%% file: thesis.tex
\documentclass{uzhthesis}
\input{headers}

\hypersetup{pdftitle={
Beyond QED: 
Electroweak and Hadronic Effects in Low-Energy Precision Physics},pdfauthor={
Sophie Kollatzsch}}

\title{Beyond QED: \\[5pt]
Electroweak and Hadronic Effects \\[5pt] in Low-Energy Precision Physics}
\author{Sophie Kollatzsch}
\from{Deutschland}
\committee{
    \member{Prof.~Dr.~Adrian~Signer~(Vorsitz)}
    \member{Prof.~Dr.~Dominik~St\"ockinger}
    \member{Prof.~Dr.~Peter~Stoffer}
}
\input{abstract}

\begin{document}
\setlength{\parindent}{0pt}

\maketitle

\chapter*{Towards the peak}
\addcontentsline{toc}{chapter}{Towards the peak}
\input{chapter/00-intro}
\chapter{Precision physics at low energies}
\input{chapter/01-precision}
\chapter{Adding electroweak effects}
\input{chapter/02-ew}

\chapter{Bringing hadrons into the loop}
\input{chapter/03-hadrons}
\chapter{Towards the future}
\input{chapter/04-outlook}

\appendix
\input{chapter/ap-tools-used}
\input{chapter/ap-renormalisation}
\input{chapter/ap-DET}

\bibliographystyle{JHEP}
\bibliography{references}{}

\end{document}

%% file: headers.tex
\usepackage[svgnames,x11names]{xcolor}
\definecolor{lightgray}{HTML}{D5D5D5}
\definecolor{lightergray}{HTML}{EEEEEE}

\usepackage[numbers,sort&compress]{natbib}
\usepackage{amsmath}
\usepackage{mathtools}
\usepackage{makecell}
\usepackage{amsfonts}
\usepackage{amssymb}
\usepackage{upgreek}
\usepackage{bbm}
\usepackage{booktabs}
\usepackage{slashed}
\usepackage[T1]{fontenc}
\usepackage{multirow}
\usepackage{multibib}
\newcites{my}{Mine}
\newcites{myt}{thesis}
\newcites{all}{References}
\usepackage{float}
\usepackage{subcaption}

\usepackage{multicol}
\usepackage[printonlyused,nohyperlinks]{acronym}
\makeatletter
    \input{acronyms}
\makeatother

\usepackage{listings}
\lstdefinelanguage{vim}{
  morekeywords={
  set, let
  map, nmap,
  filetype,
  on, off,
  autocmd,
  Plugin,
  call,
   },
morecomment=[l]{"}, 
morestring=[b]' 
}

\usepackage[colorlinks=true
,urlcolor=blue
,anchorcolor=blue
,citecolor=blue
,filecolor=blue
,linkcolor=blue
,menucolor=blue
,linktocpage=true
,pdfproducer=medialab
]{hyperref}

\usepackage{tikz}
\usetikzlibrary{decorations.pathmorphing,positioning,decorations.pathreplacing,shapes,calc}
\usetikzlibrary{decorations.pathreplacing}
\usetikzlibrary{decorations.markings}
\usetikzlibrary{arrows,backgrounds}

\tikzset{
    photon/.style={decorate, decoration={snake,amplitude=1pt,segment length=6pt}},
    zigzag it/.style={decorate, decoration=zigzag},
    gluon/.style={decorate, draw=black,decoration={coil,amplitude=4pt, segment length=5pt}},
    tightgluon/.style={decorate, draw=black,decoration={coil,amplitude=2pt, segment length=3pt}},
    fermion/.style={postaction={decorate},
        decoration={markings,mark=at position .55 with {\arrow{>}}}},
    antifermion/.style={postaction={decorate},
        decoration={markings,mark=at position .55 with {\arrow{<}}}},
  on each segment/.style={
    decorate,
    decoration={
      show path construction,
      moveto code={},
      lineto code={
        \path [#1]
        (\tikzinputsegmentfirst) -- (\tikzinputsegmentlast);
      },
      curveto code={
        \path [#1] (\tikzinputsegmentfirst)
        .. controls
        (\tikzinputsegmentsupporta) and (\tikzinputsegmentsupportb)
        ..
        (\tikzinputsegmentlast);
      },
      closepath code={
        \path [#1]
        (\tikzinputsegmentfirst) -- (\tikzinputsegmentlast);
      },
    },
  },
  mid arrow/.style={postaction={decorate,decoration={
        markings,
        mark=at position .5 with {\arrow[#1]{stealth}}
      }}},
 mfermion/.style={postaction={on each segment={mid arrow=black}}}
}

\def\centerarc[#1](#2,#3)(#4:#5:#6)
    { \draw[#1] ({#2+#6*cos(#4)},{#3+#6*sin(#4)}) arc (#4:#5:#6); }

\usepackage{enumitem}
\makeatletter
    \newlist{treelist}{itemize}{5}
    \setlist[treelist]{label=\treelist@label}

    \tikzset{treelist line/.style={thick, line cap=round, rounded corners}}
    \def\treelist@label{%
        \begin{tikzpicture}[remember picture, baseline={([yshift=-.6ex] treelist-bullet-\the\enit@depth.center)}]
            \draw [treelist line] (0, 0) -- node (treelist-bullet-\the\enit@depth) {} ++(.5em, 0);
        \end{tikzpicture}%
        \ifnum\enit@depth>1
            \tikz[remember picture, overlay] \draw [treelist line] (treelist-bullet-\the\numexpr\enit@depth-1\relax.center) |- (treelist-bullet-\the\enit@depth.center);%
        \fi
    }
\makeatother

\newcommand{\mtextsc}[1]{\relax\ifmmode\textsc{#1}\else\ac{#1}\fi}

\newcommand\mcmule{{\sc McMule}}
\newcommand{\OpenLoops}{{\rmfamily\scshape OpenLoops}}

\def\D{\mathrm{d}}

\def\MS{\overline{\text{MS}}}

\def\mcmule{{{\sc McMule}}}
\def\OL{{{\sc OpenLoops}}}

\newcommand{\M}[2]{\mathcal{M}_{#1}^{(#2)}}

\newcommand\eik{\mathcal{E}}
\newcommand\ieik{\hat{\mathcal{E}}}

\newcommand{\Amp}[2]{\mathcal{A}_{#1}^{(#2)}}
\newcommand{\AmpS}[3]{\mathcal{A}_{#1}^{(#2),#3}}

\newcommand{\cA}{{\cal A}}
\newcommand{\cM}{{\cal M}}
\newcommand{\Mmix}[1]{\mathcal{M}_{n,\,\rm mixed}^{(1)#1}}
\newcommand{\Mborn}{\mathcal{M}^{(0)}_n}

\def\pref#1{%
 \ifnum0<0#1\relax
   \newcount\foo%
   \foo=0%
   \loop
     \advance\foo +1
     \D\Upsilon_{\the\foo}
   \ifnum\foo<#1
   \repeat
 \else
   \prod_{i=1}^{#1}\D\Upsilon_i
 \fi
  \D \Phi_{n,#1}
}

\def\io{{\rm i0}^+}

\makeatletter
\def\thickhline{%
  \noalign{\ifnum0=`}\fi\hrule \@height \thickarrayrulewidth \futurelet
   \reserved@a\@xthickhline}
\def\@xthickhline{\ifx\reserved@a\thickhline
               \vskip\doublerulesep
               \vskip-\thickarrayrulewidth
             \fi
      \ifnum0=`{\fi}}
\makeatother

\newlength{\thickarrayrulewidth}
\usepackage{chngcntr}
\usepackage{acronym}
\counterwithout{footnote}{chapter}

\usepackage{ifoddpage}
\usepackage{marginnote}

\makeatletter
  \def\ps@headings{%
      \let\@oddfoot\@empty\let\@evenfoot\@empty
      \def\@evenhead{\thepage\hfil\slshape\leftmark}%
      \def\@oddhead{{\slshape\rightmark}\hfil\thepage}%
      \let\@mkboth\markboth
    \def\chaptermark##1{%
      \markboth {{%
        \ifnum \c@secnumdepth >\m@ne
            \@chapapp\ \thechapter. \ %
        \fi
        ##1}}{}}%
    \def\sectionmark##1{%
      \markright {{%
        \ifnum \c@secnumdepth >\z@
          \thesection. \ %
        \fi
        ##1}}}}
\makeatother

\newcommand{\Mew}{\Lambda_\text{EW}}

\def\D{{\rm d}}

\def\M{\mathcal{M}}

\def\cL{\mathcal{L}}

\newcommand\GeV{{\rm GeV}}

\newcommand\cO[1]{\mathcal{O} #1}

\newcommand\sigrgen[1]{\Sigma^{\rm renorm.}_{#1}}
\newcommand\sigbgen[1]{\Sigma^{\rm bare}_{#1}}

\def\D{{\rm d}}
\def\th{{\rm th}}
\def\sth{{4m_\pi^2}}
\def\dispint{\int_\sth^\infty}
\def\F{\mathcal{F}}
\def\Fpi{F_\pi^V}
\def\Pih{\Pi_{\rm had}}

\def\Pires{\Pi_{\rm res}}
\def\io{i\delta}
\def\thavg{\theta_{\rm avg}}
\def\eepp{$ ee\to \pi \pi$}
\def\eeppg{$ ee\to \pi \pi \gamma$}
\def\dpone{{s_1}}
\def\dponesq{{s^2_1}}
\def\dponesqc{{s^3_1}}
\def\dptwo{{s_2}}

\def\mcmule{{{\sc McMule}}}

\definecolor{stuff}{rgb}{0.88,0.88,0.88}
\definecolor{thesis}{rgb}{0.88,0.88,0.88}
\newcommand\thesis[1]{\textcolor{purple}{#1}}
\newcommand\other[1]{\textcolor{blue}{#1}}
\usetikzlibrary{arrows.meta}

\tikzset{
    photon/.style={decorate, decoration={snake,amplitude=1.5pt,segment length=6pt}},
    tighterphoton/.style={
    decorate,
    decoration={
      snake,
      amplitude=1pt,
      segment length=3pt
    }},
    tightphoton/.style={decorate, decoration={snake,amplitude=1.5pt,segment length=5pt}},
    zigzag/.style={decorate, decoration=zigzag},
        fermion1/.style={draw=black, postaction={decorate},decoration={markings,mark=at position .54 with {\arrow{Latex[length=3pt]}}}},
	fermion2/.style={draw=black, postaction={decorate},decoration={markings,mark=at position .72 with {\arrow{Latex[length=3pt]}}}},
    photon1/.style={decorate, decoration={snake,amplitude=1.5pt,segment length=5.25pt}}
}

\newcommand*\pFqskip{8mu}
\catcode`,\active
\newcommand*\pFq{\begingroup
        \catcode`\,\active
        \def ,{\mskip\pFqskip\relax}%
        \dopFq
}
\catcode`\,12
\def\dopFq#1#2#3#4#5{%
        {}_{#1}F_{#2}\biggl[\genfrac..{0pt}{}{#3}{#4};#5\biggr]%
        \endgroup
}
\include{figures/tikz-diags}
\usepackage{enumitem}

\renewcommand{\Re}{\mathrm{Re}}
\renewcommand{\Im}{\mathrm{Im}}

%% file: acronyms.tex
\newacro{SCET}{soft-collinear effective theory}
\newacro{NTS}{next-to-soft}
\newacro{PDG}{Particle Data Group}
\newacro{ISC}{initial-state-corrections}
\newacro{YFS}{Yennie, Frautschi and Suura}
\newacro{HVP}{hadronic vacuum polarisation}
\newacro{EW}{electroweak}
\newacro{VFF}{vector form factor}
\newacro{QCD}{Quantum Chromodynamics}
\newacro{QED}{Quantum Electrodynamics}
\newacro{MUonE}{MUon-Electron scattering}
\newacro{MOLLER}{Measurement Of a Lepton–Lepton Electroweak Reaction}
\newacro{EDM}{electric dipole moment}
\newacro{HQET}{heavy-quark effective theory}
\newacro{LBK}{Low, Burnett, and Kroll}
\newacro{LL}{leading logarithmic}
\newacro{NLL}{next-to-leading logarithmic\def\AC@acronyms@LL{@<>@<>@}}
\newacro{MEG}{Muon to Electron Gamma}
\newacro{QFT}{quantum field theory}
\newacro{CDR}{conventional dimensional regularisation}
\newacro{HEFT}{Higgs \ac{EFT}}
\newacro{ABJ}{Adler-Bell-Jackiw}
\newacro{pQCD}{perturbative QCD}
\newacro{ChPT}[$\chi$PT]{chiral perturbation theory}
\newacro{SM}{Standard Model}
\newacro{HLbL}{hadronic light-by-light}
\newacro{VMD}{Vector Meson Dominance}
\newacro{UV}{ultraviolet}
\newacro{IR}{infrared}
\newacro{SNSF}{Swiss National Science Foundation}
\newacro{DET}{disperon effective theory}
\newacro{EFT}{effective field theory}
\newacroplural{EFT}[EFTs]{effective field theories}
\newacro{LEFT}{low energy \ac{EFT}}
\newacro{SMEFT}{\ac{SM} \ac{EFT}}
\newacro{RGE}{renormalisation group evolution}
\newacro{sQED}{scalar QED}
\newacro{FsQED}{form-factor scalar QED}
\newacro{FxsQED}[F$\times$sQED]{form-factor times \ac{sQED}}
\newacro{GVMD}{Generalised Vector Meson Dominance}
\newacro{HVP}{hadronic vacuum polarisation}
\newacro{MC}{Monte Carlo}
\newacro{BSM}{beyond the \ac{SM}}
\newacro{MoR}{method of regions}
\newacro{VFF}{vector form factor}
\newacro{VP}{vacuum polarisation}
\newacro{dp}[{\tt dp}]{double precision}
\newacro{qp}[{\tt qp}]{quadruple precision}
\newacro{IR}{infrared}
\newacro{UV}{ultraviolet}
\newacro{ISC}{initial-state corrections}
\newacro{FSC}{final-state corrections}
\newacro{CT}{counterterm}
\newacro{TPE}{two-photon exchange}
\newacro{FKSl}[FKS$^\ell$]{}
\newacro{HIPA}{High Intensity Proton Accelerator}
\newacro{PSI}{Paul Scherrer Institute}
\newacro{HIMB}{High Intensity Muon Beams}
\acrodefplural{CT}{counterterms}
\newacro{PVES}{parity-violating electron scattering}
\newacro{LFV}{lepton-flavour violation}
\newacro{PS}{parton shower}
\newacro{CS}{collinear structures}
\newacro{FDH}{four-dimensional helicity}
\newacro{HV}{'t~Hooft--Veltman}
\newacro{VPC}{\ac{VP} corrections}
\newacro{LHC}{Large Hadron Collider}
\newacro{FCC}{Future Circular Collider}
\newacro{LO}{leading order}
\newacro{NLO}{next-to-leading order\def\AC@acronyms@NNLO{@<>@<>@}\def\AC@acronyms@LO{@<>@<>@}\def\AC@acronyms@NNNLO{@<>@<>@}}
\newacro{NNLO}{next-to-next-to-leading order\def\AC@acronyms@NNNLO{@<>@<>@}\def\AC@acronyms@NLO{@<>@<>@}\def\AC@acronyms@LO{@<>@<>@}}
\newacro{NNNLO}[N$^3$LO]{next-to-next-to-next-to-leading order\def\AC@acronyms@NLO{@<>@<>@}\def\AC@acronyms@LO{@<>@<>@}\def\AC@acronyms@NNLO{@<>@<>@}}

%% file: figures/tikz-diags.tex
\def\centerarc[#1](#2,#3)(#4:#5:#6)
    { \draw[#1] ({#2+#6*cos(#4)},{#3+#6*sin(#4)}) arc (#4:#5:#6); }

\newcommand\boxdiag[2]{
    \begin{gathered}
        \begin{tikzpicture}
            \draw (135:0.7) -- (135:0.5) -- (-135:0.5) -- (-135:0.7);
            \draw (45:0.7) -- (45:0.5) -- (-45:0.5) -- (-45:0.7);
            \draw[#1] (135:0.5) -- (45:0.5);
            \draw[#2] (-135:0.5) -- (-45:0.5);
        \end{tikzpicture}
    \end{gathered}
}
\newcommand\boxdiagphoton[3]{
        \begin{tikzpicture}[scale=#3,baseline=-0.5ex]
            \draw (135:0.7) -- (135:0.5) -- (-135:0.5) -- (-135:0.7);
            \draw (45:0.7) -- (45:0.5) -- (-45:0.5) -- (-45:0.7);
            \draw[#1] (135:0.5) -- (45:0.5);
            \draw[#2] (-135:0.5) -- (-45:0.5);
            \draw[photon] (-135:0.6) -- ++(-40:0.5);
        \end{tikzpicture}
}
\newcommand\boxdiagphotontwo[3]{
        \begin{tikzpicture}[scale=#3,baseline=-0.5ex]
            \draw (135:0.7) -- (135:0.5) -- (-135:0.5) -- (-135:0.7);
            \draw (45:0.7) -- (45:0.5) -- (-45:0.5) -- (-45:0.7);
            \draw[#1] (135:0.5) -- (45:0.5);
            \draw[#2] (-135:0.5) -- (-45:0.5);
            \draw[photon] (135:0.6) -- ++(40:0.5);
        \end{tikzpicture}
}
\newcommand\pentagon[3]{
        \begin{tikzpicture}[scale=#3,baseline=-0.5ex]
            \draw (135:0.7) -- (135:0.5) -- (-135:0.5) -- (-135:0.7);
            \draw (45:0.7) -- (45:0.5) -- (-45:0.5) -- (-45:0.7);
            \draw[#1] (135:0.5) -- (45:0.5);
            \draw[#2] (-135:0.5) -- (-45:0.5);
            \draw[photon] (-0.35, 0) -- ++(0:-0.4);
        \end{tikzpicture}
}

\def\disperonphotonbox{\boxdiag{zigzag, line width=1.2pt}{photon}}

\newcommand{\seagulld}[1]{
    \begin{tikzpicture}[scale=#1,baseline=-0.5ex]
    \draw (0,-1) -- (0.8,-1) -- (0.8,1) -- (0,1); 
    \draw[zigzag, line width=1.2pt] (0.8,-1) -- (2.4,0);
    \draw[zigzag, line width=1.2pt] (0.8,1) -- (2.4,0);
    \draw[dashed] (3.6,-1) -- (2.4,0) -- (3.6,1);
    \end{tikzpicture}
}

\newcommand{\seagulleftdd}[1]{
    \begin{tikzpicture}[scale=#1,baseline=-0.5ex]
    \draw[dashed] (45:0) -- (45:1.2);
    \draw (-135:0) -- (-135:1.2);
    \draw (135:0) -- (135:1.2);
    \draw[dashed] (-45:0.22) -- (-45:1.2);
    \draw
        (0,0) .. controls ++(-1.2,0.8) and ++(-1.2,-0.8) .. (0,0);
    \draw[fill=white] (0:0) circle (0.22);
    \node at (0:0) {3};
    \end{tikzpicture}
}
\newcommand{\seagulls}[1]{
    \begin{tikzpicture}[scale=#1,baseline=-0.5ex]
    \draw (0,-1) -- (0.8,-1) -- (0.8,1) -- (0,1); 
    \draw[zigzag, line width=1.2pt] (0.8,-1) -- (2.4,0);
    \draw[photon] (0.8,1) -- (2.4,0);
    \draw[dashed] (3.6,-1) -- (2.4,0) -- (3.6,1);
    \end{tikzpicture}
}

\newcommand{\seagulleftssix}[1]{
    \begin{tikzpicture}[scale=#1,baseline=-0.5ex]
    \draw (135:0.2) -- (135:1.2);
    \draw  (-135:0.2) -- (-135:1.2);
    \draw[dashed] (45:0.2) -- (45:1.2);
    \draw[dashed] (-45:0.2) -- (-45:1.2);
    \draw[photon] (-135:0.9) arc[start angle=-135, end angle=20, radius=0.4]; 
    \draw (0:0) circle (0.22);
    \node at (0:0) {1};
    \end{tikzpicture}
}
\newcommand{\seagulleftseight}[1]{
    \begin{tikzpicture}[scale=#1,baseline=-0.5ex]
    \draw (135:0.2) -- (135:1.2);
    \draw  (-135:0.2) -- (-135:1.2);
    \draw[dashed] (45:0.2) -- (45:1.2);
    \draw[dashed] (-45:0.2) -- (-45:1.2);
    \draw[photon] (-135:0.9) arc[start angle=-135, end angle=20, radius=0.4]; 
    \draw (0:0) circle (0.22);
    \node at (0:0) {2};
    \end{tikzpicture}
}

\tikzset{
  midarrow/.style={
    postaction={decorate},
    decoration={markings, mark=at position 0.5 with {\arrow{<}}}
  }
}

\newcommand{\fourpointsixd}[1]{
    \begin{tikzpicture}[scale=#1,baseline=-0.5ex]
    \draw[midarrow] (135:0.2) -- (135:1);
    \draw[midarrow] (-135:1) -- (-135:0.2);
    \draw[dashed] (45:0.2) -- (45:1);
    \draw[dashed] (-45:0.2) -- (-45:1);
    \fill[white] (0:0) circle (0.22);
    \draw (0:0) circle (0.22);
    \node at (0:0) {1};
    \end{tikzpicture}
}
\newcommand{\fivepointsixd}[1]{
    \begin{tikzpicture}[scale=#1,baseline=-0.5ex]
    \draw[midarrow] (135:0.2) -- (135:1) ;
    \draw[midarrow] (-135:1) -- (-135:0.2);
    \draw[dashed] (45:0.2) -- (45:1);
    \draw[dashed] (-45:0.2) -- (-45:1);
    \draw[photon] (90:0.2) -- (90:1);
    \draw[photon,color=white] (-90:0.3) -- (-90:1);
    \fill[white] (0:0) circle (0.22);
    \draw (0:0) circle (0.22);
    \node at (0:0) {1};
    \end{tikzpicture}
}

\newcommand{\fourpointeightd}[1]{
    \begin{tikzpicture}[scale=#1,baseline=-0.5ex]
        \draw[midarrow] (135:0.2) -- (135:1);
    \draw[midarrow] (-135:1) -- (-135:0.2);
    \draw[dashed] (45:0.2) -- (45:1);
    \draw[dashed] (-45:0.2) -- (-45:1);
    \fill[white] (0:0) circle (0.22);
    \draw (0:0) circle (0.22);
    \node at (0:0) {2};
    \end{tikzpicture}
}

\newcommand{\fivepointeightd}[1]{
    \begin{tikzpicture}[scale=#1,baseline=-0.5ex]
    \draw[midarrow] (135:0.2) -- (135:1) ;
    \draw[midarrow] (-135:1) -- (-135:0.2);
    \draw[dashed] (45:0.2) -- (45:1);
    \draw[dashed] (-45:0.2) -- (-45:1);
    \draw[photon] (90:0.2) -- (90:1);
    \draw[photon, color=white] (-90:0.3) -- (-90:1);
    \fill[white] (0:0) circle (0.22);
    \draw (0:0) circle (0.22);
    \node at (0:0) {2};
    \end{tikzpicture}
}

\newcommand{\sixpoint}[1]{
    \begin{tikzpicture}[scale=#1,baseline=-0.5ex]
    \draw[midarrow] (-150:0.2) -- (-150:1.) ;
    \draw[dashed] (-30:0.2) -- (-30:1.);
    \draw[midarrow] (-90:1.) -- (-90:0.2);
    \draw[midarrow] (90:0.2) -- (90:1.);
    \draw[midarrow] (150:1.0) -- (150:0.2);
    \draw[dashed] (30:0.2) -- (30:1.);
    \fill[white] (0:0) circle (0.22);
    \draw (0:0) circle (0.22);
    \node at (0:0) {3};
    \end{tikzpicture}
}

\newcommand{\hvpsix}[1]{
\begin{tikzpicture}[scale=#1,baseline=-0.5ex]
    \draw[midarrow] (135:0.2) -- (135:1) ;
    \draw[midarrow] (-135:1) -- (-135:0.2);
    \draw[midarrow] (45:1) -- (45:0.2);
    \draw[midarrow] (-45:0.2) -- (-45:1);
    \fill[white] (0:0) circle (0.22);
    \draw (0:0) circle (0.22);
    \node at (0:0) {4};
    \end{tikzpicture}
}

\newcommand{\hvpeight}[1]{
\begin{tikzpicture}[scale=#1,baseline=-0.5ex]
    \draw[midarrow] (135:0.2) -- (135:1) ;
    \draw[midarrow] (-135:1) -- (-135:0.2);
    \draw[midarrow] (45:1) -- (45:0.2);
    \draw[midarrow] (-45:0.2) -- (-45:1);
    \fill[white] (0:0) circle (0.22);
    \draw (0:0) circle (0.22);
    \node at (0:0) {5};
    \end{tikzpicture}
}

%% file: abstract.tex
\abstractE{Particle physics 
has entered the era in which 
high precision experiments are taking centre stage.
To fully exploit their potential, experimental measurements must be accompanied by
equally accurate theoretical predictions of the Standard Model.
For low-energy lepton scattering experiments, higher-order QED corrections form the foundation of such predictions.
Building upon them, the next step is to include corrections that go beyond QED.
\\
Over the past decade, the Monte Carlo framework \mcmule{} has grown into a recognised tool capable of providing predictions in QED up to next-to-next-to-leading order and beyond that can be directly used by experiments.
This thesis extends \mcmule{} by adding higher-order electroweak and hadronic effects in an efficient and systematic way.
\\
This endeavour comes with a wide range of challenges.
While hadronic effects require complicated experimental input that needs to be combined with the requirements of a Monte Carlo code, electroweak effects increase the complexity of almost every layer of \mcmule{} and introduce a range of intricate technical and phenomenological aspects.
We overcome several of these challenges by exploiting effective field theory methods, and utilise automatised tools where possible.
\\
This work paves the way for \mcmule{}
to deliver the theoretical precision needed for
stringent studies of non-perturbative effects in lepton processes with internal (such as the hadronic vacuum polarisation) and external (such as pion-pair production) hadrons and for advancing the field of parity-violating electron scattering.
}

\declaration{This thesis is based on the following works to which the author contributed directly:
    \nocitemy{Fang:2026naz}
    \nocitemy{Kollatzsch:2026ubi}
    \nocitemy{Fang:2025mhn}
    \nocitemy{Kollatzsch:2025pnp}
    \nocitemy{Aliberti:2024fpq} 
    \nocitemy{Kollatzsch:2022bqa} 
    \bibliographymy{thesis}{} \bibliographystylemy{JHEP}
\noindent
Hence, text may be copied in verbatim without direct reference.
The work presented in the thesis has been supported by the \ac{SNSF} under contract \href{https://data.snf.ch/grants/grant/207386}{207386}.
}

%% file: chapter/00-intro.tex
Imagine standing in a valley, 
perfectly described by a map, 
surrounded by mountains, 
their peaks always hidden in clouds.
Every path and peak explored so far appears exactly as the map predicts.
Still, those clouds remain,
making you wonder whether a map can truly capture places no one has ever seen. \\

That is exactly the situation in particle physics.
Our map of the fundamental building blocks of nature, the \acl{SM} of particle physics, is extraordinarily successful in describing the world.
Yet, some mysteries, challenging our present view of the universe, remain unexplained. \\

To uncover what lies beyond our current knowledge, 
to climb more of those peaks, 
we must understand nature in ever greater detail.
This endeavour relies not only on technological advances, but goes hand-in-hand with equally powerful theoretical predictions. \\

This thesis contributes to the development of the theoretical tools that make such explorations possible.

\begin{figure}[h!]
\centering
\includegraphics[width=0.55\linewidth]{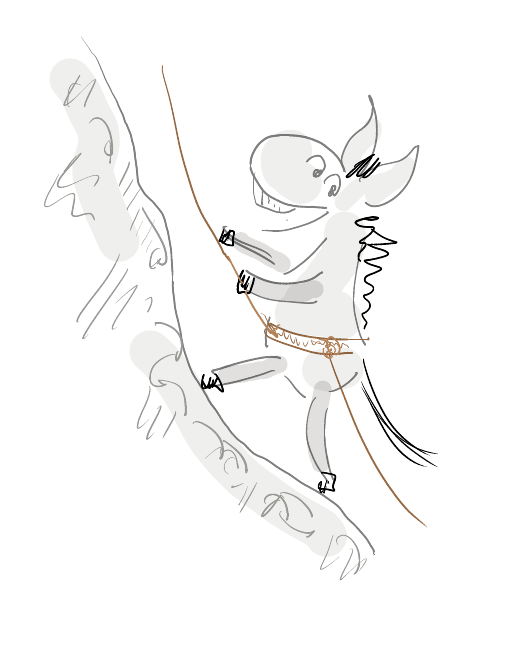}
\end{figure}

\newpage

Particle physicists around the world operate some of the largest scientific infrastructures ever built in order to measure some of nature's smallest effects with the greatest level of detail ever attained.
These efforts aim to reveal the limits of our current description of fundamental interactions, and yet continue to confirm the triumph of the \ac{SM} of particle physics.
While discovery machines such as the \ac{LHC} aim for ever higher energies to directly produce new particles, experiments at the precision and intensity frontier, such as MEG at the \ac{PSI}, aim to measure properties of known particles in ever greater detail.
Although this thesis does not directly serve the MEG experiment, we use its physics environment to motivate and illustrate several key concepts.

MEG is one of the flagship experiments at the high-intensity frontier, 
where enormous numbers of particles are required to probe processes that are either forbidden or extremely rare within the \ac{SM}.
Any observation of such a forbidden process would directly indicate a breakthrough in particle physics, a discovery of \ac{BSM} effects.
At the high-precision frontier, measurements of \ac{SM} processes are compared against equally precise theoretical predictions, potentially uncovering deviations caused by \ac{BSM}.
Together, they form the field of low-energy precision physics -- the area of research explored in this thesis.

At its core, this thesis is devoted to refining the \ac{SM} predictions for low-energy processes and making them directly accessible to experimental analyses through a Monte Carlo framework.
Generally, experiments strongly depend on such tools to
\begin{itemize}
    \item model their background: This is the core of the high-precision frontier. 
    On a more practical level, measuring well-known \ac{SM} processes is crucial to enable experiments to validate their setup.
    \item model their signal: This could be a potential \ac{BSM} scenario, but also a \ac{SM} process that requires a less precisely known parameter or quantity as an input.
    By repeatedly comparing the measured data with its theoretical prediction, the experiment can determine the value of this input parameter that best reproduces their observations.
\end{itemize}
At energy scales relevant for the MEG experiment and for all other experiments that are of main interest in this thesis (see Table~\ref{tab:experiments}), \ac{QED} is the dominant interaction describing the respective background processes.
The signal, however, if not exclusively due to \ac{BSM}, also demands a precise prediction of more complicated interactions.
\begin{itemize}
    \item 
    \Ac{EW} effects, due to exchange of the \ac{EW} gauge bosons, 
    are conceptually and technically far more challenging than their \ac{QED} counterpart.
    Yet, it is precisely this fundamentally different behaviour that gives rise to a broad range of physics opportunities.
    \item Hadronic effects, arising from the non-perturbative nature of \ac{QCD} at low energies, depend on intricate objects that are often known only with limited precision -- if at all.
    Their determination constitutes a research programme on its own.
    Yet, they enter precision predictions and potentially limit their achievable accuracy.
\end{itemize}
In order to fully realise the physics potential of ongoing and upcoming low-energy experiments, the best possible description of hadrons and nuclei must be combined with the most precise \ac{QED} and \ac{EW} radiative corrections and implemented into a Monte Carlo framework capable of providing precision predictions directly usable by experiments.
This is precisely the challenge addressed in this thesis.

We extend the Monte Carlo framework \mcmule{}, originally developed for higher-order corrections in \ac{QED} in preceding theses~\cite{Ulrich:2020frs,Engel:2022kde}, to systematically incorporate \ac{EW} and hadronic effects in an efficient and automated manner, paving the way towards establishing \mcmule{} as \textit{the} simulation tool for the intensity and precision frontiers of low-energy particle physics.

\begin{table}
\centering
\begin{tabular}{p{2cm} p{2.5cm} p{2.5cm} p{2.75cm} p{3cm}}
\toprule
experiment & measured \newline quantity \newline (selected,\newline differential) & signal & background \newline (selected) & target precision \newline (experimental) \\
\midrule
MEG~II & $\text{BR}(\mu \to e \gamma)$ & LFV & SM $\mu \to e \nu\bar\nu \gamma$ & $\leq 6 \times 10^{-14}$~\cite{MEGII:2018kmf}  \\
\midrule
MUonE & $\mu e \to \mu e$ & HVP & LO EW + \newline QED $\mu e \to \mu e$ & $0.001\,\%$~\cite{MUonE:2016hru} \\
\midrule
CMD-3 & $ee \to \pi\pi$ & $F^V_\pi(q^2)$ & QED $ee\to\pi\pi$ & $0.7\,\%$~\cite{CMD-3:2023alj} \\
\midrule
KLOE & $ee \to \pi\pi\gamma$ & $F^V_\pi(q^2)$ & QED $ee\to\pi\pi\gamma$ & $0.8\,\%$~\cite{KLOE:2012anl} \\
\midrule
MOLLER & $A_{LR}(ee \to ee)$ & EW $ee\to ee$ & QED $ee\to ee$ & $2-3\,\%$~\cite{MOLLER:2014iki} \\
\midrule
P2 & $A_{LR}(e p \to e p)$ & EW $ep\to ep$ & QED $ep\to ep$ & $1-2\,\%$~\cite{Becker:2018ggl} \\
\bottomrule
\end{tabular}
\caption{
Overview of selected experiments 
that play a significant role
throughout this thesis.
We either show results (MOLLER, CMD-3 and KLOE), refer to future work (P2), or use them for illustration (MEG~II and MUonE).
We show the measured quantities from which the signals are extracted and a selection of the corresponding background processes.
The target precision states the (anticipated) relative uncertainty on the measured quantity, except for MEG~II, where it gives the anticipated absolute value.
The uncertainty associated with the theory prediction for the background is expected to be considerably smaller.
For example, the ongoing KLOE and CMD analyses aim to improve the precision quoted in the table by about a factor of two~\cite{KLOE:private}. 
To this end, they require a theoretical precision of $\leq 0.1\%$ for differential cross sections for $ee\to\pi\pi(\gamma)$~\cite{KLOE:private}.
We refer to Chapter~\ref{chap:precision} for an introduction and explanation of all quantities and abbreviations shown.
}
\label{tab:experiments}
\end{table}

%% file: chapter/01-precision.tex
\label{chap:precision}
Experiments at the high-precision and high-intensity frontier of particle physics provide some of the most stringent tests of the \ac{SM}.
Thanks to its accelerator infrastructure providing the highest intensities worldwide of low momentum pions and muons, \ac{PSI} is the home of several world-leading particle physics experiments~\cite{Signer:2021hxr}.
\begin{tikzpicture}[remember picture,overlay,shift=(current page.north west)]
\begin{scope}[x={(current page.north east)},y={(current page.south west)}]
\node [overlay,remember picture] at (0.76,0.15)
{\includegraphics[width=0.35\textwidth]{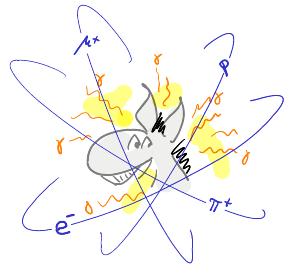}};
\end{scope}
\end{tikzpicture}
One of those experiments currently taking data at \ac{PSI} is the MEG~II experiment~\cite{MEGII:2018kmf}, following its predecessor MEG~\cite{MEG:2016leq}.
By aiming for a measurement of $\mu\to e \gamma$, MEG pushes the study of \ac{LFV} of the muon to an extraordinary level of precision.
Together with the Mu3e experiment ($\mu \to eee$)~\cite{Mu3e:2020gyw} and $\mu \to e$ conversion in nuclei ($\mu N \to e N$) measurements (for example Mu2e~\cite{Mu2e:2014fns} and COMET~\cite{COMET:2018auw}), it belongs to the \textit{golden channels} of particle physics.
Those processes allow for a `background free' search for \ac{BSM} physics.
For example, the process $\mu\to e \gamma$ is realised in the \ac{SM} through neutrino oscillation. 
This loop process leads to a branching ratio (defined later in~\eqref{eq:defBRMEG}) of below $ 10^{-50}$~\cite{Petcov:1976ff}. 
This is roughly 40 orders of magnitude below the current experimental precision and hence, inaccessible from the practical point of view.
A theoretical and experimental review on those topics can be found in~\cite{Calibbi:2017uvl}.

However, even when the \ac{SM} prediction for the process of interest is negligible, a truly background-free search exists only as an idealisation.
While the MEG signal is time coincident, back-to-back and monoenergetic with outgoing-particle energies of the order of the mass of the muon $E_e \simeq E_\gamma \simeq m_\mu /2 $, finite detector resolutions inevitably allow background events to mimic this signature.
The dominant background contribution is accidental, i.e. a combination of the normal muon decay $\mu \to e \nu \bar\nu$ and a photon originating from another process (for example through $ee\to\gamma\gamma$ or the radiative muon decay $\mu \to e \nu \bar\nu \gamma$), and can be rejected by requiring electron and photon to be produced at the `same' time (within the detector resolution).
In contrast, the identification of the (irreducible) background due to a $\mu \to e \nu \bar\nu \gamma$ event with small neutrino energies requires precise knowledge of the kinematics.
While this poses challenging requirements on the detector, it also requires the differential decay width (introduced later in~\eqref{eq:defdecaywidth})
\begin{align}
    \label{eq:whatMEGneeds}
    \frac{\mathrm{d}^3 }{\mathrm{d} E_\gamma \,\, \mathrm{d} E_e \,\, \mathrm{d} \theta_{e\gamma} } \,\, \Gamma_{\mu \to e \nu \bar\nu \gamma}\,,
\end{align}
where $\theta_{e\gamma}$ is the angle between the electron and photon, to be known very precisely.
This is where high-precision predictions of \ac{SM} processes become indispensable, even at the high-intensity frontier.
In the case of MEG, the quantity in~\eqref{eq:whatMEGneeds} was also measured by the experiment itself~\cite{MEG:2013mmu}.

Moreover, \eqref{eq:whatMEGneeds} already gives a sense of the complexity of such a fully-differential prediction.
A direct comparison with experiment requires modelling their detector as accurately as possible, that is through a full detector simulation (see for example~\cite{Cattaneo:2011ep} for the MEG analysis tools). 
Consequently, it relies on a Monte Carlo tool capable of handling complex integrations including experimental acceptance cuts. 

While there exists a wide range of such tools for various experiments and processes (see~\cite{Campbell:2022qmc,Aliberti:2024fpq} for overviews of such tools), this thesis is devoted to the development of the Monte Carlo framework \mcmule{} (Monte Carlo for muons and other leptons)~\cite{Banerjee:2020rww, McMule:manual} whose code and results are publicly available at
\begin{quote}
    \url{https://mule-tools.gitlab.io}
\end{quote}
More precisely, we describe the efforts~\cite{Kollatzsch:2022bqa,Aliberti:2024fpq,Fang:2025mhn,Kollatzsch:2025pnp,Kollatzsch:2026ubi,Fang:2026naz}
that have been undertaken to extend \mcmule{} to not only include perturbative \ac{QED}~\cite{Ulrich:2020frs,Engel:2022kde} but also \ac{EW} (Chapter~\ref{chap:EW}) and hadronic (Chapter~\ref{chap:hadrons}) effects in a systematic way.

The remainder of this chapter is devoted to presenting the relevant concepts, methods, and challenges associated with this endeavour. 
As emphasised before, we introduce and motivate them in the context of the MEG experiment (see Table~\ref{tab:overview}).
More precisely, in Section~\ref{sec:perturbativeQED} we introduce some basic notations and concepts of perturbative \ac{QED} needed for later discussions.
This is followed by concepts that go beyond perturbative \ac{QED}.
Section~\ref{sec:beyondQED} focuses mainly on how \ac{EW} effects can be described at low energies.
While this energy regime simplifies certain aspects of \ac{EW} calculations, it increases the complexity of \ac{QCD} effects, which appear in the form of non-perturbative hadronic contributions.
Some of these complications are discussed in Section~\ref{sec:beyondperturbation}.
Section~\ref{sec:mcmule} is then devoted to the foundations of \mcmule{}, our tool for turning these theoretical ingredients into physical predictions.
We conclude in Section~\ref{sec:challenges} with an overview of challenges that appear when higher-order \ac{QED} calculations are combined with \ac{EW} and hadronic effects.

Throughout this work, \acp{EFT} serve as a guiding and powerful tool.
An overview of those encountered and employed is given in Table~\ref{tab:EFTs}.

\begin{table}[]
\centering
\begin{tabular}{p{3.75cm} p{4.5cm} p{5.5cm}}
\toprule
MEG's                   & motivates & contribution of this thesis \\
\midrule
\ac{SM} background \dots   &  perturbative higher-order \acs{QED} corrections \newline (Section~\ref{sec:perturbativeQED}). &            \\
\midrule
\dots in a \newline fully-differential form & the Monte Carlo framework \mcmule{} (Section~\ref{sec:mcmule}).   &  Chapters~\ref{chap:EW} and~\ref{chap:hadrons} are realised in \mcmule{}.\\
\midrule
signal                &  effects beyond pure \acs{QED} (Section~\ref{sec:beyondQED}) that are described in \acs{LEFT}.         &   Chapter~\ref{chap:EW} exploits \acs{LEFT} to describe \acs{EW} effects at low energies and combines them with higher-order \acs{QED}.                         \\
\midrule
connection to other observables         &  the puzzle around the $(g-2)$ of the muon that involves non-perturbative contributions (Section~\ref{sec:beyondperturbation}).  &             Chapter~\ref{chap:hadrons} presents the method enabling the incorporation of non-perturbative objects into higher-order calculations within a Monte Carlo code. \\
\bottomrule
\end{tabular}
\caption{Overview of concepts introduced in this thesis (Chapter~\ref{chap:precision}), how they are motivated by the MEG experiment and how the results of this thesis (Chapters~\ref{chap:EW} and~\ref{chap:hadrons}) contribute to them.}
\label{tab:overview}
\end{table}

\begin{table}[]
\centering
\begin{tabular}{p{1cm} p{1cm} p{4cm} p{4.5cm} p{3.5cm}}
\toprule
\multicolumn{2}{l}{\acs{EFT}}                    & description & technical use case in \mcmule{} & appearance throughout thesis \\
\midrule
\multicolumn{2}{l}{\acs{LEFT}}                   &   describes and includes higher orders of \ac{EW} (and \ac{BSM}) effects  at $\sqrt{s} \ll 100\,{\rm GeV}$ &     &    introduced in Section~\ref{sec:beyondQED}, basis for Chapter~\ref{chap:EW}                          \\
\cmidrule(lr){2-5}
& SCET &  describes a very energetic but light fermion   & overcome non-availability of massive two-loop amplitudes and recover their \acs{IR} properties        &   \multirow{2}{*}{\parbox{3.1cm}{introduced in Section~\ref{sec:mcmule}, used for all \acs{NNLO} results in Sections~\ref{sec:mollerresults} and~\ref{sec:results}}}                           \\
\cmidrule(lr){2-4}
 & HQET &  describes a heavy fermion emitting a soft photon  &  numerical stability of radiative matrix elements during phase-space integration       &                              \\
\midrule
\multicolumn{2}{l}{\acs{ChPT}}                   & describes \ac{QCD} below \newline $\approx 770\,{\rm MeV}$  &          & introduced in Section~\ref{sec:beyondperturbation}, potentially to be used in future \acs{LEFT} predictions (Chapter~\ref{chap:EW})\\
\midrule
\multicolumn{2}{l}{\acs{DET}}                   &  describes amplitudes involving dispersion relations in the limit of large values of the dispersion parameter                &   numerical stability in dispersive integration      &      introduced in Section~\ref{sec:det}, used for results in Section~\ref{sec:results}            \\
\bottomrule
\end{tabular}
\caption{Overview of \acp{EFT} that appear in this thesis.
For further explanations, context and abbreviations we refer to the respective sections given in the last column.}
\label{tab:EFTs}
\end{table}

\section{Fundamentals of perturbative QED}
\label{sec:perturbativeQED}
The \ac{SM} is a relativistic \acl{QFT} whose predictive power rests on perturbative expansions.
In the \ac{SM}, the muon decay (and its radiative version, shown in~\eqref{eq:treeamp}) can be described in terms of the Fermi constant $G_F$.
As we will discuss in Section~\ref{sec:EWeffectsintro}, this description is part of the \ac{LEFT}.
Radiative corrections to the Fermi theory are governed by \ac{QED}, a subset of the full \ac{SM},
\begin{align}
    \mathcal{L}_{\rm QED} = \bar\psi_j (i \slashed{D} - m_j)\psi_j - \frac{1}{4} F_{\mu\nu}F^{\mu\nu} + \text{gauge-fixing terms}\,,
    \label{eq:LQED}
\end{align}
where $F^{\mu\nu} = \partial^\mu A^\nu - \partial^\nu A^\mu$ is the field-strength tensor and the covariant derivative acts as $D_\mu = (\partial_\mu - i e \, Q_j A_\mu)$ on fermion fields $\psi_j$ with mass $m_j$ and $Q_\ell = -1$ for the leptons $\ell \in\{e,\mu,\tau\}$ and $Q_u = 2/3$ and $Q_d =-1/3 $ for the $u$- and $d$-type quarks.
The electromagnetic gauge coupling $e$ is typically expressed in terms of the fine-structure constant $\alpha$
\begin{align}
    \label{eq:OSalpha}
    \alpha = \frac{e^2}{4 \pi} \approx \frac{1}{137}\,.
\end{align}
Since $\alpha \ll 1$, we can rely on perturbation theory when using~\eqref{eq:LQED} to calculate processes in \ac{QED}, such as $\mu \to e \nu \bar\nu \gamma$ needed in~\eqref{eq:whatMEGneeds}.
The amplitude for a process with $n$ final states at loop order $\ell$ is denoted as $\Amp{n}{\ell}$ and contributes to the total amplitude $\cA_n $ as
\begin{align}
 \cA_n = \Amp{n}{0} + \alpha \, \Amp{n}{1} + \alpha^2 \, \Amp{n}{2} + \mathcal{O}(\alpha^3)\,,
 \label{eq:amplitudedecomp}
\end{align}
where $\Amp{n}{0}$ can in general already contain $\alpha^m$.
For $\mu \to e \nu \bar\nu \gamma$, this means in terms of diagrams (with $n=4$, only example diagrams are shown)
\begin{subequations}
\label{eq:nloopamp}
\begin{align}
     \begin{gathered}
    \begin{tikzpicture}[scale=0.5]
        \draw[thick] (0,0) -- (-2,2)  node [left] {$\mu$};
        \draw (0,0) -- (-2,-2); 
        \draw[dashed] (0,0) -- (2,2); 
        \draw[dashed] (0,0) -- (2,-2); 
        \fill[black] (0,0) circle (0.2);
        \draw[photon] (-1,-1) -- (0,-2);
    \end{tikzpicture}
    \end{gathered} &\subset \Amp{n}{0}\,, \label{eq:treeamp}\\
          \begin{gathered}
    \begin{tikzpicture}[scale=0.5]
        \draw[thick] (0,0) -- (-2,2)  node [left] {$\mu$};
        \draw (0,0) -- (-2,-2); 
        \draw[dashed] (0,0) -- (2,2); 
        \draw[dashed] (0,0) -- (2,-2); 
        \fill[black] (0,0) circle (0.2);
        \draw[photon] (-1,-1) -- (0,-2);
        \draw[photon] (-1.4,-1.4) -- (-1.4,1.4);
        \fill[purple] (-1.4,-1.4) circle (0.1);
        \fill[purple] (-1.4,1.4) circle (0.1);
    \end{tikzpicture}
    \end{gathered} &\subset \frac{\textcolor{purple}{e^2}}{4 \pi} \,\Amp{n}{1} = \alpha \, \Amp{n}{1}\,, \label{eq:1loopamp} \\
    \begin{gathered}
    \begin{tikzpicture}[scale=0.5]
        \draw[thick] (0,0) -- (-2,2)  node [left] {$\mu$};
        \draw (0,0) -- (-2,-2); 
        \draw[dashed] (0,0) -- (2,2); 
        \draw[dashed] (0,0) -- (2,-2); 
        \fill[black] (0,0) circle (0.2);
        \draw[photon] (-0.7,-0.7) -- (0,-1.7);
        \draw[photon] (-1.1,-1.1) -- (-1.1,1.1);
        \fill[purple] (-1.1,-1.1) circle (0.1);
        \fill[purple] (-1.1,1.1) circle (0.1);
        \draw[photon] (-1.6,-1.6) -- (-1.6,1.6);
        \fill[purple] (-1.6,-1.6) circle (0.1);
        \fill[purple] (-1.6,1.6) circle (0.1);
    \end{tikzpicture}
    \end{gathered}
    +
    \begin{gathered}
    \begin{tikzpicture}[scale=0.5]
        \draw[thick] (0,0) -- (-2,2)  node [left] {$\mu$};
        \draw (0,0) -- (-2,-2); 
        \draw[dashed] (0,0) -- (2,2); 
        \draw[dashed] (0,0) -- (2,-2); 
        \fill[black] (0,0) circle (0.2);
        \draw[photon] (-1,-1) -- (0,-2);
        \draw[photon] (-1.4,-1.4) -- (-1.4,1.4);
        \fill[purple] (-1.4,-1.4) circle (0.1);
        \fill[purple] (-1.4,1.4) circle (0.1);
        \fill[gray] (-1.4,0) circle (0.5);
        \fill[purple] (-1.4,0.5) circle (0.1);
        \fill[purple] (-1.4,-0.5) circle (0.1);
    \end{tikzpicture}
    \end{gathered}
    &\subset \alpha^2\,\Amp{n}{2}\,. \label{eq:2loopamp}
\end{align}
\end{subequations}
The second diagram of~\eqref{eq:2loopamp} is a fermionic contribution, containing the \ac{VP}, that depends on the number of active fermions $n_f$ contributing to such a closed loop.
In general, these are all leptons and quarks. 
The latter come with a factor $N_c$ that denotes the number of colours and provide the \ac{HVP}.
Dealing with quarks at low energies is a separate challenge that we will come to in Section~\ref{sec:beyondperturbation}.
The other contributions in~\eqref{eq:nloopamp} are called bosonic.
Independently of this classification, the calculation of amplitudes involving loops, in particular $\Amp{n}{2}$ and beyond, presents one of the main bottlenecks of precision calculations in particle physics (and beyond), see for example~\cite{Weinzierl:2006qs,Smirnov:2012gma}.
In fact, the bosonic contributions to~\eqref{eq:2loopamp} are currently not available.
Even if $G_F$ was reduced to a pure vector interaction without $\gamma_5$ (we provide its complete interaction structure later in~\eqref{eq:LFermi}), those contributions would only be known in an analytical form with $m_e = m_\mu = 0$, i.e. $\ell \ell \to \gamma \gamma^*$~\cite{Garland:2001tf,Garland:2002ak,Gehrmann:2011ab,Badger:2023xtl}. 
While there also exist numerical ways to evaluate such integrals, analytical approaches are typically preferred for phenomenological applications given their faster evaluation time.
However, work is ongoing to overcome this shortcoming, e.g.~\cite{PetitRosas:2025xhm,Pozzoli:2026eiu}.

While calculating amplitudes with loops, we face singularities that can be treated in dimensional regularisation that changes the loop integration to
\begin{align}
    \label{eq:intro-mcmule-measure}
    \int \frac{\mathrm{d}^4 k}{(2\pi)^4} \to \mu^{4-d} \int \frac{\mathrm{d}^d k}{(2\pi)^d} \overset{
    \substack{
    \text{\mcmule{}'s} \\
    \text{convention}
    }
    }{\longrightarrow}  \mu^{4-d} \,\Gamma(1-\epsilon) \int\frac{\mathrm{d}^d k}{i (4\pi)^{-d/2}} =\int \left[\mathrm{d}k\right]\,,
\end{align}
and hence, regularises them in $d=4-2\epsilon$ dimensions such that they appear as $1/\epsilon^n$ poles.
In~\eqref{eq:intro-mcmule-measure} we have introduced the convention that is used within \mcmule{}~\cite{Ulrich:2020frs}.
$\Gamma(x)$ denotes the gamma function. 

While \ac{UV} singularities ($k \to \infty$) can be removed from any $\cA_n$ by appropriately renormalising the fields and parameters in the Lagrangian~\eqref{eq:LQED}, the \ac{IR} singularities ($k \to 0$) remain.
This is not surprising as the amplitude is not a physical quantity.
We instead define the cross section
\begin{align}
    \sigma =\sigma^{(0)} + \alpha\, \sigma^{(1)} + \alpha^2\, \sigma^{(2)} + \mathcal{O}(\alpha^3)\,,
\end{align}
where squared amplitudes, that we refer to as matrix elements,
\begin{align}
    \label{eq:matrix-elements}
    \cM_n &= \vert \cA_n \vert^2 = \vert \Amp{n}{0} \vert^2 + \alpha \, 2 \, \text{Re}[ \Amp{n}{1} (\Amp{n}{0})^\dagger ] + \alpha^2 \, \left( \vert \Amp{n}{1} \vert^2 + 2 \, \text{Re}[ \Amp{n}{2} (\Amp{n}{0})^\dagger ] \right) + \mathcal{O}(\alpha^3) \\
    &= \M^{(0)}_n + \alpha \,\M^{(1)}_n + \alpha^2 \,\M^{(2)}_n + \mathcal{O}(\alpha^3) \notag
\end{align}
enter according to their counting in $\alpha$, i.e.
\begin{subequations}
    \label{eq:defsigma1}
    \begin{align}
    \label{eq:sigma1specific}
   \alpha^1\,\sigma^{(1)} &= 
   \alpha^1\,\int\mathrm{d}\Phi_n \, \M^{(1)}_n +
   \alpha^0\,\int\mathrm{d}\Phi_{n+1} \, \M_{n+1}^{(0)}\,, \\ 
   \label{eq:sigma2specific}
   \alpha^2\,\sigma^{(2)}  &= \alpha^2\,\int\mathrm{d}\Phi_n \,\M^{(2)}_n + \alpha^1\,\int\mathrm{d}\Phi_{n+1} \, \M_{n+1}^{(1)} + \alpha^0\,\int\mathrm{d}\Phi_{n+2} \,\M_{n+2}^{(0)}\,,
\end{align}
\end{subequations}
together with their $n$ particle phase-space integral $\mathrm{d}\Phi_{n}$.
Together, they form the \ac{LO} ($\sigma^{(0)}$), \ac{NLO} ($\sigma^{(1)}$) and \ac{NNLO} ($\sigma^{(2)}$) contribution, and so on.
In~\eqref{eq:defsigma1}, in addition to the virtual amplitudes~\eqref{eq:nloopamp}, also the real amplitudes with additional photon emission
\begin{subequations}
\begin{align}
       \begin{gathered}
    \begin{tikzpicture}[scale=0.5]
        \draw[thick] (0,0) -- (-2,2)  node [left] {$\mu$};
        \draw (0,0) -- (-2,-2); 
        \draw[dashed] (0,0) -- (2,2); 
        \draw[dashed] (0,0) -- (2,-2); 
        \fill[black] (0,0) circle (0.2);
        \draw[photon] (-1,-1) -- (0,-2);
        \draw[photon] (-1,1) -- (0,2);
        \fill[purple] (-1,1) circle (0.1);
    \end{tikzpicture}
    \end{gathered} &\subset \alpha^{\frac{1}{2}} \, \Amp{n+1}{0}\,, \\ 
       \begin{gathered}
    \begin{tikzpicture}[scale=0.5]
        \draw[thick] (0,0) -- (-2,2)  node [left] {$\mu$};
        \draw (0,0) -- (-2,-2); 
        \draw[dashed] (0,0) -- (2,2); 
        \draw[dashed] (0,0) -- (2,-2); 
        \fill[black] (0,0) circle (0.2);
        \draw[photon] (-1,-1) -- (0,-2);
        \draw[photon] (-1,1) -- (0,2);
        \fill[purple] (-1,1) circle (0.1);
        \draw[photon] (-1.4,-1.4) -- (-1.4,1.4);
        \fill[purple] (-1.4,-1.4) circle (0.1);
        \fill[purple] (-1.4,1.4) circle (0.1);
    \end{tikzpicture}
    \end{gathered} &\subset \alpha^{\frac{3}{2}} \, \Amp{n+1}{1}\,, \\ 
              \begin{gathered}
    \begin{tikzpicture}[scale=0.5]
        \draw[thick] (0,0) -- (-2,2)  node [left] {$\mu$};
        \draw (0,0) -- (-2,-2); 
        \draw[dashed] (0,0) -- (2,2); 
        \draw[dashed] (0,0) -- (2,-2); 
        \fill[black] (0,0) circle (0.2);
        \draw[photon] (-1,-1) -- (0,-2);
        \draw[photon] (-1,1) -- (0,2);
        \fill[purple] (-1,1) circle (0.1);
        \draw[photon] (-1.7,-1.7) -- (-2.7,-0.7);
        \fill[purple] (-1.7,-1.7) circle (0.1);
    \end{tikzpicture}
    \end{gathered}&\subset \alpha \, \Amp{n+2}{0}\, 
\end{align}
\end{subequations}
enter.
Once combined with the phase-space measure, they present a logarithmically divergent integrand in the photon energy, i.e.
\begin{align}
    \label{eq:logdivIR}
    \mathrm{d}\Phi_{n+1} \, \M_{n+1}^{(0)} \sim \frac{\mathrm{d} E_\gamma}{E_\gamma}\,.
\end{align}
According to the Bloch-Nordsieck theorem~\cite{Bloch:1937pw}, this singularity will cancel against the \ac{IR} poles encountered in the virtual amplitudes, rendering the physical cross section finite.
Even more, in \ac{QED} with physical, non-zero masses \ac{IR} singularities are universal according to the \ac{YFS} theorem~\cite{Yennie:1961ad}. 
We can write
\begin{align}
    \label{eq:YFSfactor}
    e^{\ieik } \sum^{\infty}_{\ell = 0} \alpha^{\ell} \M_n^{(\ell)}  = \text{IR\,finite}\,,
\end{align}
where all \ac{IR} poles are absorbed by the integrated eikonal $\ieik$, using the notation of~\cite{Engel:2019nfw}.
The fundamental reason underlying this \ac{IR} cancellation is that it is impossible to distinguish a charged lepton from one emitting arbitrarily soft photons. 
In practice, any detector has a finite energy resolution, below which emitted photons remain undetected.

\begin{figure}
\centering
    \includegraphics[width=0.85\textwidth]{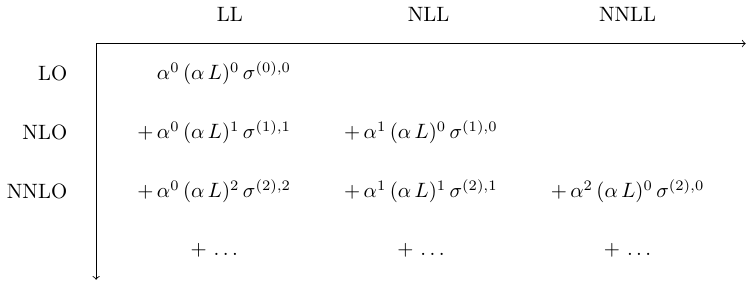}
    \caption{Schematic illustration of N$^n$LO contributions at fixed order and resummation effects at N$^n$LL assuming a large logarithm $L$ per order $n$ and using the decomposition 
    $\sigma^{(n)} = \sum^{n}_{j=0} \alpha^j (\alpha\,L)^{n-j}\,\sigma^{(n),n-j}$.
    }
    \label{fig:NNLONLL}
\end{figure}

Generally, stringent detector or observable constraints introduce additional scales that create large logarithms that can spoil the perturbative expansion.
In fact, in some cases their resummation can be essential. 
At a given scale of the process $Q^2$, there are two types of logarithms that can appear in \ac{QED}.
\begin{itemize}
    \item As a consequence of the \ac{IR} divergences~\eqref{eq:logdivIR}, there are soft logarithms of the form $\ln(Q^2 / E^2_{\gamma,{\rm min}})$, where $E_{\gamma,{\rm min}}$ denotes an implicit or explicit cut-off on the energy of the emitted photon.
    Those logarithms can become large if $E^2_{\gamma,{\rm min}} \ll Q^2$.
    They are important when additional photons open up phase-space regions that would otherwise be kinematically forbidden.
    Soft logarithms can be resummed to all orders by exploiting the universal \ac{IR} structure of~\eqref{eq:YFSfactor}, allowing the effects of arbitrarily many soft-photon emissions to be incorporated on top of a fixed-order prediction in an \ac{IR}-finite manner, e.g.~\cite{Jadach:2000ir,Schonherr:2008av,Jadach:2023pka,Price:2025fiu}.
    \item Non-vanishing physical masses convert collinear $1/\epsilon$ poles into collinear logarithms of the form $\ln(Q^2 / m_\ell^2)$, and we potentially have $m_\ell^2 \ll Q^2$.
    Especially at higher $Q^2$, their resummation is essential, e.g. see some current efforts~\cite{Bertone:2019hks,Frixione:2012wtz,Stahlhofen:2025hqd}.
    The effect of multiple collinear photon emission, e.g.~\cite{Altarelli:1977zs,Cacciari:1992pz,Skrzypek:1992vk}, can be incorporated analytically (later in Section~\ref{sec:RMCLW2} we will refer to this as including \ac{CS}, see~\cite{Aliberti:2024fpq}), or numerically within the Monte Carlo code through a \ac{PS}.
    In \ac{QED}, such \ac{PS} can be based on~\cite{CarloniCalame:2001ny} and matched to fixed-order calculations~\cite{Balossini:2006wc,CarloniCalame:2000pz}.
    At present, resummation through a \ac{PS} in \ac{QED} is available at \ac{LL} accuracy (see Figure~\ref{fig:NNLONLL}).
\end{itemize}

A more detailed overview of resummation of \ac{QED} logarithms is given in~\cite{Montagna:1998sp,WorkingGrouponRadiativeCorrections:2010bjp,Afanasev:2023gev,Aliberti:2024fpq}.
At its present stage, \mcmule{} does not yet support any form of resummation of those logarithms.
Work to change this is ongoing.
Later, in Chapter~\ref{chap:EW}, we encounter the underlying physics principle (factorisation and evolution) again when we resum large \ac{EW} logarithms that arise from the hierarchy  $m_\ell^2, Q^2 \ll M^2_Z, M^2_W$ imposed by the masses of the \ac{EW}  gauge bosons.

Coming back to fixed-order calculations, tremendous effort has been devoted over the past years to push \ac{QED} corrections for scattering and decay processes to \ac{NNLO} and beyond.
The state-of-the-art for the fully-differential description of $2\to 2$ scattering processes in \ac{QED} is \ac{NNLO}~\cite{Bucoveanu:2018soy,Banerjee:2020rww,CarloniCalame:2020yoz,Banerjee:2021mty,Banerjee:2021qvi,Budassi:2021twh,Broggio:2022htr,Engel:2023arz} as well as all-order resummation improved \ac{NLO}~\cite{Balossini:2006wc, Balossini:2008xr,Budassi:2024whw, Price:2025fiu,Price:2025pru}.
The first phase of the RadioMonteCarLow 2 effort~\cite{Aliberti:2024fpq} (discussed later in Section~\ref{sec:RMCLW2}) indicates that resummation effects are dominated by the emission of a single additional photon.

For $2\to 3$ processes, progress towards \ac{NNLO} is ongoing~\cite{Fadin:2023phc,Badger:2023xtl,Badger:2023mgf,PetitRosas:2025xhm,Pozzoli:2026eiu} and will likely lead to concrete results in the near future (see also Chapter~\ref{sec:outlook}). 
All-order resummation-improved \ac{NLO} predictions based on a \ac{PS} have already been realised~\cite{Budassi:2026lmr}.
As we will discuss in Section~\ref{sec:RMCLW2}, improved theory for $2\to{3}$ processes is urgently needed, since radiative processes with an
additional photon in the final state play a decisive role in the
experimental extraction of the \ac{HVP}. 
A remarkable example to that end, where the \ac{HVP} can be extracted from a $2\to 2$ process, is the MUonE experiment~\cite{MUonE:2016hru,CarloniCalame:2015obs} (see also Table~\ref{tab:experiments}).
In that case, even \ac{NNNLO} \ac{QED} effects (together with \ac{LO} \ac{EW}~\cite{Alacevich:2018vez} and inclusions of hadronic effects~\cite{Fael:2018dmz,Fael:2019nsf}) for $\mu e \to \mu e$ are required (see for example~\cite{Banerjee:2020tdt,Engel:2022kde}).
Currently, several independent Monte Carlo codes~\cite{Alacevich:2018vez,CarloniCalame:2020yoz,Budassi:2021twh,Broggio:2022htr,Price:2025pru} are being developed to reach MUonE's ambitious goal.

Coming back to MEG, the process $\mu \to e \nu\bar\nu \gamma$ has been calculated at \ac{NLO}~\cite{Pruna:2017upz,Fael:2015gua,Fael:2016hnz}.
The decay width for the muon required in~\eqref{eq:whatMEGneeds} is given by
\begin{align}
    \label{eq:defdecaywidth}
    \Gamma (E_{\gamma,{\rm min}}) = \frac{1}{2 m_\mu} \, \int\mathrm{d}\Phi \, \Theta(E_\gamma - E_{\gamma,{\rm min}}) \,  \cM \,,
\end{align}
where a minimal energy for the detected photon $E_{\gamma,{\rm min}}$ is imposed through the unit step function $\Theta$.
In the kinematic scenario of the MEG experiment, the \ac{NLO} corrections can easily reach up to $10\%$, caused by large logarithms $\ln(E^2_{\gamma,{\rm min}}/Q^2)$.
Without reaching this precision in the theoretical prediction (or in a dedicated measurement~\cite{MEG:2013mmu}), a reliable interpretation of the data is not possible.

For observables without kinematic dependence such as the $(g-2)$ of the muon (discussed in Section~\ref{sec:muongm2puzzle}), the calculation of \ac{QED} corrections simplifies drastically as `only' virtual amplitudes have to be considered.
Hence, they are available at $\ell = 5$~\cite{Aoyama:2012wj,Aoyama:2012wk}.

\section{Beyond QED}
\label{sec:beyondQED}
Equipped with precise \ac{SM} predictions for the relevant backgrounds, experiments can translate their measurements into constraints on potential \ac{BSM} scenarios.
The current best limit on the branching ratio of the \ac{LFV} muon decay is set by MEG~II~\cite{MEGII:2025gzr},
\begin{align}
    \label{eq:defBRMEG}
    \text{BR}(\mu \to e \gamma) = \frac{\Gamma_{\mu \to e \gamma}}{\Gamma_\mu} < 1.5 \times 10^{-13}.
\end{align}
Here, $\Gamma_\mu$ denotes the total decay width of the muon that is obtained from measuring its lifetime~\cite{MuLan:2010shf}. 
The extraction of $\Gamma_\mu$ relies on the availability of \ac{NNLO} predictions for $\mu\to e\nu\bar\nu$~\cite{vanRitbergen:1999fi}.
The limit~\eqref{eq:defBRMEG} allows us to learn about and constrain potential new physics scenarios.
While there are many models available (see~\cite{Calibbi:2017uvl} for a review), we focus on a model independent description of heavy new physics: \acp{EFT}.

\acp{EFT} allow the effective description of processes that include very different energy scales (see also Table~\ref{tab:EFTs}), such as $m_\mu$ and the scale of (potential) new physics $\Lambda \gtrsim \rm{TeV}$. 
For processes at energies well below the \ac{EW} scale $\Mew$ of around $100\,{\rm GeV}$, this \ac{EFT} is called \ac{LEFT}.
An introduction to \acp{EFT} can be found,
for example, in~\cite{Smirnov:2002pj,Manohar:2018aog,Buras:2020xsm}.

In what follows we briefly sketch the most important concepts of \acp{EFT} that will be used in the following chapters.
Motivated by MEG's measurement~\eqref{eq:defBRMEG}, we begin in Section~\ref{sec:LEFTintro:scales} 
by explaining how \ac{LEFT} connects different \ac{BSM} searches.
Then, in Section~\ref{sec:EWeffectsintro} we explain how the same techniques allow for resummation-improved predictions of the \ac{EW} \ac{SM} at low energies.
This directly connects to the field of \ac{PVES} whose basic (but mostly theoretical) aspects are introduced in Section~\ref{sec:PVES}.

\subsection{LEFT to streamline predictions}
\label{sec:LEFTintro:scales}
For small energy scales $\mu_s$ below the \ac{EW} scale $\mu_s\ll \Mew \simeq 100\,{\rm GeV}$ such as $\mu_s = m_\mu$ for MEG, the \ac{SM} can be effectively described by the Lagrangian\footnote{We use the notation and conventions of~\cite{Jenkins:2017jig}. As an exception to the rule, we denote the Wilson coefficients of \ac{LEFT} by $C_i$ rather than $L_i$.}
\begin{align} \label{eq:Lagb}
  \cL_{\text{LEFT}}&= \cL_\text{QED} + \cL_\text{QCD} 
  + \sum_i C_i\, \mathcal{O}_i(\ell,q) \, ,
\end{align}
where $\mathcal{O}_i$ denotes LEFT operators~\cite{Jenkins:2017jig}.
We restrict ourselves to operators of mass dimension~5 and dimension~6, written in terms of leptonic fields $\ell\in\{e,\mu,\tau\}$, light quark fields $q\in\{u,d,s,c,b\}$, and the photon and gluon field.
A selection of those operators is shown in Table~\ref{tab:LEFT-operators}.
\begin{table}[]
\centering
\begin{tabular}{cc}
\toprule
Dipole~$+$~h.c. & Scalar~$+$~h.c. \\
\midrule
$\mathcal{O}_{e\gamma} = (\bar\psi_e \sigma_{\mu\nu} P_R \psi_e) F^{\mu\nu}$ 
&
$\mathcal{O}^{S,RR}_{ee} = (\bar\psi_e P_R \psi_e)(\bar\psi_e P_R \psi_e)$ \\
\midrule
\multicolumn{2}{c}{Vector} \\
\midrule
$\mathcal{O}^{V,LL}_{\nu\nu} = (\bar\psi_{\nu} \gamma^\mu P_L \psi_\nu)(\bar\psi_\nu \gamma_\mu P_L \psi_\nu)$  
& 
$\mathcal{O}^{V,RR}_{ee} = (\bar\psi_e \gamma^\mu P_R \psi_e)(\bar\psi_e \gamma_\mu P_R \psi_e)$ \\
\addlinespace
$\mathcal{O}^{V,LL}_{ee} = (\bar\psi_e \gamma^\mu P_L \psi_e)(\bar\psi_e \gamma_\mu P_L \psi_e)$             
&  
$\mathcal{O}^{V,LR}_{ee} = (\bar\psi_e \gamma^\mu P_L \psi_e)(\bar\psi_e \gamma_\mu P_R \psi_e)$ \\
\addlinespace
$\mathcal{O}^{V,LL}_{\nu e} = (\bar\psi_\nu \gamma^\mu P_L \psi_\nu)(\bar\psi_e \gamma_\mu P_L \psi_e)$             
&
$\mathcal{O}^{V,LR}_{\nu e} = (\bar\psi_\nu \gamma^\mu P_L \psi_\nu)(\bar\psi_e \gamma_\mu P_R \psi_e)$ \\
\bottomrule
\end{tabular}
\caption{
\ac{LEFT} operators at dimension~6 for left-handed neutrinos and charged leptons $e = \ell$ that do not violate lepton and baryon number conservation.
The full set of dimension~6 operators with equivalent definitions can be found in~\cite{Jenkins:2017jig}.
The~$+$~h.c. indicates that those operators appear in the Lagrangian~\eqref{eq:Lagb} together with their Hermitian conjugate.
}
\label{tab:LEFT-operators}
\end{table}
Each operator is described with family indices $\{p,r,s,t\}\in \{1,2,3\}$ and~\eqref{eq:Lagb} includes a sum over all of them, i.e.
\begin{align}
    \label{eq:operatornumbers}
    \cL_{\text{LEFT}} &= \cL_\text{QED} + \cL_\text{QCD} \\ 
    &+  C^{V,LL}_{ee,1111}\, {\mathcal{O}}^{V,LL}_{ee,1111} + 4\,C^{V,LL}_{ee,1122} \,{\mathcal{O}}^{V,LL}_{ee,1122} + 4\,C^{V,LL}_{ee,1133} \,{\mathcal{O}}^{V,LL}_{ee,1133} + \dots + \rm{h.c.}\,. \notag
\end{align}
In~\eqref{eq:operatornumbers} we have used symmetry relations together with Fierz identities (introduced in the next section) when simplifying the sum over all family indices.
In total, there are 3701 such operators up to dimension~6 that do not violate lepton and baryon number conservation~\cite{Jenkins:2017jig}.
While the operator basis at dimension~8 is available~\cite{Murphy:2020cly}, we will not include them.

The Wilson coefficients $C_i$ encode the physics at  heavy scales $\mu_h \simeq \Mew$ and beyond.
These are potential \ac{BSM} effects, but also the \ac{EW} gauge bosons and the top. 
We will come to the \ac{SM} and discuss further \ac{EFT} aspects in Section~\ref{sec:EWeffectsintro}.

Using the Lagrangian~\eqref{eq:Lagb}, we find for the decay width at \ac{LO}
\begin{align}
    \label{eq:GammainMEG}
    \Gamma_{\mu \to e \gamma} =  \frac{1}{4 \pi} \frac{(m_\mu^2 - m_e^2)^3}{m^3_\mu} \left( |C_{e\gamma,12}|^2 + |C_{e\gamma,21}|^2 \right)\,,
\end{align}
where the $C_{e\gamma, rs}$ are Wilson coefficients of the dipole operator $\mathcal{O}_{e\gamma}$.
MEG's measurement~\eqref{eq:defBRMEG} puts a direct limit on the Wilson coefficients in~\eqref{eq:GammainMEG}.
As any other parameter in the \ac{LEFT} Lagrangian~\eqref{eq:Lagb}, they depend on the scale $\mu$ of the process. 
In the case of~\eqref{eq:GammainMEG}, that is $\mu_s = m_\mu$.
In order to relate this constraint to potential \ac{BSM} (or heavy \ac{SM}) physics at $\mu_h \simeq \Lambda $ ($\mu_h = \Mew$), the scale dependence of the $C_i(\mu)$ must be accounted for via \ac{RGE}.
In practice, we use the anomalous dimensions, e.g. from~\cite{Jenkins:2017dyc}, and obtain the running of $C_{e\gamma}$ via
\begin{align}
    \label{eq:thedipoleRGE}
     16 \pi ^2 \mu \frac{\mathrm{d}}{\mathrm{d}\mu} C_{e\gamma,rs} 
     =& \left( 10 \, Q^2_e - \beta_0 \right) C_{e \gamma,rs} \\
     &- 8 \, e \, N_c \sum_{q\in\{u,d\}} \sum_p  Q_q\,  m_{q,p}\,  C^{T,RR}_{eq,rspp} + 2 \, e \, Q_e \sum_p m_{e,p}\, C^{S, RR}_{ee, rpps}\,. \notag
\end{align}
That also includes the running of the electromagnetic coupling with
\begin{align}
    16 \pi ^2 \mu \frac{\mathrm{d}}{\mathrm{d}\mu} e = - \beta_0 \, e^3 \quad {\rm and} \quad \beta_0 = -\frac{4}{3}\left(Q_e^2 \, n_e + N_c \, Q^2_d \, n_d+ N_c \, Q^2_u \, n_u\right)\,,
\end{align}
where $n_e = 3$, $n_u = 2$ and $n_d = 3$ are the numbers of active charged leptons and $u$- and $d$-type quarks, respectively, at $m_b < \mu < \Mew$.
For simplicity, in~\eqref{eq:thedipoleRGE} we assume diagonal fermion mass matrices and drop products of $C_{e \gamma}$.
The latter would only be needed in non-linear realisations of the \ac{EW} symmetry breaking, where the Wilson coefficient of the dipole operator is not additionally suppressed, see e.g.~\cite{Brivio:2016fzo}.
This is for example what is realised in the \ac{HEFT}~\cite{Feruglio:1992wf,Grinstein:2007iv,Gavela:2016bzc}.

By employing the \ac{RGE} via the one-loop anomalous dimension~\eqref{eq:thedipoleRGE}, we are able to resum large logarithms of the form $\ln(\mu_s/\mu_h)$ to \ac{LL} accuracy (see also Figure~\ref{fig:NNLONLL}).
The two-loop term of~\eqref{eq:thedipoleRGE} is already available~\cite{Ciuchini:1993fk} and substantial progress
towards the computation of the complete set of two-loop anomalous dimensions in \ac{LEFT} has been made~\cite{Buras:2000if, Morell:2024aml, Naterop:2024cfx, Aebischer:2025hsx, Naterop:2025lzc, Naterop:2025cwg}.
This opens up the possibility to resum logarithms at \ac{NLL} accuracy for all \ac{LEFT} observables.
There are tools available~\cite{Celis:2017hod,Aebischer:2018bkb,Fuentes-Martin:2020zaz} for the numerical evaluation of the $C_i(\mu_s)$.

Another remarkable point of~\eqref{eq:thedipoleRGE} is the connection of the MEG measurement to other observables.
\acp{RGE} not only describe the evolution of the Wilson coefficient as a function of $\mu$, but also directly link $C_{e \gamma}$ to coefficients that are constrained by other experiments and do not contribute to $\Gamma_{\mu \to e \gamma}$ at \ac{LO}.
In the case of~\eqref{eq:thedipoleRGE} this means that limits from Mu3e and $\mu N \to e N$ measurements have to be taken into account.
In their observables, $C^{S, RR}_{ee}$ and $C^{T,RR}_{eq}$ appear at \ac{LO}, respectively.
Such an analysis can be found in~\cite{Crivellin:2017rmk}.

If \ac{LEFT} is matched to the \ac{EFT} description of the \ac{SM} at higher energies $\mu_s \simeq 1\,{\rm TeV}$, the \ac{SMEFT}~\cite{Buchmuller:1985jz,Grzadkowski:2010es}, low-energy constraints can be combined in a unified framework with those obtained at current and future colliders with $\sqrt{s}\simeq \mu_s$, i.e. the \acs{LHC} or a potential \acs{FCC}-ee; see for example the Physics Briefing Book~\cite{EuropeanStrategyforParticlePhysicsPreparatoryGroup:2019qin} for the European Strategy for Particle Physics and its ongoing update.

\subsection{LEFT to streamline precision}
\label{sec:EWeffectsintro}
The previous section was motivated by the analysis of the MEG measurement~\eqref{eq:defBRMEG} and its impact on \ac{BSM} physics.
In this section, we return to the description of its \ac{SM} background, focusing on how \ac{EW} effects can be incorporated into precision predictions at low energies. 
As we will see, both perspectives (\ac{BSM} search and \ac{EW} $\in$ \ac{SM} prediction) are naturally embedded into the same framework: \ac{LEFT}.

In general, \ac{SM} predictions for low-energy lepton observables can be split into
\begin{align}
    \label{eq:QEDEWHAD}
    \sigma = \sigma_{\rm QED} + \sigma_{\rm EW} + \sigma_{\rm had}\,,
\end{align}
where typically $\sigma_{\rm QED} \gg \sigma_{\rm had}, \sigma_{\rm EW}$.
The hierarchy arises because hadronic effects enter only at higher orders (for instance, in the second diagram of~\eqref{eq:2loopamp}) and are therefore suppressed by powers of $\alpha$. 
\ac{EW} contributions, on the other hand, scale approximately as $m^2_\mu/ M^2_W$ in the case of the muon decay.
As a result, the \ac{SM} muon decay at low energies can be described in the Fermi theory~\cite{Fermi:1934hr}, a precursor to the modern \ac{EW} \ac{SM},
\begin{align}
    \label{eq:LFermi}
    \mathcal{L}_{\rm Fermi} = \cL_\text{QED} -\frac{4 G_F}{\sqrt{2}} \left(\bar\psi_{\nu,2} \, \gamma^\mu P_L \, \psi_{\nu,1}\right) 
    \left( \bar\psi_{e,1} \, \gamma_\mu P_L \, \psi_{e,2} \right) + {\rm h.c.} + \mathcal{O}\left(\frac{m^4_\mu}{M^4_W}\right)\,.
\end{align}
We have made use of this fact before in Section~\ref{sec:perturbativeQED}.
As we know today,~\eqref{eq:LFermi} is a subset of \ac{LEFT}.
In fact, we can identify
\begin{align}
    C^{V,LL}_{\nu e, 2112} = -\frac{4 G_F}{\sqrt{2}}\,. 
\end{align}
In contrast to the previous section, where the Wilson coefficients run under their \ac{RGE}, this is not the case for $G_F$. 
Its \ac{RGE} is zero to all orders~\cite{BERMAN196220}.
$G_F$ can also be expressed in terms of \ac{SM} parameters such as the weak mixing angle $s_W$.
We find~\cite{Sirlin:1980nh}
\begin{align}
    \label{eq:GFsw}
    G_F = \frac{e^2}{4 s^2_W \sqrt{2}} \frac{1}{M^2_W} \left(1+\Delta r\right)\,,
\end{align}
where $\Delta r$ contains higher-order corrections that are known including $\mathcal{O}(\alpha^2)$ and including $\mathcal{O}(\alpha\, \alpha^2_s)$ for mixed \ac{QCD}-\ac{EW} effects; see~\cite{Erler:2019hds,ParticleDataGroup:2024cfk,Dubovyk:2026nhx} for an overview and a recent calculation.
Conventionally, those effects are calculated in the on-shell scheme imposing
\begin{align}
    s^2_W = 1-c^2_W = 1 - \frac{M^2_W}{M^2_Z}
\end{align}
to all orders.

In general, the \ac{SM} value of the Wilson coefficients is calculated through the matching procedure, where the $C_i$ are typically determined such that $S$-matrix elements calculated using the \ac{LEFT} Lagrangian~\eqref{eq:Lagb} agree with those calculated in the \ac{SM}, up to terms that would correspond to dimension~8 or dimension~6 squared effects in the \ac{EFT}.
Hence, while the \ac{EFT} produces the same physical result, the results may differ for (off-shell) Green's functions.
The physical justification of this procedure is provided by the Appelquist-Carazzone decoupling theorem~\cite{Appelquist:1974tg,Ovrut:1980uv}.
It describes how heavy fields ($\sim \mu_h$) are encoded in an \ac{EFT} with light fields ($\sim \mu_s$) only.
It states that effects of a heavy field can be absorbed into renormalisation constants of the dimension~4 part of the \ac{LEFT} Lagrangian~\eqref{eq:Lagb}, as well as in a set
of higher-dimensional operators.
The matching of \ac{LEFT} onto the \ac{SMEFT} is known at one loop~\cite{Dekens:2019ept}.

The key ingredient for \acp{EFT}, and, in principle, all of physics, is the presence of widely separated energy scales $\mu$.
For low-energy \ac{EW} effects, these scales are:
\begin{itemize}
    \item The soft scale $\mu_s$ is characterised by the centre-of-mass energy $\sqrt{s}$, masses of the leptons such as $m_e$ and further kinematical variables.
    \item The hard scale $\mu_h$ is of the order of the \ac{EW} scale $\Mew$, given by the mass of the \ac{EW} gauge bosons.
\end{itemize}
The appearance of different scales does not only cause complications when calculating two-loop integrals\footnote{At higher $\sqrt{s}$, the calculation of \ac{EW} two-loop scattering amplitudes is a highly-challenging task, e.g.~\cite{Armadillo:2025mfx,Armadillo:2026wdb}.}, but also introduces large logarithms of the form $\ln(\mu_s/\mu_h) \gg 1$ that spoil the perturbative expansion.
\ac{LEFT} addresses those challenges by factorising the calculation into different components that only involve one scale.
\begin{itemize}
    \item Soft component: The \ac{LEFT} matrix elements that are described by the \ac{LEFT} Lagrangian in~\eqref{eq:Lagb} contain fewer scales than those described by the \ac{SM}.
    Also, they only contain logarithms like $\ln(s/\mu^2)$ that are computed at $\mu=\mu_s$.
    \item Hard component: 
    The matching of the Wilson coefficient $C_i(\mu)$ is performed at the hard scale $\mu=\mu_h$. It contains the information and \ac{SM} parameters associated to the heavy \ac{EW} gauge bosons, as well as logarithms such as $\ln(\mu^2/M_Z^2)$.
\end{itemize}
When connecting the Wilson coefficients $C_i(\mu_h)$ to their value at $\mu_s$ through their \ac{RGE} this resums all large logarithms of the form 

\begin{align}
    \ln\left(\frac{\mu_s}{\mu_h}\right) \sim \ln\left(\frac{s}{M^2_Z}\right) =  \underbrace{\ln\left(\frac{s}{\mu^2}\right)}_{
    \substack{
    \text{coefficient obtained} \\
    \text{through LEFT RGEs}
    }
    } + \ln\left(\frac{\mu^2}{M_Z^2}\right)\,,
\end{align}
and thereby significantly improving the perturbative expansion.
\acp{RGE} were already described in the previous section, Section~\ref{sec:LEFTintro:scales}, in the context of connecting \ac{BSM} constraints from various experiments.
Also, the same underlying principles appear when, for example, a \ac{PS} as mentioned in Section~\ref{sec:perturbativeQED} is constructed.

While \acp{EFT} offer a variety of attractive features, they also impose additional complications.
In particular, the higher-dimensional operators require the use of a set of reduction formulas that are only valid in $d=4$ dimensions.
An example for such a relation are Fierz identities~\cite{Fierz:1937wjm}, of which the
Fermi description of the muon decay~\eqref{eq:LFermi} is a prominent example.
From the \ac{SM} point of view, where the $W$ boson interacts with a charged lepton and its neutrino, the natural spinor ordering arising from this interaction would be different to~\eqref{eq:LFermi}, i.e.
\begin{align}
    \mathcal{L}^{\rm SM\,inspired}_{\rm Fermi} \ni \left(\bar\psi_{\nu,2} \, \gamma^\mu P_L \,\psi_{e,2}\right) \left( \bar\psi_{e,1}\, \gamma_\mu P_L \,\psi_{\nu,1} \right)\,.
\end{align}
Both orderings are related through Fierz relations.
In fact, we have the identity
\begin{align}
    \label{eq:defE}
    \left(\bar\psi_{\nu,2} \, \gamma^\mu P_L \, \psi_{\nu,1}\right) 
    \left( \bar\psi_{e,1} \, \gamma_\mu P_L \, \psi_{e,2} \right) = \left(\bar\psi_{\nu,2} \, \gamma^\mu P_L \,\psi_{e,2}\right) \left( \bar\psi_{e,1}\, \gamma_\mu P_L \,\psi_{\nu,1} \right) + \mathcal{E}\,,
\end{align}
that is implemented in dimensional regularisation with an evanescent operator $\mathcal{E}$ that vanishes in the limit $d \to 4$.
As only the four-dimensional part of~\eqref{eq:defE} is uniquely fixed, there exist different choices and conventions.
In particular when calculating \ac{QED} corrections to the muon decay (as described in Section~\ref{sec:perturbativeQED}), the spinor ordering in~\eqref{eq:LFermi}, i.e. the l.h.s. of~\eqref{eq:defE}, is preferred.
The neutrino part of~\eqref{eq:LFermi} will remain unchanged and can be averaged over before performing further calculations~\cite{Anastasiou:2005pn}.
As in any chiral theory, such as the \ac{SM}, there are also challenges related to the use of $\gamma_5$ in $d\neq4$ dimensions, e.g.~\cite{Jegerlehner:2000dz}.  
While there is an algebraically consistent scheme, the Breitenlohner-Maison-’t Hooft-Veltman~\cite{Breitenlohner:1977hr,tHooft:1972tcz} scheme, it comes with unattractive features, see~\cite{Belusca-Maito:2023wah,Weisswange:2025tab} for reviews on its application to chiral gauge theories and~\cite{Naterop:2023dek,Naterop:2025aeb} specifically to \ac{LEFT}.
Throughout this work we restrict ourselves to applications, where a naive, anti-commuting $\gamma_5$ together with a suitable trace treatment~\cite{Korner:1991sx} can be used.

Due to their suppression (and complexity), \ac{EW} calculations are less advanced than those in pure \ac{QED}.
For $2\to 2$ processes, they are available at \ac{NLO} and are combined with \ac{QED} corrections into Monte Carlo codes~\cite{Alacevich:2018vez, Arbuzov:2022mij,Kollatzsch:2022bqa}.
Work towards low-energy \ac{EW} \ac{NNLO} for the phenomenologically interesting (see next section) process $ee\to ee$ is ongoing~\cite{Aleksejevs:2012xua,Aleksejevs:2013gxa,Aleksejevs:2015dba,Aleksejevs:2015zya,Du:2019evk,Erler:2022ckm,Chen:2026Mainz}.
While all those calculations exploit the scale hierarchy $\mu_s \ll \mu_h$, none of them is carried out in the framework of \ac{LEFT}.
This will change in Chapter~\ref{chap:EW}.

\subsection{Parity-violating electron scattering}
\label{sec:PVES}
After introducing \ac{LEFT} as a tool for streamlining both \ac{BSM} searches and \ac{SM} predictions at low energies, the following section focuses on a class of experiments that directly benefit from these developments: \ac{PVES}, e.g.~\cite{Kumar:2013yoa,Erler:2014fqa,Souder:2015mlu}.
Those experiments study the asymmetry in the cross section of a left- ($\sigma_L$) or right-handed ($\sigma_R$) electron scattering off an unpolarised target
\begin{align} \label{ALRdef}
  A_{LR} &= \frac{\D\sigma_L-\D\sigma_R}{\D\sigma_L+\D\sigma_R}\,.
\end{align}
This parity-violating observable has established the \ac{EW} \ac{SM} roughly 50 years ago through measurements of electron-deuterium scattering at SLAC~\cite{Prescott:1978tm,Prescott:1979dh},
and continues today to probe the interaction of the target with the axial current of the $Z$ boson (or a potential \ac{BSM} particle, for example~\cite{Ramsey-Musolf:1999qyv,Davoudiasl:2023cnc}).
In particular, it is used to measure some of the \ac{EW} parameters of the \ac{SM} to an extremely high precision.
Together with other observables at higher energies, they enter the global \ac{EW} fit, see~\cite{Erler:2025mub} for a recent overview.

\begin{figure}[]
\centering
\includegraphics[width=0.8\linewidth]{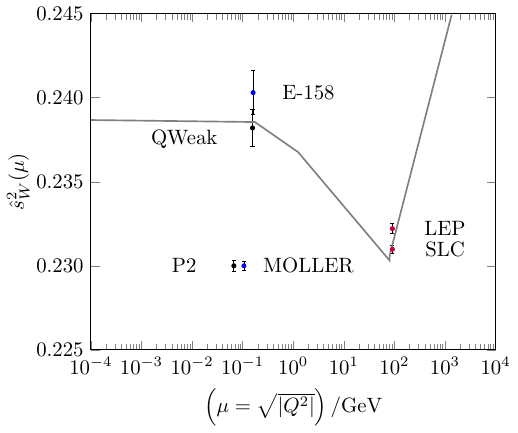}
\caption{
Scale dependence of the $\MS$ renormalised $\hat{s}^2_W$.
The grey curve illustrating the \ac{SM} prediction is numerically reproduced from~\cite{Erler:2004in,Erler:2017knj}.
The kinks in this curve correspond to the masses of the particles that are integrated out at this point. 
For example, the minimum is at $\mu= M_W$.
The data points correspond to 
\textcolor{blue}{$e e \to e e$} (E-158~\cite{SLACE158:2005uay} and MOLLER~\cite{MOLLER:2014iki}), 
$ep \to e p$ (Qweak~\cite{Qweak:2018tjf} and P2~\cite{Becker:2018ggl}) and \thesis{$Z$ pole} measurements~\cite{ALEPH:2005ab}.
The values for MOLLER and P2 are shown with their projected precision but with a replaced central value.
Further explanations of the plot can be found in~\cite{Erler:2017knj,ParticleDataGroup:2024cfk}.
Further measurements, such as those from neutrino scattering~\cite{NuTeV:2001whx} and atomic parity violation, e.g.~\cite{Safronova:2017xyt,Wood:1997zq,Dzuba:2012kx}, are not shown, as their precision is not (yet) competitive with the results shown.
}
\label{fig:sintheta}
\end{figure}

A quantity that has motivated many of these experiments is $s^2_W$.
The weak mixing angle has been measured in several experiments and processes across several energy scales.
Some of them are shown in Figure~\ref{fig:sintheta}.
As can be seen in this figure, the current most-precise measurements at the $Z$ pole~\cite{ALEPH:2005ab} are in disagreement.
A recent review on this topic can be found in~\cite{Bodek:2025kxl}.
At higher $Q^2 > M_Z^2$, no measurement of similar precision has been performed yet.
However, possibilities to extract $s^2_W$ from LHC data exist~\cite{Amoroso:2023uux}.
At lower $Q^2$, two upcoming experiments are expected to reach a precision comparable to the $Z$-pole measurements: P2~\cite{Becker:2018ggl} based on $ep\to ep$ (and $e\,{}^{12}C\to e\,{}^{12}C$) scattering and MOLLER~\cite{MOLLER:2014iki} through $ee\to ee$ (see also Table~\ref{tab:experiments}).
As shown in Figure~\ref{fig:sintheta}, they aim to improve upon the previous measurements by several factors.

Later in Chapter~\ref{chap:EW}, we will focus on predictions for the MOLLER experiment.
At tree-level with $m_e = 0$, the left-right asymmetry~\eqref{ALRdef} reads including dimension~6 effects
\begin{align}\label{eq:ALRmollerstart}
 A_{LR}(e^- e^- \to e^- e^-) &= P \frac{G_F}{\sqrt{2}}
    \frac{ s\, y (1-y)}{(1-y+y^2)^2}\,
    \frac{(1-4\, s_W^2)}{2\pi \alpha} \\
    &= - P \frac{s\, y (1-y)}{(1-y+y^2)^2} 
    \frac{C_{ee,1111}^{V,LL}(\mu_h)-C_{ee,1111}^{V,RR}(\mu_h)}{2\pi \alpha}\,, \notag
\end{align}
where $P$ is the degree of polarisation and $y= -t/s$ the ratio of Mandelstam variables.
The factor $1-4 s^2_W$ together with $s^2_W \approx 1/4$ makes $A_{LR}$ tiny.
While such a measurement is experimentally extremely challenging and will be limited by statistics, the suppression makes $A_{LR}$ theoretically extremely powerful.
It amplifies the sensitivity not only to the value of $s^2_W$, but also to higher-order contributions that potentially do not scale like $1-4 s^2_W$. 
We will discuss~\eqref{eq:ALRmollerstart} and its radiative corrections in more detail in Chapter~\ref{chap:EW}.

A further challenge in measuring $A_{LR}$ is the control of the electron beam polarisation, both in terms of potential helicity-correlated systematic effects as well as the precise determination of its degree $P$, e.g.~\cite{Souder:2015mlu}.
As evident from~\eqref{eq:ALRmollerstart}, the latter directly limits the achievable precision of $A_{LR}$.
Consequently, facilities that (aim to) host \ac{PVES} experiments are pushing for sub-percent precision in $P$~\cite{MOLLER:2014iki,USBelleIIGroup:2022qro,Charlet:2023qvh,Zec:2024iky}.
To put this into context, the degree of polarisation of the muons in the MEG experiment is known only up to a relative error of a few percent~\cite{MEG:2015kvn}.

Although MOLLER is designed to measure $ee\to ee$ and, hence, requires \ac{SM} predictions for $ee\to ee$, there are further background and detector calibration processes that demand the attention of theorists. 
For example,
\begin{itemize}
    \item MOLLER's liquid hydrogen target introduces $ep\to ep$ scattering events that constitute an important background channel. 
    At the same time, it provides input for insufficiently-known hadronic matrix elements in the kinematic region of the experiment, e.g.~\cite{Hall:2013loa}.
    \item the (potential) transversal component of the beam polarisation influences the measurement of $A_{LR}$ and needs to be controlled to the desired precision.
    A theoretical prediction primarily based on \ac{QED}, e.g.~\cite{Dixon:2004qg}, is needed.
\end{itemize}
Aside from precision tests of the \ac{EW} \ac{SM}, the \ac{EW} effects in \ac{PVES} experiments offer a unique opportunity to  study the internal structure of their nuclear targets.
In particular, they make it possible to distinguish between neutron and proton distributions, which is not possible in pure \ac{QED}.

\section{Beyond perturbation theory}
\label{sec:beyondperturbation}
When discussing the link between MEG and $\mu N \to e N$ measurements in Section~\ref{sec:LEFTintro:scales}, we encountered semileptonic operators that include light quark fields, e.g. in~\eqref{eq:thedipoleRGE}.
However, at energies below $\sim 2\,\rm{GeV}$\footnote{
At this energy, the strong coupling reaches $\alpha_s \approx 0.3$, e.g.~\cite{Pich:2012jty}. 
Below this energy, perturbation theory will break down.
} non-perturbative \ac{QCD} effects must be included.
While there exists an \ac{EFT} to describe the interaction of the lightest hadrons, such as pions, \ac{ChPT}~\cite{Weinberg:1968de,Gasser:1983yg,Gasser:1984gg}, it is only applicable until a resonance appears that is not part of \ac{ChPT}.
The lightest of these is the $\rho$ resonance at $\approx770\,{\rm MeV}$.
The combination of LEFT with non-perturbative effects is a topic that is actively under
investigation~\cite{Tomalak:2020zfh,Aebischer:2021uvt,Cirigliano:2024nfi,Cirigliano:2023fnz,Haxton:2024lyc,Noel:2024swe}.
A discussion for $\mu\to e \gamma$ can be found in~\cite{Dekens:2018pbu}.

The description and inclusion of non-perturbative input into particle physics calculations is a general challenge covering a wide range of precision observables.
Some of these problems can be solved by employing lattice \ac{QCD} calculations, e.g.~\cite{FlavourLatticeAveragingGroupFLAG:2024oxs}.
Other approaches rely on experimental measurements of the required quantities.
A prominent example probing our understanding of these effects in precision tests of the \ac{SM} is the anomalous magnetic moment of the muon,
\begin{align}
    a_\mu = \frac{(g-2)_\mu}{2}\,,
\end{align}
also known as the $(g-2)$ of the muon.
Using the language of \ac{LEFT}, this observable is also related to the Wilson coefficient of the dipole operator, but in this case to its flavour-diagonal components.
The leading contributions read, e.g.~\cite{Aebischer:2021uvt}
\begin{align}
    \label{eq:amuinLEFT}
    a_\mu = \alpha \frac{Q^2_e}{2\pi}- 4 \frac{m_\mu}{e Q_e} \, \text{Re}(C_{e\gamma,22}) + \mathcal{O}(\alpha^2, \alpha\, C_{e \gamma})\,.
\end{align}
The first term arises from pure \ac{QED} and is known as the Schwinger term~\cite{Schwinger:1948iu}.
The Wilson coefficient includes both the \ac{EW} contribution of the \ac{SM} and potential \ac{BSM} effects.
Hence, in contrast to the observable measured by MEG~\eqref{eq:GammainMEG}, the $(g-2)$ of the muon has a measurable non-zero \ac{SM} prediction.

Directly connected to $a_\mu$ is the \ac{EDM} of the muon
\begin{align}
    d_\mu = - 2 \, \text{Im}(C_{e\gamma,22})\,.
\end{align}
A significant difference to the anomalous magnetic moment is that, due to its charge-parity violating properties, the \ac{SM} prediction for the \ac{EDM} is almost zero.
In fact, the largest contribution to $d_\mu$ arises from hadronic effects~\cite{Yamaguchi:2020eub} and is
more than 15 orders of magnitude below the (anticipated) precision of current and future measurements~\cite{Adelmann:2025nev,Abe:2019thb,Chislett:2016jau,Muong-2:2008ebm}.

In the next section, Section~\ref{sec:muongm2puzzle}, we briefly review the situation around the $a_\mu$ and highlight where high-precision Monte Carlo codes, such as \mcmule{}, become indispensable.
As we will see, pions play a central role in current muon $(g-2)$ discussions.
Section~\ref{sec:onpions} explains why this is the case.
This is followed in Section~\ref{sec:ComptonTensor} by further background on how pions, given their non-trivial internal structure, can be described with precision predictions for scattering processes in mind.
In Section~\ref{sec:othertargets} we briefly comment on how such a description could change when more complicated hadrons and nuclei are considered.

\subsection{Puzzles within the \texorpdfstring{$(g-2)$}{g-2} of the muon}
\label{sec:muongm2puzzle}
\begin{figure}
    \centering
    \begin{subfigure}[t]{0.5\textwidth}
        \centering
        \begin{tikzpicture}[scale=0.5]
        \draw[thick] (-2,-2) -- (0,0) ;
        \draw[thick] (2,-2) -- (0,0) ;
        \draw[photon] (-1.5,-1.5) -- (1.5,-1.5);
        \draw[photon] (0,0) -- (0,1.5);
        \fill[gray] (0,-1.5) circle (0.5);
    \end{tikzpicture}
        \caption{The \ac{LO} \ac{HVP} contribution $a^{\rm LO\,HVP}_\mu$.}
        \label{fig:LOHVPgm2}
    \end{subfigure}%
    ~ 
    \begin{subfigure}[t]{0.5\textwidth}
        \centering
                \begin{tikzpicture}[scale=0.5]
        \draw[thick] (-2,-2) -- (2,-2) ;
        \draw[photon] (0,-2) -- (0,0);
        \draw[photon] (-1.5,-2) -- (0,0);
        \draw[photon] (1.5,-2) -- (0,0);
        \draw[photon] (0,0) -- (0,1.5);
        \fill[gray] (0,0) circle (0.5);
    \end{tikzpicture}
        \caption{The \ac{HLbL} contribution $a^{\rm HLbL}_\mu$.}
        \label{fig:HLBLgm2}
    \end{subfigure}
    \caption{Different contributions to $a^{\rm had}_\mu$ that are under scrutiny in~\cite{Aoyama:2020ynm,Aliberti:2025beg}. 
    The grey blob denotes the non-perturbative, hadronic input that enters the diagram.
    For Figure~\ref{fig:LOHVPgm2}, this is the \ac{HVP} that also enters the second diagram of~\eqref{eq:2loopamp}.}
    \label{fig:hadcontributionsgm2}
\end{figure}
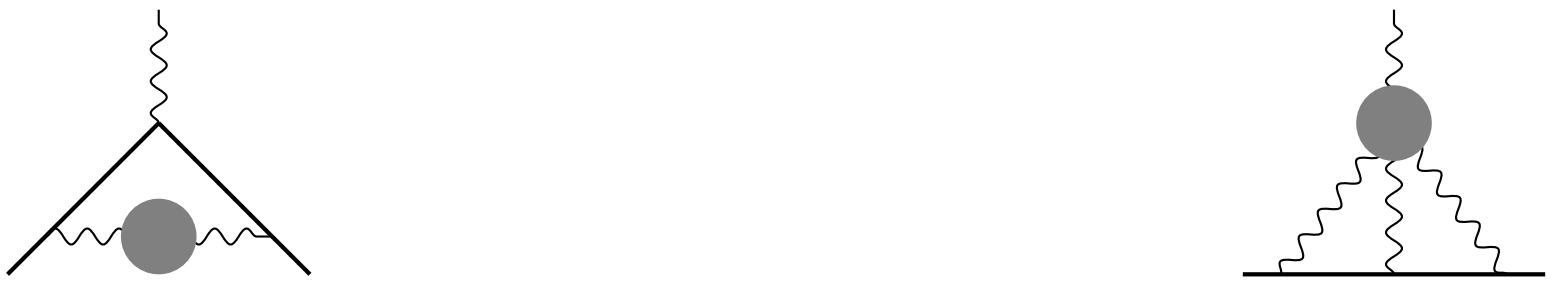

\begin{figure}[]
\centering
\includegraphics[width=0.8\linewidth]{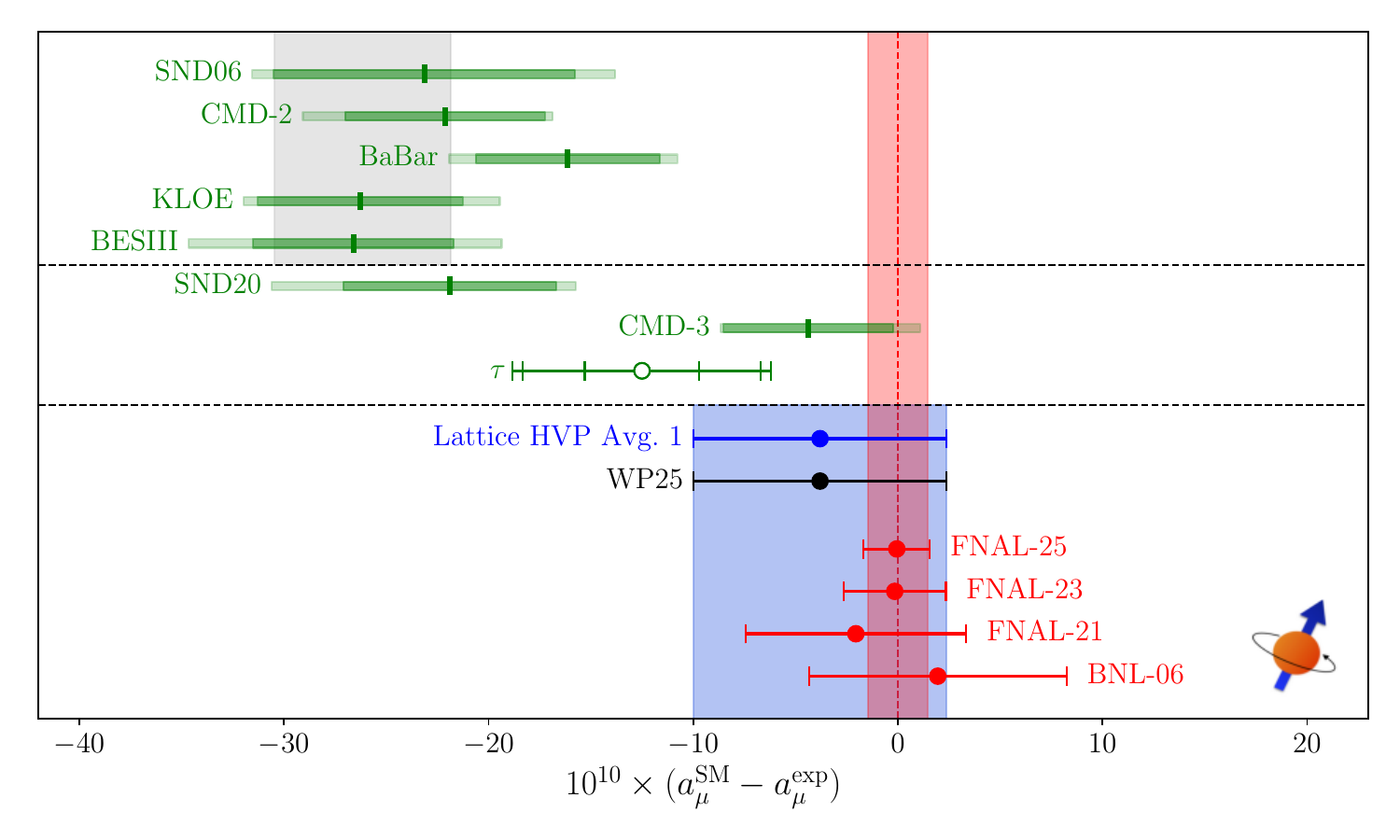}
\caption{
Summary of the current prediction for $a^{\rm SM}_\mu$ taking into account different values for $a^{\rm LO\,HVP}_\mu$ that are either obtained by the data-driven approach shown in green (thick green lines for $e^+e^-\to\text{hadrons}$ and a thin green line for data coming from $\tau$ decays) or lattice \ac{QCD} shown in blue.
Those values are compared to the experiment results shown in red.
Figure taken from~\cite{Aliberti:2025beg}.
  }
\label{fig:summary_plot_final}
\end{figure}

In 2025, the Fermilab $(g-2)_\mu$ experiment has obtained its final result~\cite{Muong-2:2025xyk} leading to a  spectacular precision of $0.0000124 \%$
\begin{align}
    a^{\rm exp}_\mu = 1165920715(145)\times 10^{-12} \,.
\end{align}
This can be compared to the experiments listed in Table~\ref{tab:experiments}.
At the same time, the \ac{SM} prediction, $a^{\rm SM}_\mu$, has been advanced to an unprecedented level of accuracy~\cite{Aoyama:2020ynm,Aliberti:2025beg}.
While the dominant contribution arises from \ac{QED}, 
most attention of the community~\cite{mgm2TI}
is devoted to $a^{\rm had}_\mu$ -- the contribution which contributes dominantly to the uncertainty of $a^{\rm SM}_\mu$.
Example diagrams are shown in Figure~\ref{fig:hadcontributionsgm2}.
Their subsets are hadronic objects, the \ac{HVP} in Figure~\ref{fig:LOHVPgm2} that contributes at \ac{LO} at $\mathcal{O}(\alpha^2)$ and the \ac{HLbL} scattering in Figure~\ref{fig:HLBLgm2} that is $\mathcal{O}(\alpha^3)$, that enter the \ac{SM} prediction.
As mentioned before, those objects have to be either extracted from experimental measurements (data-driven approach) or calculated in lattice \ac{QCD}.
In the case of the \ac{HVP}, the data-driven approach focuses mostly on $e^+ e^- \to \text{hadrons}$ measurements.
Since it cannot be easily related to an experimental observable, some analytic approaches exist for \ac{HLbL}, see~\cite{Aoyama:2020ynm,Aliberti:2025beg}.
While the data-driven and lattice evaluations of \ac{HLbL} show only a slight systematic difference but agree within uncertainties~\cite{Stoffer:2023gba,Stoffer:2025TI}, the situation in case of the \ac{HVP} is an unresolved puzzle that is depicted in Figure~\ref{fig:summary_plot_final}.
There is not only a disagreement for $a^{\rm LO\,HVP}_\mu$ between the data-driven approach and lattice \ac{QCD}, but also different methods and experiments within the data-driven approach disagree among themselves.
Most notable is the CMD-3 result~\cite{CMD-3:2023alj,CMD-3:2023rfe} released in 2023 that disagrees with previous measurements.
Prior to CMD-3, the first White Paper (WP20)~\cite{Aoyama:2020ynm} relied exclusively on the data-driven approach for $a^{\rm LO\,HVP}_\mu$ and stated a $3.7\sigma$ tension between the \ac{SM} prediction and the experimental result
\begin{align}
    a^{\rm exp}_\mu - \left(a^{\rm SM}_\mu  \ni a^{\rm LO\,HVP}_\mu \vert_{\rm data-driven} \right) = 279(76) \times 10^{-11}.
\end{align}
This has triggered a tremendous effort in the community aiming to explain this difference as a consequence of new physics.
An extensive review of such scenarios in and around the $(g-2)_{\mu}$ can be found in~\cite{Athron:2025ets}.
The latest White Paper (WP25)~\cite{Aliberti:2025beg}, taking into account only lattice QCD calculations (as a consequence of the unresolved puzzles among the data-driven approach) for $a^{\rm LO\,HVP}_\mu$, however, states no tension
\begin{align}
    a^{\rm exp}_\mu - \left(a^{\rm SM}_\mu  \ni a^{\rm LO\,HVP}_\mu \vert_{\rm lattice} \right) = 38(63) \times 10^{-11}\,,
\end{align}
which can also be seen in Figure~\ref{fig:summary_plot_final}.
Work to resolve these puzzles is ongoing. 
High-precision predictions for scattering processes are connected to two efforts that potentially help shed light on them:
\begin{itemize}
    \item An alternative measurement of the $a^{\rm LO\,HVP}_\mu$ via the MUonE experiment~\cite{CarloniCalame:2015obs,MUonE:2016hru} (see also Table~\ref{tab:experiments}):
    Instead of taking time-like ($s > 0$) data from $e^+ e^- \to \text{hadrons}$, it is possible to only use space-like ($s < 0$) data~\cite{Barbieri:1974nc} obtained from $\mu e \to \mu e$.
    This is an opportunity to provide an independent data-driven determination of $a^{\rm LO\,HVP}_\mu$.
    \item A community effort aimed at preserving, maintaining accessibility, and further improving the Monte Carlo codes that have, or could, contribute to the analysis of $e^+ e^- \to \text{hadrons}$ scattering data~\cite{Aliberti:2024fpq}. 
    We will present more details about this effort in Chapter~\ref{chap:hadrons}. 
    Important processes are $ee\to\mu\mu(\gamma)$ and $ee\to\pi\pi(\gamma)$.
    The methods developed in Chapter~\ref{chap:hadrons} contribute to both, with a particular focus on $ee\to\pi\pi(\gamma)$, whose importance will be discussed in the next section.
\end{itemize}
A review on future and current efforts to improve both the \ac{SM} and the experimental measurements can be found in~\cite{Hertzog:2025ssc}.

\subsection{On pions \texorpdfstring{\dots}{...}}
\label{sec:onpions}
Pions, the lightest hadrons, provide several opportunities for testing the \ac{SM} and beyond, see for example~\cite{Colangelo:2021xix}.
As mentioned above, one focus of this thesis is to compute $ee\to \pi\pi(\gamma)$.
This section is devoted to emphasising the importance of this process to the determination of the \ac{HVP}.

The \ac{LO} \ac{HVP} contributions to the $(g-2)$ of the muon can be computed using time-like data~\cite{gm2Kernel1,Brodsky:1967sr,Lautrup:1968tdb} 
\begin{align}
    a^{\rm LO\,HVP}_\mu = \frac{\alpha^2}{3 \pi^2} \int^\infty_{m^2_{\pi^0}} \frac{\mathrm{d}s}{s} \, K(s) \, R(s),
    \label{eq:muongm2kerneleq}
\end{align}
where $K$ is a kernel function that satisfies the requirements for dispersion relations (see Appendix~\ref{sec:disp-proof}).
The measurable $R$ ratio relates $e^+ e^- \to \text{hadrons}$ to the $e^+ e^- \to \mu^+ \mu^-$ cross section at \ac{LO} $\sigma_0 = \sigma^{(0)}$
\begin{align}
    \label{eq:Rratio}
    R(s) = \frac{\sigma(e^+ e^- \to \text{hadrons})}{\sigma_{0}(e^+ e^- \to \mu^+ \mu^-)\vert_{m_e= m_\mu = 0}} = \frac{3 \, s}{ 4 \pi \alpha^2} \, \sigma(e^+ e^- \to \text{hadrons})\,.
\end{align}

From~\eqref{eq:muongm2kerneleq}, we make the following observations highlighting the importance of pion-pair production processes.
\begin{itemize}
    \item[a)] 
    The dispersive integral starts at $m^2_{\pi^0}$, the threshold for hadronic particle states. 
    At higher energies, increasingly more final states become available
    \begin{align}
        \pi^0 \gamma, \quad \pi^+ \pi^-, \quad \pi^+ \pi^- \pi^0,\quad \eta\,\gamma,\quad \pi^+\pi^-\pi^0\pi^0,\quad \dots\,.
        \label{eq:channels}
    \end{align}
    Although the threshold for $\pi^0 \gamma$ is lower than for $\pi^+\pi^-$, the latter dominates the cross section for $\sqrt{s}\leq 1\,{\rm GeV}$.
    This is due to the dominance of the $\rho(770)$ peak which almost exclusively produces $\pi^+\pi^-$ pairs \cite{ParticleDataGroup:2024cfk}
    \begin{align}
    \frac{\Gamma(\rho\to\pi^0\gamma)}{\Gamma(\rho\to\pi^+\pi^-)} \simeq 10^{-4},\quad  \frac{\Gamma(\rho\to\pi^+\pi^-\pi^0)}{\Gamma(\rho\to\pi^+\pi^-)} \simeq 10^{-5}\,.
    \end{align} 
    This can be partially explained by the presence of $\alpha$ in the $\pi^0 \gamma$ case compared to the purely hadronic $\pi^+\pi^-$, when described through the \ac{VMD} model~\cite{Kroll:1967it,Gell-Mann:1961jim,Sakurai:book}.
    Compared to \ac{ChPT} mentioned above, \ac{VMD} is a phenomenological approach that is not fundamentally derived from QCD but assumes that the physics is dominated by resonances.   
    \item[b)] For $s\to\infty$, the kernel $K$ scales as $1/s$.
    Hence, the low energy contributions from $R(s)$ are enhanced. 
    In fact, the dominant $e^+ e^- \to \pi^+ \pi^-$ contributes more than 70\% to the value and also dominates the uncertainty of $a^{\rm LO\,HVP}_\mu$~\cite{Aoyama:2020ynm,Aliberti:2025beg}.
\end{itemize}
There are two classes of experiments at $e^+ e^-$ colliders that are able to measure $ee \to \pi\pi(\gamma)$, and hence
the interaction of an electromagnetic current with a pair of charged on-shell pions, the pion \ac{VFF} $F_\pi^V$
\begin{align}
\langle \pi^+(p) \pi^-(q) \vert j_{em}^\mu(0)\vert 0 \rangle = (-ie) F^V_{\pi}\big((p+q)^2\big)(q^\mu - p^\mu) = 
\begin{gathered}
    \begin{tikzpicture}
        \draw[dashed] (0,0) -- (45:1) node [right] {$\pi^+(p)$};
        \draw[dashed] (0,0) -- (-45:1) node [right] {$\pi^-(q)$};
        \draw[photon] (0,0) -- (180:1) node [left] {$\mu$};
        \fill[gray] (0.15,0.) circle (0.2);
    \end{tikzpicture}
    \end{gathered}\,,
    \label{eq:feynmanrule:fxsqed}
\end{align}
where the blob corresponds to $\Fpi$.
Such a measurement has to be carried out at different $s = (p+q)^2$.

\begin{figure}[]
\centering
\includegraphics[width=0.8\linewidth]{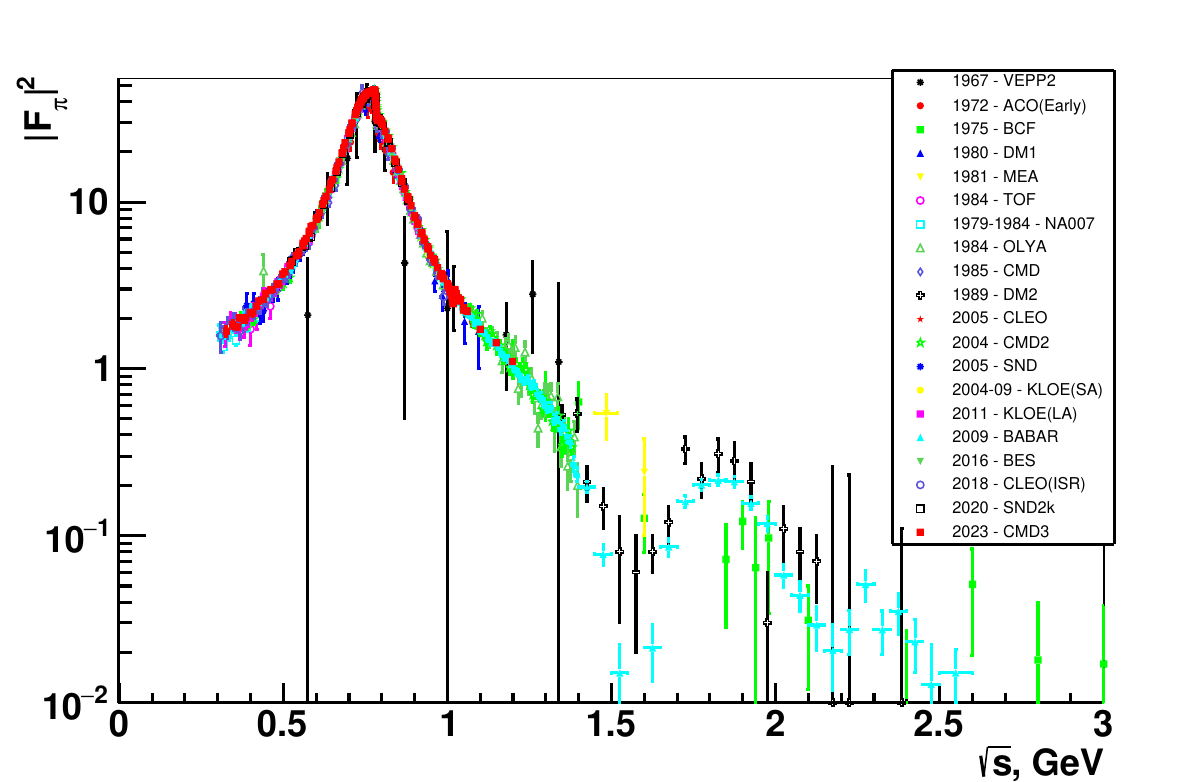}
\caption{Status of $|F^V_\pi|^2$ measurement
  with different experiments contributing over the years. 
  Plot updated from~\cite{Ignatov:2018fss} and taken from~\cite{Aliberti:2024fpq}.
  The imperfect shape of the $\rho$ peak is due to the $\rho$-$\omega$ mixing.
  }
\label{fig-fpiyears}
\end{figure}

\begin{itemize}
    \item At energy scan experiments, $\sqrt{s}$ is varied by adjusting the beam energy of the collider.
    This is possible at the VEPP collider in Novosibirsk that has been used by, for example, the SND~\cite{SND:2020nwa} and CMD-3~\cite{CMD-3:2023alj} (see also Table~\ref{tab:experiments}) experiments.
    \item At radiative-return experiments the collider operates at a fixed $\sqrt{s}$. 
    Thanks to photon emission, the experiments are able to measure the cross section $ee \to \pi\pi \gamma$ with various values of $s$ entering $F^V_\pi$.
Such experiments are performed, for example, at DA$\Phi$NE in Frascati (KLOE~\cite{KLOE-2:2017fda}, see also Table~\ref{tab:experiments}), at BEPC in Beijing (BESIII~\cite{BESIII:2015equ}), at SLAC in Stanford (BaBar~\cite{BaBar:2012bdw}), or at SuperKEKB in Tsukuba (Belle~II~\cite{Liu:2025TI}).
\end{itemize}
Over the past decades, many experiments have contributed to the measurement of $|F^V_\pi|^2$, as illustrated in Figure~\ref{fig-fpiyears}.
A resulting challenge is the consistent combination of these data sets (together with measurements of the other channels in~\eqref{eq:channels}) along with their uncertainties, and their matching to \acl{pQCD} at higher energies.
The groups currently addressing this are KNTW~\cite{Keshavarzi:2018mgv,Keshavarzi:2019abf,Keshavarzi:2024wow,Keshavarzi:2026xwi}, DHMZ~\cite{Davier:2017zfy,Davier:2019can,Davier:2010nc,Davier:2023fpl}, and CHKLS~\cite{Colangelo:2018mtw,Colangelo:2022prz,Stoffer:2023gba,Leplumey:2025kvv}.
Further codes for the \ac{HVP} are \texttt{alphaQED}~\cite{Jegerlehner:2001ca, Jegerlehner:2006ju, Jegerlehner:2011mw, Jegerlehner:hvp19} and the NSK routine~\cite{Ignatov:2008bfz,Ignatov:hvp}.
A pedagogical overview of methodologies related to the data-driven determination of the \ac{HVP} can be found in~\cite{Jegerlehner:2017gek,Aoyama:2020ynm,Aliberti:2025beg}.
Further details on experiments and measurements can be found in~\cite{WorkingGrouponRadiativeCorrections:2010bjp,Aliberti:2024fpq} and the references therein.

Both types of experiments and their analyses strongly rely on radiative corrections not only for the process $ee\to \pi\pi(\gamma)$ but also for their leptonic counterparts $ee\to ee(\gamma)$ and $ee\to \mu\mu(\gamma)$ as they are used for normalisation and cross checks.
This highlights the central role of precision predictions for scattering processes and, consequently, of \mcmule{} and the developments presented in this thesis in investigating the situation around the $(g-2)$ of the muon.

\subsection{\texorpdfstring{\dots}{...} and how to describe them}
\label{sec:ComptonTensor}
In this section, we will briefly discuss how a pion and its interaction with photons can be described (or estimated) in the context of low-energy $e^+ e^-$ scattering. Our discussion will follow~\cite{Colangelo:2015ama,Hoferichter:2019nlq,Colangelo:2017fiz}.

A naive starting point to describe charged pions could be \ac{sQED}, where the photon couples to spin zero scalar fields~\cite{Urech:1994hd,Neufeld:1995mu,Knecht:1999ag}
\begin{align}
    \label{eq:LsQED}
    \cL_{\rm sQED} = \cL_{\rm QED} + (D_\mu \pi)^\dagger (D^\mu \pi) - m_\pi^2 \,\pi^\dagger \,\pi\,.
\end{align}
However, as clearly demonstrated in~\cite{Ignatov:2022iou} this approach oversimplifies the internal structure of the pion, in particular in the $\rho$ resonance region, where $\Fpi(s)$ has a strong dependence on $s$.
In fact, for processes with external hadrons, additional hadronic matrix elements such as the
Compton tensor $\gamma^*(k_1)\,\gamma^*(k_2) \to \pi^+(p)\,\pi^-(q)$ (with off-shell photons $\gamma^*$)
\begin{align}
    W^{\mu\nu}(p, q; k_1,k_2) = \int\D^4x\ e^{-i k_1\cdot x} \langle \pi^+(p) \pi^-(q) \vert j_{em}^\mu(0)j_{em}^\nu(x)\vert 0 \rangle
    =
    \begin{gathered}
        \begin{tikzpicture}
            \draw[dashed] (0, 0.5) -- (  45:1) node [right] {$\pi^+(p)$};
            \draw[dashed] (0,-0.5) -- ( -45:1) node [right] {$\pi^-(q)$};
            \draw[photon] (0, 0.5) -- ( 135:1) node [left ] {$\gamma^*(k_1)$};
            \draw[photon] (0,-0.5) -- (-135:1) node [left ] {$\gamma^*(k_2)$};
            \fill[gray] (0,0.) ellipse (0.3 and 0.7);
        \end{tikzpicture}
    \end{gathered}
\end{align}
need to be considered.
This non-perturbative object can be written in terms of five form factors that can in principle be measured or estimated~\cite{Hoferichter:2013ama,Colangelo:2015ama,Colangelo:2017fiz,Hoferichter:2019nlq}.
Alternatively, we can derive a dispersive decomposition of $W^{\mu\nu}$.
To do this, one fixes for example $s=(p+q)^2$ and considers the discontinuities $D_i$ along the $t=(k_1-p)^2$ and $u=(k_2-p)^2$ cuts
\begin{align}
    W^{\mu\nu} = \frac1\pi\int_0^\infty\D t'\frac{D_t^{\mu\nu}(t',s)}{t'-t} + \frac1\pi\int_0^\infty\D u'\frac{D_u^{\mu\nu}(u',s)}{u'-u}\,.
\end{align}
Using unitarity relations, the discontinuities can be written as a sum over all possible intermediate states $|n\rangle$.
Schematically,
\begin{align}
    D_t(t,s)\sim\sum_{n}\int\D\Phi_n \langle \pi^-(q)\gamma^*(-k_2) | n\rangle \langle n | \pi^-(-p)\gamma^*(k_1)\rangle\,.
\end{align}
The first state in this sum is the pion itself, $|n\rangle = |\pi\rangle$, which results in
\begin{align}
    \label{eq:disp-cut}
    D_t^{\mu\nu}(t,s) &=
        \begin{gathered}
            \begin{tikzpicture}
                \draw[dashed] (0, 0.5) -- (  45:1) node [right] {$\pi^+(p)$};
                \draw[dashed] (0,-0.5) -- ( -45:1) node [right] {$\pi^-(q)$};
                \draw[photon] (0, 0.5) -- ( 135:1) node [left ] {$\gamma^*(k_1)$};
                \draw[photon] (0,-0.5) -- (-135:1) node [left ] {$\gamma^*(k_2)$};
                \draw[dashed] (0, 0.5) -- (0,-0.5);
                \fill[black] (0, 0.5) circle (0.08);
                \fill[black] (0,-0.5) circle (0.08);
                \draw (-0.2,0) -- (0.2,0);
            \end{tikzpicture}
        \end{gathered}\\
    &=
    e^2\pi \delta(t-m_\pi^2) F_\pi^V(k_1^2) F_\pi^V(k_2^2)\Bigg(
        k_1^\nu k_2^\mu
        -\frac12 (s-k_1^2-k_2^2) g^{\mu\nu}
        -Q^\mu Q^\nu\notag\\&\qquad\qquad
        +2k_1\cdot Q \frac{k_2^\mu Q^\nu-k_1^\nu Q^\mu+k_1\cdot Q g^{\mu\nu}}{s-k_1^2-k_2^2}
    \Bigg)\,, \nonumber
\end{align}
with $Q=p-q$ and $D_u$ with $t\leftrightarrow u$.
The dispersive cut in~\eqref{eq:disp-cut} is indicated with the black line crossing the pion propagator.
Therefore, we can write the Compton tensor as
\begin{align}
    W^{\mu\nu} & =
     e^2 F_\pi^V(k_1^2) F_\pi^V(k_2^2)\ \Bigg(
        \frac{(2 k_1^\mu-p^\mu) (2 k_2^\nu-q^\nu)}{t-m_\pi^2}
       +\frac{(2 k_1^\nu-q^\nu) (2 k_2^\mu-p^\mu)}{u-m_\pi^2}+2  g^{\mu\nu}\Bigg) \nonumber
    \\&=
        \begin{gathered}
            \begin{tikzpicture}
                \draw[dashed] (0, 0.5) -- (  45:1);
                \draw[dashed] (0,-0.5) -- ( -45:1);
                \draw[photon] (0, 0.5) -- ( 135:1);
                \draw[photon] (0,-0.5) -- (-135:1);
                \draw[dashed] (0, 0.5) -- (0,-0.5);
                \fill[black] (0, 0.5) circle (0.08);
                \fill[black] (0,-0.5) circle (0.08);
                \draw (-0.2,0) -- (0.2,0);
            \end{tikzpicture}
        \end{gathered}+
        \begin{gathered}
            \begin{tikzpicture}
                \draw[dashed] (0, 0.5) -- ( -45:1);
                \draw[dashed] (0,-0.5) -- (  45:1);
                \draw[photon] (0, 0.5) -- ( 135:1);
                \draw[photon] (0,-0.5) -- (-135:1);
                \draw[dashed] (0, 0.5) -- (0,-0.5);
                \fill[black] (0, 0.5) circle (0.08);
                \fill[black] (0,-0.5) circle (0.08);
                \draw (-0.2,0) -- (0.2,0);
            \end{tikzpicture}
        \end{gathered}
    = F_\pi^V(k_1^2) F_\pi^V(k_2^2)\Bigg(
    \begin{gathered}
        \begin{tikzpicture}
            \draw[dashed] (0, 0.5) -- (  45:1);
            \draw[dashed] (0,-0.5) -- ( -45:1);
            \draw[photon] (0, 0.5) -- ( 135:1);
            \draw[photon] (0,-0.5) -- (-135:1);
            \draw[dashed] (0, 0.5) -- (0,-0.5);
        \end{tikzpicture}
    \end{gathered}+
    \begin{gathered}
        \begin{tikzpicture}
            \draw[dashed] (0, 0.5) -- ( -45:1);
            \draw[dashed] (0,-0.5) -- (  45:1);
            \draw[photon] (0, 0.5) -- ( 135:1);
            \draw[photon] (0,-0.5) -- (-135:1);
            \draw[dashed] (0, 0.5) -- (0,-0.5);
        \end{tikzpicture}
    \end{gathered}+
    \begin{gathered}
        \begin{tikzpicture}
            \draw[dashed] (0,0) -- ( -45:1);
            \draw[dashed] (0,0) -- (  45:1);
            \draw[photon] (0,0) -- ( 135:1);
            \draw[photon] (0,0) -- (-135:1);
        \end{tikzpicture}
    \end{gathered}\Bigg) + \dots \,.
    \label{eq:compton:bornpole}
\end{align}
In other words, it is possible to obtain the pion-pole  contribution ($|n\rangle=|\pi\rangle$) for $\gamma^*\gamma^*\to\pi\pi$ by calculating in \ac{sQED} and multiplying every interaction vertex with its appropriate \ac{VFF}, i.e. using~\eqref{eq:LsQED} with a modified covariant derivate when acting on pion fields
\begin{align}
    D_\mu \pi = \left( \partial_\mu + i e \, \Fpi(\partial^2) \, A_\mu\right) \pi \,.
\end{align}
This is what we will refer to as \ac{FxsQED}.
The pion-pole approximation used here assumes that the propagator of the intermediate particle still remains that of a pion.
This approximation has been shown to be good enough for $\gamma^*\gamma^*\to\pi\pi$ at low energies~\cite{Aoyama:2020ynm}.
The full expression for this matrix element is known~\cite{Hoferichter:2013ama,Colangelo:2015ama,Hoferichter:2019nlq} but has a kinematic
structure that is extremely difficult to use for phenomenological predictions~\cite{Hoferichter:2025rescatteringpp} that we come to later in Chapter~\ref{chap:hadrons}.
For other tensors such as $\gamma^*\gamma^*\gamma\to\pi\pi$, it is less clear whether \ac{FxsQED} is a good approximation (see Table~\ref{tab:ComptonTensors}). 
Contributions beyond the pion pole are delicate. 
For example the $f_2(1270)$ tensor resonance requires a treatment of intermediate hadronic states beyond the simple \ac{FxsQED} picture for the Compton tensor~\cite{Hoferichter:2019nlq}.

The different hadronic tensors that we will encounter throughout this thesis are summarised in Table~\ref{tab:ComptonTensors}.

\begin{table}[]
\centering
\begin{tabular}{p{1.5cm} p{4.5cm} p{4.5cm} p{3cm}}
\toprule
hadronic tensor        &         $\begin{gathered}
    \begin{tikzpicture}
            \draw[dashed] (0, 0.5) -- (  45:1) node [right] {$\pi^+$};
            \draw[dashed] (0,-0.5) -- ( -45:1) node [right] {$\pi^-$};
            \draw[photon] (0, 0.5) -- ( 135:1) node [left ] {$\gamma^*$};
            \draw[photon] (0,-0.5) -- (-135:1) node [left ] {$\gamma^*$};
            \fill[gray] (0,0.) ellipse (0.3 and 0.7);
        \end{tikzpicture}\end{gathered}$ & 
        $\begin{gathered}
    \begin{tikzpicture}
            \draw[dashed] (0, 0.5) -- (  45:1) node [right] {$\pi^+$};
            \draw[dashed] (0,-0.5) -- ( -45:1) node [right] {$\pi^-$};
            \draw[photon] (0, 0.5) -- ( 135:1) node [left ] {$\gamma^*$};
            \draw[photon] (0, 0) -- ( 180:1) node [left ] {$\gamma$};
            \draw[photon] (0,-0.5) -- (-135:1) node [left ] {$\gamma^*$};
            \fill[gray] (0,0.) ellipse (0.3 and 0.7);
        \end{tikzpicture}\end{gathered}$
        &  
        $\begin{gathered}
        \begin{tikzpicture}
            \draw[photon] (0.5,0) -- (-0.5,0) node [left] {$\gamma^*$};
            \draw[tighterphoton] (0.9,0.3) arc[start angle=90,end angle=-90,radius=0.3];
            \draw[dashed] (0.5,0) -- (1.3,-0.8) node [right] {$\pi^-$};
            \draw[dashed] (0.5,0) -- (1.3,0.8) node[right] {$\pi^+$};
            \fill[gray]
        (0.6,0) ellipse (0.35 and 0.7);
        \end{tikzpicture}
    \end{gathered}$
        \\
        & $\gamma^* \gamma^* \to \pi\pi$& $\gamma^* \gamma^* \gamma \to \pi\pi$ & radiative corrections to Compton tensor \\
\midrule
status       
& pole contribution described by \ac{FxsQED}, beyond-pole contributions known but too complicated for use in $e^+ e^-$ predictions
& notion of pole terms ambiguous, \ac{FxsQED} reasonable starting point for pole contribution if on-shell photon is soft~\cite{Ludtke:2023hvz,Kaziukenas:2025gggpp}, beyond-pole contributions required but not yet available, e.g.~\cite{Lymperiadou:2026gggpp}  
& could be calculated using \ac{sQED}, e.g.~\cite{Monnard:2021pvm}, under investigation~\cite{Aliberti:2024fpq} but physics justification questionable \\
\bottomrule
\end{tabular}
\caption{Pion Compton tensors and the status of their dispersive description.}
\label{tab:ComptonTensors}
\end{table}

\subsection{Other targets}
\label{sec:othertargets}
Another important area where radiative corrections intersect with hadronic physics is electron-nucleus scattering, which provides a powerful probe of the internal structure of the target.
A recent example is the world's first electron scattering experiment with unstable nuclear targets~\cite{PhysRevLett.131.092502} at RIKEN.

Pure \ac{QED} corrections, i.e. only those associated to the electron line\footnote{
Later in Section~\ref{sec:RMCLW2} we will refer to a crossed version of them as \acl{ISC}.
}, can be conveniently described for any nuclei $X$ by decomposing the matrix element into a leptonic $L$ and hadronic $H$ tensor
\begin{align}
    \label{eq:genericX}
    \cM \sim L_{\mu \nu} \, H^{\mu \nu} = L_{\mu \nu} \left(\sum_h \, j_X^\mu j_X^{* \nu}\right)\,,
\end{align}
that can be written in terms of their electromagnetic current $j^\mu_X$ and as a sum over all helicity states $h$.
The general form of $j^\mu_X$ is known for every spin $j$~\cite{Lorce:2009br,Lorce:2009bs} and hence, once all form factors are known, the implementation of~\eqref{eq:genericX} is straightforward~\cite{Rodrigo:2001kf,Czyz:2013xga,McMule:privateimplementation} and is also used in~\cite{Rodrigo:2001kf,Czyz:2013xga} to model further multi-hadron channels that we have listed in~\eqref{eq:channels}.
The pure \ac{QED} corrections for the process $\mu X \to \mu X e e $, with $X=\prescript{9}{}{\text{Be}}$ (and $X=\prescript{12}{}{\text{C}}$ for test runs) are an important background of MUonE and are available in {\sc Mesmer}~\cite{Abbiendi:2024swt} implemented in terms of a nuclear charge distribution.
Work towards realising these processes using~\eqref{eq:genericX} in \mcmule{} is ongoing.
Typical targets are the proton (see~\cite{Afanasev:2023gev} for a review) and $\prescript{12}{}{\text{C}}$.
Both can serve as the target in the P2 experiment, e.g.~\cite{Cadeddu:2024baq}.
While analogous, though more involved (see e.g.~\cite{Eichmann:2018ytt,Hagelstein:2017cbl,Hagelstein:2018bdi}), constructions of the Compton tensor compared to those presented in Section~\ref{sec:ComptonTensor} exist for the proton, $\prescript{12}{}{\text{C}}$ presents an additional challenge due to its large nuclear charge $Z$.
Corrections due to the presence of the Coulomb potential $\sim Z \, \alpha$ need to be considered (see~\cite{Benhar:2006wy} for a review).

\section{The Monte Carlo framework \texorpdfstring{\mcmule{}}{McMule}}
\label{sec:mcmule}
As a link between theory and experiment, Monte Carlo tools are an integral part of particle physics research.
The Monte Carlo framework \mcmule{} is a parton-level integrator\footnote{
In contrast, generators offer a greater flexibility with respect to a full detector simulation. 
Work on including a generator mode for \mcmule{} is ongoing~\cite{Ulrich:2025fij}.
A big challenge arises from the number of negative weights present, due to~\eqref{eq:subtraction}.} capable of providing fully-differential, e.g.~\eqref{eq:whatMEGneeds}, predictions for scattering and decay processes involving leptons.

\begin{figure}
\centering
\begin{tikzpicture}[
  >=stealth,
  thick,
  scale = 1.5,
  process/.style={->, thick},
  label/.style={font=\small},
  blob/.style={circle, draw, fill=white, minimum size=1.1cm}
]

\begin{scope}
\coordinate (beamstart) at (0,0);
\def\radxout{3cm}
\def\radyout{1.25cm}
\pgfmathsetlengthmacro{\radxin}{0.866667*\radxout}
\pgfmathsetlengthmacro{\radyin}{0.75*\radyout}
\def\lenglin{3.5cm}
    \clip (-1,-2.5) rectangle (8,4.5);

    \draw (0,\radyin) -- (\lenglin,\radyin);
    \draw (0,\radyout) -- (\lenglin,\radyout);
    
    \fill[gray!20, even odd rule]
        (beamstart) ellipse [x radius=\radxout, y radius=\radyout]
        (beamstart)ellipse [x radius=\radxin, y radius=\radyin];
    \draw (beamstart) ellipse [x radius=\radxout, y radius=\radyout];
    \draw (beamstart) ellipse [x radius=\radxin, y radius=\radyin];

    \begin{scope}[on background layer]
        \fill[gray!20] (0,\radyin) rectangle (\lenglin,\radyout);
    \end{scope}

    \pgfmathsetlengthmacro{\ymid}{0.5*(\radyin+\radyout)}
    \node[blob,align=center] (blob) at (\lenglin,\ymid) {fixed \\ target};
    \draw[process] (blob) -- ++(120:3) node[above,align=center] {$e X\to eX$~\cite{Banerjee:2020rww} \\ $X = \text{any}$};
    \draw[process] (blob) -- ++(150:3) node[above,align=center] {$e \nu\to e \nu$};
    \draw[process] (blob) -- ++(60:3) node[above,align=center] {$ee\to ee$~\cite{Banerjee:2021qvi,Kollatzsch:2025pnp}};
    \draw[process] (blob) -- ++(20:3) node[above,align=center] {$e p \to e p$~\cite{Engel:2023arz}};  
    \draw[process] (blob) -- ++(0:3) node[right,align=center] {$\mu e\to \mu e$~\cite{Broggio:2022htr}};

    \pgfmathsetlengthmacro{\xmid}{0.5*(\radxin+\radxout)}
    \node[blob] (int) at (\xmid,0) {collider};
    \draw[process] (int) -- ++(10:3) node[right,align=center] {$\gamma\gamma$~\cite{Engel:2025fmp}};
    \draw[process] (int) -- ++(-10:3) node[right,align=center] (taunode) {$\tau\tau$~\cite{Kollatzsch:2022bqa,Gogniat:2025eom}};
    \draw[process] (int) -- ++(180:2) node[left,align=center] {
    $\mu\mu(\gamma)$~\cite{Aliberti:2024fpq}\\
    $ee(\gamma)$~\cite{Banerjee:2021mty}\\
    $\pi\pi(\gamma)$~\cite{Fang:2025mhn,Fang:2026naz}};

    \node[blob] (dec) at ($(taunode.south)+(1,-1)$) {decays};
    \draw[process] (dec) -- ($(dec)+(-1.5,0)$)
      node[left,align=center] {$\mu\to\nu\nu e(\gamma,ee)$\\~\cite{Banerjee:2022nbr,Pruna:2017upz}};

    \node[label] at (0,\ymid) {$e^-\,\longrightarrow$};
    \node[label] at (0,-\ymid) {$e^+\,\longrightarrow$};
    \end{scope}

\end{tikzpicture}
    \caption{
    Illustrative overview of processes that are currently available in \mcmule{} together with their respective publications, sorted in categories of collider, fixed-target and decay processes.
    }
    \label{fig:mcmuleoverview}
\end{figure}
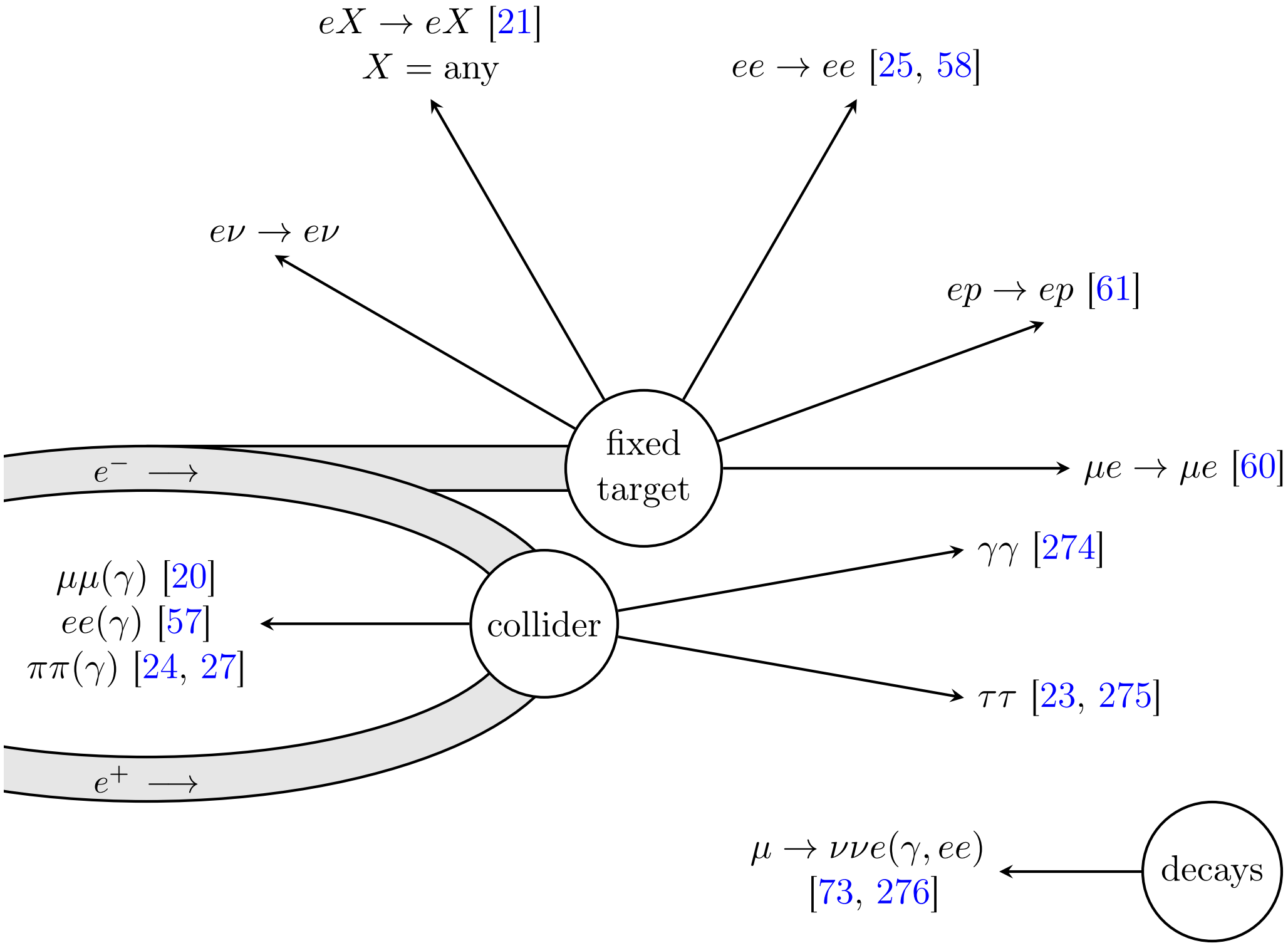

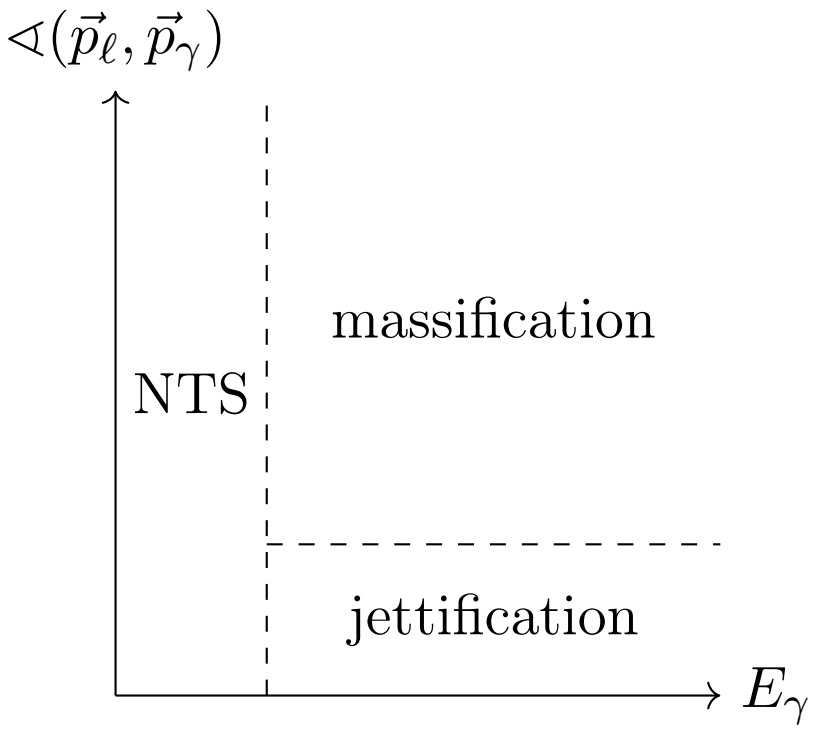
\begin{figure}
    \centering
    \begin{tikzpicture}
        \draw[->] (0,0) -- (0,4) node[above] {$\sphericalangle(\vec{p}_\ell, \vec{p}_\gamma)$};
        \draw[->] (0,0) -- (4,0) node[right] {$E_\gamma$};
        \draw[dashed] (1,0) -- (1,4);
        \draw[dashed] (1,1) -- (4,1);
        \node at (2.5,0.5) {jettification} ;
        \node at (2.5,2.5) {massification} ;
        \node at (0.5,2) {NTS} ;
    \end{tikzpicture}
    \caption{Schematic illustration of how amplitudes with photon emission can be approximated, thereby connecting the \protect\hyperlink{massification}{second} and \protect\hyperlink{stabilisation}{third} ingredients of \mcmule{} and showing the limits of massification.
    $\sphericalangle(\vec{p}_\ell, \vec{p}_\gamma)$ denotes the angle between a lepton and the emitted photon.
    }
    \label{fig:jettification}
\end{figure}

Historically motivated by the MUonE experiment to provide \ac{QED} corrections for \mbox{$\mu e \to \mu e$} at \ac{NNLO} and beyond, \mcmule{} now supports a huge range of low-energy processes and experiments, as can be seen in Figure~\ref{fig:mcmuleoverview}.
\mcmule{} builds upon three main ingredients:
\begin{itemize}
    \item[1.] \textbf{Subtraction} \\
    As mentioned in Section~\ref{sec:perturbativeQED}, in \ac{QED} with physical, non-zero masses, \ac{IR} singularities are universal according to the \ac{YFS} theorem~\eqref{eq:YFSfactor}.
    This absence of collinear singularities allows the formulation of a subtraction scheme that is valid to all orders in $\alpha$: the FKS$^\ell$ subtraction scheme~\cite{Engel:2019nfw}, an extension of the FKS subtraction~\cite{Frixione:1995ms,Frederix:2009yq} developed for \ac{NLO} calculations in \ac{QCD}.
    Using the general expression for cross sections~\eqref{eq:sigma1specific} as a starting point, this means schematically
    \begin{align}
    \label{eq:subtraction}
\alpha\,\sigma^{(1)} &= 
   \int\mathrm{d}\Phi_n \, \underbrace{\left( \alpha\,\M^{(1)}_n + \ieik \M^{(0)}_n \right)}_{\text{finite}}
   + \underbrace{\int\mathrm{d}\Phi_{n+1} \, \left( \alpha\,\M_{n+1}^{(0)} - \eik \M^{(0)}_n\right)}_{\text{finite}}\,,
    \end{align}
    where the eikonal $\eik$, once analytically integrated over the photon phase space, results in $\ieik$.
    If all matrix elements in~\eqref{eq:subtraction} are known, the numerical
integration of FKS$^\ell$-arranged matrix elements, combined with a suitably defined observable determined by the experimental conditions, results in a fully-differential Monte Carlo code.
Details on the technical implementation of~\eqref{eq:subtraction} can be found in~\cite{Engel:2019nfw,Ulrich:2020frs}.

Alternatively to a subtraction scheme, it is also possible to partition the phase space of $\M^{(0)}_{n+1}$ into a region where the photon is soft and a region where the photon is hard.
In the hard region, there are no singularities and the integration can be performed numerically.
In the soft region, $\M^{(0)}_{n+1}$ can be approximated by the eikonal and $\M_n^{(0)}$ and added to the $\mathrm{d}\Phi_n$ integration.
Traditionally, slicing schemes have been performed by using a non-zero photon mass as the \ac{IR} regulator.
\end{itemize}
While (charged) lepton masses simplify the IR treatment, these (typically small) scales impose additional challenges for the matrix elements and their evaluation over the phase space.
\begin{itemize}
    \item[2.] 
    \hypertarget{massification}{\textbf{Massification}} \\
    \mcmule{} obtains the required matrix elements either from analytic calculations or, for standard one-loop amplitudes, through interfaces to external libraries such as \OL{}~\cite{Buccioni:2017yxi,Buccioni:2019sur} and \textsc{Collier}~\cite{Denner:2016kdg}.
    Since there is no general approach for matrix elements with $\ell \geq 2$, a high number of scales complicates the situation.
    If (and only if) the lepton mass $m_\ell$ is small compared to all other scales $Q$ of the process, the matrix element with mass dependence can be related to the matrix element with vanishing masses~\cite{Penin:2005eh,Mitov:2006xs,Becher:2007cu,Engel:2018fsb,Bonciani:2021okt,Ulrich:2023mfs},
    \begin{align}
        \label{eq:massification}
        \cM(m_\ell) = \left(\prod_j Z(m_\ell)\right) \times S \times \cM(m_\ell = 0) + \mathcal{O}\left(\frac{m_\ell}{Q}\right)\,,
    \end{align}
    where the product is over all external lepton legs with mass $m_\ell$, `massification'. 
    The factorisation is a consequence of collinear
and soft degrees of freedom factorising at leading power, as shown in \ac{SCET}~\cite{Bauer:2000yr,Bauer:2001yt,Beneke:2002ph}.
The leptons correspond to a collinear sector in \ac{SCET} and contribute to the massification constant $Z$. This process-independent factor is known up to three loop~\cite{Ulrich:2023mfs}.
The soft part $S$ is process dependent, starts at \ac{NNLO}, and is obtained from fermionic corrections only~\cite{Becher:2007cu}.
Since we treat those corrections in a different way (see Section~\ref{sec:HVPwdisperon}), we can think of massification as a completely universal procedure. 
    By using this small-mass expansion, all terms that are not polynomially suppressed in $m_\ell / Q$, i.e. the logarithmically enhanced ones as well as the constant terms, can be recovered.
    The error of this approximation was found to be $\alpha^2 \times 10^{-3}$ for a differential cross section at \ac{NNLO} with $Q\sim\sqrt{s}\simeq 0.42\,\GeV$~\cite{Broggio:2022htr} -- much smaller than the Monte Carlo error.
    \item[3.] 
    \hypertarget{stabilisation}{\textbf{Stabilisation}} \\
    In order to perform the phase-space integration, the integrand needs to be numerically stable throughout the whole phase space.
    While tools like \OL{} are particularly successful in overcoming this challenge, they are tailored to \ac{QCD}, where no fermion masses are present.
    Due to the multi-scale nature of \ac{QED} involving large scale hierarchies $m_\ell \ll Q$ and the more exclusive nature of the observables, additional efforts are needed for the case when the emitted photon of, for example, the real-virtual matrix element $\M_{n+1}^{(1)}$ from~\eqref{eq:sigma2specific} becomes extremely soft.
    In \mcmule{}, we overcome this challenge by using \ac{NTS} stabilisation, i.e. replacing
the real-virtual matrix elements by numerically adequate matrix elements in the
problematic soft regions of the phase space~\cite{Banerjee:2021mty}.
Such an expansion up to next-to-leading power in the photon energy $E_\gamma$ can be written as~\cite{Engel:2021ccn,Engel:2022kde}
\begin{align}
    \alpha^2\,\M_{n+1}^{(1)} = (\eik+\mathcal{D}) \,\alpha\,\M_{n}^{(1)} +\mathcal{S}^{(1)} \M_n^{(0)} + \mathcal{O}(E_\gamma^0)\,.
    \label{eq:NTS}
\end{align}
The leading $\mathcal{O}(E^{-2}_\gamma)$ term of this expansion is the well-known eikonal $\eik$~\cite{Yennie:1961ad}.
The \ac{LBK} operator $\mathcal{D}$~\cite{Low:1958sn,Burnett:1967km} as well as the one-loop exact soft function $\mathcal{S}^{(1)}$ provide the $\mathcal{O}(E^{-1}_\gamma)$ contribution.
Since $\mathcal{D}$ can be expressed through momentum mappings~\cite{Bonocore:2021cbv,Balsach:2023ema,Balsach:2024rkn}, a remarkable aspect of~\eqref{eq:NTS} is that it does not require the knowledge of additional matrix elements.
While~\eqref{eq:NTS} is given for the real-virtual matrix element, it can be used to all orders in $\alpha$~\cite{Engel:2023ifn} and can be generalised for any number of photon emissions~\cite{Engel:2023rxp}.
Since a massive lepton emitting a soft photon can be regarded as nearly on-shell with a residual momentum $|q_\ell| \ll m_\ell$, soft photon emission can be conveniently described by the Abelian version of \ac{HQET}~\cite{Eichten:1989zv,Georgi:1990um,Neubert:1993mb,Manohar:2000dt,Grozin:2004yc}.
\end{itemize}
Based on the three-loop efforts~\cite{Fael:2022rgm,Crisanti:2026luo}, in the coming years, \mcmule{} will push for a \ac{NNNLO} QED calculation of $\ell \ell \to \gamma^*$ (and more-complicated processes).
As summarised in~\cite{Engel:2022kde}, the main bottleneck is $\M^{(2)}_{n+1}$ that is currently only available with $m_\ell = 0$~\cite{Garland:2001tf,Garland:2002ak,Gehrmann:2011ab,Badger:2023xtl} and hence, massification has to be employed.
However, in the region of the phase space where the photon is collinear to the lepton, additional parameters such as the angle between both particles become small and~\eqref{eq:massification} breaks down.
As illustrated in Figure~\ref{fig:jettification}, in such a limit the matrix element reduces to a simpler form, known as jettification~\cite{Engel:2021ccn}.
This procedure, governed by \ac{SCET}, is known at one loop~\cite{Engel:2021ccn}. 
Work to calculate the necessary constant at two loop is planned for the future.
Alternatively, applying~\eqref{eq:NTS} allows the soft-collinear region to be captured up to next-to-leading power in the soft-photon energy~\cite{Engel:2023ifn}.
The impact of the neglected hard-collinear region is currently under investigation (see~\cite{Gundogdu:2026NTS}).

\section{Challenges beyond perturbative QED}
\label{sec:challenges}
The previous section summarised the main challenges for higher-order \ac{QED} predictions in the Monte Carlo framework \mcmule{}. 
In the following, we list a number of challenges, some more general, others more specific to \mcmule{}, that arise when going beyond perturbative \ac{QED}. 
Some of these are touched upon in this thesis, others are ongoing work within \mcmule{} and some are left for the future.

As already mentioned in Section~\ref{sec:EWeffectsintro}, \ac{EW} effects are both conceptually and technically more challenging than pure \ac{QED}.
While the large separation of scales, $\mu_s \ll \mu_h$, is one source of this complexity at low energies, it is not the only one.
\begin{itemize}[labelwidth=1cm, leftmargin=!, align=left]
    \item[\hypertarget{EW1}{EW1}] The \ac{HVP} discussed in Section~\ref{sec:muongm2puzzle} is related to the \ac{VP} of the photon propagator.
    \ac{EW} effects also include the hadronic $\gamma$-$Z$ mixing.
    Since \ac{EW} effects are strongly suppressed in low-energy $e^+ e^- \to {\rm hadrons}$ measurements and their direct determination would require data from $\bar\nu \nu \to \text{hadrons}$ scattering, they are not directly accessible experimentally.
    Further input, e.g. from lattice \ac{QCD}, is required.
    \item[\hypertarget{EW2}{EW2}] While the natural choice for the renormalisation scheme of \ac{QED} is the on-shell scheme, some quantities in \ac{EW} corrections are preferably renormalised in $\MS$, including $\alpha$.
    Further, there are different input parameter schemes, e.g.~\cite{Brivio:2021yjb}, and subtleties related to the renormalisation of tadpole contributions, e.g.~\cite{Fleischer:1980ub,Denner:1991kt,Dittmaier:2022maf}, that can impact the prediction and need to be studied.
\end{itemize}

In an \ac{EFT} approach, different input and renormalisation schemes of the \ac{EW} fields and parameters are encoded exclusively in the Wilson coefficients.
However, \acp{EFT} come with their own challenges.

\begin{itemize}[labelwidth=1cm, leftmargin=!, align=left]
    \item[\hypertarget{EFT1}{EFT1}] Evanescent operators and scheme dependencies, as introduced in Section~\ref{sec:EWeffectsintro}, need to be carefully studied order by order. 
    In particular, this also requires the calculation of the (finite) renormalisation of physical Wilson coefficients that arise from evanescent operators, e.g.~\cite{Buras:1989xd,Dugan:1990df,Herrlich:1994kh}.
    \item[\hypertarget{EFT2}{EFT2}] The use of \acp{RGE} prompts the $\MS$ scheme for \ac{EW} effects and calculations within \ac{LEFT}. 
    This needs to be combined with existing calculations in \ac{QED} in the on-shell scheme (see challenge~\hyperlink{EW2}{EW2}).
    \item[\hypertarget{EFT3}{EFT3}] While there are publicly available tools for the diagram generation in the \ac{SM}, e.g.~\cite{Hahn:2000kx}, this is not yet the case for \ac{LEFT}, rendering calculations extremely tedious.
    The same holds for automatised matrix-element generation tools like \OL{}.
\end{itemize}
While there are also cases in pure \ac{QED} for which polarisation effects are important\footnote{
    For example, when asymmetries for the fully polarised $e^+e^-\to \tau^+\tau^-$ are constructed in order to extract $(g-2)_\tau$~\cite{Bernabeu:2007rr,Bernabeu:2008ii}.
    Work to that end is also underway within \mcmule{}~\cite{Gogniat:2025eom}.
    Another example is polarised Compton scattering $e\gamma \to e \gamma$ whose \ac{NLO} calculation~\cite{Denner:1998nk} is used for precisely determining the electron beam polarisation at Jefferson Lab~\cite{Zec:2024iky}, as required for MOLLER.
    }, the parity-violating behaviour of \ac{EW} corrections features observables that require polarisation.
    This challenges some of the main ingredients of \mcmule{}, e.g.~\cite{Ulrich:2025fij,Gogniat:2025eom}.
    \begin{itemize}[labelwidth=1cm, leftmargin=!, align=left]
    \item[\hypertarget{POL1}{POL1}] Massification in its current form will not be able to recover those helicity states that do not exist in the massless case.
    \item[\hypertarget{POL2}{POL2}] The extension of \ac{NTS} to polarised amplitudes was first addressed in~\cite{Kollatzsch:2022bqa} and requires additional terms that need to be implemented.
    \item[\hypertarget{POL3}{POL3}] Polarised matrix elements calculated with traditional techniques make use of the spinor completeness relation
    \begin{align}
    \label{eq:completeness}
    u(p_i)\bar u(p_i) = (\slashed p_i+m_i)(1+\slashed n_i\gamma_5)\,,
\end{align}
that has been extended with the polarisation vector $n_i$ along the beam direction for each particle.
This vector takes the form
\begin{align}
        \label{eq:polarisationvector}
        n_i = \big(0, 0, 0, P_i\big)\,, \quad
        p_i = \big(m_i, 0, 0, 0\big)\,,
\end{align}
in the particle's rest frame with $n_i\cdot p_i=0$ and $|P_i|\leq 1$.
Since this approach requires the evaluation of several traces, the inclusion of additional polarised particles significantly increases the workload. 
This can be circumvented by computing the amplitudes using the spinor-helicity formalism, e.g.~\cite{Dixon:1996wi}.
    \end{itemize}

As already highlighted in Sections~\ref{sec:LEFTintro:scales} and~\ref{sec:beyondperturbation}, the inclusion of non-perturbative effects in \ac{LEFT} and \ac{QED} processes is an ongoing research topic that comes with many challenges.
\begin{itemize}[labelwidth=1cm, leftmargin=!, align=left]
    \item[\hypertarget{HAD1}{HAD1}] In the non-perturbative regime of \ac{QCD}, the quark fields in \ac{LEFT} are not the adequate degrees of freedom to describe those effects. 
    In this regime, quark operators and their (generic) Wilson coefficients need to be linked to \ac{SM} quantities such that, for example, data input for the $\gamma$-$ Z$ mixing can be used (see also challenge~\hyperlink{EW1}{EW1}).
    \item[\hypertarget{HAD2}{HAD2}] If $\mu_s\leq m_b$, one in principle needs to consider a version of \ac{LEFT}, where the $b$ quark has been integrated out.
    As a result, the $b$ quark needs to be removed from the active part of the theory, i.e. also from \ac{HVP} data provided by the employed tool (see Section~\ref{sec:onpions}).
    In addition, in order to address challenge~\hyperlink{EW2}{EW2}, the \ac{SM} parameters entering the \ac{HVP} description need to be adjustable by the user.
    None of the tools providing the \ac{HVP} listed in Section~\ref{sec:onpions} currently offers this functionality.
    \item[\hypertarget{HAD3}{HAD3}] In Section~\ref{sec:ComptonTensor}, we reviewed how the interaction of photons with pions can be described.
    While several theoretical challenges have already been discussed, such descriptions also rely on the availability of experimental input.
    For example, the construction of the pion Compton tensor requires knowledge of the relevant hadronic subprocesses and the corresponding experimentally constrained transition form factors, see e.g.~\cite{Hoferichter:2020lap}.
    Another example is the \ac{HLbL}.
    Although its contribution to the $(g-2)$ can be predicted with sufficient precision (see Section~\ref{sec:muongm2puzzle}), no general description is currently available that satisfies the kinematic requirements of a scattering process.
    In fact, \ac{HLbL} will enter the \ac{NNNLO} for $\ell \ell \to \gamma^*$.
    At \ac{NNLO}, it already enters for $ee\to \gamma\gamma$ and hence, its impact on potential future luminosity measurements at \acs{FCC}-ee should be quantified beyond what was done in~\cite{Engel:2025fmp} (see also Chapter~\ref{sec:outlook}).
    \item[\hypertarget{HAD4}{HAD4}] If a suitable description of hadrons (see challenge~\hyperlink{HAD3}{HAD3}) is known, it has to be embedded in a scattering process.
    For multi-hadron processes such as all the channels listed in~\eqref{eq:channels}, this requires a highly automated procedure.
For high-precision predictions, as required for $ee\to\pi\pi(\gamma)$, this must be complemented by a representation of the Compton tensors that is suitable for their combination with loop integrals, and ultimately with a Monte Carlo integration.
\end{itemize}

This list of challenges beyond perturbative \ac{QED} is far from complete.
Nevertheless, it illustrates some of the intricate aspects that we encounter in upgrading \mcmule{} from a pure \ac{QED} framework to a tool capable of describing a broad spectrum of precision processes.
At the same time, it highlights how this endeavour connects to neighbouring subfields, from hadron physics at lower energies to \ac{EW} precision observables at higher energies.

%% file: chapter/02-ew.tex
\label{chap:EW}
Although \ac{EW} effects are strongly suppressed in low-energy processes, they become indispensable once experiments reach extremely high precision or
probe parity-violating observables.
Effective theories provide a systematic and efficient way to treat such situations.
In this chapter, we take a first step towards incorporating \ac{LEFT} into \mcmule{}, opening the door to a Monte Carlo capable of providing fully-differential high-precision predictions for \ac{EW} effects in low-energy processes.
\begin{tikzpicture}[remember picture,overlay,shift=(current page.north west)]
\begin{scope}[x={(current page.north east)},y={(current page.south west)}]
\node [overlay,remember picture] at (0.77,0.15)
{\includegraphics[width=0.3\textwidth]{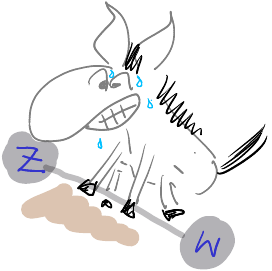}};
\end{scope}
\end{tikzpicture}

Specifically, we focus on the left-right asymmetry $A_{LR}$ in M\o{}ller scattering in the context of the MOLLER experiment~\cite{MOLLER:2014iki} that has been introduced before in Section~\ref{sec:PVES}.
Measuring at $\mu_s \sim\sqrt{s}\backsimeq0.1\,\GeV$,
the experimental goal, 
as outlined in Table~\ref{tab:experiments},
would translate into a measurement of the weak mixing angle at the $0.1\%$ level, providing a stringent test of the \ac{EW} \ac{SM}.
Such an outstanding experimental precision must be accompanied by equally precise theoretical predictions, whose improvement is the main goal of this chapter.

The parity-violating asymmetry $A_{LR}$ in M\o{}ller scattering at energies well below the \ac{EW}
scale \\
\mbox{$\mu_h \sim \Mew$} has been known at one loop for 30 years~\cite{Derman:1979zc,Czarnecki:1995fw,Denner:1998um}. 
Also, complete \ac{NLO} (including real radiation) results have been presented~\cite{Petriello:2002wk,Zykunov:2004nk,Ilyichev:2005rx,Zykunov:2005md,Aleksejevs:2010ub,Aleksejevs:2010nf,Aleksejevs:2018bzh}.
Recently, the fermionic two-loop corrections, including the evaluation of non-perturbative hadronic
contributions, have also been obtained~\cite{Du:2019evk,Erler:2022ckm}. 
The evaluation of other 
subclasses of two-loop diagrams has been addressed in~\cite{Aleksejevs:2012xua,Aleksejevs:2013gxa,Aleksejevs:2015dba,Aleksejevs:2015zya,Chen:2026Mainz}.
However, the complete two-loop result is still missing. 
These results are based on \ac{SM} calculations and often exploit the \ac{MoR}~\cite{Beneke:1997zp,Smirnov:2002pj} to obtain an expansion in the small scales $\mu_s$, like $m_e$ or $\sqrt{s}$.

What makes radiative corrections to $A_{LR}(e^- e^- \to e^- e^-)$ defined in~\eqref{ALRdef} particularly striking is their size.
\ac{NLO} effects have been observed to reduce the \ac{LO} result by $\sim 40\%$~\cite{Czarnecki:1995fw}. 
The origin of these large corrections
is well understood.
\begin{itemize}
    \item First, there is an accidental numerical suppression of the \ac{LO} term $\propto 1-4 s^2_W$ that we have already mentioned in Section~\ref{sec:PVES}.
    At \ac{NLO}, some contributions do not carry this suppression factor. In particular,  this is the case for quark loops, due to the difference in their coupling to the $Z$ boson compared to the leptons.
    \item Second, there are large logarithms $\ln\left(\mu_s/\mu_h\right)$ induced by the hierarchy of scales $\mu_h \gg \mu_s$ that spoil the perturbative expansion.
    We have discussed them in Section~\ref{sec:EWeffectsintro}.
\end{itemize}
As a consequence, the resummation of (some of) these logarithms through the \ac{RGE} of \ac{SM} parameters, in particular the $\MS$ renormalised weak mixing angle $\hat{s}_{W}(\mu)$, has received a lot of attention in the literature~\cite{Czarnecki:1998xc,Czarnecki:2000ic,Spiesberger:2024tfs,Erler:2004in,Erler:2017knj,Erler:2024lds}.
In this chapter, we instead employ an \ac{EFT} framework to consistently resum all those large logarithms and, in addition, benefit from further advantages offered by \ac{LEFT}.
All of this is combined with \ac{NNLO} \ac{QED} corrections in a Monte Carlo framework, \mcmule{}.

Our approach to calculate $A_{LR}(e^- e^- \to e^- e^-)$ in \ac{LEFT} is sketched in Section~\ref{sec:framework} where we 
compare and contrast
with the corresponding calculation in the \ac{SM}.
The details of our calculation are given in Section~\ref{sec:calculation}, before we present some results for the MOLLER experiment in Section~\ref{sec:mollerresults}.
Finally, Section~\ref{sec:NNLOEW} highlights upcoming challenges for calculating the full \ac{NNLO} \ac{EW} effects which are 
urgently needed to reach the precision goal of the MOLLER experiment.

\section{Parity-violating electron scattering in LEFT}\label{sec:framework}
\begin{figure}
    \centering
    \begin{tikzpicture}
        \draw[->] (0,0) -- (0,5) node [above] {$\mu$};
        \draw[->] (1,1) -- (1,4) node [midway, sloped, above] {RGE};
        \draw (-0.25, 0.5) -- (0.25,0.5) node [right] {$C_i(\mu_s)$};
        \draw node[align=center] at (3,0.5) {measure in \\ experiment};
        \draw (-0.25, 4.5) -- (0.25,4.5) node [right] {$C_i(\mu_h)$};
         \draw node[align=center] at (3,4.5) {relate to \\ $\hat{s}_W(\mu_h)$ \\ through \ac{SM} \\ matching};
    \end{tikzpicture}
    \caption{Schematic illustration of how low-energy experiments probe the weak mixing angle in a \ac{LEFT} approach.
    }
    \label{fig:measureSWinLEFT}
\end{figure}
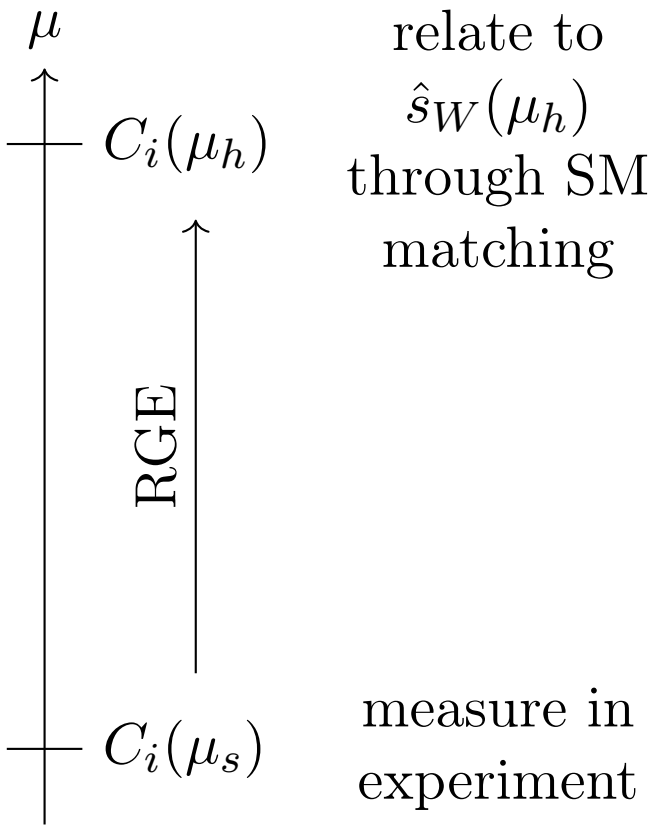

In this section, we describe our framework of using \ac{LEFT} to combine \ac{EW} effects with higher-order \ac{QED}, and contrast it with previous approaches presented in the literature for low-energy \ac{PVES}.
The key difference is that we perform the computation strictly within \ac{LEFT}.
Hence, our results are not formulated in terms of the weak mixing angle $s_W$, since such a quantity is not present in \ac{LEFT}. 
Rather, our results are expressed in terms of Wilson coefficients $C_i$ that appear in the \ac{LEFT} Lagrangian~\eqref{eq:Lagb} and are related to \ac{SM} parameters as sketched in Figure~\ref{fig:measureSWinLEFT}.
This was already mentioned briefly in Section~\ref{sec:PVES}.

For MOLLER, operating at $\sqrt{s}\sim \mu_s$, the Wilson coefficients $C_i$ have to be evaluated at $\mu_s$. 
Their values are connected to the \ac{SM} matching results $C_i(\mu_h)$ through \acp{RGE}.
This is illustrated in Figure~\ref{fig:measureSWinLEFT}.
As described in Section~\ref{sec:EWeffectsintro}, through this procedure, all large logarithms of the form $\ln(\mu_s/\mu_h)$ are resummed. 
This is not to be confused with \ac{QED} logarithms of the form $\ln(m_e/\mu_s)$ that have been mentioned before in Section~\ref{sec:perturbativeQED}.

\begin{figure}
\centering  
    \includegraphics[height=2.4cm]{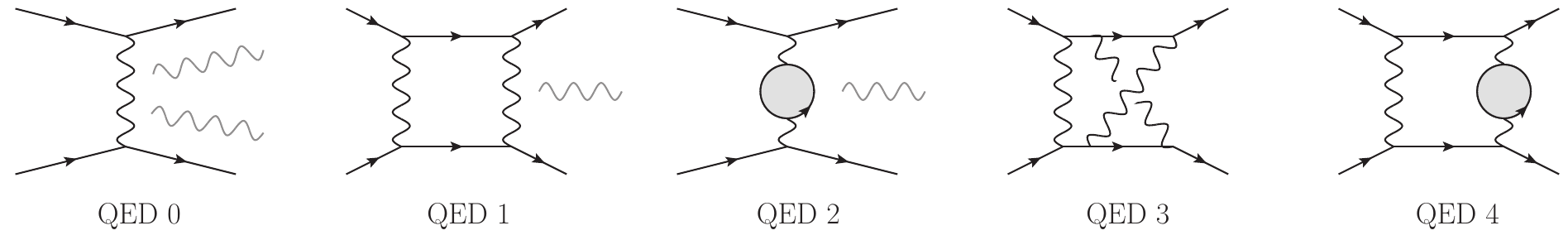} \\[20pt]
    \includegraphics[height=2.4cm]{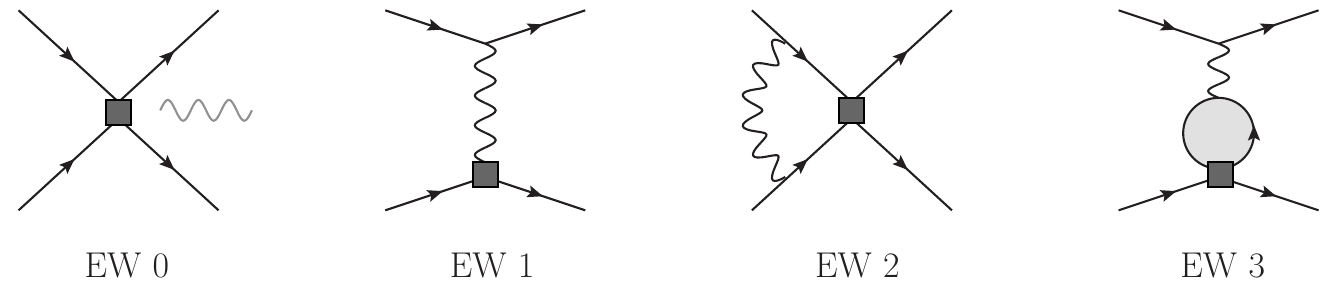}
\\[10pt]
    \caption{Representative diagrams for the M{\o}ller scattering amplitude~\eqref{eq:amplitudedecompEW}. 
    The top line are \ac{LO}, \ac{NLO}, and \ac{NNLO} QED diagrams. 
    The bottom line shows \ac{LO} and \ac{NLO} diagrams with a single insertion of a higher-dimensional operator. 
    The required real amplitudes are indicated by additional (grey) external photons.  }
    \label{fig:diagsEW}
\end{figure}

In order to further illustrate our approach, we briefly discuss the calculation of the leading contribution to $A_{LR}$ and its $\mu$ dependence.  
The leading result for $A_{LR}$ in \ac{LEFT} was already given in~\eqref{eq:ALRmollerstart}, along with the definition $y=-t/s$. 
It reads (with $P=1$)
\begin{align}\label{ALRLO}
A_{LR} &= 
     -\frac{s\, y (1-y)}{(1-y+y^2)^2} 
    \frac{C_{ee,1111}^{V,LL}-C_{ee,1111}^{V,RR}}{2\pi \bar\alpha} + \ldots\,.
\end{align}
While before in~\eqref{eq:ALRmollerstart} the renormalisation scheme of the quantities was left undefined for simplicity, we now require the $\MS$ scheme for the \ac{QED} coupling, $\bar\alpha$.
The use of this scheme for $\alpha$ is tied to our aim of resumming all large logarithms (see also challenge~\hyperlink{EW2}{EW2}).
Through the tree-level matching at $\mu_h=\Mew$ the \ac{LEFT} approach is related to the \ac{SM} as follows
\begin{align}\label{CLRmatching}
C_{ee,1111}^{V,LL}(\mu_h)-C_{ee,1111}^{V,RR}(\mu_h)& = 
-\frac{G_F}{\sqrt{2}} \big(1-4 \hat s_W^2(\mu_h)\big) + \cO(\alpha) \, .
\end{align}
As mentioned before, $ 16 \pi ^2 \mu \frac{\mathrm{d}}{\mathrm{d}\mu} G_F = 0$.
An important point is that the running of $C_{ee,1111}^{V,LL}-C_{ee,1111}^{V,RR}$ in LEFT differs from the running of $\hat s_W$. 
The precise evaluation of $\hat s_W$ and its \ac{RGE} dependence has been studied in great detail in the literature~\cite{Erler:2014fqa, Erler:2022ckm,Erler:2004in}. 
The leading $\mu$ dependence is governed by
\begin{align}\label{RGEsw}
16\pi^2 \mu \frac{\D \hat s_W^2}{\D\mu} 
&= -\frac{2e^2}{3} \Big( n_e \big(1-4 \hat s_W^2\big) 
+ n_u \frac{2N_c}{9} \big(3-8 \hat s_W^2\big) 
+ n_d \frac{N_c}{9} \big(3 - 4 \hat s_W^2\big) \Big)\,.
 \end{align}
These terms also appear through the anomalous dimensions of $C_{ee,1111}^{V,LL}$ and $C_{ee,1111}^{V,RR}$. More precisely, it is the contribution of penguin diagrams with a closed fermion loop, shown as EW~3 in Figure~\ref{fig:diagsEW} that reproduces \eqref{RGEsw}. 
The corresponding logarithms can be absorbed in a process-independent manner, and their numerical impact has been shown to be very large, particularly for hadronic loops. 
However, there are additional leading logarithms that cannot be described through $\hat s_W(\mu_s)$. Indeed, the running of $C_{ee,1111}^{V,LL}$ and $C_{ee,1111}^{V,RR}$ also receives contributions from penguin diagrams with an open fermion line (also represented by EW~3), as well as diagrams with photonic corrections, represented by EW~2 of Figure~\ref{fig:diagsEW}. 
Their equivalent in the \ac{SM} are vertex corrections and box diagrams involving heavy gauge bosons. 

Summarising, the leading $\mu$ dependence for $A_{LR}$ in \ac{LEFT} is governed by $\bar\alpha$ and the anomalous dimensions of the Wilson coefficients taken from~\cite{Jenkins:2017dyc}
\begin{align}
    & 16 \pi ^2 \mu \frac{\mathrm{d}}{\mathrm{d}\mu} \Big( C_{ee,1111}^{V,LL}-C_{ee,1111}^{V,RR}\Big)
    =  
    12 e^2 Q_e^2 ( C_{ee,1111}^{V,LL} - C_{ee,1111}^{V,RR}) 
    \nonumber \\
    &
    + \frac{4}{3} e^2 Q_e \bigg( 
    Q_e \sum_{p=1}^3( 4 C_{ee,11pp}^{V,LL} + C_{ee,11pp}^{V,LR} - C_{ee,pp11}^{V,LR} - 4 C_{ee,11pp}^{V,RR}) 
    \nonumber
    \\
    &
    +
    N_c Q_d \sum_{p=1}^3( C_{ed,11pp}^{V,LL} - C_{de,pp11}^{V,LR} + C_{ed,11pp}^{V,LR} - C_{ed,11pp}^{V,RR}) 
    \nonumber
    \\
    &
    + N_c Q_u \sum_{p=1}^2( C_{eu,11pp}^{V,LL} - C_{ue,pp11}^{V,LR} + C_{eu,11pp}^{V,LR} - C_{eu,11pp}^{V,RR} ) \bigg)\,. \label{RGEleft}
\end{align}

Inserting the tree-level matching expressions for the Wilson coefficients on the r.h.s., 
the terms $Q_e Q_d$ and $Q_e Q_u$ agree with the $n_d$ and $n_u$ terms in~\eqref{RGEsw}. This also holds for the $Q_e^2$ terms due to the muon and tau, i.e. for $p\in\{2,3\}$, which agree with the corresponding $n_e$ terms associated to the muon and tau in~\eqref{RGEsw}. However, the $Q_e^2$ terms from electrons ($p=1$) differ. While these terms are proportional to the factor $1-4 s_W^2$ and, hence, are numerically suppressed, they contribute at \ac{LL} accuracy.  

Let us analyse how this difference in the RGE is translated into $A_{LR}$. 
The resummation of large logarithms from the RGE of $\hat s_W$ leads to the following result for $A_{LR}$
\begin{eqnarray}
 A_{LR}^{\text{run}\,\hat{s}_W} =
 \frac{G_F}{\sqrt{2}}  \frac{ s y (1-y) }{(1 - y + y^2) ^2 } \frac{1}{2\pi \bar\alpha}
  \bigg[ (1-4\hat s_W^2) + \frac{20N_c}{27}\frac{\bar\alpha}{\pi}L
  + \mathcal{O}(\alpha^2 L^2)\bigg]\,,
\end{eqnarray}
where $L= \ln(\mu_s/\mu_h)$ and we only show explicitly the single logarithm term. 
We observe that the $n_e$ terms cancel out between the running of $\hat{s}_W$ and the electromagnetic coupling, such that terms coming from closed lepton loops do not contribute. 
This makes the $\alpha\,L$ term proportional to $N_c$ only. In the EFT we obtain
\begin{align}
 A_{LR} &=
 \frac{G_F}{\sqrt{2}}  \frac{ s y (1-y) }{(1 - y + y^2) ^2 } \frac{1}{2\pi \bar\alpha}
  \bigg[ (1-4\hat s_W^2) + \bigg(\frac{20N_c}{27} + \frac{11}{3}Q_e^2 (1 - 4\hat s_W^2)\bigg)\frac{\bar\alpha}{\pi}L + \mathcal{O}(\alpha^2 L^2)\bigg]\,,
\end{align}
where the difference compared to the previous result is proportional to $(1-4\hat s_W^2)\, Q^2_e$.
This again originates from penguin diagrams with an open fermion line, EW~3, and from diagrams with photonic corrections, EW~2. 
With $N_c=3$, these contributions increase the coefficient of the $\alpha \, L$ term by about $13\%$.
The terms arising from closed lepton loops do not enter, and the terms coming from closed quark loops coincide with the ones obtained from the running of $\hat s_W$.

It has long been noted that the use of a running $\hat s_W(\mu_s)$ does not reproduce all leading logarithms~\cite{Erler:2004in} of M{\o}ller scattering and that there are additional process-dependent logarithms. 
As already emphasised in Section~\ref{sec:EWeffectsintro}, with \ac{LEFT} we have a framework that allows for the resummation of all large logarithms of the form $\ln(\mu_s/\mu_h)$.
This is combined with further advantages that were partially already highlighted in Section~\ref{sec:LEFTintro:scales}, and will be later in Section~\ref{sec:choiceofWC}.
The price we have to pay is the restricted range of applicability, since we need $\sqrt{s} \ll \Mew$. 
However, it is still perfectly possible to use it for electron-positron colliders up to $\sqrt{s}\simeq 10\,\GeV$ and therefore also covers a potential measurement of $A_{LR}(e^+ e^- \to e^+ e^-)$ at Belle~II~\cite{USBelleIIGroup:2022qro,Miller:2024ivn}.

\section{Setup of the calculation}\label{sec:calculation}
This section presents the technical details of the computation of \ac{EW} effects in \ac{LEFT}. 
We first introduce a power-counting scheme that combines \ac{QED} and \ac{EW} effects for $A_{LR}$ in Section~\ref{sec:perturbative}.
We then discuss aspects of using \ac{LEFT} for phenomenological predictions in Section~\ref{sec:choiceofWC}, and finally turn to non-perturbative \ac{EW} effects in Section~\ref{sec:hadronicGZeffects}.

\subsection{Power counting} \label{sec:perturbative}
\newcommand{\EWcount}{\lambda}
When describing \ac{EW} effects combined with \ac{QED}, the introduction of an additional power counting parameter next to $\alpha$ is required.
Hence, we introduce $\EWcount$ together with the naive counting scheme
\begin{align}
    \EWcount \sim \frac{\mu^2_s}{\mu^2_h}\sim \alpha\,.
    \label{eq:naivecounting}
\end{align}
From an \ac{EFT} point of view, $\EWcount$ represents a dimension~6 (or dimension~5 squared) effect.
For $\sqrt{s}\simeq 10\,\GeV$ and standard parity-conserving observables, the scaling~\eqref{eq:naivecounting} numerically turns out to be $\EWcount~\sim\alpha^2$ for the differential cross section~\cite{Kollatzsch:2022bqa}.
Similar effects have been observed for MUonE's $\sqrt{s}\simeq 0.42\,\GeV$~\cite{Alacevich:2018vez}.
Nevertheless, for this work, we take~\eqref{eq:naivecounting} as a starting point specifically for $A_{LR}$.
If \ac{EW} effects are calculated at N$^k$LO, \eqref{eq:naivecounting} suggests that \ac{QED} corrections should be included at N$^{k+1}$LO.

Within our calculation in \ac{LEFT}, we restrict ourselves to $\mathcal{O}(\EWcount^1)$, such that the expanded amplitude introduced in Section~\ref{sec:perturbativeQED} gets the following additional terms
\begin{align}
     \cA_n = \overbrace{\underbrace{\cA_n(\eqref{eq:amplitudedecomp})}_{
     \substack{\text{contribute}\\ \text{to N$^k$LO QED}}}
     + \,\EWcount \left( \Amp{n}{0,1} + \alpha \, \Amp{n}{1,1} + \alpha^2 \, \Amp{n}{2,1} + \mathcal{O}(\alpha^3)\right)}^{
     \substack{
     \mathcal{O}(\EWcount^1)\,\text{interference terms contribute to N$^k$LO \ac{EW}}
     }
     }+ \,\mathcal{O}(\EWcount^2)\,.
     \label{eq:amplitudedecompEW}
\end{align}
In the second part of~\eqref{eq:amplitudedecompEW} we have used $\Amp{n}{\ell,m}$ to denote the $\ell$-loop amplitude of order $\EWcount^m$.
Representative diagrams are shown in Figure~\ref{fig:diagsEW}.
Diagrams with insertions of $\mathcal{O}_i$ are illustrated in the bottom panel of Figure~\ref{fig:diagsEW}.
In the \ac{SM}, the dipole operator appearing in EW~1 is loop induced and includes an additional factor of $\sqrt{\alpha}$ from the photon coupling.
This is combined with 
its additional suppression mentioned before in Section~\ref{sec:LEFTintro:scales}.
Given its chirality-flipping property, the Wilson coefficient of the dipole operator has to be proportional to a fermion mass and leads to $\EWcount^{1/2} \sim m_\ell/\Mew$ for charged leptons.
We obtain for the counting of the dipole operator
\begin{alignat}{2}
    C_{e\gamma,11} \sim 
    &\underbrace{\EWcount^{1/2}}_{\substack{
\text{operator} \\ \text{counting}
    }}\,
    \overbrace{\alpha^{1/2}}^{
    \substack{
    \text{photon} \\
    \text{coupling}
    }
    }\,
    \underbrace{\alpha}_{
    \substack{\text{loop} \\
    \text{supp.}}}\,
    \overbrace{\EWcount^{1/2}}^{
    \substack{
    \text{add.} \\
    \text{supp.}
    }
    }\,   &\left(1+\mathcal{O}(\alpha)\right)\,, \\
    C^{V,LL}_{ee,1111} \sim &\underbrace{\EWcount}_{
    \substack{\text{operator}\\
    \text{counting}}
    }\,\overbrace{\alpha}^{
    \substack{\text{tree-level}\\
    \text{matching}}
    }\,&\left(1+\mathcal{O}(\alpha)\right)\,, \notag
\end{alignat}
which can be compared to the counting of the other operators relevant for $ee\to ee$.
Hence, we treat the dipole operator effectively as a dimension~6 operator that contributes to $\cA_n^{(1,1)}$ via EW~1.
QED~2, QED~4 and EW~3 show the fermionic contribution that, in the case of hadrons, requires non-perturbative input.

Based on~\eqref{eq:amplitudedecompEW} and the accordingly defined matrix elements (see also~\eqref{eq:matrix-elements}), we define the perturbative expansion of the differential cross sections
\begin{align} \label{dsigmaPT}
    \D\sigma_{L/R}&=
     \sum_{i=0}^{\infty}\alpha^{i}\,\D\sigma^{(i)}
     + \sum_{j=0}^\infty \lambda\,\alpha^{j}\,\D\sigma_{L/R}^{(j,1)}
     + \cO(\lambda^2)\,,
\end{align}
where we have used that $\D\sigma^{(i)}_L = \D\sigma^{(i)}_R$ in \ac{QED} due to parity conservation.
As a result, the \ac{QED} effects will vanish in the numerator of $A_{LR}$ (see its definition in~\eqref{ALRdef}) but contribute to its denominator.
Given the naive counting in~\eqref{eq:naivecounting}, in a first step, we include terms with $i\le 2$ and $j\le 1$ in \eqref{dsigmaPT}. 
The extension to $j=2$ is discussed in Section~\ref{sec:NNLOEW}.
Due to our \ac{EFT} power counting,
we consistently drop terms $\cO(\lambda^2)$ despite the naive scaling~\eqref{eq:naivecounting}.

Once the cross sections~\eqref{dsigmaPT} are known, they can be directly inserted into the definition of $A_{LR}$~\eqref{ALRdef} to evaluate what we call the `unexpanded' or `full' result for $A_{LR}$. The corresponding \ac{LO} and \ac{NLO} results read
\begin{subequations}\label{ALRfull}
\begin{align} \label{ALRfullLO}
 A_{LR}^{\text{LO full}} &= \frac{\lambda\,\D\sigma_{L-R}^{(0,1)}}{2(\D\sigma^{(0)} + \alpha\, \D\sigma^{(1)}) + \lambda\, \D\sigma_{L+R}^{(0,1)}} \, ,
 \\
\label{ALRfullNLO}
 A_{LR}^{\text{NLO full}} &= 
 \frac{\EWcount\,\D\sigma_{L-R}^{(0,1)} + \alpha \EWcount\,\D\sigma_{L-R}^{(1,1)}}{2 (\D\sigma^{(0)} + \alpha\,\D\sigma^{(1)}+  \alpha^2\,\D\sigma^{(2)})  + \EWcount\,\D\sigma_{L+R}^{(0,1)} + \alpha\lambda\, \D\sigma_{L+R}^{(1,1)}} \, ,
\end{align}
\end{subequations}
where we have defined $\D\sigma_{L\pm R}^{(j,1)}= \D\sigma_L^{(j,1)}\pm\D\sigma_R^{(j,1)}$.
Hence, the \ac{LO} result for $A_{LR}$~\eqref{ALRfullLO} contains \ac{QED} effects up to \ac{NLO} together with \ac{LO} \ac{EW}.
The \ac{NLO} result~\eqref{ALRfullNLO} combines \ac{NNLO} \ac{QED} with \ac{NLO} \ac{EW}.

Alternatively, \eqref{ALRdef} can be expanded in $\alpha$ and $\lambda$. 
We define the `expanded' version of $A_{LR}$ as 
\begin{subequations}\label{ALRexp}
\begin{align} \label{ALRexpLO}
 A_{LR}^{\text{LO exp}} &= 
 \EWcount \frac{\D\sigma_{L-R}^{(0,1)}}{2\,\D\sigma^{(0)}}\,, 
   \\ \label{ALRexpNLO} 
A_{LR}^{\text{NLO exp}} &= 
 \EWcount \frac{\D\sigma_{L-R}^{(0,1)}}{2\,\D\sigma^{(0)}} 
 + \alpha \EWcount\, \frac{\D\sigma^{(0)}\,\D\sigma_{L-R}^{(1,1)} - 
   \D\sigma^{(1)} \,\D\sigma_{L-R}^{(0,1)}}{2\,\big(\D\sigma^{(0)}\big)^2} \, .
\end{align}
\end{subequations}

The expanded version~\eqref{ALRexpNLO} has an incidental feature.
As a consequence of the factorisation of \ac{IR} divergences~\eqref{eq:YFSfactor}, the quantity $A_{LR}^{\text{NLO exp}}$ is \ac{IR} finite even without including the real correction diagrams shown in Figure~\ref{fig:diagsEW}.
Roughly speaking, if only virtual diagrams were included in $\D\sigma^{(1)}$ and $\D\sigma^{(1,1)}$, the \ac{IR} divergences in $A_{LR}^{\text{NLO exp}}$ would behave as follows
\begin{align}
    \label{eq:IRcancelALR}
    \eqref{ALRexpNLO} \longrightarrow \EWcount \frac{\D\sigma_{L-R}^{(0,1)}}{2\,\D\sigma^{(0)}} + \EWcount\, \frac{
    \D\sigma^{(0)}\,\left(\alpha\,\D\sigma_{L-R}^{(1,1)}
    \textcolor{blue}{\,-\,\ieik \,\D\sigma_{L-R}^{(0,1)}}\right) - 
   \left(\alpha\,\D\sigma^{(1)}\textcolor{blue}{\,-\,\ieik \,\D\sigma^{(0)}}\right) \,\D\sigma_{L-R}^{(0,1)}}{2\,\big(\D\sigma^{(0)}\big)^2} \, ,
\end{align}
and, hence, cancel in the end.
This is due to the fact that the \ac{IR} divergences can be absorbed by a universal constant, the integrated eikonal $\ieik$ introduced before in Section~\ref{sec:perturbativeQED}.
Given the all-order statement~\eqref{eq:YFSfactor}, this will also happen for the corresponding $A_{LR}^{\text{NNLO exp}}$ and so on.
As clearly visible from its structure in~\eqref{ALRfullNLO}, the same does not happen for the full version, $A_{LR}^{\text{NLO full}}$.

The matrix elements entering $\D\sigma_{L,R}^{(0,1)}$ and $\D\sigma_{L,R}^{(1,1)}$ are available at
\begin{quote}
    \url{https://gitlab.com/mule-tools/left-tools}
\end{quote}
for both the $\MS$ and on-shell renormalisation scheme of $\alpha$ (see also the discussion in the next section). 
These results are calculated in the \ac{CDR} scheme.
For a review about and illustrative examples of regularisation schemes we refer to~\cite{Gnendiger:2017pys,Ulrich:2020frs}.

As a check, we have verified that the EFT result for~\eqref{ALRexpNLO} agrees with an explicit computation within the \ac{SM} after expanding the latter in $\mu_s/\Mew$. 
In addition, we have checked our results against~\cite{Czarnecki:1995fw}, where a different renormalisation and input scheme was used.

\subsection{Phenomenological aspects within LEFT}
\label{sec:choiceofWC}
Usually, the literature available on \ac{LEFT} focuses on more formal \ac{EFT} aspects such as \acp{RGE} and renormalisation.
In what follows, we instead emphasise several aspects that must be taken into account when using \ac{LEFT} for phenomenological predictions.
In particular, this section provides an opportunity to reflect on the different choices that have to be made. 
Together with the following section, Section~\ref{sec:hadronicGZeffects}, it illustrates and explains the decisions underlying the final results presented later in Section~\ref{sec:mollerresults}.

\subsubsection{Arranging terms in LEFT}
A calculation in \ac{LEFT}, using the Wilson coefficients given in the Lagrangian~\eqref{eq:Lagb}, can be arranged in different ways.
While there is a clearly preferred one (\hyperlink{AR2}{AR2}), we also discuss a second arrangement (\hyperlink{AR1}{AR1}) that is closer to a calculation in the \ac{SM}.
\begin{itemize}
    \item[\hypertarget{AR1}{AR1}] Reproducing the \ac{SM}: 
    The Wilson coefficients of \ac{LEFT} are matched onto their \ac{SM} value order-by-order in $\alpha$ at $\mu_h$.
    Hence, they can be written as a perturbative expansion
    \begin{align}
        \label{eq:WCpertexpansion}
        C_i(\mu_h) = C^{(0)}_i (\mu_h) + \alpha \, C^{(1)}_i (\mu_h) + \alpha^2 \, C^{(2)}_i (\mu_h) + \mathcal{O}(\alpha^3)\,.
    \end{align}
    When calculating an amplitude involving the diagrams shown in Figure~\ref{fig:diagsEW} in this arrangement, the Wilson coefficients are inserted according to their counting in $\alpha$.
    Hence, the tree-level EW~0 diagram contains $\alpha \, C^{(1)}_i$, whereas the one-loop diagram EW~2 only depends on $C^{(0)}_i$.
    As a result, this calculation in \ac{LEFT} reproduces a calculation in the \ac{SM}, where for example the \acp{RGE} for the \ac{SM} parameters can be used.
    \item[\hypertarget{AR2}{AR2}] Externally given Wilson coefficients:
    We can treat \eqref{eq:Lagb} as a fundamental Lagrangian with externally given Wilson coefficients $C_i(\mu_s)$.
    In practice, these Wilson coefficients have been obtained through matching and running as described in Section~\ref{sec:EWeffectsintro}.
    The \ac{SM} input value $C_i(\mu_h)$ follows the perturbative expansion~\eqref{eq:WCpertexpansion}. 
    However, after applying \acp{RGE}, the simple dependence on $\alpha$ has disappeared. 
    Instead, we use the resulting $C_i(\mu_s)$ for all \ac{EW} diagrams in Figure~\ref{fig:diagsEW}.
    As a result, we also include terms at \ac{NLO} that are of the order $\mathcal{O}(\alpha^2\,L^0)$ that would only appear at \ac{NNLO} in~\hyperlink{AR1}{AR1}.
\end{itemize}
The most prominent benefit of~\hyperlink{AR2}{AR2} compared to~\hyperlink{AR1}{AR1} is the resummation of large logarithms through the \acp{RGE} of \ac{LEFT}.
Further, with~\hyperlink{AR2}{AR2} \ac{LEFT} offers the possibility to systematically include higher-order (in $\alpha$) effects by rearranging the perturbative expansion.
Hence, when presenting results for MOLLER later in Section~\ref{sec:mollerresults}, we always use~\hyperlink{AR2}{AR2}.

\subsubsection{Renormalisation scheme at \texorpdfstring{$\mu_h$}{mu_h}}
In what follows, we illustrate the sensitivity of \ac{EW} effects to the choice of the renormalisation scheme by explicitly comparing the on-shell and $\MS$ (at $\mu_h$) schemes for $s_W^2$ in low-energy \ac{PVES} at MOLLER.
Specifically, we use the following \ac{PDG} values~\cite{ParticleDataGroup:2024cfk} as input for $s^2_W$ in the two schemes
\begin{align}
    \label{eq:valuesSW}
    s^2_W = 0.22342\,, \quad \text{and} \quad 
    \hat{s}^2_W(\mu = M_Z) = 0.23140\,.
\end{align}
All other parameters are renormalised in the on-shell scheme, with their numerical values taken from the \ac{PDG}.
Since, as discussed in Section~\ref{sec:PVES}, MOLLER's \ac{PVES} is extremely sensitive to the value of $s_W^2$, we specifically focus on the impact of its renormalisation scheme.
Furthermore, we exceptionally use~\hyperlink{AR1}{AR1} as we do not include resummation effects through the \ac{LEFT} \acp{RGE}.

\begin{figure}[t]
\centering  
    \includegraphics[width=0.75\textwidth]{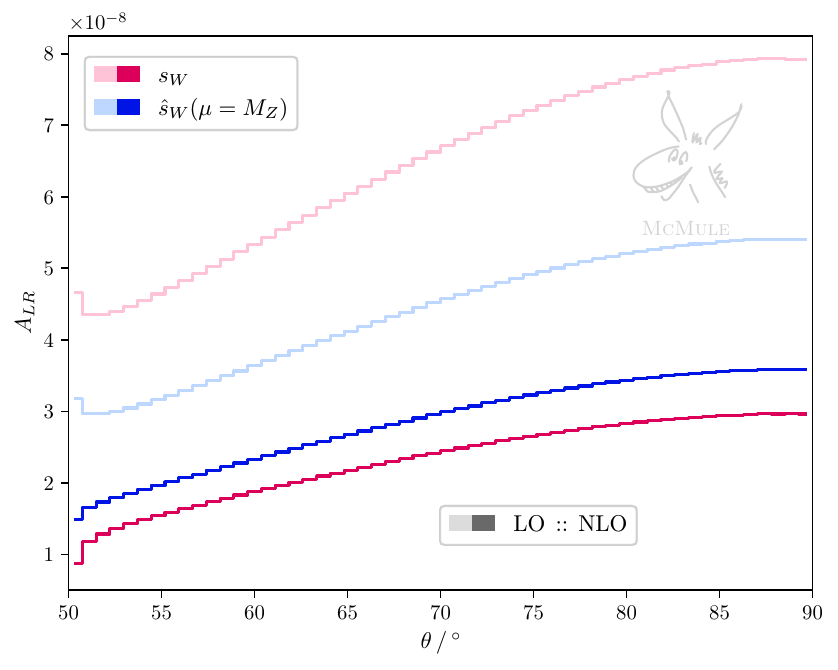}
    \caption{
    $A_{LR}$ as defined in~\eqref{ALRfull} for the MOLLER experiment in the kinematical scenario defined in~\eqref{eq:cuts} and shown in Figure~\ref{fig:mollercm} but with different renormalisation schemes for $s^2_W$  ($\MS$ and on-shell) and using~\protect\hyperlink{AR1}{AR1}.}
    \label{fig:schemes}
\end{figure}

The result is shown in Figure~\ref{fig:schemes}.
As clearly visible, the \ac{NLO} corrections in the on-shell scheme amount to more than $-60\%$ and only roughly half of it in the $\MS$ scheme.
This huge difference is not surprising given that the \ac{LO} $A_{LR}(e^- e^-\to e^- e^-)$ (see~\eqref{eq:ALRmollerstart}) scales like $1-4 s^2_W$.
Hence, even moderate shifts in $s^2_W$, such as the different values in~\eqref{eq:valuesSW}, are strongly amplified. 

Interestingly, when comparing to Figure~\ref{fig:mollercm} (we refer to Section~\ref{sec:mollerresults} for more details on this figure) we also learn something about the importance of large logarithms stemming from $\alpha$.
The \ac{NLO} effects on $A_{LR}$ in
\begin{itemize}
    \item[a)] Figure~\ref{fig:schemes} with \hyperlink{AR1}{AR1} and $\hat{s}_W(\mu=M_Z)$ and $\alpha$ are about $-35\%$\,.
    \item[b)] Figure~\ref{fig:mollercm} with
\hyperlink{AR2}{AR2} and $\hat{s}_W(\mu=M_Z)$ and $\bar\alpha(\mu=M_Z)$ are about $-48\%$\,.
\end{itemize}
While this is not a direct comparison it tells us that even partial resummation associated to $\alpha$, i.e. 
$\alpha = \bar\alpha(\mu = 0) $ but no further \ac{RGE} effects in a) 
compared to no resummation at all in b),
has a huge impact on the result.

In general, as discussed before and shown in Section~\ref{sec:framework}, the $\MS$ scheme (for $s_W$, but also $\alpha$ and the masses of the leptons) combined with resummation is the preferred choice for the parameters entering a given low-energy \ac{PVES} observable.
Hence, we use their $\MS$ values at $\mu_h = \Mew$ as a numerical input in the $C_i(\mu_h)$.
The precise values can be found in Appendix~\ref{sec:appendixinput}.

We emphasise that a change of the renormalisation (or input parameter, see also challenge~\hyperlink{EW2}{EW2}) scheme amounts only to a change in the numerical values of the Wilson coefficients. 
For $A_{LR}$ computed within \ac{LEFT}, such scheme studies are therefore straightforward and do not require a re-calculation or re-expansion of the matrix elements.

\subsubsection{Renormalisation scheme at \texorpdfstring{$\mu_s$}{mu_s}}
We have just discussed the renormalisation scheme of the \ac{SM} parameters that enter $C_i(\mu_h)$ and, hence, define the $C_i(\mu_s)$.
These Wilson coefficients enter the \ac{LEFT} Lagrangian~\eqref{eq:Lagb} and will be used for computations.
Also the Wilson coefficients themselves need a renormalisation scheme and the canonical choice is $\MS$, apart from finite remnants of
evanescent operators (see challenge~\hyperlink{EFT1}{EFT1}).
What is, in principle, still undefined is the renormalisation scheme of the parameters in the dimension~4 part of~\eqref{eq:Lagb}.
We identify two perspectives:
\begin{itemize}
    \item[a)] In principle, we can treat~\eqref{eq:Lagb} as a fundamental Lagrangian with externally given Wilson coefficients $C_i(\mu_s)$.
    The Wilson coefficients then have no connection to the parameters of $\cL_\text{QED}$ (and $\cL_\text{QCD}$, but, as discussed, \ac{QCD} is not perturbative at $\mu_s$) and we are free to
    use whatever renormalisation scheme we want for $\cL_\text{QED}$. 
    Typically, for low-energy processes the
    on-shell scheme for $\alpha$ and the masses $m_\ell$ is the natural choice.
    \item[b)] Since the $C_i(\mu_h) \longrightarrow C_i(\mu_s)$ are determined with \ac{QED} $\subset$ \ac{SM} parameters renormalised in $\MS$, the natural choice for the parameters in  $\cL_\text{QED} \subset \cL_{\rm LEFT}$ is also $\MS$.
    This ensures that the calculation in \ac{LEFT} correctly reproduces the \ac{SM}, up to higher-order terms as discussed in~\hyperlink{AR2}{AR2}.
\end{itemize}
When presenting \mcmule{} results later in Section~\ref{sec:mollerresults}, we follow perspective a) and use the on-shell scheme for all parameters in $\cL_\text{QED}$.
For standard \ac{QED} processes, this is the best motivated choice as the renormalised parameters are low-energy observables.
Hence, higher-order \ac{QED} corrections have been calculated and implemented in \mcmule{} in that scheme.
Switching from an on-shell $\alpha$ to $\bar\alpha$ is in principle easily possible.
Since this change would happen at $\mu_s$, it also does not introduce large logarithms in the corresponding \acl{CT} that is $\propto \Pi_{\gamma\gamma}(0)$. However, as emphasised later in Section~\ref{sec:hadronicGZeffects}, it introduces additional dependencies on non-perturbative input.

\subsubsection{Including BSM effects}
As emphasised in Section~\ref{sec:LEFTintro:scales}, \ac{LEFT} offers the option to systematically investigate new-physics effects induced by heavy degrees of freedom.
In fact, the calculation can be done with arbitrary Wilson coefficients, rather than those obtained through matching to the \ac{SM}. 
This approach also reveals that at \ac{NLO} for $A_{LR}$, the contribution of non-\ac{SM} operators vanishes in the limit $m_e\to 0$. 
This will make it challenging to obtain strong limits on the Wilson coefficients of such operators.
The repository referred to in the previous section (Section~\ref{sec:perturbative}) provides the general expression for the matrix elements in \ac{LEFT}, not just restricted to operators with a non-vanishing \ac{SM} contribution.

Typical examples of \ac{BSM} models mentioned in connection with MOLLER are a dark $Z$~\cite{Davoudiasl:2012ag} or doubly charged scalar~\cite{Dev:2018sel}, which both contribute to vector operators. 
On the other hand, leptoquarks are an example of \ac{BSM} physics, leading to scalar operators~\cite{Bischer:2021jqn}. 
At the high scale, these are lepton-quark operators that mix into pure lepton operators.

Hence, a calculation of $A_{LR}$ in \ac{LEFT} allows to predict both \ac{SM} and potential \ac{BSM} effects within the same tool.
Again, the only change is the numerical values of the Wilson coefficients.
A first demonstration of this in \mcmule{} has been performed in~\cite{Rauscher:summer} using a dark $Z$.

\subsection{Non-perturbative effects}
\label{sec:hadronicGZeffects}
As already discussed in Section~\ref{sec:beyondperturbation}, calculations at low energies require the inclusion of non-perturbative objects, for example the \ac{HVP}.
The \ac{HVP} is typically expressed in terms of current-current correlators $\Pi$ that are connected to the self-energy as follows
\begin{align}
    \label{eq:defineSigma}
    \Sigma(q^2) = q^2 \, \Pi(q^2) + \Sigma(0) \,.
\end{align}
Relevant for this work are the
charge-charge $\Pi_{\gamma\gamma}$ and the charge-isospin $\Pi_{\gamma 3}$ contributions, where
$\Pi_{\gamma 3}$ is related to the third component of the isospin current of the $Z$ coupling which leads to
\begin{align}
\label{eq:gammaZpi}
    \Pi_{\gamma Z}(q^2) = \frac{1}{c_W s_W} \left(\Pi_{\gamma 3}(q^2) - s_W^2 \Pi_{\gamma \gamma}(q^2) \right)\,.
\end{align}
The isospin-isospin correlators $\Pi_{3 3}$ are part of $\Pi_{Z Z}$. 
At dimension 6, these terms will not contribute, except in the renormalisation constant for $M_Z$ in the on-shell scheme, see~\cite{Kollatzsch:2022bqa}.
In~\eqref{eq:gammaZpi}, $s_W$ is renormalised in the on-shell scheme. 
Since we are only considering EW effects at \ac{NLO}, we will later use $\hat{s}_W$ as the numerical value in~\eqref{eq:gammaZpi} and the subsequent equations.
When going towards \ac{NNLO} for the \ac{EW} effects, as discussed in Section~\ref{sec:NNLOEW}, such scheme changes have to be taken into account (see challenge~\hyperlink{HAD2}{HAD2}).

The combination $\Pi_{\gamma\gamma}(q^2)-\Pi_{\gamma\gamma}(0)$ appears in standard \ac{QED} calculations (with on-shell renormalisation of $\alpha$).
It is therefore well established and can be obtained from different codes~\cite{Jegerlehner:2001ca, Jegerlehner:2006ju, Jegerlehner:2011mw, Jegerlehner:hvp19,Ignatov:2008bfz,Ignatov:hvp,Keshavarzi:2018mgv,Keshavarzi:2019abf,Keshavarzi:2024wow,Hernandez:2023ipz}.
On the other hand, the evaluation of the hadronic $\gamma$-$Z$ mixing is a recurring topic in the literature~\cite{Tomalak:2025tls,Du:2019evk,Erler:2022ckm,Erler:2017knj,Marciano:1982mm,Marciano:1993jd,Czarnecki:1995fw,Hoferichter:2025yih}.
In the rest of this section we discuss some aspects of it.

\subsubsection{Renormalisation}
\label{sec:EWHADrenormalisation}
In what follows, we discuss the renormalisation of the \ac{VP} contributions in \ac{NLO} \ac{EW} corrections to lepton scattering processes in the \ac{SM}.
In order to avoid discussing the Higgs sector, we assume the masses of those leptons to be zero $m_\ell = 0$.
In this case, we only have photon and $Z$ boson exchanges.
Further, as mentioned above, all parameters and fields are renormalised in the on-shell scheme.

The source of $n_f$ contributions are (bare) self-energy insertions and counterterms (see also Figure~\ref{fig:diagsEW}).
While the generic form of one-loop renormalisation constants can be found in~\cite{Denner:1991kt}, restricting to $n_f$ contributions simplifies several of them due to their Abelian structure.
In particular, the field renormalisation induced by the $\gamma$-$Z$ mixing vanishes and the renormalisation of the electric charge reduces to the pure \ac{QED} case, where it cancels against the renormalisation of the photon field, as it follows from the Ward-Takahashi identity.

A consequence of this is the vanishing of $n_f$ contributions stemming from the photon vertex renormalisation.
It turns out that the renormalisation of the (bare) self-energy can be expressed in terms of renormalised self-energies (the $Z$ boson is drawn with a dashed line)
\begin{subequations}
\label{eq:allrenorm1loop}
\begin{align}
    \label{eq:GGrenorm1loop}
    &\begin{tikzpicture}[scale=.7,baseline={(1,0)}]
    \draw[line width=.3mm] (3,0)  -- (3.5,1);
    \draw[line width=.3mm] (3,0)  -- (3.5,-1);
    \draw[line width=.3mm] (-1,0)  -- (-1.5,1);
    \draw[line width=.3mm] (-1,0)  -- (-1.5,-1);
    \draw[line width=.3mm]  [tightphoton] (-1,0) -- (1,0);
    \draw[line width=.3mm]  [tightphoton] (2,0) -- (3,0);
    \draw[line width=.3mm]  [fill=stuff] (1,0) circle (1) node[]{$\sigbgen{\gamma \gamma}$};
    \end{tikzpicture} 
    +
    \begin{tikzpicture}[scale=.7,baseline={(1,0)}]
    \draw[line width=.3mm] (3,0)  -- (3.5,1);
    \draw[line width=.3mm] (3,0)  -- (3.5,-1);
    \draw[line width=.3mm] (-1,0)  -- (-1.5,1);
    \draw[line width=.3mm] (-1,0)  -- (-1.5,-1);
    \draw[line width=.3mm]  [tightphoton] (-1,0) -- (3,0);
        \draw[line width=.3mm] (0.5,0.5)  -- (1.5,-0.5);
    \draw[line width=.3mm] (0.5,-0.5)  -- (1.5,0.5);
    \end{tikzpicture} \nonumber \\ 
    &\propto \frac{1}{s} \left(\Pi_{\gamma\gamma}(s)-\Pi_{\gamma\gamma}(0)\right) = \frac{1}{s^2} \sigrgen{\gamma\gamma}(s)\,, \\
    &\begin{tikzpicture}[scale=.7,baseline={(1,0)}]
    \draw[line width=.3mm] (3,0)  -- (3.5,1);
    \draw[line width=.3mm] (3,0)  -- (3.5,-1);
    \draw[line width=.3mm] (-1,0)  -- (-1.5,1);
    \draw[line width=.3mm] (-1,0)  -- (-1.5,-1);
    \draw[line width=.3mm]  [dashed] (-1,0) -- (1,0);
    \draw[line width=.3mm]  [tightphoton] (2,0) -- (3,0);
    \draw[line width=.3mm]  [fill=stuff] (1,0) circle (1) node[]{$\sigbgen{\gamma Z}$};
        \end{tikzpicture} +     
    \begin{tikzpicture}[scale=.7,baseline={(1,0)}]
    \draw[line width=.3mm] (3,0)  -- (3.5,1);
    \draw[line width=.3mm] (3,0)  -- (3.5,-1);
    \draw[line width=.3mm] (-1,0)  -- (-1.5,1);
    \draw[line width=.3mm] (-1,0)  -- (-1.5,-1);
    \draw[line width=.3mm] (0.5,0.5)  -- (1.5,-0.5);
    \draw[line width=.3mm] (0.5,-0.5)  -- (1.5,0.5);
    \draw[line width=.3mm]  [dashed] (-1,0) -- (1,0);
    \draw[line width=.3mm]  [tightphoton] (1,0) -- (3,0);
        \end{tikzpicture} \nonumber
        \\
        \label{eq:GZrenorm1loop}
        &\propto \frac{1}{s-M^2_Z} \left(\Pi_{\gamma Z}(s)-\Pi_{\gamma Z}(M^2_Z)\right) = \frac{1}{s(s-M^2_Z)} \sigrgen{\gamma Z}(s)\,,\\
    &\begin{tikzpicture}[scale=.7,baseline={(1,0)}]
    \draw[line width=.3mm] (3,0)  -- (3.5,1);
    \draw[line width=.3mm] (3,0)  -- (3.5,-1);
    \draw[line width=.3mm] (-1,0)  -- (-1.5,1);
    \draw[line width=.3mm] (-1,0)  -- (-1.5,-1);
    \draw[line width=.3mm]  [dashed] (-1,0) -- (3,0);
    \draw[line width=.3mm] (0.5,0.5)  -- (1.5,-0.5);
    \draw[line width=.3mm] (0.5,-0.5)  -- (1.5,0.5);
    \draw[line width=.3mm]  [fill=stuff] (1,0) circle (1) node[]{$\sigbgen{Z Z}$};
        \end{tikzpicture}
        + 
    \begin{tikzpicture}[scale=.7,baseline={(1,0)}]
    \draw[line width=.3mm] (3,0)  -- (3.5,1);
    \draw[line width=.3mm] (3,0)  -- (3.5,-1);
    \draw[line width=.3mm] (-1,0)  -- (-1.5,1);
    \draw[line width=.3mm] (-1,0)  -- (-1.5,-1);
    \draw[line width=.3mm]  [dashed] (-1,0) -- (3,0);
    \draw[line width=.3mm] (0.5,0.5)  -- (1.5,-0.5);
    \draw[line width=.3mm] (0.5,-0.5)  -- (1.5,0.5);
        \end{tikzpicture} \nonumber \\
        &\propto \frac{s}{(s-M^2_Z)^2} \left(\Pi_{Z Z}(s)-\Pi_{Z Z}(M^2_Z)\right) = \frac{1}{(s-M^2_Z)^2} \sigrgen{Z Z}(s)\,.
\end{align}
\end{subequations}
While this is well known in \ac{QED}, i.e.~\eqref{eq:GGrenorm1loop}, it is less clear for the other two cases since there might be additional contributions from the $Z$ boson vertex renormalisation.
However, it turns out that those counterterms add up to a \ac{UV}-finite contribution.
We find
\begin{subequations}
\label{eq:surprise-relations}
\begin{align}
    \label{eq:PiGG0rel}
    &\frac{\mathrm{d}}{\mathrm{d}q^2} \Sigma^{(1)}_{ZZ}(q^2)
    \vert_{q^2 = M^2_Z}\vert_{\rm{UV\,div}} + \frac{2 \, c_W^2}{s_W} \Pi^{(1)}_{\gamma Z}(M^2_Z)\vert_{\rm{UV\,div}} \\
    & + \frac{1}{s_W^2 M_W^2 M_Z^2} \left(M_Z^2 \Sigma^{(1)}_{WW}(M_W^2)  - M_W ^2 \Sigma^{(1)}_{ZZ}(M_Z^2) \right) \vert_{\rm{UV\,div}}
    = \Pi^{(1)}_{\gamma\gamma}(0)\vert_{\rm{UV\,div}}\,, \notag \\ 
    &\frac{s_W}{c_W} \Pi^{(1)}_{\gamma Z}(M_Z^2)\vert_{\rm{UV\,div}} = - \frac{1}{M_W^2 M_Z^2} \left(M_Z^2 \Sigma^{(1)}_{WW}(M_W^2)  - M_W ^2 \Sigma^{(1)}_{ZZ}(M_Z^2) \right) \vert_{\rm{UV\,div}}  \,.
\end{align}
\end{subequations}
These relations require the evaluation of the \ac{UV} pole including the $\ln(\mu^2)$ term of $\Pi^{(1)}_{\gamma\gamma}(0)$ in perturbation theory.
For the other contributions perturbation theory is well justified as they are evaluated at $q^2 = M_Z^2$ or $q^2 = M_W^2$.

\subsubsection{Approaches for evaluating the \texorpdfstring{$\gamma$-$Z$}{y-Z} mixing}
\label{sec:approachesEWGZ}

As discussed before in Section~\ref{sec:beyondperturbation} and mentioned in challenge~\hyperlink{EW1}{EW1}, the evaluation of~\eqref{eq:GZrenorm1loop} requires input from lattice \ac{QCD} and $e^+ e^- \to \text{hadrons}$ data.
In total, we need for the hadronic \ac{EW} pieces at dimension 6
\begin{itemize}
    \item[i)] the \ac{UV}-finite and $\mu$-independent combination $\Pi_{\gamma Z,{\rm had}}(q^2)-\Pi_{\gamma Z,{\rm had}}(M^2_Z)$ for~\eqref{eq:GZrenorm1loop}.
    \item[ii)] a description for the finite and $\mu$-independent remainder of $\Pi_{\gamma\gamma,{\rm had}}(0)$, as required for~\eqref{eq:surprise-relations}.
    This quantity also enters the higher-order effects $\Delta r$ connecting $G_F$ with $\alpha, M_Z$ and $M_W$ in~\eqref{eq:GFsw}.
    Moreover, it is required when converting between the $\MS$ $\bar\alpha$ and its on-shell version $\alpha$.
\end{itemize}
There exist different approaches in the literature to model one or both of them.
\begin{itemize}
    \item Both expressions can be modelled by using artificial quark masses such as those calculated in~\cite{Erler:2017knj}. 
    Different sets of fitted masses were used in several calculations at low energies, for example~\cite{Du:2019evk,Arbuzov:2022mij,Alacevich:2018vez}.
    \item Since the $\Pi_{\gamma Z,{\rm had}}(M_Z^2)$ in~\eqref{eq:GZrenorm1loop} can be calculated perturbatively,
    the problem is reduced to evaluating $\Pi_{\gamma Z,{\rm had}}(q^2)$.
    This quantity has been approximated by $\Pi_{\gamma Z,{\rm had}}(0)$.
    \begin{itemize}
        \item There exists a prescription~\cite{Czarnecki:1995fw,Marciano:1982mm,Marciano:1993jd,Kumar:2013yoa} that states
    \begin{align}
        \label{eq:688relation}
        \frac{2 \pi}{\alpha} s_W c_W \Pi_{\gamma Z,{\rm had}}(q^2=0, \mu = M_Z) &= \sum_{f=u,d,s,c,b} (I^3_f Q_f - 2\, Q^2_f s^2_W) \ln\left(\frac{m^2_f}{M^2_Z}\right) \\
        &\to -6.88\pm 0.06\,,\nonumber
    \end{align}
    where $I^3_f$ denotes the third component of the isospin, i.e. $I^3_u = 1/2$ and $I^3_d = -1/2$ for the $u$- and $d$-type quarks.
    The value in the second line of~\eqref{eq:688relation} can be obtained by inserting certain values for masses and a \ac{QCD} correction factor into the one-loop perturbative expression in~\eqref{eq:688relation} that are determined to be consistent with $e^+ e^- \to \text{hadrons}$ data~\cite{Marciano:1993jd,Erler:2004in}.
    This expression further corresponds to the $\ln(M^2_Z/m^2_f)$ terms in the following $\mu$-independent expression
    \begin{align}
        \eqref{eq:688relation} = - \frac{2\pi}{\alpha} s_W c_W \left( \Pi_{\gamma Z,{\rm had}}(q^2 = - M^2_Z) - \Pi_{\gamma Z,{\rm had}}(q^2 = 0)\right) \Bigg\vert_{LL} + \mathcal{O}\left(\frac{\mu_s}{\Mew}\right)\,,
    \end{align}
    and is used in the prediction of the corresponding $\gamma$-$Z$ mixing diagram for the $(g-2)$ prediction~\cite{Czarnecki:2002nt} (and recently updated in~\cite{Hoferichter:2025yih}).
    \item Alternatively, for example~\cite{Tomalak:2019ibg,Tomalak:2020zfh} employ a simple rescaling for $\Pi_{\gamma 3}$ based on certain flavour assumptions~\cite{Jegerlehner:1985gq}, 
    \begin{align}
        \Pi_{\gamma 3}(0) \propto \Pi_{\gamma\gamma}(0) 
    \end{align}
    together with lattice QCD input for $\Pi_{\gamma\gamma}(0)$~\cite{Erler:1998sy,Erler:2017knj,Erler:2004in}.
    \end{itemize}
\end{itemize}
The validity of these approaches, however, must be assessed in the context of the kinematic regime in which they are applied.
This makes them impractical for applications beyond \ac{NLO} when dispersion relations become necessary and $\Pi(q^2)$ needs to be evaluated for all $q^2$ (see Chapter~\ref{chap:hadrons}).
Moreover, they potentially depend on or are limited to fixed parameters (such as~\eqref{eq:688relation}) and hence do not offer the desired flexibility for phenomenological studies (see challenge~\hyperlink{EW2}{EW2}).
Until a more-flexible tool to evaluate $\Pi_{\gamma Z, {\rm had}}(q^2)-\Pi_{\gamma Z,{\rm had}}(M^2_Z)$ becomes available (see challenge~\hyperlink{HAD2}{HAD2}), we rely on the Fortran library {\tt alphaQED}~\cite{Jegerlehner:2001ca, Jegerlehner:2006ju, Jegerlehner:2011mw, Jegerlehner:hvp19} in its most recent version, {\tt alphaQEDc23}, to model all hadronic contributions, including their resonances in the time-like region.
{\tt alphaQED} provides the quantities
\begin{subequations}
\label{eq:deltaalphas}
\begin{align}
    \Delta\alpha_{\rm had}(q^2) &= - \left(\Re \Pi_{\gamma\gamma,{\rm had}}(q^2)-\Pi_{\gamma\gamma,{\rm had}}(0)\right)\,, \\
    \Delta\alpha_{2, {\rm had}}(q^2) &= - \left(\Re \Pi_{\gamma 3,{\rm had}}(q^2)-\Pi_{\gamma 3,{\rm had}}(0)\right)\,,
\end{align}
\end{subequations}
by extracting them from $e^+ e^-\to\text{hadrons}$ data.
The main idea for $\Delta\alpha_{2}$ is to perform a flavour separation of the 
data and then recombine the individual re-weighted contributions using the \ac{VMD} model.
While {\tt alphaQED} is the only code available for the evaluation of $\Delta\alpha_{2, {\rm had}}(q^2)$, its results have been verified against lattice QCD~\cite{Burger:2015lqa}.
From~\eqref{eq:gammaZpi} and~\eqref{eq:deltaalphas} it follows that the non-perturbative contributions to the difference $\Pi_{\gamma Z, {\rm had}}(q^2)-\Pi_{\gamma Z, {\rm had}}(0)$ can be expressed through quantities given by {\tt alphaQED}
\begin{align}
    \left(\Re \Pi_{\gamma Z,{\rm had}}(q^2)-\Pi_{\gamma Z,{\rm had}}(0)\right) &=  -\frac{1}{c_W s_W}\left(\Delta\alpha_{2,{\rm had}}(q^2)-\Delta\alpha_{\rm had}(q^2)s_W^2\right)\,.
    \label{eq:relgZtoalphaQED}
\end{align}

Within \mcmule{}, in order to allow for flexibility in the renormalisation scheme, the required quantities are implemented as follows.
For the (one-loop) self-energy we can write
\begin{align}
    \Pi^{(1)}_{{\rm had}}(q^2,\mu) =& 
    \left(\Pi_{{\rm had}}(q^2)-\Pi_{{\rm had}}(0)\right) - 
    \left(\Pi_{{\rm had}}(M_Z^2)-\Pi_{{\rm had}}(0)\right) \nonumber
    \\ &+ \Pi^{(1)}_{{\rm had}}(M_Z^2,\mu)
    \label{eq:relatedgZtoMZ}\,.
\end{align}
The second line of~\eqref{eq:relatedgZtoMZ}, the self-energy evaluated at a heavy scale, here chosen to be $M_Z$, has two advantages: it can be evaluated perturbatively with vanishing quark masses, and it preserves the $\mu$ dependence of the l.h.s. of~\eqref{eq:relatedgZtoMZ}.
At one loop, we obtain in perturbation theory
\begin{subequations}
\begin{align}
    \Pi^{(1),\MS}_{\gamma Z,{\rm had}}(M_Z^2,\mu) &= - \frac{\alpha}{\pi} \frac{44 s_W^2 - 21}{324 c_W s_W} \left(5+3\ln\left(-\frac{\mu^2}{M_Z^2}\right)\right)N_c\,, \\
    \Pi^{(1),\MS}_{\gamma \gamma,{\rm had}}(M_Z^2,\mu) &= - \frac{\alpha}{\pi} \frac{11}{81} \left(5+3\ln\left(-\frac{\mu^2}{M_Z^2}\right)\right) N_c\,.
\end{align}
\end{subequations}
Hence, in~\eqref{eq:relatedgZtoMZ} we have related the non-perturbative ($\MS$ subtracted) $\Pi^{(1)}_{{\rm had}}(q^2,\mu)$ at a low scale to two non-perturbative quantities provided by {\tt alphaQED} (first line of~\eqref{eq:relatedgZtoMZ}) and to the perturbative ($\MS$ subtracted) $\Pi^{(1)}_{{\rm had}}(M_Z^2,\mu)$, preserving their $\mu$ dependencies.

\begin{figure}[t]
\centering  
    \includegraphics[width=0.75\textwidth]{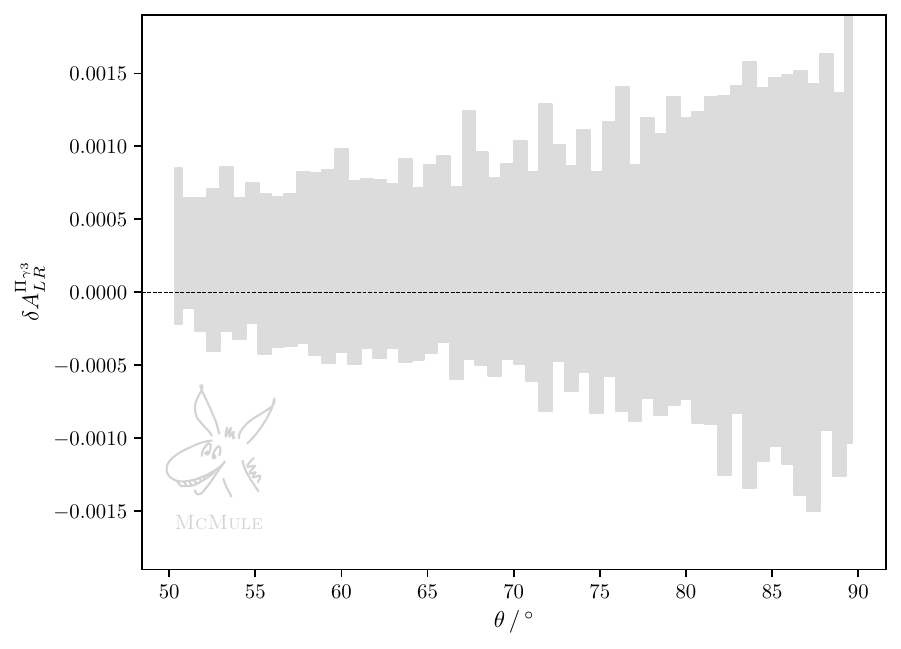}
    \caption{
    This plot shows the impact, as defined in~\eqref{eq:HVPimpact}, of evaluating $\Pi_{\gamma Z}(q^2)-\Pi_{\gamma Z}(0)$ using the prescription of~\cite{Hoferichter:2025yih,Hoferichter:privateHVPcode} compared to {\tt alphaQED} for $A_{LR}$ in the kinematical scenario defined in~\eqref{eq:cuts} and shown later in Figure~\ref{fig:mollercm}.
    The uncertainty band shows the Monte Carlo error.
    }
    \label{fig:mollerhvptest}
\end{figure}

In Figure~\ref{fig:mollerhvptest}, we show the impact on $A_{LR}$ for the MOLLER experiment (see Section~\ref{sec:mollerresults}) of using a model for $\Pi_{\gamma 3}$ different from {\tt alphaQED}.
To that end, we define the quantity
\begin{align}
    \label{eq:HVPimpact}
    \delta A_{LR}^{\Pi_{\gamma 3}}
    = 
    \frac{
    A_{LR}(\Pi_{\gamma 3}\,{\rm via\,{\tt alphaQED}}) 
    - A_{LR}(\Pi_{\gamma 3}\,{\rm via\,\cite{Hoferichter:2025yih}})
    }{
    A_{LR}(\Pi_{\gamma 3}\,{\rm via\,\cite{Hoferichter:2025yih}})
    }\, .
\end{align}
This model~\cite{Hoferichter:2025yih,Hoferichter:privateHVPcode}, valid only in the space-like region, relies on {\tt alphaQED} only for $\Delta \alpha$ and uses lattice input to describe $\Pi_{\gamma 3}$.
As visible from the plot, the differences are completely negligible.
The error bars in Figure~\ref{fig:mollerhvptest} show only the Monte Carlo uncertainty. 
At present, \mcmule{} does not yet support uncertainty propagation for input parameters.

\subsubsection{Connection to LEFT}
A conceptual challenge in our approach is how these hadronic objects are linked to the Wilson coefficients of \ac{LEFT}. 
In the non-perturbative regime, the quark fields in \ac{LEFT}~\eqref{eq:Lagb} are not the adequate degrees of freedom to describe hadronic effects in the dimension 6 part of the electron-photon three-point function,

\begin{equation}
    i\Gamma_{\text{had}}^{eeA}(p,k,q)=\hspace{-3pt}
    \begin{tikzpicture}[scale=0.8,baseline=-\the\dimexpr\fontdimen22\textfont2\relax]
	\draw[photon1] (0.2,0) -- (1.8,0);
	\draw[fermion1] (0,1) -- (0.2,0);
	\draw[fermion2] (0.2,0) -- (0,-1);
	\fill[gray!30] (0.6,0) circle[radius=0.4];
	\draw[
	postaction={decorate},
	decoration={markings, mark=at position 0.75 with {\draw[-{Latex[length=3pt]}] (-1pt,0) -- (1pt,0);}}
	] (0.6,0) circle[radius=0.4];
	\filldraw[black!80,draw=black!80] (-0.12+0.2,-0.12) rectangle (0.12+0.2,0.12);
    \draw[-{Latex[length=1mm, width=0.9mm]}] (-0.16,-0.8) -- (-0.05,-0.3) node[midway, left] {\scriptsize$p$};
	\draw[-{Latex[length=1mm, width=0.9mm]}] (-0.16,0.8) -- (-0.05,0.3) node[midway, left] {\scriptsize$k$};
	\draw[-{Latex[length=1mm, width=0.9mm]}] (1.6,0.27) -- (1.1,0.27) node[midway, above] {\scriptsize$q$};
\end{tikzpicture}\;\;.
\end{equation}
As a consequence, the effects due to $\gamma$-$Z$ mixing in the \ac{SM} cannot be expressed in terms of the Wilson coefficients of \ac{LEFT}. 
Instead, they have to be related to data as described above. 
We use the following Lorentz decomposition at one loop
\begin{equation}\label{eq:leptonZvertexdecomp}
    \Gamma_{\text{had}}^{eeA}(p,k,q)=\biggl(g_{\mu\nu}-\frac{q_{\mu}q_{\nu}}{q^2}\biggr)\gamma^{\nu}P_L\,\Gamma^{V,L}(q^2)+q_{\mu}P_L\,\Gamma^{S,L}(q^2)+\sigma_{\mu \nu } q^\nu P_L\,\Gamma^{T,L}(q^2)+\{L\leftrightarrow R\}\,.
\end{equation} 
The ($\overline{\text{MS}}$ subtracted) finite parts of the functions $\Gamma^i(q^2)$ are matched by equating~\eqref{eq:leptonZvertexdecomp} to the one-loop expression for the hadronic contributions to the lepton-photon vertex in the SM, written in terms of $\Pi_{\gamma Z,\text{had}}^{\overline{\text{MS}}}(q^2)$. In fact, among the functions entering lepton-lepton scattering in \ac{LEFT}, only $\Gamma^{V,L/R}$ receive a non-zero contribution in the \ac{SM}. We obtain
\begin{subequations}
\label{eq:HVPGammas}
\begin{align}
    \Gamma_{\overline{\text{MS}}}^{V,L,(1)}(q^2)&=\frac{\sqrt{4\pi\alpha}\,(1+2 s_W^2\,Q_e)}{2 c_W s_W M_Z^2}\,q^2\,\Pi_{\gamma Z,\text{had}}^{\overline{\text{MS}}}(q^2)\,,\\
    \Gamma_{\overline{\text{MS}}}^{V,R,(1)}(q^2)&=\frac{\sqrt{4\pi\alpha}\,s_W\,Q_e}{c_W\,M_Z^2}\,q^2\,\Pi_{\gamma Z,\text{had}}^{\overline{\text{MS}}}(q^2)\,.
\end{align}
\end{subequations}

The explicit results for all $\Gamma^i$ and details on our use of {\tt alphaQED} can be found in the public repository that is linked in Section~\ref{sec:perturbative}.
In particular, we provide a documented tool that
allows the use of {\tt alphaQED} in Mathematica based on~\cite{Fael:Mathlinkprivate}
at
\begin{quote}
    \url{https://gitlab.com/mule-tools/alphaqed/-/tree/mathlink}
\end{quote}

The functions in~\eqref{eq:leptonZvertexdecomp} depend, in particular, on $\alpha$, $s_W$ and $M_Z$.
Within our perturbative expansion in \ac{LEFT} we are free to choose the scale $\mu$ at which they are evaluated.
When using those functions in Section~\ref{sec:mollerresults} in \mcmule{}, we evaluate $s_W$ and $M_Z$ at $\mu=\Mew$ given in Appendix~\ref{sec:appendixinput} and take the on-shell value for $\alpha$.
This is not optimal, as these terms then do not benefit from the \ac{RGE} improvement applied elsewhere. 
How to best combine \ac{LEFT} \acp{RGE} with \ac{SM} input for the hadronic contributions remains to be understood.

To study those effects in the framework of artificial quark masses,
to allow for any potential \ac{BSM} application and to enable its use in the perturbative regime,
\mcmule{} also allows to switch to a version where~\eqref{eq:leptonZvertexdecomp} is expressed in terms of Wilson coefficients involving leptons and light quarks.

Since the only $\mu$ dependence in~\eqref{eq:HVPGammas} stems from the potentially $\mu$-dependent \ac{SM} parameters, our decision to evaluate them at a fixed $\mu$ independent of $\mu_s$ renders the plot in Figure~\ref{fig:mollerhvptest} $\mu$ independent.

\section{Results for MOLLER} \label{sec:mollerresults}
In what follows, we present results tailored to the MOLLER experiment.
The \ac{LO} and \ac{NLO} \ac{EW} corrections $\D\sigma_{L/R}^{(0,1)}$ and $\D\sigma_{L/R}^{(1,1)}$ are evaluated with \ac{LL} \ac{RGE}-improved Wilson coefficients $C_i(\mu_s)$ and combined with the already available \ac{NNLO} \ac{QED} calculation~\cite{Banerjee:2021qvi}.
We base our \ac{RGE} running on {\tt DsixTools}~\cite{Fuentes-Martin:2020zaz,Celis:2017hod} (see also Appendix~\ref{sec:appendixinput}).

We present results in the centre-of-mass and in the laboratory frame of MOLLER.
All raw data, analysis pipelines, and plots can be found at~\cite{McMule:data}
\begin{quote}
    \url{https://mule-tools.gitlab.io/user-library/moller-scattering/moller}
\end{quote}

In order to mimic the MOLLER detector we follow their technical design report~\cite{MOLLERTDR} and use 
\begin{subequations} \label{eq:cuts}
\begin{align}
    &\mbox{Longitudinal polarisation } P=90\%  \label{cutsPol} \\
    &E_{\rm beam} = 11\,{\rm GeV} \quad (\sqrt{s}=106.031 \,{\rm MeV}) \label{cutsEnergy} \\ 
    &50^\circ \le \theta_{3,4} \le 130^\circ \quad
    \mbox{for electron scattering angles in the centre-of-mass frame} \label{cutsThetaCoM} \\
    &5\,{\rm mrad}\le \tilde{\theta}_{3,4} \le 20\,{\rm mrad} \quad
    \mbox{for electron scattering angles in the laboratory frame} \label{cutsThetaLab}
\end{align}
\end{subequations}
The angular cut in the centre-of-mass frame~\eqref{cutsThetaCoM} is inferred from the cut imposed in the laboratory frame~\eqref{cutsThetaLab}.
The longitudinal polarisation is realised in \mcmule{} through a polarisation vector as given in~\eqref{eq:polarisationvector}.
It is understood that both electrons must satisfy the angular cuts in order for the event to be selected. 
For the results in the laboratory frame, we apply both angular cuts,~\eqref{cutsThetaLab} and~\eqref{cutsThetaCoM}.
Furthermore, we are completely inclusive with respect to additional photon radiation. 

As an example for an observable in the centre-of-mass frame, we define
\begin{align} \label{eq:CoMtheta}
    \theta &= \frac{1}{2} \left(\pi - \vert \theta_3 - \theta_4 \vert\right) \quad \text{with} \quad \theta \leq 90^\circ \, .
\end{align}

This observable takes into account that the two scattered electrons are indistinguishable. For $2\to 2$ kinematics, $\theta$ corresponds to the scattering angles $\theta_{3,4}$.

\begin{figure}
    \centering
    \subfloat[
        $A_{LR}$ for the MOLLER experiment using the angular cuts in~\eqref{cutsThetaCoM}.
        ]{\includegraphics[width=0.75\textwidth]{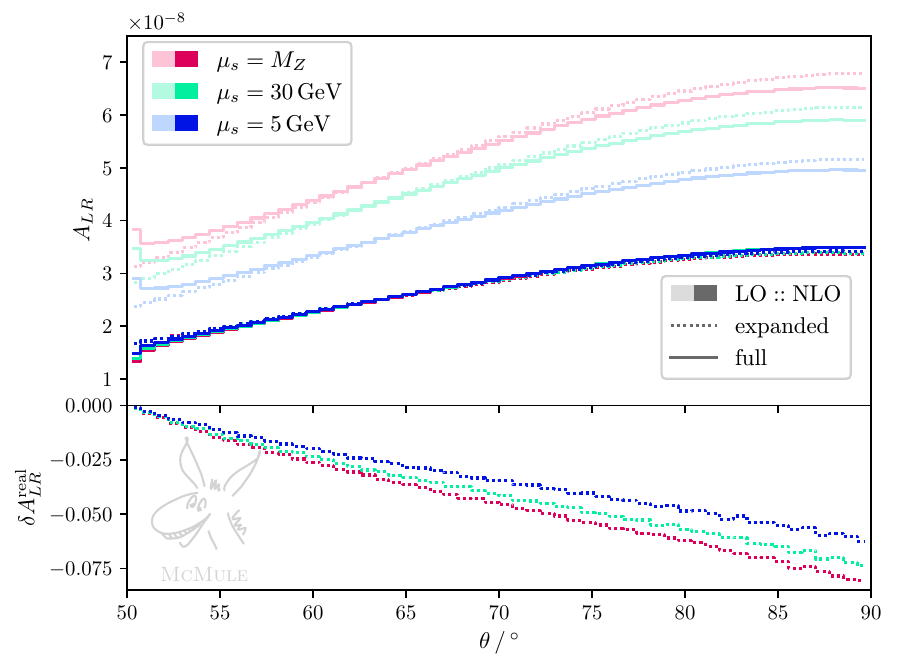}\label{fig:mollercm}}\\
    \subfloat[
    $A_{LR}$ for the MOLLER experiment but with modified angular cuts \mbox{$10^\circ \le \theta_{3,4} \le 170^\circ$}.
    ]{\includegraphics[width=0.75\textwidth]{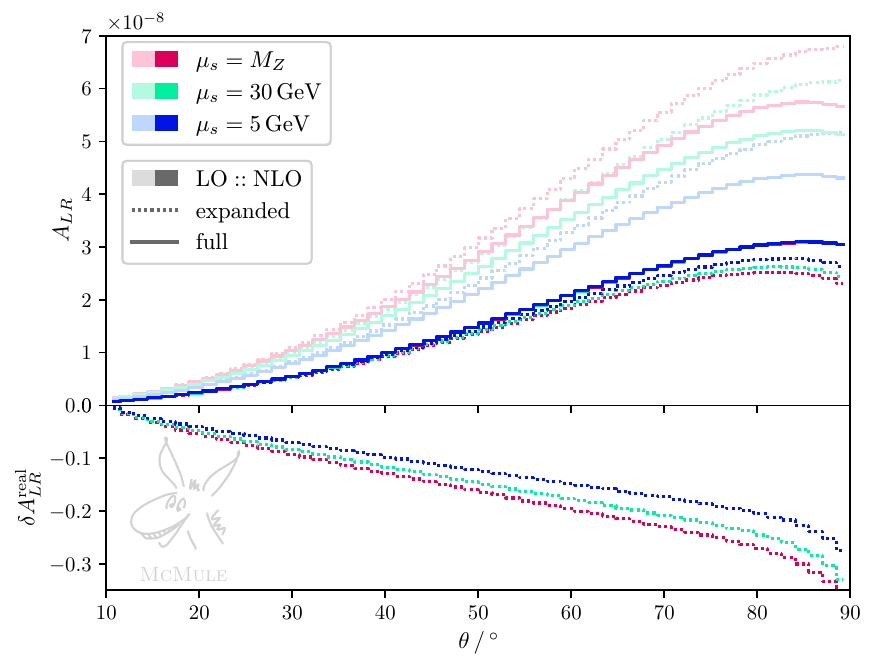}\label{fig:mollercmLA}}
    \caption{
$A_{LR}$ for the MOLLER experiment in Figure~\ref{fig:mollercm} and with modified angular cuts in Figure~\ref{fig:mollercmLA}, as a function of $\theta$ defined in~\eqref{eq:CoMtheta} in the centre-of-mass frame at \ac{LO} and \ac{NLO} in \ac{LL} \ac{RGE}-improved perturbation theory, for three choices of $\mu_s$. Solid and dotted lines correspond to \eqref{ALRfull} and \eqref{ALRexp} respectively. The bottom panels show the impact of real corrections for the expanded version of $A_{LR}$.
    }
    \label{fig:mollercmall}
\end{figure}

The results are shown in Figure~\ref{fig:mollercm} for three choices of $\mu_s$. 
The solid lines correspond to the full $A_{LR}$ \eqref{ALRfull} at \ac{LO} (light colours) and \ac{NLO} (dark colours) in \ac{LL} \ac{RGE}-improved perturbation theory. 
The dotted lines show the corresponding expanded results \eqref{ALRexp}. 
There are noticeable differences between the two at \ac{LO}, whereas at \ac{NLO} the full and expanded results are much closer, as expected. 
In principle, the most suitable choice for $\mu_s$ would be $\mu_s\simeq 100\,{\rm MeV}$. However, the implementation of the non-perturbative contributions as described in Section~\ref{sec:hadronicGZeffects} includes all quarks (other than the top).
This restricts our choice to $\mu_s \ge m_b$, see challenge~\hyperlink{HAD2}{HAD2}. 
The corrections are reduced for smaller scales of $\mu_s$. Furthermore, the dependence on $\mu_s$ is drastically reduced from LO to NLO, with only minor changes at NLO from $\mu_s=30\,\GeV$ to $\mu_s=5\,\GeV$. This gives some confidence that the choice $\mu_s=5\,\GeV$ leads to numerical results that are not unreasonable, even if smaller values of $\mu_s$ are preferred.
However, as shown in~\cite{Kollatzsch:2025pnp}, \ac{NLL} effects have a sizeable impact on $A_{LR}$ and cannot be neglected when aiming for the anticipated precision of the MOLLER experiment.

\begin{figure}
    \centering
    \subfloat[
        $A_{LR}$ as a function of $\tilde\theta_s$.
        ]{\includegraphics[width=0.75\textwidth]{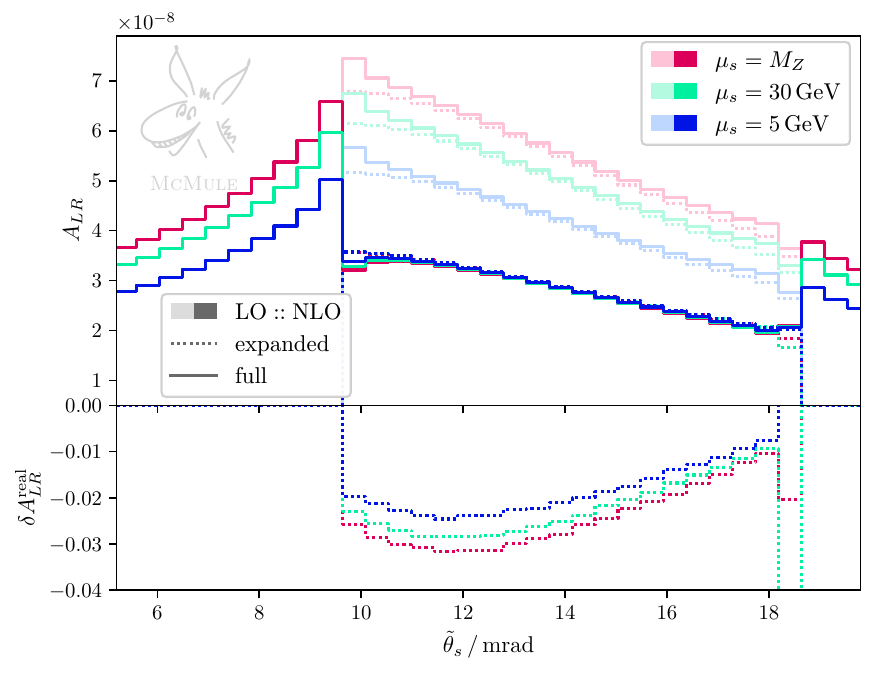}\label{fig:mollerlabsoft}}\\
    \subfloat[
    $A_{LR}$ as a function of $\tilde\theta_h$.
    ]{\includegraphics[width=0.75\textwidth]{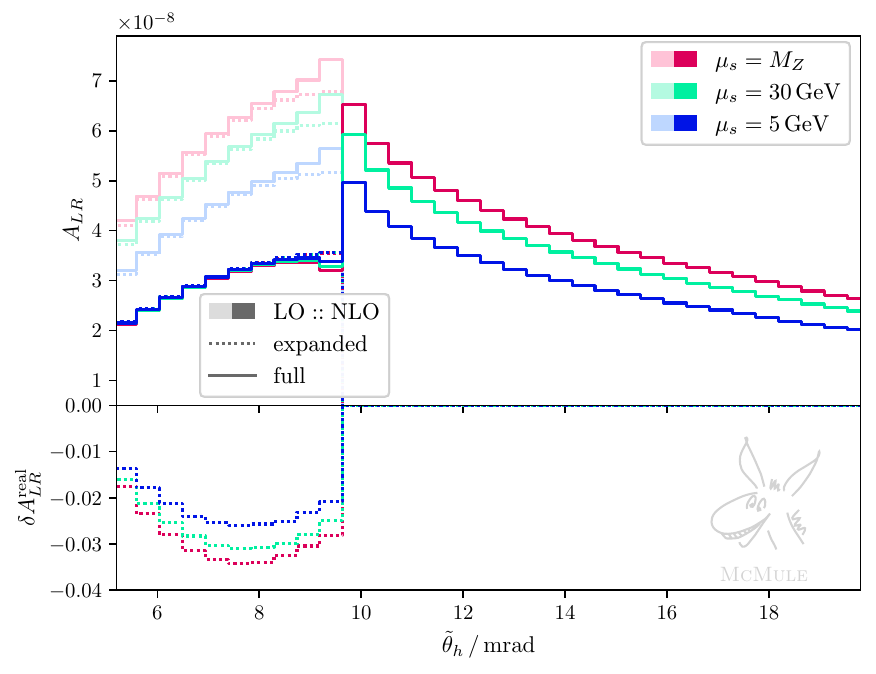}\label{fig:mollerlabhard}}
    \caption{
       $A_{LR}$ for the MOLLER experiment in the laboratory frame at LO and \ac{NLO} in LL RGE-improved perturbation theory, for three choices of $\mu_s$. Solid and dotted lines correspond to \eqref{ALRfull} and \eqref{ALRexp} respectively.
    The hard cuts around $\tilde{\theta}_c=9.64\,\rm{mrad}$ and $\tilde{\theta}_c=18.58\,\rm{mrad}$ are a consequence of $2\to2$ kinematics and \eqref{cutsThetaCoM}.
    The bottom panels show the impact of real corrections for the expanded version in the kinematically allowed region defined by $\tilde\theta_c$.
    }
    \label{fig:mollerlab}
\end{figure}

In the lower panel of Figure~\ref{fig:mollercm} we show the impact of the real corrections through the ratio
\begin{align} \label{eq:deltaReal}
    \delta A_{LR}^\text{real}&= 
    \frac{A_{LR}^\text{NLO exp} - A_{LR}^{\text{vNLO exp}}}{A_{LR}^\text{vNLO exp}}\, ,
\end{align}
where $A_{LR}^{\text{vNLO exp}}$ contains only the virtual diagrams contributing to $A_{LR}^{\text{NLO exp}}$.
Such an object can, at least from a technical point of view, be defined because the \ac{IR} singularities cancel incidentally in $A_{LR}^{\text{NLO exp}}$, as discussed around~\eqref{eq:IRcancelALR}.
We emphasise the impact of real corrections since some of the above mentioned literature on $A_{LR}(e^- e^- \to e^- e^-)$ focuses on the virtual corrections only.

With the standard cuts on the scattering angles \eqref{cutsThetaCoM} the size of the real corrections ranges between 0 and $-7.5$\%. However, we emphasise that the impact of the real corrections strongly depends on the precise definition of the observable. To illustrate this, in Figure~\ref{fig:mollercmLA} we show the same results, however with modified angular cuts $10^\circ \le \theta_{3,4} \le 170^\circ$ rather than \eqref{cutsThetaCoM}. As can be seen from the lower panel, real corrections now amount to up to $-30$\%. Related to this, also the difference between the full and the expanded version of $A_{LR}$ changes between the two scenarios with different angular cuts. The improved convergence of the perturbative series for small values of $\mu_s$ remains unchanged.
For these results, the \ac{NNLO} \ac{QED} corrections are at the permille level and, thus, have no significant impact. 

We now turn to some examples in the laboratory frame, where we define $\tilde{E}_h$ and $\tilde{\theta}_h$ as the energy and scattering angle of the more energetic (hard) electron, and similarly $\tilde{E}_s$ and $\tilde{\theta}_s$ for the less energetic (soft) electron. To avoid ambiguities, we reject events with a very small energy difference, i.e. we request $\tilde{E}_h-\tilde{E}_s \ge 10\,{\rm MeV}$. 

The angular cuts \eqref{cutsThetaLab} are more or less equivalent (slightly more restrictive) to the corresponding cuts in the centre-of-mass frame \eqref{cutsThetaCoM}.
They translate to $54.84^\circ \leq\theta_{3,4} \leq 128.54^\circ$.
With tree-level kinematics,  there is a lower (upper) limit for the soft (hard) electron at 
\begin{align}\label{def:thc}
\cos\tilde{\theta}_c &=
\sqrt{\frac{E_\text{beam}^2-m_e^2}{(E_\text{beam}+m_e)^2-4m_e^2}} \implies \tilde{\theta}_c \simeq 9.64\,{\rm mrad}\, .
\end{align}
In addition, due to  the request that both electrons satisfy~\eqref{cutsThetaCoM} and \eqref{cutsThetaLab}, the allowed range of the scattering angles in the laboratory frame is $5\,{\rm mrad}\leq\tilde{\theta}_{3,4} \leq 18.58\,{\rm mrad}$ for tree-level kinematics.
This is visible in Figures~\ref{fig:mollerlabsoft} and \ref{fig:mollerlabhard}, where we show $A_{LR}$ as a function of $\tilde{\theta}_s$ and $\tilde{\theta}_h$ respectively. In the region that is allowed by ${2}\to{2}$ kinematics, the picture is similar to Figure~\ref{fig:mollercm}, however with larger differences between the full and expanded results for $A_{LR}$. The real corrections are of the order of $-3$\%. However, in the region not accessible by ${2}\to{2}$ kinematics ($\tilde\theta_s < \tilde\theta_c$, $\tilde\theta_s > 18.58\,{\rm mrad}$, and $\tilde\theta_h > \tilde\theta_c$) the real corrections are absolutely crucial. In fact, the expanded version $A_{LR}^\text{exp}$ is not even defined in this region, since $\D\sigma^{(0)}=\D\sigma^{(0,1)}=0$. Thus, we can only consider the full version of $A_{LR}$.
In that region, also the impact of \ac{NNLO} \ac{QED} corrections is large and reaches up to $10\%$. This is not surprising, since the \ac{NNLO} \ac{QED} 
calculation is, in fact, a \ac{NLO} result in this region, due to the kinematic constraints. However, it is a clear illustration of the importance of combining \ac{QED} with EW corrections to obtain accurate results for the whole range of scattering angles in the laboratory frame. Furthermore, this example illustrates that a fully-differential implementation of combined \ac{EW} and \ac{QED} corrections to M{\o}ller scattering benefits a direct comparison to experimental results. 
If required, further cuts can be readily added, such as a cut on the energy of the electrons or 
incorporating the energy spread of the incoming beam.

\section{Towards NNLO}
\label{sec:NNLOEW}
Given the tremendous size of \ac{NLO} \ac{EW} effects in $A_{LR}(e^- e^- \to e^- e^-)$, achieving the precision goals of the MOLLER experiment (see Table~\ref{tab:experiments}) requires a Monte Carlo implementation that also includes \ac{EW} effects at (at least) \ac{NNLO}.
The naive power counting~\eqref{eq:naivecounting} introduced before suggests that 
this means \ac{NNNLO} \ac{QED} effects are also needed.
In fact, the three-loop matrix element for $ee\to ee$ is already known with $m_e=0$~\cite{Crisanti:2026luo} and the massless two-loop matrix element with an additional photon can be obtained from $q\bar q \to q\bar q \gamma$~\cite{Badger:2023mgf}.
However, as emphasised in Section~\ref{sec:mcmule}, the necessary massification procedure of the latter requires the currently unknown two-loop massive jettification constant or an alternative procedure.
In what follows, we describe our efforts towards \ac{NNLO} \ac{EW}~\cite{Kollatzsch:2026Mainz}, whose realisation builds on the foundations laid in this thesis.
Once \ac{NNNLO} \ac{QED} becomes available, \ac{NNLO} \ac{EW} can be combined with it.

In this section we outline the path towards the \ac{NNLO} \ac{EW} corrections, having in mind their implementation into \mcmule{}. 
After commenting on the necessary ingredients and tools for a \ac{NNLO} calculation in Section~\ref{sec:anatomy}, we describe first steps and considerations with regard to the \ac{EW} two-loop amplitude in Section~\ref{sec:EW2loopamp}.
In particular, we comment on how the individual regions arising from the \ac{MoR} are treated in \ac{LEFT} compared to a calculation in the \ac{SM}.
After briefly commenting on challenges related to the \ac{QED} two-loop amplitude in Section~\ref{sec:QED2loop}, we identify the first step that is most relevant from the perspective of our approach towards a full \ac{NNLO} \ac{EW} calculation in Section~\ref{sec:ssasfirststep}.

\subsection{Anatomy of the calculation}
\label{sec:anatomy}
As any other \ac{NNLO} calculation, the \ac{NNLO} \ac{EW} effects require the calculation of three types of matrix elements that will be arranged with their phase spaces as given in~\eqref{eq:sigma2specific}.
For \ac{NNLO} \ac{EW} effects at dimension~6 we collect all terms $\mathcal{O}(\alpha^2\,\lambda)$
in the virtual-virtual
\begin{align}
    \label{eq:VVEW}
    \M^{(2,1)}_n = 
    2 \, \text{Re}[ \Amp{n}{2} (\Amp{n}{0,1})^\dagger ] +  
    2 \, \text{Re}[ \Amp{n}{2,1} (\Amp{n}{0})^\dagger ] +
    2 \, \text{Re}[ \Amp{n}{1,1} (\Amp{n}{1})^\dagger ]\,,
\end{align}
the real-virtual
\begin{align}
    \label{eq:RVEW}
    \M^{(1,1)}_{n+1} = 
    2 \, \text{Re}[ \Amp{n+1}{1} (\Amp{n+1}{0,1})^\dagger ] +  
    2 \, \text{Re}[ \Amp{n+1}{1,1} (\Amp{n+1}{0})^\dagger ]\,,
\end{align}
and the real-real matrix element
\begin{align}
    \label{eq:RREW}
    \M^{(0,1)}_{n+2} = 
    2 \, \text{Re}[ \Amp{n+2}{0} (\Amp{n+2}{0,1})^\dagger ]\,,
\end{align}
where different \ac{QED} $\Amp{n}{\ell}$ and \ac{EW} $\Amp{n}{\ell,1}$ amplitudes are interfered according to their scaling in $\alpha$ and $\lambda$.
While the subset $   
    \Amp{n}{2,1} (\Amp{n}{0})^\dagger \subset \M^{(2,1)}_n$ has been calculated partially~\cite{Aleksejevs:2012xua,Aleksejevs:2013gxa,Aleksejevs:2015dba,Aleksejevs:2015zya,Chen:2026Mainz} by expanding \ac{SM} matrix elements,
a calculation of the complete \ac{NNLO} \ac{EW} effects requires a substantially greater effort.

In principle, the calculation of the real-virtual and real-real matrix elements is straightforward as it only consists of one-loop and tree-level matrix elements.
However, given the unavailability of a \ac{LEFT} model in \OL{} (see challenge~\hyperlink{EFT3}{EFT3}), the calculation of these contributions is rather tedious.
This is not specific to our \ac{LEFT} approach. 
Tools like \OL{} also do not provide expanded versions of \ac{SM} matrix elements.
Furthermore, the numerical stability of~\eqref{eq:RVEW} throughout the phase-space integration (see the~\hyperlink{stabilisation}{third} ingredient of \mcmule{}) has to be guaranteed.

\subsection{The EW amplitude at two loops}
\label{sec:EW2loopamp}
According to the \ac{MoR}, the two-loop \ac{EW} amplitude $\Amp{n}{2,1}$ can be divided into three regions: hard-hard ($hh$), hard-soft ($hs$), and soft-soft ($ss$) 
\begin{align}
    \label{eq:sssplitMoR}
    \Amp{n}{2,1} = 
    \Amp{n}{2,1}\vert_{hh} 
    + \Amp{n}{2,1}\vert_{hs}
    + \Amp{n}{2,1}\vert_{ss}\,.
\end{align}
This statement can be illustrated best by considering a two-loop box with one $Z$ boson and two photons that contains the loop momenta $k_j$
\begin{align}
\label{eq:illustrateMoR}
&\begin{gathered}
    \begin{tikzpicture}[scale=0.5]
        \draw (-2,1.5) -- (2,1.5);
        \draw (-2,-1.5) -- (2,-1.5);
        \draw[dashed] (0,-1.5) -- (0,1.5);
        \draw[photon] (-1.6,-1.5) -- (-1.6,1.5) node[midway, sloped, above] {\other{$\overset{k_1}{\longleftarrow}$}};
        \draw[photon] (1.6,-1.5) -- (1.6,1.5) node[midway, sloped, below] {\thesis{$\underset{k_2}{\longleftarrow}$}};
    \end{tikzpicture}
    \end{gathered} \\
    &=  
\overbrace{\underbrace{\begin{gathered}
    \begin{tikzpicture}[scale=0.5]
        \draw (0,0) -- (-2,2);
        \draw (0,0) -- (-2,-2);
        \draw (0,0) -- (2,2);
        \draw (0,0) -- (2,-2);
        \fill[black] (0,0) circle (0.2);
        \node at (0,1.5) {{\tiny $(\other{1}+\thesis{1},1)$}};
    \end{tikzpicture}
    \end{gathered}}_{
    \substack{
    k_1 \,\sim\,{\rm hard} \\
    k_2 \,\sim\,{\rm hard}
    }
    }}^{hh}
    +
    \overbrace{\underbrace{\begin{gathered}
    \begin{tikzpicture}[scale=0.5]
        \draw (0,0) -- (-2,2);
        \draw (0,0) -- (-2,-2);
        \draw (0,0) -- (2,2);
        \draw (0,0) -- (2,-2);
        \fill[black] (0,0) circle (0.2);
        \node at (0,1.5) {{\tiny $(\thesis{1},1)$}};
        \draw[photon] (-1.6,-1.6) -- (-1.6,1.6) node[midway, sloped, above] {\other{$\overset{k_1}{\longleftarrow}$}};
    \end{tikzpicture}
    \end{gathered}}_{
    \substack{
    k_1\,\sim\,{\rm soft\phantom{t}} \\
    k_2\,\sim\,{\rm hard}
    }
    }
    +
    \underbrace{\begin{gathered}
    \begin{tikzpicture}[scale=0.5]
        \draw (0,0) -- (-2,2);
        \draw (0,0) -- (-2,-2);
        \draw (0,0) -- (2,2);
        \draw (0,0) -- (2,-2);
        \fill[black] (0,0) circle (0.2);
        \node at (0,1.5) {{\tiny $(\other{1},1)$}};
        \draw[photon] (1.6,-1.6) -- (1.6,1.6) node[midway, sloped, below] {\thesis{$\underset{k_2}{\longleftarrow}$}};
    \end{tikzpicture}
    \end{gathered}}_{
    \substack{
    k_1\,\sim\,{\rm hard} \\
    k_2\,\sim\,{\rm soft\phantom{t}}
    }
    }}^{hs}
    +
    \overbrace{\underbrace{\begin{gathered}
    \begin{tikzpicture}[scale=0.5]
        \draw (0,0) -- (-2,2);
        \draw (0,0) -- (-2,-2);
        \draw (0,0) -- (2,2);
        \draw (0,0) -- (2,-2);
        \fill[black] (0,0) circle (0.2);
        \node at (0,1.5) {{\tiny $(0,1)$}};
        \draw[photon] (-1.6,-1.6) -- (-1.6,1.6) node[midway, sloped, above] {\other{$\overset{k_1}{\longleftarrow}$}};
        \draw[photon] (1.6,-1.6) -- (1.6,1.6) node[midway, sloped, below] {\thesis{$\underset{k_2}{\longleftarrow}$}};
    \end{tikzpicture}
    \end{gathered}}_{
    \substack{
    k_1\,\sim\,{\rm soft} \\
    k_2\,\sim\,{\rm soft}
    }
    }}^{ss}
    + \, \mathcal{O}(\lambda^2) \notag\,.
\end{align}
The loop momenta either scale as $\sim\mu_s$ (soft) or $\sim\mu_h$ (hard).
Expanding the whole amplitude to the desired order (in this case $\mathcal{O}(\lambda)$) and summing up all combinations recovers $\Amp{n}{2,1}$, or, equivalently, the \ac{SM} result of the box diagram expanded up to $\mu^2_s/\mu^2_h \sim \lambda$.
The two-loop \ac{SM} diagram that we have used in~\eqref{eq:illustrateMoR} is for illustrative reasons only.
The \ac{MoR}~\eqref{eq:sssplitMoR} covers all diagrams with any (allowed) combination of gauge bosons.
For some of them, some regions might be zero.

In the second line of~\eqref{eq:illustrateMoR}, we show the \ac{EFT}-inspired pictures that correspond to the regions.
In this picture, propagators containing hard scales are `integrated out' and are represented by the black dot.
That is always the case for the $Z$ boson propagator that is shown in the first line of~\eqref{eq:illustrateMoR} as a dashed line, and additionally, for the propagators containing hard loop momenta in the respective region.

The black dot has the counting $(\ell,\kappa)$, where $\ell$ denotes the number of hard loops that it represents and $\kappa=1$ corresponds to the scaling in $\lambda^\kappa$.
It is equivalent to the counting used for the amplitudes and matrix elements that was introduced in Section~\ref{sec:perturbative}.
In a \ac{SM} approach, these loops have to be evaluated as usual, i.e. all expressions in~\eqref{eq:illustrateMoR} are explicit two-loop amplitudes that depend on $k_1$ and $k_2$.
For the $hs$ region, the integrals factorise.
In our \ac{LEFT} approach, the black dots correspond to the Wilson coefficients (and their corresponding operators) with their \ac{SM} values matched at the given loop order.
This again highlights how \ac{LEFT} factorises the calculation into contributions that only involve one scale.

In what follows, we discuss the different contributions of~\eqref{eq:sssplitMoR} and briefly outline their calculation. 

\subsubsection{Calculating hard loops}
\label{sec:hh}
The technically easiest but conceptually most challenging part is given by the $hh$ contribution.
All $hh$ integrals can be reduced to two-loop tadpole integrals with one, two or three masses.
As a benefit for the reader, we collect their explicit expression in Appendix~\ref{sec:tadintegrals}.
The $hh$ part provides the two-loop matching results for the Wilson coefficients (together with some additional terms as discussed for the $hs$ region below).
It requires the renormalisation of the \ac{EW} \ac{SM} taking into account different schemes as pointed out in challenge~\hyperlink{EW2}{EW2} and, most importantly, subtleties related to the matching procedure of \ac{LEFT} onto the \ac{SM}, e.g.~\cite{Jenkins:2017jig,Radic:master}.

\subsubsection{Combining hard and soft loops}
From a technical point of view, the $hs$ contribution is somewhat more involved than the $hh$ part.
In our \ac{LEFT} approach, the $hs$ contribution contains one-loop Wilson coefficients whose matching to the \ac{SM} is in principle known~\cite{Dekens:2019ept}.
However, the soft loop will give rise to $1/\epsilon$ poles.
In the \ac{SM}, that pole would hit the $\mathcal{O}(\epsilon^1)$ contribution arising from the loop integral with the hard loop momenta.
In \ac{LEFT}, this hard contribution is represented by a Wilson coefficient that is typically only matched at $\mathcal{O}(\epsilon^0)$.
Hence, in \ac{LEFT} with conventional \ac{SM} matching as in~\cite{Dekens:2019ept}, this would result in a finite mismatch $\Delta^{(\ell)}_n$ with $\ell = 2$ at $\mathcal{O}(\epsilon^n)$
\begin{align}
    \label{eq:mismatch}
     \Delta^{(2)}_0 = \Delta^{(2)}_{0,\,\rm UV} + \Delta^{(2)}_{0,\,\rm IR} = \alpha^2\,\left(\AmpS{n}{2}{\rm SM} \vert_{hs}  - \AmpS{n}{2,1}{\rm LEFT}\vert_{hs}\right) = \,\sim \frac{\epsilon}{\epsilon} + \mathcal{O}(\lambda^2),
\end{align}
where $\AmpS{n}{2,1}{\rm LEFT}\vert_{hs}$ denotes the $hs$ amplitude of~\eqref{eq:illustrateMoR} calculated in the \ac{EFT} way, i.e. with Wilson coefficients containing the \ac{SM} matching at $\mathcal{O}(\alpha^1\,\epsilon^0)$.
The amplitude $\AmpS{n}{2}{\rm SM} \vert_{hs}$ denotes the corresponding expansion in the \ac{SM}.

However, \eqref{eq:mismatch} is not a problem.
In fact, a similar situation already appears at one loop~\cite{Dekens:2019ept}. 
When constructing an operator basis, one has to apply Fierz identities such as in~\eqref{eq:defE}. 
They give rise to evanescent operators in the tree-level Wilson coefficients.
Once inserted into a one-loop diagram, they will create a finite mismatch coming from terms $\propto\epsilon/\epsilon$.
In the case of $1/\epsilon_{\rm UV}$ poles, this contribution can be absorbed into the renormalisation of physical operators (see challenge~\hyperlink{EFT1}{EFT1}).
As we discuss below, there is a subtlety related to \ac{IR} divergences.
\begin{itemize}
    \item \ac{UV} poles: As a fact of renormalisation, the $1/\epsilon_{\rm UV}$ pole arising from the soft loop is local.
The hard loop does not depend on soft scales and hence, its result is also local.
As a consequence, the resulting finite $\epsilon/\epsilon_{\rm UV} \propto \Delta^{(2)}_{0,\,\rm UV}$ term can be absorbed into Wilson coefficients of physical operators.
\item \ac{IR} poles: The $1/\epsilon_{\rm IR}$ poles of an amplitude are given by the integrated eikonal (see the \ac{YFS} factorisation in~\eqref{eq:YFSfactor}).
Its $1/\epsilon$ pole is not local (see for example~\cite{Engel:2019nfw} for the explicit expressions).
Hence, there are non-local $\epsilon/\epsilon_{\rm IR} \propto \Delta^{(2)}_{0,\,\rm IR}$ contributions that cannot be absorbed into the Lagrangian.
However, this is resolved once the amplitudes are combined in a physical, \ac{IR}-finite way given by \ac{YFS} as stated in~\eqref{eq:YFSfactor} on the matrix-element level.
For simplicity, we make use of the equivalent statement to~\eqref{eq:YFSfactor} on the amplitude level, i.e.
\begin{align}
    \label{eq:YFSfactorAmp}
    e^{\frac{\ieik}{2}} \sum^{\infty}_{\ell = 0} \alpha^{\ell}\Amp{n}{\ell}  = \text{IR\,finite}\,.
\end{align}
In fact, the only difference to~\eqref{eq:YFSfactor} is that the integrated eikonal in~\eqref{eq:YFSfactorAmp} includes a factor of $1/2$ compared to the one in~\eqref{eq:YFSfactor}, that originates from the additional factor of $2$ in the one-loop matrix element (see their definition in~\eqref{eq:matrix-elements}) compared to the tree-level one.
Once the amplitudes are combined as in~\eqref{eq:YFSfactorAmp}, they can be interfered accordingly without introducing further $\epsilon/\epsilon$ terms.

In particular, we have for the \ac{IR} divergences in the $hs$ part stemming from the soft loop
\begin{align}
    \label{eq:hsIRfin}
   \alpha^2\, \Amp{n}{2} \vert_{hs}  + \alpha\,\frac{\ieik}{2} \, \Amp{n}{1} \vert_{h} = \text{IR finite}\,,
\end{align}
where $\Amp{n}{1} \vert_{h}$ denotes the hard region of the one-loop amplitude $\Amp{n}{1}$.
The \ac{IR} divergences arising from the hard loop are an artefact of the \ac{MoR} and hence, unphysical.
They vanish once the whole amplitude is combined as in~\eqref{eq:sssplitMoR}.

After absorbing the local $\Delta^{(2)}_{0,\,\rm UV}$ mismatch terms into $\AmpS{n}{2,1}{\rm LEFT} \vert_{hs}$ as part of the renormalisation, i.e.
\begin{align}
   \alpha^2\,\AmpS{n}{2,1}{\rm LEFT'} \vert_{hs} =  \alpha^2\,\AmpS{n}{2,1}{\rm LEFT} \vert_{hs} + \Delta^{(2)}_{0,\,\rm UV}\,,
\end{align} 
we are left with
\begin{align}
    \label{eq:IRmismatch}
   \Delta^{(2)}_{0,\,\rm IR} =  \alpha^2\left(\AmpS{n}{2}{\rm SM} \vert_{hs}  - \AmpS{n}{2,1}{\rm LEFT'} \vert_{hs}\right)
    +\mathcal{O}(\lambda^2)
    \,.
\end{align}
However, this mismatch in~\eqref{eq:IRmismatch} is a result of the $\mathcal{O}(\epsilon)$ mismatch of the hard one-loop amplitudes
\begin{align}
    \label{eq:mismatch1loop}
    \Delta^{(1)}_1 = \alpha\left(\AmpS{n}{1}{\rm SM} \vert_{h} - 
    \AmpS{n}{1,1}{\rm LEFT} \vert_{h} \right) + \mathcal{O}(\lambda^2)\,.
\end{align}
More specifically, since we know the structure of the \ac{IR} divergences~\eqref{eq:hsIRfin}, we have 
\begin{align}
    - \frac{\ieik}{2}\, \Delta^{(1)}_1 = \Delta^{(2)}_{0,\,\rm IR} \,.
\end{align}
Hence, once plugging~\eqref{eq:IRmismatch} and~\eqref{eq:mismatch1loop} into~\eqref{eq:hsIRfin} we have agreement for the physical, \ac{IR}-finite combination of amplitudes
\begin{align}
    \label{eq:hsSMLET}
   \alpha^2\, \AmpS{n}{2}{\rm SM} \vert_{hs}  + \frac{\ieik}{2} \, \alpha\,\AmpS{n}{1}{\rm SM} \vert_{h} = 
   \alpha^2\, \AmpS{n}{2,1}{\rm LEFT'} \vert_{hs}  + \frac{\ieik}{2} \,\alpha\, \AmpS{n}{1,1}{\rm LEFT} \vert_{h}
   +\mathcal{O}(\lambda^2)
   \,, 
\end{align}
as expected.
In other words, as long as all amplitudes and matrix elements are treated in a consistent way, there will be no complications stemming from $\mathcal{O}(\epsilon)$ terms that hit \ac{IR} poles.
This is analogous to the scheme dependence of amplitudes induced by using different variations of dimensional
regularisation~\cite{Gnendiger:2017pys}. 
Also in this case, the scheme
dependence is related to different treatments of 
$\mathcal{O}(\epsilon)$ terms (see also later in Section~\ref{sec:schemeconversion}) and the impact of evanescent couplings.
\end{itemize}
As a summary, the mismatch due to $\mathcal{O}(\epsilon)$ terms (or evanescent operators) in an \ac{EFT} treatment can either be absorbed into the Wilson coefficients of physical operators (for \ac{UV} poles, as mentioned in challenge~\hyperlink{EFT1}{EFT1}), or will cancel for physical quantities (for \ac{IR} poles). 
The validity of such a treatment of $\mathcal{O}(\epsilon)$ terms in combination with dimensionally regularised \ac{IR} divergences is an important ingredient for phenomenological applications of \acp{EFT}.

From a practical point of view when calculating the $hs$ contribution, there are two possibilities and we will aim for option b).
\begin{itemize}
    \item[a)] The more natural approach: 
    As described in Section~\ref{sec:EWeffectsintro}, the matching can be performed for physical $S$-matrix elements.
    In order to obtain the two-loop matching, 
   we calculate $S$-matrix elements in \ac{LEFT} using the known~\cite{Dekens:2019ept} \ac{SM} matching values up to one loop using~\hyperlink{AR1}{AR1}. 
   The two-loop Wilson coefficients are to be determined.
In this approach, the subtlety related to \ac{IR} divergences is automatically taken care of.
    The finite $\epsilon/\epsilon_{\rm UV}$ contributions will automatically contribute to the two-loop matching results for the Wilson coefficients.
    The price we pay is that there is no longer a one-to-one correspondence between the \ac{SM} and \ac{LEFT} as in~\eqref{eq:hsSMLET}.
    \item[b)] The more technical approach: 
    In this approach, the two-loop Wilson coefficients receive contributions from both the $hh$ and $hs$ part.
    As a technical intermediate step in the $hs$ part, we perform the one-loop matching of \ac{LEFT} to the \ac{SM} at $\mathcal{O}(\alpha^1\,\epsilon^1)$.
    The $\mathcal{O}(\epsilon^1)$ part of the Wilson coefficients is then combined with the \ac{UV} poles stemming from the soft loops of $\Amp{n}{2,1}\vert_{hs}$ such that they satisfy~\eqref{eq:IRmismatch}.
    Those additional terms are in a second step added to the result obtained from the $hh$ part and ultimately also contribute to $C^{(2)}_i(\mu_h)$.
    However, having them separate allows to recover~\eqref{eq:hsSMLET}.
    Furthermore, it prevents us from having to calculate the whole $S$-matrix element.
\end{itemize}

\subsubsection{Calculating soft loops}
The $ss$ contribution in \ac{LEFT} is a combination of tree-level matching results together with a two-loop calculation in \ac{QED}.
In principle, there is a similar problem as discussed before for the $hs$ part.
The soft two-loop integrals can now generate $1/\epsilon^2$ poles that in principle require the tree-level matching at $\mathcal{O}(\epsilon^2)$.
As mentioned before, while there cannot be explicit $(d-4)$ terms in the \ac{SM} matching result at tree level, there can be evanescent operators as a consequence of applying Fierz identities as in~\eqref{eq:defE}.
The effect of those operators, when combined with \ac{UV} poles, must be calculated and can be taken into account by adding a finite renormalisation to physical operators (see challenge~\hyperlink{EFT1}{EFT1}).
Such a calculation, together with the usual $\MS$ renormalisation of the Wilson coefficients (mentioned before in Section~\ref{sec:choiceofWC}), needs to be performed particularly taking into account the $\gamma_5$ scheme used (see also Section~\ref{sec:EWeffectsintro}).
The required \ac{UV} divergences can be extracted from the integrals for example through the method described in~\cite{Chetyrkin:1997fm,Lang:2020nnl,Jenkins:2023rtg}.

Aside from the renormalisation, for the given application to the MOLLER experiment, the $ss$ part requires a two-loop calculation using the \ac{LEFT} Lagrangian~\eqref{eq:Lagb} for $ee\to ee$ with $m_e \neq 0$.
Of course, a calculation with $m_e = 0$ followed by massification is also possible if challenge~\hyperlink{POL1}{POL1} is resolved.

The development of a dedicated tool for diagram generation in \ac{LEFT} is part of our ongoing efforts, see~\cite{Radic:2026phd}.
Once established, the biggest bottleneck is the availability of the loop integrals.

In pure \ac{QED}, the two-loop corrections for $ee\to ee$ are known with full mass dependence~\cite{Delto:2023kqv}.
The planar integrals~\cite{Henn:2013woa,Duhr:2021fhk} as well as the integrals for the heavy-quark form factor~\cite{Bernreuther:2004ih,Bernreuther:2004th} are available.
In a simplified approach, all integrals could be directly evaluated by exploiting $s,\vert t\vert \gg m^2_e$ using~\cite{Zhang:2024fcu}.

After interference with the \ac{QED} tree-level amplitude $\Amp{n}{0}$ (see~\eqref{eq:VVEW}), for instance using spinor-helicity methods (see challenge~\hyperlink{POL3}{POL3}), the result still has to be translated into the regularisation scheme used by \mcmule{} or any other Monte Carlo code before it can be implemented.
In \mcmule{} this is currently the \ac{FDH} scheme~\cite{Bern:2002zk,Kilgore:2012tb,Gnendiger:2014nxa,Gnendiger:2017pys} (see also the discussion in Section~\ref{sec:openloops}).
Hence, while technically involved, the calculation of $ss$ is conceptually straightforward. 

Work to calculate the $ss$ contribution for M\o{}ller scattering is currently in progress, see~\cite{Kollatzsch:2026Mainz}.

\subsubsection{Calculating fermion loops}
The previous discussions mostly focused on bosonic contributions.
Although such calculations are typically more technically involved, for example due to more complicated loop integrals and a more involved renormalisation procedure, they do not face the following conceptual questions.
\begin{itemize}
    \item[a)] Non-perturbative effects: While the leptonic and $t$-quark \ac{VP} contributions are treated perturbatively, this is not the case for the light quarks.
    As discussed before, this raises several questions (see Section~\ref{sec:hadronicGZeffects}).
    \item[b)] $\gamma_5$ issues: There are $n^1_f$ diagrams such as
    \begin{align}
        \begin{gathered}
    \begin{tikzpicture}[scale=0.5]
        \draw (-0.1,0) -- (-2.1,2);
        \draw (-0.1,0) -- (-2.1,-2);
        \draw[thick] (0,0) -- (1,1);
        \draw[thick] (0,0) -- (1,-1);
        \draw[photon] (1,1) -- (2,2) ;
        \draw[photon] (1,-1) -- (2,-2) ;
        \draw (2,2) -- (2,-2);
        \draw[thick] (1,-1) -- (1,1);
        \draw (2,2) -- (2.5,2.5);
        \draw (2,-2) -- (2.5, -2.5);
    \end{tikzpicture}
    \end{gathered}\, \subset \,\Amp{n}{2,1}\vert_{hs} \,,
    \end{align}
    that are part of the \acl{ABJ} or chiral anomaly~\cite{Adler:1969gk,Bell:1969ts} (we refer to~\cite{Weisswange:2025tab} for a pedagogical introduction into this topic), where particular care needs to be taken w.r.t. the $\gamma_5$ prescription used.
\end{itemize}
Except for contributions that are affected by b), the discussion of the one-loop $n^1_f$ provided in Section~\ref{sec:EWHADrenormalisation} can be applied to the two-loop $n^1_f$ terms.
The only difference is that 
now the imaginary part of $\Pi_{\gamma Z, {\rm had}}$ is also required.
To what extent this can be reliably provided by {\tt alphaQED} needs to be investigated.
Further, because the \ac{HVP} contributions will now also appear in a loop diagram, we will make use of the methods presented in Chapter~\ref{chap:hadrons}.

The $n^2_f$ contributions, free from issue b), provide a playground to check many subtleties related to the two-loop matching.
Extending the studies of Section~\ref{sec:EWHADrenormalisation} to $n_f^2$ and performing those checks is ongoing work.

\subsection{The QED amplitude at two loops}
\label{sec:QED2loop}
The virtual-virtual matrix element in~\eqref{eq:VVEW} requires the knowledge of the two-loop \ac{QED} amplitude $\Amp{n}{2}(m_e \neq 0)$ that will be interfered with $\Amp{n}{0,1}$.
This two-loop \ac{QED} amplitude can be taken from~\cite{Delto:2023kqv}.
However, an implementation of $\Amp{n}{2}(m_e \neq 0) \subset \M^{(2)}_n(m_e \neq 0)$ in \mcmule{} is highly non-trivial and pending.
Once completed, this will also provide $\Amp{n}{1}$ at $\mathcal{O}(\epsilon)$, as required for $\Amp{n}{1,1} (\Amp{n}{1})^\dagger$.
In fact, independent of the \ac{EW} efforts within \mcmule{}, the implementation of a $2\to 2$ two-loop matrix element with full mass dependence such as~\cite{Delto:2023kqv} also provides possibilities to further investigate the error associated to the massification procedure described in Section~\ref{sec:mcmule}.
Currently, the only two-loop matrix elements in \mcmule{} with full mass dependence are $2\to 1$ ($\ell \ell' \to \gamma^*$)~\cite{Bernreuther:2004ih,Chen:2018dpt,Engel:2018fsb}.
For $2\to 2$, the two-loop amplitude for $\mu e\to \mu e$ is implemented with $m_e = 0$ and $m_\mu \neq 0$~\cite{Bonciani:2021okt}.

\subsection{Soft-soft as a first step}
\label{sec:ssasfirststep}
Following the strategy employed for the MOLLER results presented in Section~\ref{sec:mollerresults}, the \ac{EW} amplitude is of the form (see also Figure~\ref{fig:diagsEW})
\begin{align}
    \mathcal{A}_n \quad \supset\quad  \begin{gathered}
    \begin{tikzpicture}[scale=0.5]
        \draw (0,0) -- (-2,2);
        \draw (0,0) -- (-2,-2);
        \draw (0,0) -- (2,2);
        \draw (0,0) -- (2,-2);
        \fill[black] (0,0) circle (0.2);
    \end{tikzpicture}
    \end{gathered}
   \quad + \quad
    \begin{gathered}
    \begin{tikzpicture}[scale=0.5]
        \draw (0,0) -- (-2,2);
        \draw (0,0) -- (-2,-2);
        \draw (0,0) -- (2,2);
        \draw (0,0) -- (2,-2);
        \fill[black] (0,0) circle (0.2);
        \draw[photon] (1.6,-1.6) -- (1.6,1.6) ;
    \end{tikzpicture}
    \end{gathered}
   \quad  + \quad 
\begin{gathered}
    \begin{tikzpicture}[scale=0.5]
        \draw (0,0) -- (-2,2);
        \draw (0,0) -- (-2,-2);
        \draw (0,0) -- (2,2);
        \draw (0,0) -- (2,-2);
        \fill[black] (0,0) circle (0.2);
        \draw[photon] (-1.6,-1.6) -- (-1.6,1.6);
        \draw[photon] (1.6,-1.6) -- (1.6,1.6);
    \end{tikzpicture}
    \end{gathered}\quad + \quad \dots \,.
    \label{eq:ssfirststep}
\end{align}
In this picture, in~\hyperlink{AR2}{AR2}, the black dots represent the best possible value for the Wilson coefficients $C_i(\mu_s)$ (together with their associated operators) in terms of
\begin{itemize}
    \item input value at $\mu_h$: the \ac{SM} matching of the Wilson coefficients should be known to as many loops as possible, in the best suited renormalisation scheme, with the most-precise input values.
    \item resummation to $\mu_s$: the resummation of large logarithms should be performed at N$^n$LL with the highest possible $n$.
\end{itemize}
As already emphasised before and shown in Figure~\ref{fig:measureSWinLEFT}, when comparing to their measurement, MOLLER will determine the $C^{\rm exp}_i(\mu_s)$ that best fit their data.
For this, not the quality of the input, $C^{\rm SM}_i(\mu_s)$, is important (except for detector calibration purposes), but the number of loops in~\eqref{eq:ssfirststep}, together with the required real emission and \ac{QED} diagrams.
Hence, calculating all \ac{EW} amplitudes as in~\eqref{eq:ssfirststep}, where a suitable value for $C_i(\mu_s)$ at $\mathcal{O}(\epsilon^0)$ is taken as in~\hyperlink{AR2}{AR2} and combining them with the corresponding \ac{QED} matrix elements as in~\eqref{eq:VVEW},~\eqref{eq:RVEW} and~\eqref{eq:RREW} is a reasonable and important first step.

All issues related to $\mathcal{O}(\epsilon)$ contributions that arise when matching \ac{LEFT} onto the \ac{SM} do not affect the analytical form of the $ss$ amplitude.
They only define the input value $C_i(\mu_h)$ at $\mathcal{O}(\alpha^2)$.

As emphasised before, \acp{EFT} allow the separation of scales.
The effort of calculating the matching, the connection to the \ac{SM}, is decoupled from pushing for higher precision using the \ac{LEFT} Lagrangian, as in~\eqref{eq:ssfirststep}.

%% file: chapter/03-hadrons.tex
\label{chap:hadrons}
Challenges arising from the non-perturbative nature of strongly interacting systems are not only an integral part of the precision frontier of particle physics, 
but also establish links to
hadronic, nuclear, and even atomic physics.
\begin{tikzpicture}[remember picture,overlay,shift=(current page.north west)]
\begin{scope}[x={(current page.north east)},y={(current page.south west)}]
\node [overlay,remember picture] at (0.805,0.15)
{\includegraphics[width=0.3\textwidth]{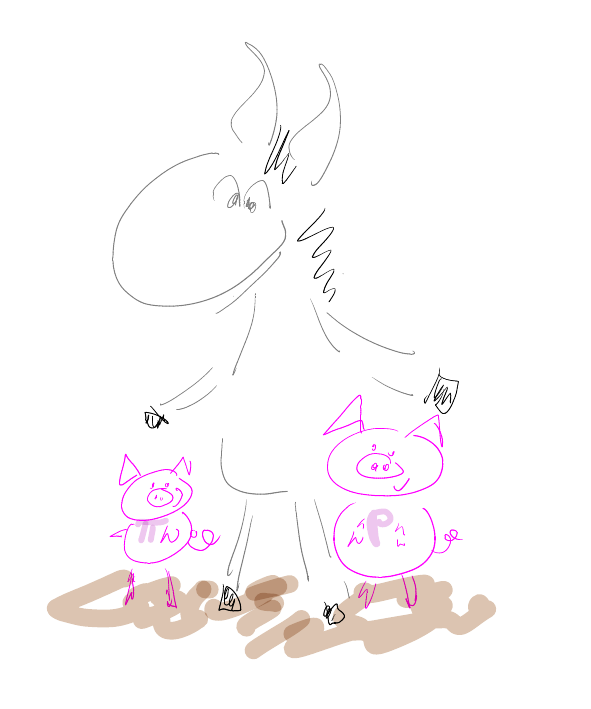}};
\end{scope}
\end{tikzpicture}
Their interplay with radiative corrections due to \ac{QED} and \ac{EW} effects are a recurring topic in the literature that could help to resolve several mysteries within the \ac{SM}, such as
\begin{itemize}
    \item 
    Tensions among different experimental determinations of the Cabibbo angle, which describes the mixing between the first two generations of quarks.
    Its extraction from $\beta$ decays between nuclear states, while experimentally very clear, highly depends on radiative corrections, see for example~\cite{Hardy:2020qwl,Cirigliano:2024msg}.
    A dedicated measurement of the experimentally more challenging but theoretically simpler $\beta$ decay of the pion $\pi \to \pi^0 \,e \,\nu $ (see for example~\cite{Cirigliano:2002ng,Czarnecki:2019iwz}) is in preparation at \ac{PSI}~\cite{PIONEER:2022yag,PIONEER:2022alm}.
    \item Tensions around the proton: If $\ell p \to \ell p$ scattering is used to
extract the proton electric and magnetic form factors at various values of the momentum
transfer, there are tensions between different experiments and
methods used, see~\cite{Afanasev:2023gev} for a review. 
From these low-$Q^2$ measurements, charge radii are extracted from the slope of the form factor at $Q^2=0$.
This procedure introduces some model dependence.
In fact, most
scattering experiment analyses lead to a proton radius that is in conflict
with the most precise spectroscopy results of
muonic~\cite{Pohl:2010zza} and atomic~\cite{Maisenbacher:2026nau} hydrogen. 
\item The puzzle around the $(g-2)$ of the muon featuring the process $ee \to \pi \pi (\gamma)$ -- already described in Section~\ref{sec:muongm2puzzle}. 
\end{itemize}
On a more general level, all processes, including pure lepton scattering such as $ee\to ee$, will at some point depend on insertions of hadronic matrix elements.
While it already happens at \ac{LO} for the processes mentioned in the listing above, at some point it will be the case for every process through the appearance of \ac{HVP} or \ac{HLbL} contributions (see for example the second diagram of~\eqref{eq:2loopamp} and Figure~\ref{fig:hadcontributionsgm2}).
Here, we do not attempt to determine these objects ourselves, but instead take them as external input and combine them with radiative corrections in a Monte Carlo framework.

In Section~\ref{sec:hadronicGZeffects} we have already emphasised the challenges related to $\gamma$-$Z$ mixing effects.
In that case, however, given our restriction to \ac{NLO} \ac{EW} in Section~\ref{sec:hadronicGZeffects}, the hadronic matrix element (in this case the \ac{HVP}) did not appear in a loop integral.
Once this happens, this raises further questions (see challenge~\hyperlink{HAD4}{HAD4})
\begin{itemize}
    \item[a)]
    How can data input be incorporated into a loop integral for hadronic matrix elements that depend on the incoming momenta in a complicated way (see for example Figure~\ref{fig-fpiyears} for the pion \ac{VFF})?
    \item[b)] If so, how can the results be combined with the efficiency, speed and stability requirements imposed by a Monte Carlo code such as \mcmule{}?
\end{itemize}
The answer to a) is well known: dispersion relations.
In order to deal with a generic numerical input, we need a recipe that brings the dependence on the loop momentum $k$ into a form that is compatible with standard loop calculations.
The most common approach is to express the numerical function $F(k^2)$ (that can be, for example, the form factor of a given particle, or the \ac{HVP} correlator $\Pi_{\rm had}$) through a (once-subtracted) dispersion relation
\begin{align}
\frac{F(k^2)}{k^2} = \frac{F(0)}{k^2} - \frac1{\pi} \int_{s_\text{thr}}^\infty \frac{\D \dpone}{\dpone} \frac{\Im\,F(\dpone)}{k^2-\dpone}\, ,
    \label{eq:disp}
\end{align}
solve the loop integral analytically and subsequently integrate numerically over the dispersion parameter~\cite{Cabibbo:1961sz}. At the cost of an additional integration over the
dispersive parameter $\dpone$ starting from the pair-production threshold $s_\text{thr}$ to infinity, this allows the expressions to be reduced to
standard loop integrals.
This procedure works if the prescription of the hadronic matrix element (as discussed, for example, in Section~\ref{sec:ComptonTensor}) can be written in a form where a dispersion relation can be applied.
If this fails, one has to rely on numerical methods to perform the resulting loop integral that are capable of dealing with the complicated structure of the appearing functions, e.g.~\cite{Hoferichter:2025rescatteringpp,Hoferichter:2013ama}.

The purpose of this chapter is to address point b). 
We introduce a technical procedure that facilitates the combination of dispersion relations with automated tools for loop calculations (in this case \OpenLoops{}) in a maximally efficient and systematic way. 
We call this method disperon QED.

First, in Section~\ref{sec:RMCLW2} we motivate the importance of radiative corrections in $ee\to \pi\pi (\gamma)$ in the context of the RadioMonteCarLow 2 community effort and introduce naming conventions that are used.
Afterwards in Section~\ref{sec:numinput}, we outline the basic idea of the dispersive approach and the challenges it encompasses.
The individual aspects of disperon \ac{QED}, built to overcome these challenges, are introduced in the following sections.
The modifications
that are required in \OpenLoops{} to deal with propagators as in~\eqref{eq:disp} are described
in Section~\ref{sec:openloops}. 
Section~\ref{sec:det} is devoted to the \ac{EFT} considerations
that are required to deal with the large-$\dpone$ region in the
dispersive integral. 
A final ingredient needed is how to deal with
threshold singularities that could be encountered within the integration.
This will be done in Section~\ref{sec:threshold}.
Then we
are ready to show phenomenological results for $ee\to\pi\pi(\gamma)$ in Section~\ref{sec:results}.

\section{Quest for precision in
\texorpdfstring{$e^+ e^-\to \text{hadrons}$}{e e -> hadrons}
}
\label{sec:RMCLW2}
Monte Carlo codes are essential tools for the analysis of low-energy scattering experiments at
electron-positron colliders. Accordingly, there is an extensive and long-standing effort by the
community~\cite{WorkingGrouponRadiativeCorrections:2010bjp,Aliberti:2024fpq} to provide and improve codes that are able to produce fully-differential predictions
for processes related to $e^+ e^- \to \text{hadrons}$ at centre-of-mass energies up to a few GeV (see also Sections~\ref{sec:muongm2puzzle} and~\ref{sec:onpions}).
The RadioMonteCarLow 2 effort~\cite{Aliberti:2024fpq}
\begin{quote}
    \href{https://radiomontecarlow2.gitlab.io/}{\tt https://radiomontecarlow2.gitlab.io}
\end{quote}
updates the initial report~\cite{WorkingGrouponRadiativeCorrections:2010bjp} and aims to maintain, preserve accessibility to, and further develop existing Monte Carlo codes.
While the most prominent motivation for investigating $e^+ e^- \to \text{hadrons}$ is the $(g-2)_{\mu}$, there are more applications, such as the running of $\alpha$ and hence the determination of \ac{EW} observables (for example~\cite{Crivellin:2020zul,Keshavarzi:2020bfy}; including the weak mixing angle), but also the upcoming precision requirements for the \acs{FCC}-ee that rely on a precise determination of the \ac{HVP}.

In the first phase of this initiative~\cite{Aliberti:2024fpq}, predictions from a total of seven Monte Carlo tools (including \mcmule{}) were compared for the processes
\begin{align*}
    ee \to ee(\gamma), \quad ee\to \mu\mu(\gamma), \quad \text{and} \quad ee\to \pi\pi(\gamma)\,,
\end{align*}
considering scenarios that resemble both scan and radiative-return experiments.
To that end, a set of simplified setups with acceptance cuts inspired by the experiments mentioned in Section~\ref{sec:onpions} was defined to study the impact of the different contributions from the Monte Carlo codes in these scenarios.
In what follows we consider $e^+ e^- \to \pi^+(p_+) \,\pi^- (p_-) \, (\gamma)$ in two scenarios, which serve as our default scan and radiative-return cases:
\begin{itemize}
    \item \textbf{CMD-like} We consider $2\to 2$ processes at $\sqrt{s}=0.7\,{\rm GeV}$ with the kinematical cuts
\begin{align}
\label{eq:thav}
    1\,{\rm rad} &\le \thavg = \frac{(\theta^- - \theta^+ + \pi)}{2} \le \pi-1\,{\rm rad}\,,
\end{align}
where $\theta^\pm$ is the angle of the $\pi^\pm$.
In addition we require
\begin{align}
    \begin{split}
        |\vec p_\pm| &> 0.45\times\sqrt{s}/2\,,\\
        \delta\phi &= \big||\phi^+-\phi^-|-\pi\big| < 0.15\,{\rm rad}\,,\\
        \xi &= \big| \theta^++\theta^--\pi\big| < 0.25\,{\rm rad}\,.
    \end{split}
\end{align}
Here we have also used the azimuthal angle $\phi^\pm$ and three-momenta $\vec p_\pm$ of the $\pi^\pm$.
\newcommand{\vp}{\mathsf{p}}
    \item \textbf{KLOE-like large-angle} We consider $2\to 3$ processes at $\sqrt{s} = 1.02\,{\rm GeV}$ with at least one detected photon and the following cuts
    \begin{subequations}\label{mcc:cutKLOE-la}
\begin{align}
&E_\gamma > 20\,{\rm MeV}& &\mbox{and}& 
&50^\circ\le\theta_\gamma\le 130^\circ\, , & \label{mcc:cutKLOE-la-y} 
\\
&|\vp^z_\pm| > 90\,{\rm MeV} \  \mbox{or}\  \vp^\perp_\pm > 160\,{\rm MeV}&
&\mbox{and}& &50^\circ\le\theta^\pm\le 130^\circ\, , & 
\\
&0.1\,{\rm GeV}^2 \le M_{\pi\pi}^2 = (p_+ + p_-)^2 \le 0.85\,{\rm GeV}^2\, , & 
\label{cut:KLOE-LA-mass}
\end{align}
\end{subequations}
where $\vp^z_\pm$ and $\vp^\perp_\pm$ denote the $z$ and transverse components of the $\pi^{\pm}$ and~\eqref{mcc:cutKLOE-la-y} is to be understood as requiring at least one such photon.
\end{itemize}
There are more radiative-return scenarios defined in~\cite{Aliberti:2024fpq} that we come to later when presenting \eeppg{} results in Section~\ref{sec:results-eeppy}.

We have already commented on the state-of-the-art for leptonic scattering processes in Section~\ref{sec:perturbativeQED}.
For $ee\to\pi\pi(\gamma)$, the situation is more involved since hadronic matrix elements (see Section~\ref{sec:ComptonTensor}) have to be taken into account.
As long as such hadronic
objects only enter tree-level amplitudes they can be included by a
simple multiplication. 
However, once they appear in loops, their momentum dependence enters the loop integrals, which can no longer be evaluated using
standard techniques.
To overcome this, several approaches for $ee\to\pi\pi\gamma$ have been developed:
\begin{itemize}
    \item \ac{FxsQED}: Diagrams calculated in \ac{sQED} (see the Lagrangian in~\eqref{eq:LsQED}) are multiplied externally, i.e. outside the loop integral, by form factors at appropriate $q^2$~\cite{Hoefer:2001mx,Tracz:2018,Arbuzov:2020foj}.
    This approach has been shown to give a poor agreement~\cite{Ignatov:2022iou,Budassi:2024whw,Colangelo:2022lzg} with experimental data in $ee\to\pi\pi$~\cite{CMD-3:2023alj,CMD-3:2023rfe}.
    We emphasise that \ac{FxsQED} for the amplitude is different to \ac{FxsQED} for the Compton tensor (see Section~\ref{sec:ComptonTensor}).
    \item \ac{GVMD}~\cite{Sakurai:1972wk}: The \ac{VFF} is written as a sum of Breit-Wigner propagators such that it can directly be written as a standard propagator~\cite{Ignatov:2022iou}.
    This comes at the cost of giving up analyticity of the \ac{VFF}, and complications in restoring unitarity (see for example~\cite{Hoferichter:2026rescattering} and the (potentially) violated conditions in Appendix~\ref{sec:disp-proof}).
    Furthermore, in practice, the complicated \ac{VFF} decomposition makes the calculation very cumbersome.
    \item \ac{FsQED}~\cite{Colangelo:2014dfa,Colangelo:2015ama,Colangelo:2022lzg}:
    This approach makes use of dispersion relations to avoid the evaluation of the \ac{VFF} within the loop integral, i.e.~\eqref{eq:disp}.
    In~\cite{Aliberti:2024fpq}, \ac{FsQED} was defined as including the pole terms of the hadronic matrix elements.
    \begin{itemize}
        \item In the case of $ee\to\pi\pi$, which requires the $\gamma^*\gamma^* \to \pi\pi$ tensor, this corresponds to using \ac{FxsQED} for the Compton tensor, see Table~\ref{tab:ComptonTensors}.
        This has
to be distinguished from the \ac{FxsQED} approach for the amplitude introduced above, where the \ac{VFF} is only multiplied after
the loop integration has been carried out.
        \item The same is true also for $ee\to\pi\pi\gamma$ if only contributions with $\gamma^*\gamma^* \to \pi\pi$ are considered. As already mentioned in Section~\ref{sec:ComptonTensor}, this relationship does not hold for $n\,\gamma^*\to\pi\pi$ matrix elements with $n\geq 3$.
        Still, in these more complicated cases, the
    use of \ac{VFF} within loops is a meaningful first step towards a more reliable description of processes with external pions~\cite{Kaziukenas:2025gggpp}.
    \end{itemize}
    Throughout this thesis, we generalise this notion and use \ac{FsQED}
as a technical definition for the calculation of any amplitude with external pions, whereby we use
\ac{sQED} but locally (i.e. also within loops) multiply the photon-pion interaction with \ac{VFF}.
\end{itemize}
Table~\ref{tab:eepipistatus} provides an overview of the usage of these models across Monte Carlo codes.
In this context it is very useful to split contributions of a cross section into \ac{ISC}, \ac{FSC} and mixed corrections (interference initial-final) parts.
Such a split is partly motivated by technical aspects (for $ee\to\pi\pi(\gamma)$, \ac{ISC} are only multiplied by the \ac{VFF} and do not require any Compton tensor) but also by different numerical impact. 
They include higher-order corrections enhanced by large collinear logarithms (see Section~\ref{sec:perturbativeQED}) such that one could expect \ac{ISC} to dominate since $m_e \ll m_\pi$.
While this is the case for some observables, we will see that pure \ac{ISC} are not sufficient to accurately describe $ee\to\pi\pi(\gamma)$ in all cases.

\begin{table}[]
\centering
\begin{tabular}{p{0.5cm} p{1cm} p{4cm} p{5.5cm} p{2.75cm}}
\toprule
     &   & \textsc{BabaYaga@NLO}   & \mcmule{} & \textsc{Phokhara}  \\
\midrule
\multirow{2}{*}{$\pi\pi$} & in~\cite{Aliberti:2024fpq} & \ac{NLO}+\ac{PS} \ac{FxsQED}   &  \ac{NNLO} \ac{ISC}~\cite{Banerjee:2020rww}  &    \multirow{2}{*}{LO}      \\
\cmidrule(lr){2-4}
                         & current best &  \ac{NLO}+\ac{PS} \ac{FsQED} and \ac{GVMD}~\cite{Budassi:2024whw,Gurgone:2025cci}   &  \thesis{\ac{NLO} mixed \ac{FxsQED} \newline and \ac{FsQED}~\cite{Fang:2025mhn}}     &          \\
                         \midrule
\multirow{2}{*}{$\pi\pi\gamma$} & in~\cite{Aliberti:2024fpq} &\ac{LO}+\ac{PS}  &  \ac{NLO} \ac{ISC}  &   \ac{NLO} \ac{FxsQED}\newline\cite{Czyz:2003ue,Tracz:2018,Campanario:2019mjh}  \\
\cmidrule(lr){2-5}
                         & current best &\ac{NLO}+\ac{PS} \ac{FxsQED}~\cite{Budassi:2026lmr} and \ac{GVMD}~\cite{CarloniCalame:2026hhy}   &  \ac{NNLO} \ac{ISC}$^{\thesis{*}}$ (see Chapter~\ref{sec:outlook}), \newline \thesis{partial \ac{NLO} mixed \ac{FsQED}}~\cite{Fang:2026naz}  &  \ac{NLO} \ac{GVMD}~\cite{PetitRosas:2026iuq}     \\
\bottomrule
\end{tabular}
\caption{A selection of codes with an active development for $ee\to \pi\pi(\gamma)$. 
We show both the status of the code during the preparation stage of~\cite{Aliberti:2024fpq} as well as the current best prediction.
The \ac{GVMD} prescription has also been employed in MCGPJ~\cite{Ignatov:2022iou}, \ac{FxsQED} in \textsc{Sherpa}~\cite{Price:2025fiu} (both $ee\to\pi\pi$).
The contributions (only \ac{VP} contributions$^{*}$) enabled through the methods described in this chapter are \thesis{highlighted}.
}
\label{tab:eepipistatus}
\end{table}

\begin{figure}
    \centering
    \subfloat[
        Distribution of $\thavg$ in the CMD-like scenario for $ee\to\pi\pi$.
        ]{\includegraphics[width=0.8\textwidth]{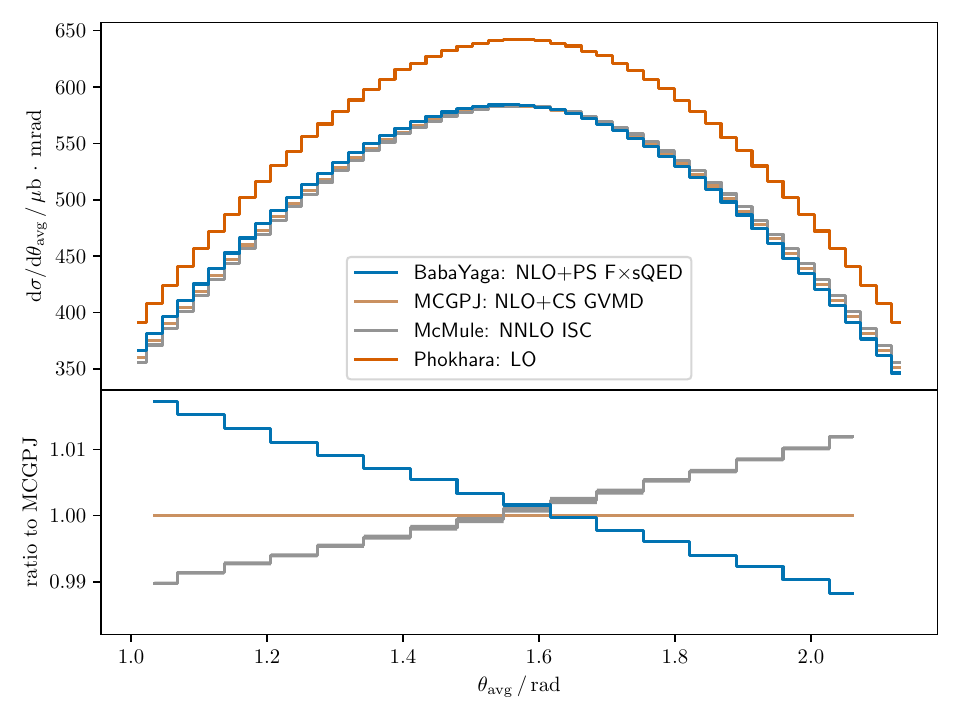}\label{fig:rmclw2-cmd}}\\
    \subfloat[
    Distribution of $\theta^+$ in the KLOE-like large-angle scenario for $ee\to \pi\pi\gamma$. The dashed line shows the \ac{LO} (with \ac{ISC} only) result of \mcmule{}.
    ]{\includegraphics[width=0.8\textwidth]{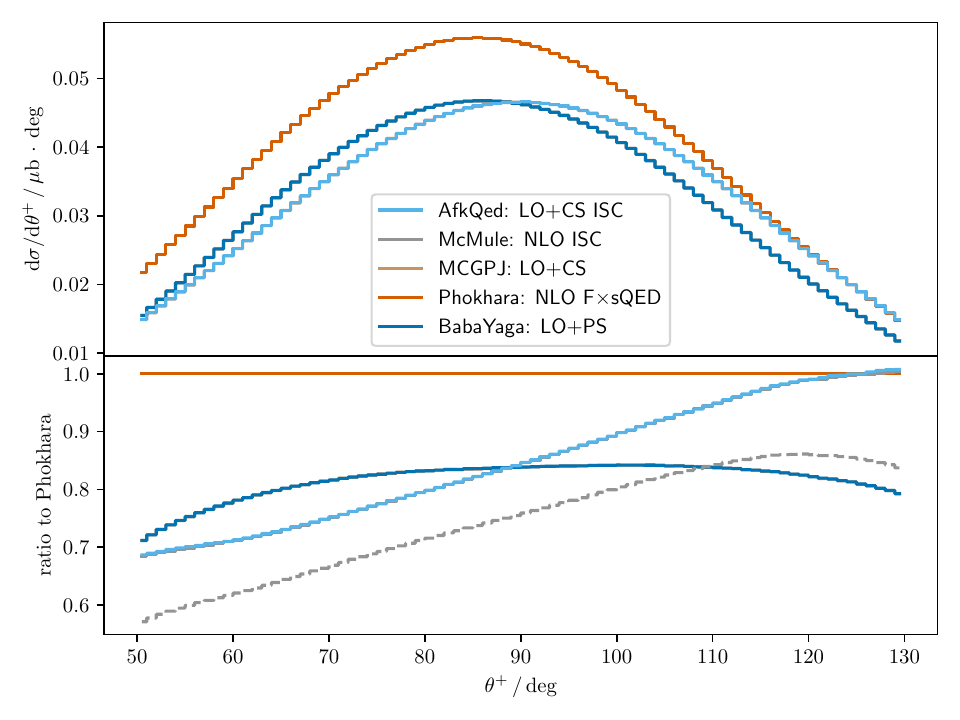}\label{fig:rmclw2-kloeLA}}
    \caption{
        Monte Carlo comparison plots presented in~\cite{Aliberti:2024fpq} for the CMD-like (Figure~\ref{fig:rmclw2-cmd}) and KLOE-like large-angle scenario (Figure~\ref{fig:rmclw2-kloeLA}). 
        We refer to~\cite{Aliberti:2024fpq} and references therein for a detailed description of effects implemented in the individual codes.
        }
    \label{fig:rmclw2-mcc-plots}
\end{figure}

As an illustration of the importance of higher-order effects in $ee\to\pi\pi(\gamma)$ and to discuss their behaviour, we show the comparison plots presented in~\cite{Aliberti:2024fpq} in Figure~\ref{fig:rmclw2-cmd} for $ee\to\pi\pi$ and in Figure~\ref{fig:rmclw2-kloeLA} for $ee\to\pi\pi\gamma$.
From those, we make the following observations:
\begin{itemize}
    \item The \ac{sQED} Lagrangian~\eqref{eq:LsQED} $\ni A_\mu \, J^\mu_{\rm \ac{sQED}}$ produces an electromagnetic current that flips sign under charge conjugation, i.e.
\begin{align}
    J^\mu_{\rm \ac{sQED}} \sim (\partial^\mu \pi)^\dagger \pi - \pi^\dagger \partial^\mu \pi \quad \text{with} \quad J^\mu_{\rm \ac{sQED}} \xrightarrow{C} - J^\mu_{\rm \ac{sQED}} \quad \text{if} \quad \pi \xrightarrow{C} \pi^\dagger\,.
\end{align}
Hence, matrix elements that include an even (odd) number of pion-photon interactions are $C$-even ($C$-odd) and result in contributions that are (anti-)symmetric under $\pi^+ \leftrightarrow \pi^-$ exchange.
Hence, depending on the $C$ symmetry of the observable, certain contributions vanish.
This is clearly visible in Figure~\ref{fig:rmclw2-cmd}.
\ac{ISC} effects (as provided by \mcmule{}) are $C$-even and hence, completely symmetric w.r.t. $\thavg = \pi/2$. As we will see later in Section~\ref{sec:results-eepp}, only mixed corrections contribute to the corresponding asymmetry defined later in~\eqref{eq:CMDasym}.
Measurements of such quantities could be used to constrain the hadronic tensors entering the contributing matrix elements, see for example~\cite{Czyz:2003ue}.
    \item \textsc{BabaYaga@NLO} and MCGPJ both provide \ac{NLO} corrections for $ee\to\pi\pi$ that take into account the internal structure of the pion. However, they differ in their treatment, leading to differences above the percent level in Figure~\ref{fig:rmclw2-cmd}.
    A comparison of those models for the above-mentioned asymmetry can be found in~\cite{Budassi:2024whw}.
\end{itemize}
In Figure~\ref{fig:rmclw2-kloeLA}, both \textsc{AfkQed} and \mcmule{} provide only \ac{ISC}.
\begin{itemize}
    \item The good agreement of \mcmule{}'s \ac{NLO} \ac{ISC} with \textsc{AfkQed}'s \ac{LO} \ac{ISC} combined with beyond fixed order effects (\ac{CS}) for \ac{ISC} shows that those effects are dominated by the radiation of one additional photon.
    \item A comparison between the \ac{LO} \ac{ISC} line of \mcmule{} in the second panel with the full \ac{LO} result of \textsc{BabaYaga@NLO} shows that neglecting final-state radiation 
    already has a huge effect at \ac{LO}.
    At \ac{NLO}, the large effect of \ac{FSC} and mixed corrections is enhanced.
    The difference of pure \ac{ISC} and a full \ac{NLO} calculation in \ac{FxsQED} from \textsc{Phokhara} reaches up to $30\%$.
\end{itemize}

The RadioMonteCarLow 2 initiative has motivated \mcmule{} to not only push for a $2\to 3$ calculation at \ac{NNLO} (see Chapter~\ref{sec:outlook}) but to also significantly improve the prediction for $ee\to \pi\pi(\gamma)$ by going beyond \ac{ISC}~\cite{Fang:2025mhn,Fang:2026naz}.
Both advancements rely (at least partially in the case of $ee\to \mu \mu \gamma$) on the techniques presented in the rest of this chapter.

\section{Numerical input functions in loop integrals} \label{sec:numinput}

When calculating higher-order corrections that at any point involve composite particles such as hadrons, we need to solve loop integrals that include functions depending on the loop momentum $k$ but are presumed to be only known numerically.
The way out is to use a dispersive representation of these functions.
Here, we will consider the \ac{HVP} function $\Pih$ (see also our previous discussions in Chapter~\ref{chap:EW} around~\eqref{eq:defineSigma}) or the pion \ac{VFF} as examples, though other numerical input functions can be treated the same way. We will use the once-subtracted dispersive representation \eqref{eq:disp} with $s_\text{thr}=\sth$ (see also the discussion of the different hadron channels around~\eqref{eq:channels}).
The interpretation of $k^2=k^2+i\delta$ in \eqref{eq:disp} is always understood, even if often suppressed in the notation. 

We stress that the disperon \ac{QED} method is not limited to those scenarios but is applicable wherever a dispersion theorem like~\eqref{eq:disp} exists, with a function $F(k^2)$ that fulfils the requirements set out in Appendix~\ref{sec:disp-proof}. For the sake of completeness, a proof of~\eqref{eq:disp} is also sketched in Appendix~\ref{sec:disp-proof}.

In the following, we discuss the use of~\eqref{eq:disp} for (hadronic) \ac{VP} insertions in Section~\ref{sec:HVPwdisperon} and the calculation of one-loop corrections in \ac{FsQED} in Section~\ref{sec:FsQEDwdisperon} for \eepp{}.
This is followed by a description of how we calculate (a subset of) those corrections for \eeppg{} in Section~\ref{sec:FsQEDppg}.
Section~\ref{sec:disperonQEDpillars} summarises the core principles of our method capable of realising \ac{FsQED} in a Monte Carlo code, disperon \ac{QED}.

While we use $ee\to\pi\pi(\gamma)$ as an example, we emphasise that the same technology can be applied to other and potentially more complicated processes (see also Section~\ref{sec:expanddisperonQED}).
Moreover, it enables us to compute the (hadronic) \ac{VP} contribution to any \ac{QED} process (such as $ee\to\mu\mu\gamma$) at two loop.

\subsection{HVP with a disperon}\label{sec:HVPwdisperon}
Consider the simple case of a single \ac{VP} insertion as in the second diagram of~\eqref{eq:2loopamp} and in Figure~\ref{fig:LOHVPgm2}.
The photon propagator gets modified
\begin{align}
    \frac1{k^2} \to \frac{\Pi(k^2)}{k^2}
    \label{eq:vpsub}
\end{align}
for a suitable routing where the momentum flowing through the \ac{VP} is exactly $k$.
$\Pi$ is renormalised on-shell, i.e.~$\Pi(0)=0$.
In the case of hadrons ($\Pih$) it is related to the measurable $R$-ratio~\eqref{eq:Rratio} as
\begin{align}
    \Im\,\Pih(s) &= -\frac{\alpha}{3} R(s)\,.
\end{align}
Hence, we cannot solve the integral containing~\eqref{eq:vpsub} directly.
Instead, we write, for example~\cite{Jegerlehner:2017gek}
\begin{align}
    \frac{\Pih(k^2)}{k^2} = - \frac{1}{\pi} \int_{\sth}^\infty \frac{\D \dpone}{\dpone} \frac{\Im\,\Pih(\dpone)}{k^2-\dpone+\io}\,,
    \label{eq:disphvp}
\end{align}
using \eqref{eq:disp} with $\Pi(0)=0$.
The dispersion integral runs from threshold, i.e.~$s_\text{thr}=\sth$ in the case of \ac{HVP}, to infinity.
The important point is that the $k$ dependence of the r.h.s.~of~\eqref{eq:disphvp} 
now takes
the form of a propagator which allows us to use standard loop calculus.
Based on~\eqref{eq:disphvp}, several fully
differential \ac{NNLO} calculations have been carried out with the
inclusion of \ac{HVP} effects~\cite{Banerjee:2021qvi,Broggio:2022htr,Budassi:2021twh}. 
For the $(g-2)$ of the muon (see also Figure~\ref{fig:LOHVPgm2}), even higher orders with \ac{HVP} insertions have been
computed~\cite{Balzani:2021del}. 
The applied techniques do not rely on
a particular functional form of the \ac{HVP}. 
Thus, they can be easily
adapted if a more precise non-perturbative input becomes available.

Considering again~\eqref{eq:disphvp}, the new propagator $1/(k^2-\dpone)$ looks like the propagator of a massive photon whose mass $\sqrt{\dpone}$ corresponds to the dispersion parameter.
This is what we identify as a disperon.
Since the \ac{HVP} insertion takes place on any photon propagator, we can perform the calculation in a theory that has the disperon as a particle in addition to the photon.
The disperon has the exact same coupling structure as the normal photon and we can use standard loop technology to generate and evaluate diagrams in disperon QED without having to worry that it originated from a dispersive integral.
The disperon has no effect on the underlying gauge symmetry of QED.
Once the loop calculation is completed, we need only to remember to multiply with $\Im\,\Pih(\dpone)$ and accompanying prefactors, and numerically integrate over $\dpone$.
As we will eventually implement this calculation in a Monte Carlo code, we will do this as part of the phase-space integration.

Let us now make the discussion above more concrete.
For the process under consideration, $ee\to\pi\pi$, \ac{VP} contributions can only enter at \ac{NNLO} since the \ac{VP} insertion into a tree-level diagram is already covered by the \ac{VFF}.
The ISC \ac{VP} contribution is given by
\begin{align}
\label{eq:NNLOVPamplitude}
    \Amp{n,\,{\rm ISC\,VP}}{2}
    = \begin{gathered}
        \begin{tikzpicture}
            \draw (135:1.5) -- (0,0) -- (-135:1.5);
            \draw [photon] (135:1.1) -- (-135:1.1);
            \fill[gray] ({cos(135)*1.1}, 0) circle (0.2);
            \draw [photon] (0,0) -- (1,0);
            \draw [dashed] (1,0) --+ (45:1.5);
            \draw [dashed] (1,0) --+ (-45:1.5);
        \end{tikzpicture}
    \end{gathered}
    \supset
    \int[\D k] \frac{\Pi(k^2)}{\big[k^2\big] \big[(k+p)^2-m_e^2\big] \big[(k-q)^2-m_e^2\big]}\,.
\end{align}
Other contributions, for example when the \ac{VP} is inside a box, are not part of the \ac{ISC} and hence beyond the approximation that is considered for $ee\to\pi\pi(\gamma)$.
For $ee\to\mu\mu\gamma$, however, they contribute (see Chapter~\ref{sec:outlook}).

Before we can use the dispersion relation, let us convince ourselves that the conditions discussed in Appendix~\ref{sec:disp-proof} are fulfilled.
We do this by studying the perturbative case for a particle with mass $m\neq0$ at one loop
\begin{align}
\label{eq:leptonpi}
    \frac{\Pi(k^2)}{k^2} = \frac{\alpha}{18 \pi k^2}\Bigg(6 \beta ^2+3 (\beta ^2-3) \beta  \ln\frac{\beta -1+\io}{\beta +1}-16\Bigg)\,,
\end{align}
where we have defined $\beta = \sqrt{1-4m^2/k^2}$.
This function has the necessary branch cut along the real axis from $k^2=4m^2$.
Near threshold ($k^2=4m^2$, $\beta\sim0$), this becomes
\begin{align}
    \frac{\Pi(k^2)}{k^2}\Bigg|_{k^2\sim4m^2} = -\frac{\alpha}{\pi}\frac{2}{9m^2} + \mathcal{O}(\beta)\,,
\end{align}
which is sufficiently well-behaved.
For large $k^2$, we have
\begin{align}
    \frac{\Pi(k^2)}{k^2}\Bigg|_{k^2\sim\infty} = -\frac{\alpha}{9\pi k^2}\bigg(5+3\ln\frac{-m^2}{k^2}\bigg)+ \mathcal{O}(k^{-4})\,,
\end{align}
which falls off fast enough for the dispersion relation to be valid.

In the case of $\Pih$, the high-energy limit is given by an operator product expansion in perturbative \ac{QCD}.
The leading contribution, ignoring all $\mathcal{O}{(\alpha_s)}$ terms, is given by the simple \ac{VP} used in~\eqref{eq:leptonpi} multiplied with the appropriate prefactors. 
Hence, the limit is well-behaved and reads
\begin{align}
    \frac{\Pih(k^2)}{k^2}\Bigg|_{k^2\sim\infty} = \frac{\Pi(k^2)}{k^2} \cdot N_c \sum_f Q_f^2 \Bigg|_{k^2\sim\infty}\,.
\end{align}
At the threshold, $k^2=\sth$, $\Pih(k^2)$ is only accessible through data.
Because the first resonance, the $\rho/\omega$, is not close to the threshold (indeed, it is at $\approx(7-8)\times\,\sth$, see also Figure~\ref{fig-fpiyears}), we can approximate $\Pih(k^2)$ as a linear function which satisfies the conditions in Appendix~\ref{sec:disp-proof}.

Close to narrow resonances such as the $J/\psi$ at $s\approx 30 \times \sth$ the simple replacement~\eqref{eq:vpsub} can be very delicate.
It is often customary to use Dyson resummation instead and write 
\begin{align}
    \frac1{k^2} \to \frac{1}{k^2}\frac{1}{1-\sum_i\Pi_i(k^2)} = \frac{\Pires(k^2)}{k^2}\,,
\end{align}
where the sum is over both leptonic and hadronic \ac{VP}. The resummation can have a large impact in specific regions of observables. A particularly drastic example is given in \cite{Aliberti:2024fpq}, where the invariant mass of the muon pair around the $J/\psi$ region in $ee\to\mu\mu\gamma$ is shown to differ by 60\% between resummed and non-resummed NLO computations. Hence, it is prudent to also include resummation one order higher. This amounts to the computation of box and pentagon diagrams with a Dyson resummed propagator.

Since $\sum_i\Pi_i(k^2)\neq{1}$ for all values of $k^2$, this new $F(k^2)$ has the same analyticity properties and acceptable limiting behaviour
\begin{align}
    \frac{\Pires(k^2)}{k^2}\Bigg|_{k^2\sim4m^2} &= \frac{1}{4 m^2} \frac{1}{1+\frac{8\alpha}{9\pi}} + \mathcal{O}(\beta)\,,\\
    \frac{\Pires(k^2)}{k^2}\Bigg|_{k^2\sim\infty} &= \frac{1}{k^2}\frac1{1+\frac{\alpha}{9\pi}\big(5+3\ln\frac{-m^2}{k^2}\big)}+ \mathcal{O}(k^{-4})\,.
\end{align}
We therefore conclude that $\Pires$ is an acceptable $F$ but it has $\Pires(0)=1$ instead of $\Pi(0)=0$ which means that the dispersion relation~\eqref{eq:disphvp} would need to be modified.
To avoid this, we instead define $\Pires'=\Pires-1$ which also avoids mixing up the pure QED vertex correction at \ac{NLO} (the $\Pires(0)=1$ term) and the \ac{NNLO} \ac{VP} effects.
Therefore, we may now use the replacement~\eqref{eq:disphvp} for~\eqref{eq:NNLOVPamplitude} and arrive at
\begin{align}
\label{eq:HVPmidexpressions}
    \Amp{n,\,{\rm ISC\,VP}}{2} \supset
    \frac1\pi \int_{4m_e^2}^\infty \D \dpone\ \frac{\Im\, \Pi(\dpone)}{\dpone}\int[\D k] \frac{1}{\big[k^2-\dpone\big] \big[(k+p)^2-m_e^2\big] \big[(k-q)^2-m_e^2\big]}\,.
\end{align}
In the case of the simple replacement~\eqref{eq:vpsub}, this procedure can also be used for only the hadronic (leptonic) contributions to the \ac{VP}, where the lowest threshold is $\sth$ ($4m_e^2$) instead.
The general form~\eqref{eq:HVPmidexpressions} can be easily written using disperon QED
\begin{align}
    \Amp{n,\,{\rm ISC\,VP}}{2} \supset
    \frac1\pi \int_{4m_e^2}^\infty \D \dpone\frac{\Im \,\Pi(\dpone)}{\dpone}\,\,
    \begin{gathered}
        \begin{tikzpicture}
            \draw (135:1.5) -- (0,0) -- (-135:1.5);
            \draw [zigzag,line width=1.2pt] (135:1.1) -- (-135:1.1);
            \draw [photon] (0,0) -- (1,0);
            \draw [dashed] (1,0) --+ (45:1.5);
            \draw [dashed] (1,0) --+ (-45:1.5);
        \end{tikzpicture}
    \end{gathered}
\end{align}
where we have used a zigzag line to indicate the disperon.

We have thus reduced the inclusion of \ac{VP} contributions to standard amplitudes with a new massive particle. For the computation of such amplitudes, we can use the full machinery available.

\subsection{FsQED with a disperon}\label{sec:FsQEDwdisperon}
The method presented for the inclusion of the \ac{HVP} can be adapted
to any hadronic matrix element depending on a single momentum. However, in more complicated situations we need to include
hadronic matrix elements with more than two external legs. 
In
particular, for the process \eepp{} at \ac{NLO} the
hadronic matrix element $\gamma^*\,\gamma^*\,\pi\pi$, i.e.~the (doubly virtual) pion Compton tensor (see also Table~\ref{tab:ComptonTensors}), is
needed. 
As described in Section~\ref{sec:ComptonTensor}, the
pole part of the pion Compton tensor corresponds to the \ac{sQED}
version, multiplied by $F_\pi^V$, that can be dealt with via the dispersion relation~\eqref{eq:disp}.

Turning to the concrete example of \ac{NLO} corrections to $ee\to\pi\pi$, we have \ac{ISC}
\begin{align}
    \Amp{n,\,{\rm ISC}}{1} = \begin{gathered}
        \begin{tikzpicture}
            \draw (-1.3,0.8) -- (-0.5,0) -- (-1.3,-0.8);
            \draw[photon] (-0.5,0) -- (0.5,0);
            \draw[photon] (-1.1,0.6) -- (-1.1,-0.6);
            \draw[dashed] (1.3,0.8) -- (0.5,0) -- (1.3,-0.8);
            \fill[gray] (0.5,0.) circle (0.2);
        \end{tikzpicture}
    \end{gathered}\,.
\end{align}
Those corrections are trivial w.r.t.~the inclusion of the \ac{VFF} and 
need not be discussed.
Further, our previous discussion of the Compton tensor in Section~\ref{sec:ComptonTensor} allows us to approximate mixed corrections as
\begin{align}
\label{eq:A1mixed}
     \Amp{n,\,{\rm mixed}}{1}
     = \begin{gathered}
        \begin{tikzpicture}
            \draw (135:1.5) -- (135:1) -- (-135:1) -- (-135:1.5);
            \draw[dashed] (45:1.5) -- (45:1) -- (-45:1) -- (-45:1.5);
            \draw[photon] (135:1) -- (45:1);
            \draw[photon] (-135:1) -- (-45:1);
           \fill[fill=gray]
        (0.62,0) ellipse (0.42 and 0.8);
        \end{tikzpicture}
    \end{gathered} \cong \begin{gathered}
        \begin{tikzpicture}
            \draw (135:1.5) -- (135:1) -- (-135:1) -- (-135:1.5);
            \draw[dashed] (45:1.5) -- (45:1) -- (-45:1) -- (-45:1.5);
            \draw[photon] (135:1) -- (45:1);
            \draw[photon] (-135:1) -- (-45:1);
            \fill[gray] (45:1) circle (0.2);
            \fill[gray] (-45:1) circle (0.2);
        \end{tikzpicture}
    \end{gathered}
    + \begin{gathered}
        \begin{tikzpicture}
            \draw (135:1.5) -- (135:1) -- (-135:1) -- (-135:1.5);
            \draw[dashed] (45:1.5) -- (45:1) -- (-45:1) -- (-45:1.5);
            \draw[photon] (135:1) -- (-45:1);
            \draw[photon] (-135:1) -- (45:1);
            \fill[gray] (45:1) circle (0.2);
            \fill[gray] (-45:1) circle (0.2);
        \end{tikzpicture}
    \end{gathered}
    + \begin{gathered}
        \begin{tikzpicture}
            \draw (135:1.5) -- (135:1) -- (-135:1) -- (-135:1.5);
            \draw[dashed] (45:1.5) -- (0:0.5) -- (-45:1.5);
            \draw[photon] (135:1) -- (0:0.5);
            \draw[photon] (-135:1) -- (0:0.5);
            \fill[gray] (0:0.5) circle (0.2);
        \end{tikzpicture}
    \end{gathered}
    \,,
\end{align}
where we include a \ac{VFF} for each grey blob.
By bringing the $F_\pi^V$ into the loop, we transition from an \ac{FxsQED} description of $\gamma^*\gamma^*\to \pi\pi$ to an \ac{FsQED} description of $ee\to\pi\pi$.

\Ac{FSC}, i.e.~corrections only associated to the pions,
are not considered within this work.
As discussed in~\cite{Aliberti:2024fpq} and listed in Table~\ref{tab:ComptonTensors}, \ac{sQED} may provide a reasonable approximation for those corrections in \eepp{}~\cite{Monnard:2021pvm}, and maybe even in \eeppg{}.
In~\cite{Aliberti:2024fpq}, the \ac{FSC} effects for \eepp{} are of a few percent relative to \ac{LO} for observables that do not require additional photons, e.g.~$\D\sigma/\D\theta$.

The \ac{VFF}, also pictured in Figure~\ref{fig-fpiyears}, vanishes at high energies \cite{Farrar:1979aw}
\begin{align}
\frac{\Fpi(k^2)}{k^2} \Bigg|_{k^2\sim\infty} = \frac{1}{k^2} \frac{8 \pi \alpha_s(k^2) f^2_{\pi} }{k^2}\,,
\end{align}
where $f_{\pi}$ is the pion decay constant.
This allows us to decompose $F^V_\pi$ dispersively as
\begin{align}
    \frac{\Fpi(k^2)}{k^2} = \frac{1}{k^2} - \frac1\pi\dispint \frac{\D \dpone}{\dpone}\frac{\Im \,\Fpi(\dpone)}{k^2-\dpone}\,.
    \label{eq:dispvff}
\end{align}
In contrast to \eqref{eq:disphvp} we now have $\Fpi(0)=1$.
When we use this to calculate $\mathcal{A}^{(1)}_{n,\,\rm mixed}$, we have to consider all combinations of photons and disperons.
In the case of the box diagram, $\mathcal{A}^{(1)}_{n,\,\rm mixed}$ is given by
\begin{align}
\label{eq:AfullFsQED}
    \Amp{n,\,{\rm mixed}}{1} \supset
    \underbrace{\boxdiag{photon}{photon}}_{pp}
    &- \underbrace{
        \frac1\pi\dispint\D\dpone\frac{\Im \,F^V_\pi(\dpone)}{\dpone}
        \Bigg(
            \boxdiag{zigzag, line width=1.2pt}{photon} + \boxdiag{photon}{zigzag, line width=1.2pt}
        \Bigg)
    }_{pd}
     \\
    &+\underbrace{
        \frac1{\pi^2}\dispint\D\dpone\D \dptwo
        \frac{\Im \,F^V_\pi(\dpone)}{\dpone}\frac{\Im \,F^V_\pi(\dptwo)}{\dptwo}
        \boxdiag{zigzag,line width=1.2pt}{zigzag,line width=1.2pt}
    }_{dd}\,. \nonumber
\end{align}
An analogous split into photon-photon ($pp$), photon-disperon ($pd$), and disperon-disperon ($dd$) contributions is required for the crossed box and the seagull diagram of \eqref{eq:A1mixed}.
In~\eqref{eq:AfullFsQED}, we can now use standard techniques to calculate the box diagrams and obtain expressions that can be numerically integrated.
However, there is one subtlety.
In the $pd$ term of the box (this is not the case for the seagull diagram), we have a singularity $(s-\dpone)^{-1}$
\begin{align}
    \mathcal{A}^{(1)\,pd}_{n,\,\rm mixed} \sim
        \dispint\D\dpone\frac{\Im \,F^V_\pi(\dpone)}{\dpone} \Bigg( \underbrace{\boxdiag{zigzag,line width=1.2pt}{photon}}_{\propto (s-\dpone)^{-1}} + \underbrace{\boxdiag{photon}{zigzag,line width=1.2pt}}_{\propto (s-\dpone)^{-1}}\Bigg)\,.
    \label{eq:threshold}
\end{align}
Since $s$ is also above the threshold at $\sth$, we integrate over this singularity.
Such a singularity can arise when the energy of the process, in this case $s$, is just enough to produce the intermediate state on-shell.
Hence, it can only happen in $s$-channel processes such as $ee\to \pi\pi$.
For $t$-channel processes (such as $\ell p \to \ell p$ -- see Chapter~\ref{sec:outlook}), the corresponding term would be $\propto(t-\dpone)^{-1}$ and hence unproblematic.
We will come back to the issue of threshold singularities in Section~\ref{sec:threshold}.

\subsection{FsQED and beyond in \texorpdfstring{\eeppg{}}{e e -> pi pi y}}
\label{sec:FsQEDppg}
As pointed out in the previous section, we apply \ac{FsQED} for the mixed corrections.
In the case of \eepp{} these are the diagrams in~\eqref{eq:A1mixed}. They only require the insertion of the Compton tensor $\gamma^*\gamma^*\to \pi\pi$.

For \eeppg{}, the situation is more involved. 
We devote this section to discussing the different contributions and how they can be estimated, following our discussion in Section~\ref{sec:ComptonTensor}.

\subsubsection{Charge counting}
We split the mixed corrections for \eeppg{} according to their charge counting, i.e. by assigning (formally) different charges to electron ($q_e$) and pion ($q_\pi$).
Such a strategy has been used before for processes involving two flavours such as $\mu e\to \mu e$ for MUonE~\cite{Banerjee:2020tdt}.

\newcommand{\problem}[2][blue]{%
  \fcolorbox{#1}{white}{$#2$}%
}
\newcommand{\beyond}[2][purple]{%
  \fcolorbox{#1}{white}{$#2$}%
}
 
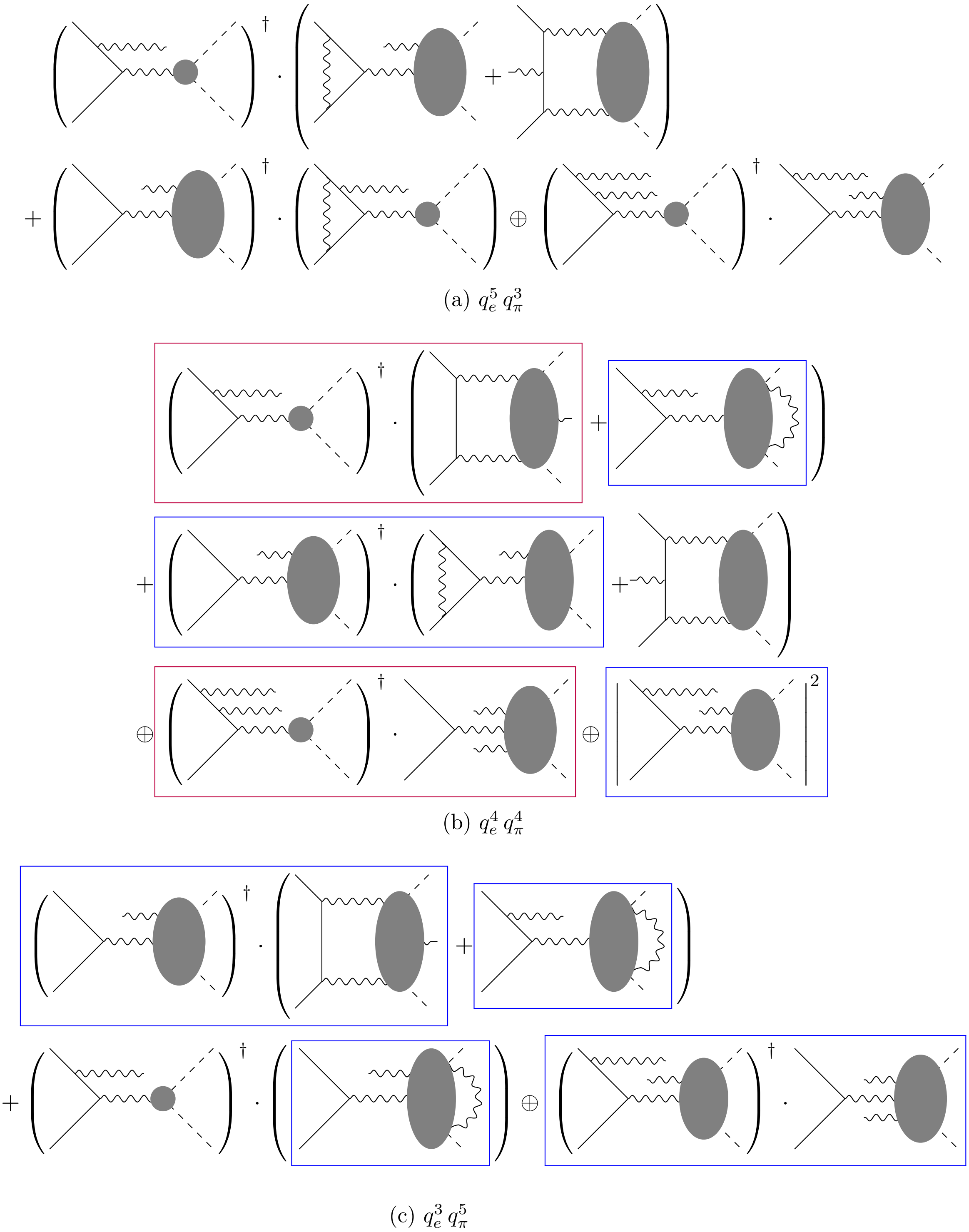
\begin{figure}[]
  \centering
  \begin{subfigure}{0.95\textwidth}
    \centering
    \begin{minipage}{0.85\textwidth}
  \begin{align*}
    &\left(\,
    \begin{gathered}
        \begin{tikzpicture}
            \draw (-1.3,0.8) -- (-0.5,0) -- (-1.3,-0.8);
            \draw[photon] (-0.5,0) -- (0.5,0);
            \draw[dashed] (1.3,0.8) -- (0.5,0) -- (1.3,-0.8);
            \draw[photon] (-0.9,0.4) -- (0.2,0.4);
            \fill[gray] (0.5,0.) circle (0.2);
        \end{tikzpicture}
    \end{gathered}
    \,\right)^\dagger
    \cdot
    \left(\,
    \begin{gathered}
        \begin{tikzpicture}
            \draw (-1.3,0.8) -- (-0.5,0) -- (-1.3,-0.8);
            \draw[photon] (-0.5,0) -- (0.5,0);
            \draw[photon] (-1.1,0.6) -- (-1.1,-0.6);
            \draw[dashed] (1.3,0.8) -- (0.5,0) -- (1.3,-0.8);
            \draw[photon] (0.9,0.4) -- (-0.2,0.4);
            \fill[fill=gray]
        (0.7,0) ellipse (0.42 and 0.7);
        \end{tikzpicture}
    \end{gathered}
    +
    \begin{gathered}
        \begin{tikzpicture}
            \draw (135:1.5) -- (135:0.9) -- (-135:0.9) -- (-135:1.5);
            \draw[dashed] (45:1.5) -- (45:0.9) -- (-45:0.9) -- (-45:1.5);
            \draw[photon] (135:0.9) -- (45:0.9);
            \draw[photon] (-135:0.9) -- (-45:0.9);
            \draw[photon] (-0.65,0) -- (-1.2,0.);
            \fill[fill=gray]
        (0.62,0) ellipse (0.42 and 0.8);
        \end{tikzpicture}
    \end{gathered}\,\right)\notag\\
    +&
    \left(\,
    \begin{gathered}
        \begin{tikzpicture}
            \draw (-1.3,0.8) -- (-0.5,0) -- (-1.3,-0.8);
            \draw[photon] (-0.5,0) -- (0.5,0);
            \draw[dashed] (1.3,0.8) -- (0.5,0) -- (1.3,-0.8);
            \draw[photon] (0.9,0.4) -- (-0.2,0.4);
            \fill[fill=gray]
        (0.7,0) ellipse (0.42 and 0.7);
        \end{tikzpicture}
    \end{gathered}
    \,\right)^\dagger
    \cdot
    \left(\,
    \begin{gathered}
        \begin{tikzpicture}
            \draw (-1.3,0.8) -- (-0.5,0) -- (-1.3,-0.8);
            \draw[photon] (-0.5,0) -- (0.5,0);
            \draw[photon] (-1.1,0.6) -- (-1.1,-0.6);
            \draw[dashed] (1.3,0.8) -- (0.5,0) -- (1.3,-0.8);
            \draw[photon] (-0.9,0.4) -- (0.2,0.4);
            \fill[gray] (0.5,0.) circle (0.2);
        \end{tikzpicture}
    \end{gathered}
    \,\right)
    \oplus\,
    \left(\,\begin{gathered}
        \begin{tikzpicture}
            \draw (-1.3,0.8) -- (-0.5,0) -- (-1.3,-0.8);
            \draw[photon] (-0.5,0) -- (0.5,0);
            \draw[photon] (-1.1,0.6) -- (0.1, 0.6);
            \draw[dashed] (1.3,0.8) -- (0.5,0) -- (1.3,-0.8);
            \draw[photon] (-0.8,0.3) -- (0.2,0.3);
            \fill[gray] (0.5,0.) circle (0.2);
        \end{tikzpicture}
    \end{gathered}\,\right)^\dagger
    \cdot
    \begin{gathered}
        \begin{tikzpicture}
            \draw (-1.3,0.8) -- (-0.5,0) -- (-1.3,-0.8);
            \draw[photon] (-0.5,0) -- (0.5,0);
            \draw[photon] (0.8,0.3) -- (-0.2, 0.3);
            \draw[dashed] (1.3,0.8) -- (0.5,0) -- (1.3,-0.8);
            \draw[photon] (-1.1,0.6) -- (0.1,0.6);
            \fill[fill=gray]
        (0.7,0) ellipse (0.39 and 0.65);
        \end{tikzpicture}
    \end{gathered}
  \end{align*}
  \end{minipage}
    \caption{$q_e^5 \,q_\pi^3$}
    \label{fig:e5p3}
  \end{subfigure}
~
  \begin{subfigure}{0.95\textwidth}
    \centering
      \begin{minipage}{0.85\textwidth}
  \begin{align*}
&\beyond{\left(\,
    \begin{gathered}
        \begin{tikzpicture}
            \draw (-1.3,0.8) -- (-0.5,0) -- (-1.3,-0.8);
            \draw[photon] (-0.5,0) -- (0.5,0);
            \draw[dashed] (1.3,0.8) -- (0.5,0) -- (1.3,-0.8);
            \draw[photon] (-0.9,0.4) -- (0.2,0.4);
            \fill[gray] (0.5,0.) circle (0.2);
        \end{tikzpicture}
    \end{gathered}
    \,\right)^\dagger
    \cdot
    \left(\,
    \begin{gathered}
        \begin{tikzpicture}
            \draw (135:1.5) -- (135:0.9) -- (-135:0.9) -- (-135:1.5);
            \draw[dashed] (45:1.5) -- (45:0.9) -- (-45:0.9) -- (-45:1.5);
            \draw[photon] (135:0.9) -- (45:0.9);
            \draw[photon] (-135:0.9) -- (-45:0.9);
            \draw[photon] (0.65,0) -- (1.2,0.);
            \fill[fill=gray]
        (0.6,0) ellipse (0.39 and 0.8);
        \end{tikzpicture}
    \end{gathered}\right.} \left.
    +
    \problem{\begin{gathered}
        \begin{tikzpicture}
            \draw (-1.3,0.8) -- (-0.5,0) -- (-1.3,-0.8);
            \draw[photon] (-0.5,0) -- (0.5,0);
            \draw[dashed] (1.3,0.8) -- (0.5,0) -- (1.3,-0.8);
            \draw[photon] (-0.9,0.4) -- (0,0.4);
            \draw[photon] (1,0.5) arc[start angle=90,end angle=-90,radius=0.5];
            \fill[fill=gray]
        (0.8,0) ellipse (0.39 and 0.8);
        \end{tikzpicture}
    \end{gathered}}\,\right)\notag\\
    +&
    \problem{
    \left(\,
    \begin{gathered}
        \begin{tikzpicture}
            \draw (-1.3,0.8) -- (-0.5,0) -- (-1.3,-0.8);
            \draw[photon] (-0.5,0) -- (0.5,0);
            \draw[dashed] (1.3,0.8) -- (0.5,0) -- (1.3,-0.8);
            \draw[photon] (0.9,0.4) -- (-0.2,0.4);
            \fill[fill=gray]
        (0.7,0) ellipse (0.42 and 0.7);
        \end{tikzpicture}
    \end{gathered}
    \,\right)^\dagger
    \cdot
    \left(\,
    \begin{gathered}
        \begin{tikzpicture}
            \draw (-1.3,0.8) -- (-0.5,0) -- (-1.3,-0.8);
            \draw[photon] (-0.5,0) -- (0.5,0);
            \draw[photon] (-1.1,0.6) -- (-1.1,-0.6);
            \draw[dashed] (1.3,0.8) -- (0.5,0) -- (1.3,-0.8);
            \draw[photon] (0.9,0.4) -- (-0.2,0.4);
            \fill[fill=gray]
        (0.6,0) ellipse (0.39 and 0.8);
        \end{tikzpicture}
    \end{gathered}\right.} \left.
    +
    \begin{gathered}
        \begin{tikzpicture}
            \draw (135:1.5) -- (135:0.9) -- (-135:0.9) -- (-135:1.5);
            \draw[dashed] (45:1.5) -- (45:0.9) -- (-45:0.9) -- (-45:1.5);
            \draw[photon] (135:0.9) -- (45:0.9);
            \draw[photon] (-135:0.9) -- (-45:0.9);
            \draw[photon] (-0.65,0) -- (-1.2,0.);
            \fill[fill=gray]
        (0.6,0) ellipse (0.39 and 0.8);
        \end{tikzpicture}
    \end{gathered}
    \,\right)
    \\
    \oplus&
    \beyond{\left(\,\begin{gathered}
        \begin{tikzpicture}
            \draw (-1.3,0.8) -- (-0.5,0) -- (-1.3,-0.8);
            \draw[photon] (-0.5,0) -- (0.5,0);
            \draw[photon] (-1.1,0.6) -- (0.1, 0.6);
            \draw[dashed] (1.3,0.8) -- (0.5,0) -- (1.3,-0.8);
            \draw[photon] (-0.8,0.3) -- (0.2,0.3);
            \fill[gray] (0.5,0.) circle (0.2);
        \end{tikzpicture}
    \end{gathered}\,\right)^\dagger
    \cdot
    \begin{gathered}
        \begin{tikzpicture}
            \draw (-1.3,0.8) -- (-0.5,0) -- (-1.3,-0.8);
            \draw[photon] (-0.5,0) -- (0.5,0);
            \draw[photon] (0.8,-0.3) -- (-0.2, -0.3);
            \draw[dashed] (1.3,0.8) -- (0.5,0) -- (1.3,-0.8);
            \draw[photon] (0.8,0.3) -- (-0.2,0.3);
            \fill[fill=gray]
        (0.7,0) ellipse (0.42 and 0.7);
        \end{tikzpicture}
    \end{gathered}}
    \oplus
    \problem{\left|\,\,\begin{gathered}
        \begin{tikzpicture}
            \draw (-1.3,0.8) -- (-0.5,0) -- (-1.3,-0.8);
            \draw[photon] (-0.5,0) -- (0.5,0);
            \draw[photon] (0.8,0.3) -- (-0.2, 0.3);
            \draw[dashed] (1.3,0.8) -- (0.5,0) -- (1.3,-0.8);
            \draw[photon] (-1.1,0.6) -- (0.1,0.6);
            \fill[fill=gray]
        (0.7,0) ellipse (0.39 and 0.65);
        \end{tikzpicture}
    \end{gathered}\,\,\right|^2}
  \end{align*}
  \end{minipage}
    \caption{$q_e^4 \,q_\pi^4$}
    \label{fig:e4p4}
  \end{subfigure}
  \begin{subfigure}{0.85\textwidth}
    \centering
    \begin{align*}
    &\problem{\left(\,
   \begin{gathered}
        \begin{tikzpicture}
            \draw (-1.3,0.8) -- (-0.5,0) -- (-1.3,-0.8);
            \draw[photon] (-0.5,0) -- (0.5,0);
            \draw[dashed] (1.3,0.8) -- (0.5,0) -- (1.3,-0.8);
            \draw[photon] (0.9,0.4) -- (-0.2,0.4);
            \fill[fill=gray]
        (0.7,0) ellipse (0.42 and 0.7);
        \end{tikzpicture}
    \end{gathered}
    \,\right)^\dagger
    \cdot
\left(\,
    \begin{gathered}
        \begin{tikzpicture}
            \draw (135:1.5) -- (135:0.9) -- (-135:0.9) -- (-135:1.5);
            \draw[dashed] (45:1.5) -- (45:0.9) -- (-45:0.9) -- (-45:1.5);
            \draw[photon] (135:0.9) -- (45:0.9);
            \draw[photon] (-135:0.9) -- (-45:0.9);
            \draw[photon] (0.65,0) -- (1.2,0.);
            \fill[fill=gray]
        (0.6,0) ellipse (0.39 and 0.8);
        \end{tikzpicture}
    \end{gathered}\right.} \left.
    +
    \problem{\begin{gathered}
        \begin{tikzpicture}
            \draw (-1.3,0.8) -- (-0.5,0) -- (-1.3,-0.8);
            \draw[photon] (-0.5,0) -- (0.5,0);
            \draw[dashed] (1.3,0.8) -- (0.5,0) -- (1.3,-0.8);
            \draw[photon] (-0.9,0.4) -- (0,0.4);
            \draw[photon] (1,0.5) arc[start angle=90,end angle=-90,radius=0.5];
            \fill[fill=gray]
        (0.8,0) ellipse (0.39 and 0.8);
        \end{tikzpicture}
    \end{gathered}}\,\right)\\
    +&\left(\,
    \begin{gathered}
        \begin{tikzpicture}
            \draw (-1.3,0.8) -- (-0.5,0) -- (-1.3,-0.8);
            \draw[photon] (-0.5,0) -- (0.5,0);
            \draw[dashed] (1.3,0.8) -- (0.5,0) -- (1.3,-0.8);
            \draw[photon] (-0.9,0.4) -- (0.2,0.4);
            \fill[gray] (0.5,0.) circle (0.2);
        \end{tikzpicture}
    \end{gathered}
    \,\right)^\dagger
    \cdot
    \left(\,
    \problem{\begin{gathered}
        \begin{tikzpicture}
            \draw (-1.3,0.8) -- (-0.5,0) -- (-1.3,-0.8);
            \draw[photon] (-0.5,0) -- (0.5,0);
            \draw[dashed] (1.3,0.8) -- (0.5,0) -- (1.3,-0.8);
            \draw[photon] (0.9,0.4) -- (-0.2,0.4);
            \draw[photon] (1,0.5) arc[start angle=90,end angle=-90,radius=0.5];
            \fill[fill=gray]
        (0.8,0) ellipse (0.39 and 0.8);
        \end{tikzpicture}
    \end{gathered}}\,\right)\notag \oplus
    \problem{\left(\,\begin{gathered}
        \begin{tikzpicture}
            \draw (-1.3,0.8) -- (-0.5,0) -- (-1.3,-0.8);
            \draw[photon] (-0.5,0) -- (0.5,0);
            \draw[photon] (0.8,0.3) -- (-0.2, 0.3);
            \draw[dashed] (1.3,0.8) -- (0.5,0) -- (1.3,-0.8);
            \draw[photon] (-1.1,0.6) -- (0.1,0.6);
            \fill[fill=gray]
        (0.7,0) ellipse (0.39 and 0.65);
        \end{tikzpicture}
    \end{gathered}\,\right)^\dagger
    \cdot
\begin{gathered}
        \begin{tikzpicture}
            \draw (-1.3,0.8) -- (-0.5,0) -- (-1.3,-0.8);
            \draw[photon] (-0.5,0) -- (0.5,0);
            \draw[photon] (0.8,-0.3) -- (-0.2, -0.3);
            \draw[dashed] (1.3,0.8) -- (0.5,0) -- (1.3,-0.8);
            \draw[photon] (0.8,0.3) -- (-0.2,0.3);
            \fill[fill=gray]
        (0.7,0) ellipse (0.42 and 0.7);
        \end{tikzpicture}
    \end{gathered}}
    \notag
\end{align*}
    \caption{$q_e^3 \,q_\pi^5$}
    \label{fig:e3p5}
  \end{subfigure}
  \caption{Schematic overview of the individual subsets contributing to $\Mmix{}$ for \eeppg{}.
  Only representative diagrams are shown.
  The problematic contributions that involve radiative corrections to Compton tensors are highlighted in blue.
  Contributions that can be calculated in \ac{FsQED} and go beyond $q_e^5 \,q_\pi^3$ are highlighted in purple.
The addition of real corrections is indicated with the symbol $\oplus$.
  }
  \label{fig:overviewmixed}
\end{figure}

The pure \ac{ISC} scale (on the matrix element, i.e. squared amplitude, level) as $q^6_e\,q^2_\pi$ and hence, the pure \ac{FSC} as $q^2_e\,q^6_\pi$.
The mixed corrections are divided into three subclasses, see Figure~\ref{fig:overviewmixed}, where we (using the symbol $\oplus$) also show the corresponding diagrams with additional real photon emission that are required for the \ac{IR} cancellation.
The charge counting that is assigned to each Compton tensor is based on its number of photon interactions.
A cancellation of \ac{IR} singularities requires all diagrams within a given subclass to be combined.
For the first subclass, $q_e^5 \,q_\pi^3$ shown in Figure~\ref{fig:e5p3}, this is straightforward since its calculation only requires the knowledge of $\gamma^*\gamma^*\to \pi\pi$.
Already the next subclass, $q_e^4 \,q_\pi^4$ shown in Figure~\ref{fig:e4p4}, however, requires radiative corrections to the Compton tensor. 
For those effects, as discussed in Section~\ref{sec:ComptonTensor} and summarised in Table~\ref{tab:ComptonTensors}, \ac{FsQED} does not appear to be a suitable description. 
Hence, strictly speaking and following our previous discussion, this subclass cannot be calculated in \ac{FsQED}.
A way of estimating its impact is described in the following.

\subsubsection{Contributions beyond \texorpdfstring{$q_e^5\,q_\pi^3$}{q_e^5 q_pi^3}}
For the subset $q_e^4 \,q_\pi^4$, we have three contributions that challenge \ac{FsQED} according to Table~\ref{tab:ComptonTensors}.
They are highlighted in blue in Figure~\ref{fig:e4p4}.
They are either directly (blue highlighted diagram in the first line) or only after evaluating their interference (blue highlighted diagrams in the second and third line) related to radiative corrections of the Compton tensor.

As mentioned before, it is strictly speaking not possible to separate the remaining contributions of $q_e^4 \,q_\pi^4$ from those mentioned above as their \ac{IR} cancellation happens all together.
In order to still 
estimate the impact of $q_e^4 \,q_\pi^4$ on physical
observables, we introduce a hadronic counting parameter $\lambda_{\text{hadr}}$ together with a set of rules that makes a further split of $q_e^4 \,q_\pi^4$ possible.
\begin{itemize}
    \item[1)] We start with the diagrams in Figure~\ref{fig:e4p4}, where all interactions are expressed in terms of \acp{VFF} and Compton tensors. 
    \item[2)] Every Compton tensor scales as $\lambda^1_{\text{hadr}}$. 
    The pion \ac{VFF} scales as $\lambda^0_{\text{hadr}}$.
    \item[3)] We use two selection rules. 
    The selected diagrams are highlighted in purple in Figure~\ref{fig:e4p4}.
    \begin{itemize}
        \item[a)] We only take contributions that scale as at most $\lambda^1_{\text{hadr}}$ on their matrix element level.
    Contributions with $\lambda^2_{\text{hadr}}$ and higher are dropped.
    \item[b)] Radiative corrections to Compton tensors (such as the blue highlighted diagram in the first line of Figure~\ref{fig:e4p4}) are dropped.
    \end{itemize}
    \item[4)] Once the diagrams are selected, we switch from Compton tensors to their \ac{FxsQED} description, i.e. as in~\eqref{eq:A1mixed}. 
    In particular, we also describe $\gamma^*\gamma^*\gamma\to\pi\pi$ in \ac{FxsQED}.
    \item[5)] The selection rules 
    require a modification of the \ac{YFS} factorisation~\eqref{eq:YFSfactor} since 
    an additional factor of $1/2$ has to be included in the integrated eikonal.
    This indicates again that the selected diagrams should in principle not be split from the rest.
\end{itemize}
With these rules, we estimate the effect of the next-most complicated contributions for \eeppg{}, namely those involving $\gamma^*\gamma^*\gamma\to\pi\pi$ rather than only $\gamma^*\gamma^*\to\pi\pi$.
When presenting results later in Section~\ref{sec:results-eeppy}, we refer to this subset of contributions from the $q_e^4 \,q_\pi^4$ subclass as `beyond'.

As can be easily seen from Figure~\ref{fig:e3p5}, the whole subclass $q_e^3 \,q_\pi^5$ is excluded by the rules presented earlier.
As emphasised in Section~\ref{sec:ComptonTensor}, there is currently no physics justification for calculating them in \ac{FsQED}.

\subsubsection{Comment on other approaches}
In the previous parts of this section, we have discussed how to separate contributions that can be calculated within \ac{FsQED} from those that cannot. 
This separation is based on the discussion in Section~\ref{sec:ComptonTensor}, in particular from the requirement to avoid radiative corrections to Compton tensors.
Hence, the argument that prevents us from evaluating the blue contributions in Figure~\ref{fig:overviewmixed} is physical rather than technical.
In fact, those contributions have been calculated in \ac{GVMD} in~\cite{CarloniCalame:2026hhy,PetitRosas:2026iuq}\footnote{
In~\cite{PetitRosas:2026iuq}, certain diagrams have been neglected based on similar arguments as presented in Section~\ref{sec:ComptonTensor}.}.
A potential difference between \mcmule{}'s \ac{FsQED} for $q_e^5 \,q_\pi^3$+beyond and a calculation of the whole set of mixed corrections would provide important insights into the theory uncertainty of \eeppg{}.

\subsection{The three pillars of disperon QED}
\label{sec:disperonQEDpillars}
After illustrating the consequences of applying the dispersion relation~\eqref{eq:disp} to both \ac{HVP} and \ac{VFF} insertions in the previous part of this section, the challenges of such a procedure can be summarised as follows:
\begin{itemize}
    \item[\hypertarget{P1}{P1}] The dispersion relation~\eqref{eq:disp} changes the propagator structure of the resulting terms. The
photon propagator is replaced by a propagator with mass $\sqrt{\dpone}$, a disperon, rendering the
calculation of the required matrix elements tedious. 
    \item[\hypertarget{P2}{P2}] The dispersive integral in~\eqref{eq:disp} has to be performed until $\dpone \to \infty$. This challenges the numerical stability of
the integrand.
\item[\hypertarget{P3}{P3}] Furthermore, as mentioned before, the integral may include a threshold singularity which requires an appropriate treatment for any given process.
\end{itemize}
As a consequence, disperon QED contains three pillars to overcome those challenges.

Disperon QED relies on the fact that the dispersive approach transforms a photon propagator
into a propagator for a massive vector boson that we dub disperon. Its mass is given by the
dispersive parameter and needs to be integrated over. For moderate values of the mass, the
corresponding loop diagrams will be evaluated with \OpenLoops{}.
The use of \OpenLoops{} resolves \hyperlink{P1}{P1} and is described in Section~\ref{sec:openloops}.
For very large values
of this mass, we improve numerical stability and speed by turning to a description inspired by
EFT considerations. This custom-made EFT, \ac{DET}, is obtained by
integrating out the heavy disperon and keeping terms up to a certain order in the inverse mass. 
\ac{DET} resolves \hyperlink{P2}{P2} and is described in Section~\ref{sec:det}.
Finally, we combine these techniques with a process-independent threshold subtraction that resolves \hyperlink{P3}{P3} and is described in Section~\ref{sec:threshold}.
Together, those methods allow us to address the inclusion of form factors and the \ac{HVP} in loop amplitudes in an efficient manner and hence, enable \mcmule{} to provide predictions for $ee\to\pi\pi(\gamma)$.

\section{Pillar 1: OpenLoops}
\label{sec:openloops}
A key feature of disperon QED is the possibility to generate and compute the required loop amplitudes with an automated numerical tool, such as \OpenLoops{}~\cite{Buccioni:2017yxi,Buccioni:2019sur}. \OpenLoops{} recursively constructs amplitudes from process-independent building blocks given by the Feynman rules of a model. It provides high numerical stability in one-loop amplitudes due to the on-the-fly reduction of tensor integrals \cite{Buccioni:2017yxi} in combination with a highly efficient numerical stability system \cite{Buccioni:2019sur}. The \OpenLoops{} program provides full \ac{QCD} and \ac{EW} corrections to the \ac{SM}, but also allows for the separate calculation of \ac{QED} and \ac{EW} corrections with a variable $n_f$.

For the applications presented here an extended disperon QED model was implemented in \OpenLoops{}, which contains charged pions, massive leptons, photons, and disperons. In addition to the standard QED interactions this includes the \ac{sQED} vertices $\pi\,\pi\,\gamma$ and $\pi\,\pi\,\gamma\,\gamma$, and analogous vertices with disperons.

The applications described in the previous section require the calculation of three types of one-loop amplitudes in this model, namely amplitudes with no disperon, amplitudes with a single disperon of mass $\sqrt{s_1}$ in the loop, and amplitudes with two disperons of independent masses $\sqrt{s_1}$ and $\sqrt{s_2}$ in the loop.
In addition to the kinematics and physical masses, these amplitudes depend on the values $s_i$, which are passed to \OpenLoops{} as numerical parameters.

In order to achieve the splitting of amplitudes into sub-contributions as discussed before, we use power counting in $q_\pi$ and $q_e$ as well as
diagram selection rules for propagator and vertex types, which are implemented in \OpenLoops{}.

In \OpenLoops{}, divergences are regularised in the \ac{HV} scheme~\cite{tHooft:1972tcz}, where external wave functions and momenta are four-dimensional, while loop momenta, metric tensors and Dirac $\gamma$-matrices inside the loops are objects in $ d$ dimensions. 
The numerators of loop integrands are split into a purely four-dimensional part and a $(d-4)$-dimensional remainder. The first is constructed with the \OpenLoops{} algorithm, while the latter is reconstructed through the insertion of rational \acp{CT} \cite{Ossola:2008xq,Garzelli:2009is} into tree-level diagrams together with the renormalisation \acp{CT}. 
In the on-shell renormalisation scheme, divergent loop amplitudes with a disperon are renormalised differently from the same amplitudes with a photon instead. The renormalisation constants that are required for the electron self-energy, mass and QED vertex are given in Appendix~\ref{sec:renormalisation}. The \ac{UV} pole, however, does not depend on the disperon mass and therefore is the same as in QED. Hence, the rational terms, which depend solely on the \ac{UV} behaviour of the amplitude are also unchanged from QED.

The default regularisation scheme used in \mcmule{} is the \ac{FDH} scheme, as already mentioned in Section~\ref{sec:NNLOEW}.
Hence, in principle the \OpenLoops{} output has to be adapted to be used within \mcmule{}. However, for our particular one-loop case, the results in the two schemes coincide. The difference between the \ac{HV} scheme and \ac{FDH} is induced by collinear singularities. Since we deal with QED with massive matter particles, they are not present.

\section{Pillar 2: Disperon Effective Theory}
\label{sec:det}

As we discussed above, we can easily use \OpenLoops{} to calculate any required disperon QED amplitude.
However, $\dpone$ in the dispersive integral~\eqref{eq:disp} can go to infinity.
While these contributions are suppressed by $F(\dpone)$, which has to become small for $\dpone\to\infty$, and carry an additional $1/\dpone$ coming from the dispersion relation, we still want a fast and reliable method to evaluate these parts.
For very large values of $\dpone$, the disperon can be described through an \ac{EFT} that guarantees a faster and stable evaluation.
To get the desired level of stability, speed and precision, we need to obtain the $1/\dpone$ (leading power) and $1/\dponesq$ (next-to-leading power) term of the expansion.
This is very similar to the stabilisation technique that \mcmule{} uses to improve the convergence for matrix elements with soft photons (see Section~\ref{sec:mcmule}).

While it is possible to simply calculate the expanded amplitude using the \ac{MoR}, we instead follow a hybrid approach and combine \ac{MoR} with \ac{EFT}-inspired considerations. We will call this approach \ac{DET}, even though no attempt is made to rigorously construct an \ac{EFT}. 
In particular, for our purpose it is not essential to obtain a complete and non-redundant set of higher-dimensional operators as it was done for \ac{LEFT} in~\cite{Jenkins:2017jig} (see Section~\ref{sec:LEFTintro:scales}).

As explained in Section~\ref{sec:NNLOEW}, the \ac{MoR} means that the amplitude can be decomposed into a hard contribution and a soft contribution.
In an \ac{EFT} language the hard contribution is a tree-level calculation that uses one-loop Wilson coefficients while the soft contribution uses tree-level Wilson coefficients in a one-loop calculation with effective operators.

As it stands, our method will only work easily at one-loop (which means \ac{NNLO} for \ac{HVP} contributions) but it can be extended to higher loops following similar steps as outlined in Section~\ref{sec:NNLOEW}.

To perform any disperon QED calculation we are interested in, we need to find dimension~6 (leading power) and dimension~8 (next-to-leading power) operators for all combinations of leptons, photons, and pions.
The construction of a complete basis, including the required field redefinitions in order to deal with equations of motion (see for example~\cite{Manohar:2018aog}), beyond dimension 6 is highly non-trivial.
Instead, we propose a hybrid approach where we only use \ac{DET} for the soft contribution while calculating the hard contribution using \ac{MoR}.
This means we will only have to find and match the dimension~6 and dimension~8 operators at tree level.
This is described in the following in Section~\ref{sec:matchingDET}.
We briefly illustrate the one-loop hard contributions in Section~\ref{sec:hardDET} before comparing the performance of \ac{DET} against a full calculation in Section~\ref{sec:resultsDET}.

\subsection{Matching at tree level}
\label{sec:matchingDET}

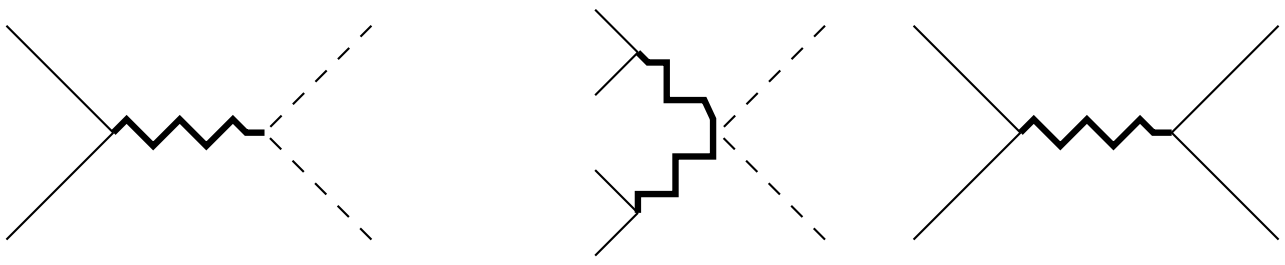
\begin{figure}
    \centering
    \begin{tikzpicture}
        \begin{scope}
            \draw (-1,0) --+ (-135:1);
            \draw (-1,0) --+ ( 135:1);
            \draw[zigzag, line width=1.2pt] (-1,0) -- (0,0);
            \draw[dashed] (-45:1) -- (0,0) --+ (45:1);
        \end{scope}
        \begin{scope}[xshift=3cm]
            \draw (-135:0.75) --+ (-135:0.4);
            \draw (-135:0.75) --+ ( 135:0.4);
            \draw ( 135:0.75) --+ (-135:0.4);
            \draw ( 135:0.75) --+ ( 135:0.4);
            \draw[zigzag, line width=1.2pt] (-135:0.75) -- (0,0) -- (135:0.75);
            \draw[dashed] (-45:1) -- (0,0) --+ (45:1);
        \end{scope}
        \begin{scope}[xshift=6cm]
            \draw (-1,0) --+ (-135:1);
            \draw (-1,0) --+ ( 135:1);
            \draw[zigzag, line width=1.2pt] (-1,0) -- (0,0);
            \draw (-45:1) -- (0,0) --+ (45:1);
        \end{scope}
    \end{tikzpicture}
    \caption{The three tree-level diagrams that need to be calculated for the matching to \ac{DET}.
    The first two diagrams are associated with disperons arising from the \ac{FsQED} approach. In the last one the disperon exclusively interacts with leptons which is due to the \ac{VP} insertion.}
    \label{fig:matching}
\end{figure}

To perform the matching (see also Section~\ref{sec:EWeffectsintro}) at tree level we need to consider the diagrams shown in Figure~\ref{fig:matching}.
We end up with the following Lagrangian     
\begin{align}
\label{eq:Lmatch}
        \mathcal{L}_{\rm DET} &\supset
            C^{[6,\pi\pi]}_1\ \bar\Psi\gamma^\mu\Psi \left[ \pi^\dag(-i\overleftarrow{D}_\mu - i \overrightarrow{D}_\mu) \pi \right]
            \\&
          + C^{[8,\pi\pi]}_2\ \left[ \bar\Psi (i\overleftrightarrow{D}_\nu)(i\overleftrightarrow{D}^\nu) \gamma^\mu\Psi \right ]  \left [ \pi^\dag(-i\overleftarrow{D}_\mu - i \overrightarrow{D}_\mu) \pi \right ]
          + C^{[8,\pi\pi]}_3\ (\bar\Psi\gamma^\mu\Psi)(\bar\Psi\gamma_\mu\Psi)\ \pi^\dag\pi \nonumber\\&
          + C^{[6,\Psi\Psi]}_4\ (\bar\Psi\gamma^\mu\Psi)(\bar\Psi\gamma_\mu\Psi)
          + C^{[8,\Psi\Psi]}_5\ \left [ (\bar\Psi\gamma_\mu i\overleftrightarrow{D}_\nu\Psi) \right ] \left [(\bar\Psi\gamma^\mu i\overleftrightarrow{D}^\nu\Psi) \right] \nonumber
          \,,
    \end{align}
where the derivatives only act within the square brackets and $\overrightarrow{D}$ acts on the field to the right. 
The $\pi$ and $\Psi$ fields contain the annihilation operator of the negatively charged particle. 
We furthermore have defined the notation $\pi^\dagger\overleftarrow{D}_\mu= -D_\mu\pi^\dagger$ as well as $\overleftrightarrow{D}_\mu=\overleftarrow{D}_\mu-D_\mu=\overleftarrow{\partial}_\mu-\partial_\mu$.
The particular form of the operator in the first line of~\eqref{eq:Lmatch} was chosen in a symmetric way to avoid the necessity of field redefinitions at dimension 8.
The label of the Wilson coefficients indicates the dimension of the corresponding operator and whether it corresponds to the \ac{FsQED} application for disperon QED described in Section~\ref{sec:FsQEDwdisperon} ($\pi\pi$) or it is used to describe the dispersive treatment of \ac{VP} insertions from Section~\ref{sec:HVPwdisperon} ($\Psi\Psi$).
Because we have used gauge covariant derivatives, these operators do not just create $\ell\ell\pi\pi$ or $\ell\ell\ell\ell$ vertices but also $\ell\ell\pi\pi\gamma$.
It is easy to show that the Wilson coefficients take the following values
\begin{align}
    C^{[6,\pi\pi]}_1 &= \frac{4 \pi \alpha }{\dpone}\,,\quad
    C^{[8,\pi\pi]}_2=\frac{ 4 \pi\alpha }{\dpone^2}\,,\quad
    C^{[8,\pi\pi]}_3= \frac{2(4\pi \alpha)^2}{\dpone \dptwo}\,,\quad \nonumber \\
    C^{[6,\Psi\Psi]}_4 &= -\frac{4 \pi \alpha }{\dpone}\,,\quad
    C^{[8,\Psi\Psi]}_5=\frac{4 \pi\alpha }{\dponesq}\,. 
    \label{eq:matchingres}
\end{align}
For the reader's convenience, we include the resulting Feynman rules for the \ac{DET} operators in Appendix~\ref{sec:feynmanrules}.
For all explicit results in this work, the additional factors associated to the dispersion relation for each disperon and their integrals are omitted for simplicity and have to be included in the calculation.

We can now use these Feynman rules to perform one-loop calculations for the \ac{VP} and \ac{FsQED} examples discussed here.
In the case of \ac{FsQED}, we have to distinguish between the case of one heavy and one (or no) light disperon, and the case of two heavy disperons.
As an example, the soft part of the seagull diagram in \ac{FsQED} with one heavy disperon consists of insertions of contributions at dimension 6 as well as dimension 8 from the operators $O^{[6,\pi\pi]}_1$ and $O^{[8,\pi\pi]}_2$ respectively
\begin{align}
    -\int \frac{\D \dpone}{\dpone} \frac{\Im \,\Fpi(\dpone)}{\pi} \seagulls{0.6}\!\implies\!  -\int \frac{\D \dpone}\dpone \frac{\Im \,\Fpi(\dpone)}{\pi} \left( C^{[6,\pi\pi]}_1\seagulleftssix{0.9}+C^{[8,\pi\pi]}_2\seagulleftseight{0.9}\right)\,,
\end{align}
whereas in the case of two heavy disperons only one dimension~8 operator is contributing
\begin{align}
\label{eq:examplesoft}
   \int \int \frac{\D \dpone}\dpone \frac{\D \dptwo}\dptwo \frac{\Im \,\Fpi(\dpone)}{\pi}  \frac{\Im \,\Fpi(\dptwo)}{\pi}
   \seagulld{0.6} \nonumber\\
   \implies \int \int \frac{\D \dpone}\dpone \frac{\D \dptwo}\dptwo \frac{\Im \,\Fpi(\dpone)}{\pi}  \frac{\Im \,\Fpi(\dptwo)}{\pi} \, C^{[8,\pi\pi]}_3 \, \seagulleftdd{0.9}\,.
\end{align}
According to the Feynman rules in Appendix~\ref{sec:feynmanrules}, insertions of an operator $O_j$ are illustrated in Feynman diagrams by a circle around the number $j$.
In the equations above we have illustrated the correct combination of explicit results from~\eqref{eq:matchingres} with the omitted prefactors from the dispersion relation~\eqref{eq:dispvff}.

\subsection{Hard contributions}
\label{sec:hardDET}
Since there are many dimension~8 operators that can be induced at the loop level, we instead
choose to perform the hard calculation in the MoR where all scales except the disperon mass and
the loop momentum are expanded around zero.

In the case of one heavy and one (or no) light disperon, contributions at both dimension 6 and dimension 8 are generated. 
At dimension 6, the result of the box diagram cancels exactly with the result of the crossed box, leaving only a $m^2_e$-suppressed non-zero contribution from the seagull diagram. 
At dimension 8, however, all three diagrams contribute.

In the case of two heavy disperons, applying \ac{MoR} generates no contributions at dimension 6.
Due to the cancellation between box and crossed-box diagrams at dimension 8, the only hard contribution in this case arises from the seagull diagram.
For $e^-(p_1) \, e^+(p_2) \to \pi^- \, \pi^+$, it is given by
\begin{align}
    \seagulld{0.6}
    \,\,\Bigg|^{\rm hard}_{\text{dim8}} 
    =& 
    \frac{\alpha^2 m_e^2 }{\pi^2} \left(\frac{m_e^2 4 (d-1) }{d(2+d) \dponesq (\dpone - \dptwo)} + \frac{s((d-2) \dptwo + (6-d) \dpone)}{2(2+d)\dpone (\dpone - \dptwo)^3}\right)T(\dpone)\bar{v}(p_2)u(p_1) \nonumber \\
    &+ (\dpone \leftrightarrow \dptwo)\,,
\end{align}
where $T(\dpone)$ is the function arising from the one-loop tadpole integral and can be found in~\eqref{eq:defTtadpole}.

\subsection{Results for DET}
\label{sec:resultsDET}
\begin{figure}
    \centering
    \includegraphics[width=0.8\textwidth]{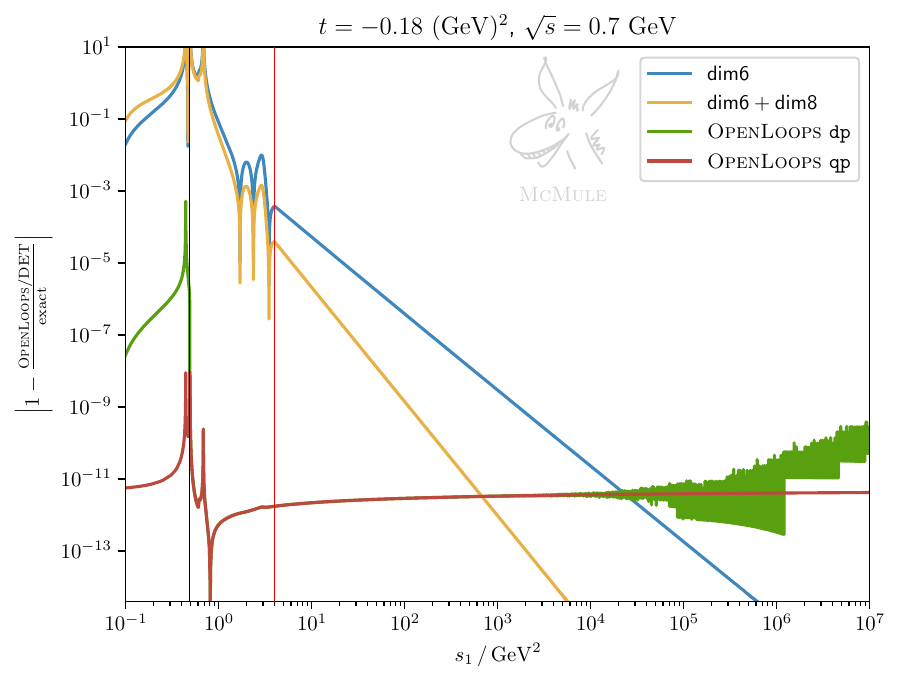}
    \caption{Single-dispersive contribution to the integrand in~\eqref{eq:AfullFsQED} for fixed kinematics but varying the dispersion parameter $s_1$, evaluated using the \ac{DET} at dimension 6 and dimension 8 as well as \OpenLoops{} in \ac{dp} and \ac{qp}.
    The vertical black line represents the value of $\dpone = s$ and hence the location of the threshold singularity.
    The other jumps are due to zero crossings.
    The vertical red line is the value of $s_{\rm cut}$.
    Exact refers to the calculation of the integrand in Mathematica with arbitrary precision.
    }
    \label{fig:single-disp}
\end{figure}

\begin{figure}
    \centering
    \subfloat[
        One of the dispersion parameters, $\dptwo \sim s,t $, is fixed at a small value and indicated with a vertical black line.
        The other parameter is varied.
        ]{\includegraphics[width=0.8\textwidth]{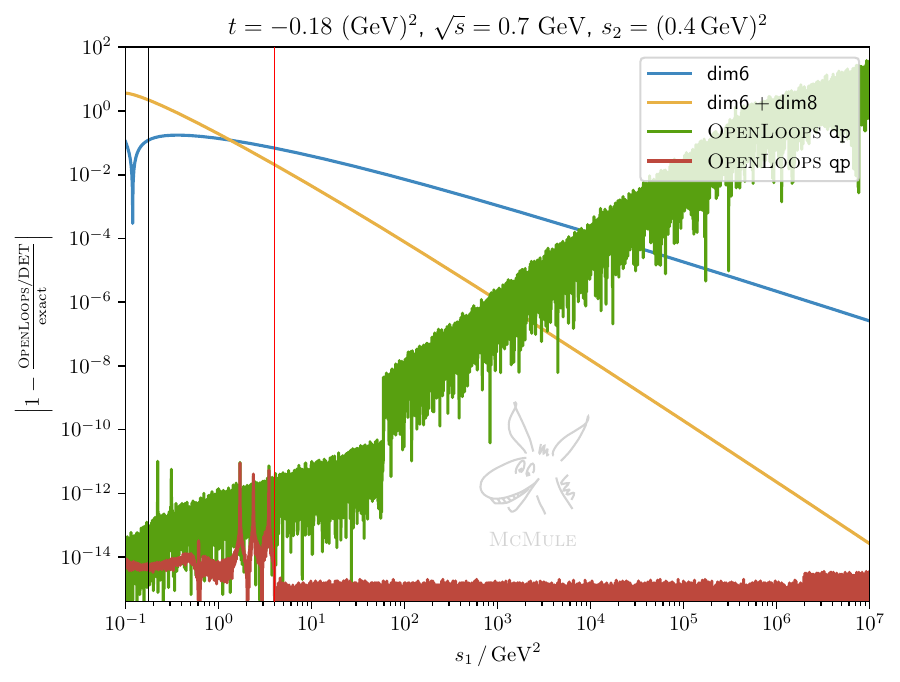}\label{fig:double-single-disp}}\\
    \subfloat[
    Both dispersion parameters are varied with a constant ratio, i.e.~$\dptwo = 2.0 \, \dpone$.
    ]{\includegraphics[width=0.8\textwidth]{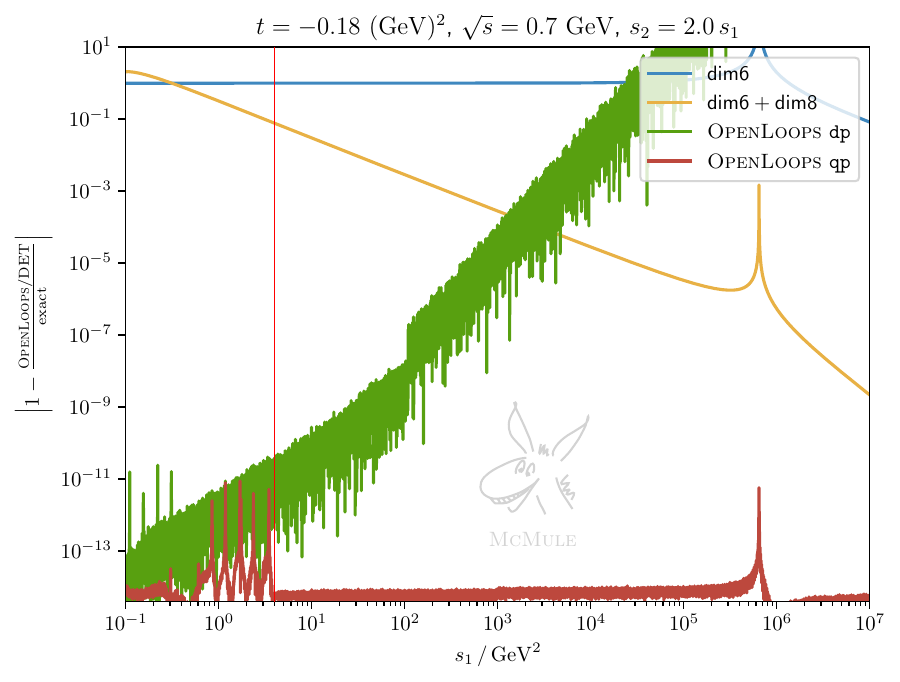}\label{fig:double-double-disp}}
    \caption{
        Double-dispersive contribution for fixed kinematics, similar to Figure~\ref{fig:single-disp}.
    }
    \label{fig:double-disp}
\end{figure}

To validate our method, we compare \ac{DET} at dimension 6 and dimension 8 as well as \OpenLoops{} in \ac{dp} and \ac{qp} against a calculation of the amplitude in Mathematica with arbitrary precision.
To do this, we fix $\sqrt{s}=0.7\,{\rm GeV}$ and $t=-0.18\,{\rm GeV}^2$ and vary the disperon masses.
Data and plots can be found at~\cite{McMule:data}
\begin{quote}
    \url{https://mule-tools.gitlab.io/user-library/pion-pair/cmd/DETstudy.html}
\end{quote}
Here we consider three scenarios for \eepp{}:
the single-dispersive ($pd$) contribution with a heavy disperon (Figure~\ref{fig:single-disp});
the double-dispersive ($dd$)  contribution with one heavy disperon (Figure~\ref{fig:double-single-disp});
the double-dispersive contribution with two heavy disperons (Figure~\ref{fig:double-double-disp}).
In each scenario, we evaluate the corresponding contribution to the integrand of the dispersive integral in~\eqref{eq:AfullFsQED}.
We first notice that \OpenLoops{} in \ac{qp} is always accurate to at least ten digits which is more than sufficient for our needs.
This also implies that similar tests for \eeppg{} will not require a full calculation in Mathematica for verification.
We also see that \ac{dp} is not always sufficient, especially in the double-dispersive case, for larger values of the dispersion parameter.
Regarding the calculation in \ac{DET}, we notice the power-law scaling in the ratio plots: the slope of the dimension~6 result is much flatter than that of dimension 6 combined with dimension 8 (which includes double insertions of dimension~6 operators).
Furthermore, the double-dispersive contribution with two heavy disperons in Figure~\ref{fig:double-double-disp} clearly shows the necessity of including dimension~8 effects into \ac{DET}.
In that case, the contribution at dimension 6 is exclusively given by the seagull diagrams that are suppressed by $m^2_e$.

\begin{figure}
    \centering
    \includegraphics[width=0.8\textwidth]{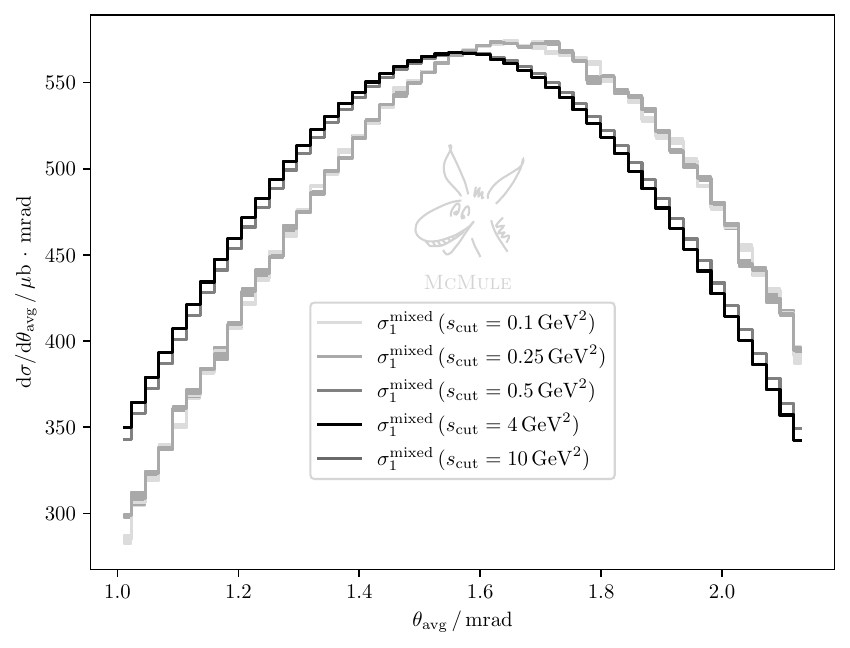}
    \caption{Same observable as shown in Figure~\ref{fig:thav} but with different values of $s_{\rm cut}$ in $\sigma_{\rm mixed\,FsQED}^{(1)} \subset \sigma^{\rm mixed}_1$ defined later in~\eqref{eq:defsigma1mixed}.
    The physics run that is shown in Section~\ref{sec:results} is performed using $s_{\rm cut} = 4\,{\rm GeV}^2$ and indicated using solid colours.
    }
    \label{fig:scut}
\end{figure}

Our strategy of using \OpenLoops{} in \ac{dp} below a cut-off value $s_{\rm cut}$ and the \ac{DET} result above this value is therefore validated.
In practice, the value of $s_{\rm cut}$ has to be found for every $\sqrt{s}$ and is chosen such that the final result is independent of it within the numerical error of integration.
The comparison of \ac{DET} and \OpenLoops{} as in Figures~\ref{fig:single-disp} and~\ref{fig:double-disp} provides a first estimate for $s_{\rm cut}$.
However, several Monte Carlo runs with different $s_{\rm cut}$ are required to confirm the independence of the final result.
For $\sqrt{s}=0.7\,{\rm GeV}$, we find $s_{\rm cut}=4\,{\rm GeV}^2$ to be sufficient for Monte Carlo usage. 
This procedure is illustrated in Figure~\ref{fig:scut}.
Here, the kinematical situation of Section~\ref{sec:results} (with $\sqrt{s}=0.7\,{\rm GeV}$) is used.
While the result clearly changes (and is out of the range of applicability of \ac{DET} since $\dpone \leq s$) for $s_{\rm cut} \lessapprox 0.5\,{\rm GeV}^2$, it stabilises at higher $s_{\rm cut} \gtrapprox s $. 

Finally, we should point out that for large values of the dispersion parameters, the additional suppression of the integrand~\eqref{eq:dispvff} with $1/\dpone$ as well as the \ac{VFF} suppression start to matter since $\Im\,\Fpi(\dpone) \to 0$ as $\dpone\to\infty$.
Therefore, we can tolerate larger errors in the regime of large $\dpone$.
Using the \ac{DET} result is beneficial as it is much faster than \OpenLoops{} (roughly one order of magnitude compared to \ac{dp} and two orders of magnitude compared to \ac{qp}).


\subsubsection{Regularisation scheme conversion}
\label{sec:schemeconversion}
As already pointed out, \mcmule{} currently requires matrix elements in the \ac{FDH} scheme.
However, at one loop it is more convenient to perform the calculation in conventional dimensional regularisation, where all objects are $d$ dimensional, and transform to \ac{FDH} later.
This is due to the trivial scheme dependence given by (see also the \ac{YFS} factorisation~\eqref{eq:YFSfactor})
\begin{align}
    \cM^{(0)}_{n,\,\rm CDR} \, \ieik + \alpha\,\cM^{(1)}_{n,\,\rm CDR} = \cM^{(0)}_{n,\,\rm FDH} \, \ieik + \alpha\,\cM^{(1)}_{n,\,\rm FDH} + \mathcal{O}(\epsilon)\,.
\end{align}
Hence, the correction term is given by the $\mathcal{O}(\epsilon)$ term of the \ac{LO} matrix element multiplied by the (\ac{IR}) pole of $\ieik$
\begin{subequations}
\begin{align}
    \label{eq:fromCDRtoFDH}
    \alpha\,\cM^{(1)}_{n,\,\rm FDH} &= \alpha\,\cM^{(1)}_{n\,,\rm CDR} + \ieik \left(\cM^{(0)}_{n\,,\rm CDR} - \cM^{(0)}_{n,\,\rm FDH}\right) \\
    &= \alpha\,\cM^{(1)}_{n,\,\rm CDR} + \ieik \vert_{\mathcal{O}(\epsilon^{-1})}  \cdot \cM^{(0)}_{n,\,\rm CDR} \vert_{\mathcal{O}(\epsilon)}\,.
\end{align}
\end{subequations}
While this is trivial for standard calculations like the \ac{NLO} \ac{EW} calculation described in Section~\ref{sec:calculation}, there is a subtle difference for calculations in \ac{FsQED}.
As we will point out later in Section~\ref{sec:IRdiv}, the \ac{IR} pole of $\Mmix{}=2\,\Re(\mathcal{A}_{n,\,\rm mixed}^{(1)}\cdot \mathcal{A}_n^{(0)*}) \subset \cM^{(1)}_n $ evolves in a non-trivial way from the individual ingredients.
In particular, the \ac{IR} pole of the single-dispersive contribution that will appear again later in~\eqref{eq:IRdivfirstintegrandform} is given by
\begin{align}
     \left(\alpha\,\Mmix{\,pd} \right)\Big|_{{\text{IR div.}}} 
    &= \left( - \frac{\ieik\Mborn}{F^V_\pi(s)} \right) \frac{s}{\pi}\dispint\frac{\D\dpone}{\dpone}\Im \,F^V_\pi(\dpone) \left( \frac{1}{\dpone}+ \frac{s}{\dponesq} + \mathcal{O}\left(\frac{1}{\dponesqc}\right) \right)\,.
\end{align}
Hence, the conversion formula~\eqref{eq:fromCDRtoFDH} needs to be modified accordingly for every value of $\dpone$.
 
\section{Pillar 3: Threshold subtraction}
\label{sec:threshold}
\def\thrs{s_{\rm thrs}}

We now turn our attention to the threshold singularity we first encountered in~\eqref{eq:threshold}.
The problem is that the disperon-photon box in the $pd$ contribution for \eepp{} has a $(s-\dpone)^{-1}$ singularity.
As we are numerically integrating over $\dpone$ from the threshold $\sth<s$, we will hit this singularity.
This is not a new problem.
Indeed, it was already noted when calculating the \ac{HVP} corrections to $s$-channel Bhabha scattering using what we would now call disperon QED~\cite{Kuhn:2008zs}.
The underlying box diagram is the same, except that it gets multiplied with $R(\dpone)$ from~\eqref{eq:Rratio} rather than $\Im\,\Fpi(\dpone)$.
In \cite{Kuhn:2008zs}, the solution was to set $R(\dpone) \to R(\dpone)-R(s)$ in the numerical integration and correct for this analytically, i.e.~they write
\begin{align}
    \dispint\D\dpone\frac{R(\dpone)}{\dpone} \disperonphotonbox =
    \dispint\D\dpone\frac{R(\dpone)-R(s)}{\dpone} \disperonphotonbox + \dispint\D\dpone\frac{R(s)}{\dpone} \disperonphotonbox\,,
    \label{eq:kuhnsubtraction}
\end{align}
where the second integral on the r.h.s~is performed analytically with a regulator.
Since for physical applications only the real part of the product of~\eqref{eq:kuhnsubtraction} and the tree-level amplitude enters, \eqref{eq:kuhnsubtraction} works well if the loop integrals are the only source of imaginary parts.
However, in the case of \eepp{} where the complex \ac{VFF} of the tree-level amplitude contributes further imaginary parts, also the imaginary part of the last integral in~\eqref{eq:kuhnsubtraction} has to be evaluated.
For the real part, this integral is well defined as the behaviour above and below the $s=\dpone$ threshold cancels.
Since the box diagram becomes imaginary only for $\dpone < s$, the principal-value prescription no longer cancels the singularity, and a different method must be used.

In~\cite{Colangelo:2022lzg,Budassi:2024whw} the real and imaginary parts of $\Fpi(\dpone)$ are treated separately.
The two groups both use a subtraction similar to \cite{Kuhn:2008zs} and then either use the analytic regulator for the endpoint divergence~\cite{Colangelo:2022lzg} 
or Cutkosky rules~\cite{Cutkosky:1960sp} to calculate the imaginary part~\cite{Budassi:2024whw}.

Here, we opt for an entirely different approach which promises greater universality by constructing a \ac{CT} for the whole amplitude that can be generalised to more complicated topologies.

We will first present our approach in Section~\ref{sec:Landauanalysis} and calculate the explicit \ac{CT} for \eepp{} in Section~\ref{eq:constrctCT}.
Afterwards, we will discuss its interplay with \ac{IR} divergences in Section~\ref{sec:IRdiv} and provide the generalisation of the \ac{CT} to \eeppg{} (and beyond) in Section~\ref{sec:universalCT}.

\subsection{Landau analysis}\label{sec:Landauanalysis}
To systematise our analysis, we perform a Landau analysis to determine the location of the kinematic singularity on the relevant integral.
For \eepp{}, this is
\begin{align}
    I = \boxdiag{zigzag, line width=1.2pt}{photon} =  \int \frac{[\D k]}{\big[(k-p_1-p_2)^2-s_1\big] \big[k^2-2 k\cdot p_2\big] \big[k^2\big] \big[k^2-2 k\cdot p_4\big]}\,,
    \label{eq:int:ee2uu}
\end{align}
with $p_1^2=p_2^2 = m_e^2$, $(p_1+p_2)^2=s$, $(p_2-p_3)^2=t$ and $p_4^2=m_\pi^2$.
Employing the Landau equations~\cite{Landau:1959fi,Eden:1966dnq} for an $N$-propagator integral
\begin{align}
    \label{eq:landaueq}
    x_i \frac{\partial\F}{\partial x_i} = 0\qquad\forall i \in \{ 1, ... N \} \quad \text{without all } x_i=0\,,
\end{align}
where the $\mathcal{F}$ graph polynomial of~\eqref{eq:int:ee2uu} is given by
\begin{align}
    \F =
        m_e^2 x_1 (x_1+x_4)+m_\pi^2 x_4 (x_1+x_4)+(-t) x_1 x_4
        +\dpone x_2 (x_1+x_2+x_3+x_4)
        -s x_2 x_3\,,
\end{align}
does not disclose a singularity.
In general, a more careful analysis is necessary to find all singularities of Feynman integrals, e.g.~\cite{Fevola:2023kaw}.
To that end, we employ the {\tt PLD.jl} package~\cite{Fevola:2023kaw,Fevola:2023fzn} together with {\tt PLD-Wrapper}~\cite{PLDwrapper}.
This tool enables searches for singularities by allowing for a scaling
\begin{align}
\label{eq:scaling}
    x_i \to \varepsilon^{w_i} x_i \quad \text{with} \quad \varepsilon \to 0\,,
\end{align}
instead of just $x_i = 0$ or $x_i \neq 0$ as in~\eqref{eq:landaueq}.
For the integral in~\eqref{eq:int:ee2uu} we find
\begin{align}
    \vec w = (-1, -1, -1, -3) \quad \text{at} \quad  \dpone = \thrs=  s\,.
\end{align}
Having all $w_i \neq 0$ means that all propagators pinch simultaneously according to~\eqref{eq:scaling}.
Hence, $\dpone = \thrs$ is a singularity of the whole diagram with no contracted propagators (corresponding to setting the corresponding $x_i = 0$).

Let us now study the integral near the singular point using the \ac{MoR}, i.e.~we write $\dpone=\thrs(1-\rho)$ and expand for $\rho\to0$.
By utilising automatised tools like {\tt asy}~\cite{Pak:2010pt,Jantzen:2012mw} or {\tt pySecDec}~\cite{Heinrich:2021dbf}, we find two region vectors
\begin{align}
    \vec v_h = (0,0,0,0)
    \quad\text{and}\quad
    \vec v_s = (-1,-1,-2,-1)\,.
\end{align}
These are defined similarly to the $w_i$ of~\eqref{eq:scaling} as $x_i\to \rho^{v_i} x_i$ and quantify how each propagator will scale in the small parameter $\rho$.
This Feynman parameter space representation can be related to momentum space.
It is easy to see that $\vec v_s$ describes a soft region (with scaling $k\to \rho \, k$) that starts at $\rho^{-1-2\epsilon}$ while the hard region starts at $\rho^{0}$.
Since the logarithmically divergent terms are integrable, 
the \ac{CT} only needs to capture the $\rho^{-1-2\epsilon}$ singular behaviour, i.e.~the soft term.
In momentum space, this can be written as
\begin{align}
    I_s &= \frac{1}{\rho^{1+2\epsilon}}\int\frac{[\D k]}{\big[2k\cdot(p_1+p_2) + s\big] \big[2k\cdot p_2\big] \big[k^2\big] \big[2k\cdot p_4\big]}= \frac1{\dpone}\Big(\frac{s}{\dpone-s-\io}\Big)^{1+2\epsilon}f(s,t,m_e,m_\pi)\,.
    \label{eq:int:ee2uu:ex}
\end{align}
The \ac{MoR} already tells us the dependence on $\dpone-\thrs$, which we have included above.
The sign of $i\delta$ is due to its appearance in the original integral~\eqref{eq:int:ee2uu} as $(\dots -\dpone + i \delta)$.
The additional $1/\dpone$ has been factored out to ensure the convergence of the dispersive integral.
The remaining factor $f(s,t,m_e,m_\pi)$ still needs to be calculated explicitly to construct a \ac{CT}.
While it is possible to calculate this integral directly, it is easier to simply expand the analytic expression for the full box function.
We find
\begin{align}
    \label{eq:fexplicit}
            f = &  \Big(\frac{\mu^2}{\thrs}\Big)^\epsilon \frac{\chi_t }{\chi_t^2 - 1} \frac{1}{m_e m_\pi}\Bigg\{
                \ln (-\chi_t) \Big(\frac{1}{\epsilon }-2 \ln (1-\chi_t^2)\Big)
                 \\&
                + \bigg[ \zeta_2 - \ln (\chi_e)^2 - \ln (\chi_\pi)^2- \text{Li}_2\Big(\chi^2_t\Big)
                 \nonumber \\&
                -\text{Li}_2\Big(1+\chi_e \chi_\pi \chi_t\Big)
                -\text{Li}_2\Big(1+\frac{\chi_t \chi_\pi}{\chi_e}  \Big)
                -\text{Li}_2\Big(1+\frac{\chi_t}{\chi_e \chi_\pi}  \Big)
                -\text{Li}_2\Big(1+\frac{\chi_t \chi_e}{\chi_\pi}  \Big) \bigg]
            \Bigg\}\,, \nonumber
    \end{align}
    where we have introduced the following symbols
\begin{align}
    \chi_e^2 = \frac{1-\sqrt{1-\frac{4m_e^2}{s}}}{1+\sqrt{1-\frac{4m_e^2}{s}}}\,,\quad
    \chi_\pi^2 = \frac{1-\sqrt{1-\frac{4m_\pi^2}{s}}}{1+\sqrt{1-\frac{4m_\pi^2}{s}}}\,,\quad
    \chi_t = \frac{1-\sqrt{\frac{(m_e+m_\pi)^2-t}{(m_e-m_\pi)^2-t}}}{1+\sqrt{\frac{(m_e+m_\pi)^2-t}{(m_e-m_\pi)^2-t}}}\,.
\end{align}
The same analysis shows that all other integrals related to this diagram are at most logarithmically divergent.

\subsection{Constructing the counterterm}\label{eq:constrctCT}
We are now ready to construct the \ac{CT} for the threshold singularity.
Instead of subtracting the numeric function $F(\dpone)$ as in~\eqref{eq:kuhnsubtraction}, we subtract the whole amplitude, i.e.~we write
\begin{align}
    \dispint\D\dpone\frac{F(\dpone)}{\dpone} \disperonphotonbox = \dispint\D\dpone\Bigg(\frac{F(\dpone)}{\dpone}\disperonphotonbox-\frac{F(\thrs)}{\thrs} \, {\rm CT}\Bigg) + \frac{F(\thrs)}{\thrs}\dispint\D\dpone\ {\rm CT}\,.
    \label{eq:oursubtraction}
\end{align}
The \ac{CT} is now simply given by the singular part of the box at $\dpone=\thrs$
\begin{align}
    {\rm CT} = \eqref{eq:int:ee2uu:ex} = \boxdiag{zigzag, line width=1.2pt}{photon} +  \mathcal{O}(\dpone-\thrs)^0\,.
\end{align}
With this, we have for each single-dispersive term in~\eqref{eq:AfullFsQED} a subtraction of the following form
\begin{subequations}
\begin{align}
    \mathcal{A}^{(1)\,pd}_{n,\,\rm mixed} &\supset -\frac{1}{\pi}\dispint\D\dpone\Bigg(
        \frac{\Im \,F^V_\pi(\dpone)}{\dpone} \disperonphotonbox
        - \frac{\Im\, F^V_\pi(s)}{s} \frac{1}{\dpone}\Big(\frac{s}{\dpone-s-\io}\Big)^{1+2\epsilon} f(s,t,m_e,m_\pi)
    \Bigg)\label{eq:counterterm1}\\&\qquad
    - \frac{1}{\pi} \frac{\Im \,F^V_\pi(s)}{s} f(s,t,m_e,m_\pi) \dispint\frac{\D\dpone}{\dpone}\Big(\frac{s}{\dpone-s-\io}\Big)^{1+2\epsilon}\,.
    \label{eq:counterterm2}
\end{align}
\end{subequations}
While~\eqref{eq:counterterm1} will be integrated numerically within the Monte Carlo, the integration of~\eqref{eq:counterterm2} requires our attention.
This integration does not depend on $f$ or $F^V_\pi$.
We perform a substitution $\dpone \to \sth(1+\tau)$ which casts the integral into the form
\begin{align}
    \dispint\frac{\D\dpone}{\dpone}\Big(\frac{\thrs}{\dpone-\thrs-\io}\Big)^{1+2\epsilon}
    = (1-x)^{1+2\epsilon} \int_0^\infty\D \tau\frac{(x+\tau-\io)^{-1-2\epsilon}}{1+\tau}
\end{align}
with $x=1-\thrs/\sth$.
This integral is a well-known hypergeometric function 
\begin{align}
    \pFq{2}{1}{a,b}{c}{1-\alpha} = \frac{\Gamma(c)}{\Gamma(b)\Gamma(c-b)} \int_0^\infty\D \tau \, \tau^{-b+c-1}\ (1+\tau)^{a-c}\ (\tau+\alpha)^{-a} \quad \text{with} \quad \Re \, c > \Re\, b > 0\,.
\end{align}
Using {\tt HypExp}~\cite{Huber:2005yg,Huber:2007dx} we arrive at
\begin{subequations}
\label{eq:intCT}
\begin{align}
    \dispint\frac{\D\dpone}{\dpone}\Big(\frac{\thrs}{\dpone-\thrs}\Big)^{1+2\epsilon}
    &= \frac{\Gamma(1+2\epsilon) }{\Gamma(2+2\epsilon)}(1-x)^{1+2\epsilon}  \pFq{2}{1}{1+2\epsilon,1+2\epsilon}{2+2\epsilon}{1-x+\io}\\
    \label{eq:intCTepsexpanded}
    &= (1-x)^{2\epsilon} \Bigg[
        \ln \frac{1}{x-\io}
        +\epsilon\Big(
            \ln^2\frac{1}{x-\io} - 2\text{Li}_2(1-x+\io)
        \Big)
        +\mathcal{O}(\epsilon^2)
    \Bigg]\,.
\end{align}
\end{subequations}
The $\mathcal{O}(\epsilon)$ part of~\eqref{eq:intCT} is required as it will meet the $1/\epsilon$ (\ac{IR}) pole of $f$.
It is now trivial to assemble the integrated \ac{CT} and implement our threshold treatment~\eqref{eq:oursubtraction} in a Monte Carlo.

Matrix elements that are required for the calculation of the whole threshold \ac{CT} expression are not affected by the regularisation scheme conversion described earlier in Section~\ref{sec:schemeconversion}.
The correction term arising from~\eqref{eq:fromCDRtoFDH} is finite at the threshold.

\subsection{Interplay with IR divergences}\label{sec:IRdiv}
To obtain a physical cross section, the \ac{IR} poles of the virtual amplitude need to cancel against those of the real phase-space integration.
In other words, the \ac{IR} structure of $\Mmix{}$ needs to match what is predicted by \ac{YFS} in~\eqref{eq:YFSfactor}.

We now discuss all \ac{IR}-divergent contributions ($pp$ and $pd$; $dd$ is finite) and how they interact with each other to demonstrate that~\eqref{eq:YFSfactor} is still valid in \ac{FsQED}.
A similar discussion using a photon mass regulator can be found in~\cite{Colangelo:2022lzg,Budassi:2024whw,Gurgone:2025cci} where certain sub-leading effects in the regulator need to be considered.
This is not necessary in our scheme. 

The simplest \ac{IR}-divergent term is the non-dispersive part
\begin{align}
\label{eq:IRdivsqed}
    \alpha\,\Mmix{\, pp} \Big|_{{\text{IR div.}}} = -  \frac{\ieik \vert_{\mathcal{O}(\epsilon^{-1})}\,\Mborn}{F^V_\pi(s)} \,.
\end{align}
It consists of the expected kinematical terms.
One \ac{VFF} of the tree-level result has to be divided out since it is not present in the $pp$ amplitude originating from the dispersion relation~\eqref{eq:dispvff}.
The structure of the divergence of~\eqref{eq:counterterm2} is given by the $\mathcal{O}(\epsilon^0)$ part of the integrated \ac{CT}~\eqref{eq:intCTepsexpanded}. We find
\begin{align}
\label{eq:IRdivpdsecond}
\big(\eqref{eq:counterterm2} \subset \alpha\,\Mmix{\,pd}\big)\Big|_{{\text{IR div.}}}  & = \left( - \frac{\ieik \vert_{\mathcal{O}(\epsilon^{-1})}\,\Mborn}{F^V_\pi(s)} \right) \frac{\Im\, F^V_\pi(s)}{\pi} \ln \frac{1}{x} \,.
\end{align}
In addition to the logarithm, we obtain a form factor mismatch between the tree-level result and the $pd$ amplitude.
The most intricate part is the combination of the $pd$ amplitude and the threshold \ac{CT}. 
Thanks to the subtractive structure of~\eqref{eq:oursubtraction}, we arrive at
\begin{subequations}
\label{eq:IRdivpdfirst}
\begin{align}
\label{eq:IRdivfirstintegrandform}
     \left(\eqref{eq:counterterm1}\subset \alpha\,\Mmix{\,pd} \right)\Big|_{{\text{IR div.}}} 
    &= \left( - \frac{\ieik \vert_{\mathcal{O}(\epsilon^{-1})}\,\Mborn}{F^V_\pi(s)} \right) \frac{s}{\pi}\dispint\frac{\D\dpone}{\dpone} \frac{\Im \,F^V_\pi(s)-\Im \,F^V_\pi(\dpone)}{(s-\dpone)}  \\
    &= \left( - \frac{\ieik \vert_{\mathcal{O}(\epsilon^{-1})}\,\Mborn}{F^V_\pi(s)} \right) \left( - 1 + F^V_\pi(s) - \frac{\Im \,F^V_\pi(s)}{\pi} \ln \frac{1}{x} \right)\,. 
\end{align}
\end{subequations}
The integrand in~\eqref{eq:IRdivfirstintegrandform} is a sum of two terms. 
The one involving $\Im \, F^V_\pi(\dpone)$ is the l.h.s.~of the dispersion relation~\eqref{eq:dispvff} and hence leads to $\propto F^V_\pi(s)$.
The other term, once integrated according to~\eqref{eq:intCT}, will generate the logarithm. 
In the end, we find
\begin{align}
   \alpha\,\Mmix{}\Big|_{{\text{IR div.}}} &=  \alpha\,\Mmix{\,pp}\Big|_{{\text{IR div.}}} + \alpha\,\Mmix{\,pd} \Big|_{{\text{IR div.}}} \notag \\
   &= \eqref{eq:IRdivsqed} + \eqref{eq:IRdivpdsecond} + \eqref{eq:IRdivpdfirst} = -\ieik \vert_{\mathcal{O}(\epsilon^{-1})}\,\Mborn\,.
\end{align}
Hence, we have established~\eqref{eq:YFSfactor} as required.
The amplitude containing the corresponding real corrections does not require the disperon QED framework; it is trivial w.r.t.~the treatment of the \ac{VFF}.

\subsection{Generalising beyond \texorpdfstring{\eepp{}}{e e -> pi pi}}\label{sec:universalCT}
\begin{figure}
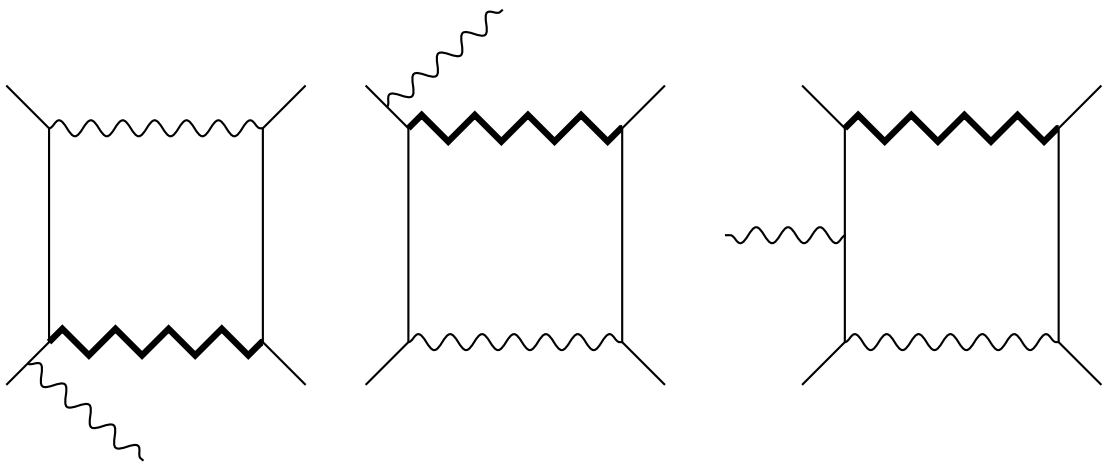

    \centering
    \boxdiagphoton{photon}{zigzag, line width=1.2pt}{2}
    \boxdiagphotontwo{zigzag, line width=1.2pt}{photon}{2}
    \pentagon{zigzag, line width=1.2pt}{photon}{2}
    \caption{Topologies contributing to the threshold singularity in \eeppg{}. Since the photon can be emitted from either the electron or the pion line, we do not use dashed lines to indicate a pion.}
    \label{fig:ee2uug}
\end{figure}

When considering similar topologies for $ee\to\pi\pi\gamma$ as shown in Figure~\ref{fig:ee2uug}, we find that the singularity is at $\thrs=\dpone=(p_1+p_2-p_5)^2$.
Singularities arising from box topologies (the first two of Figure~\ref{fig:ee2uug}) can easily be dealt with through the \ac{CT} for \eepp{}.
When analysing the scaling vector $w_i$ of the pentagon topology (last topology of Figure~\ref{fig:ee2uug})
\begin{align}
    I = \int \frac{[\D k]}{
         \big[(k+p_1+p_2-p_5)^2-\dpone\big]
         \big[k^2+2k\cdot(p_2-p_5)-2p_2\cdot p_5\big]
         \big[k^2+2k\cdot p_4\big]
         \big[k^2\big]
         \big[k^2+2k\cdot p_2\big]
     }\,,
\end{align} 
we find that it has one zero entry.
This indicates that the singularity arises from a subdiagram.
In order to show this, we find the soft region vector for the first non-zero power in $\rho$ 
\begin{align}
     \vec v_s = (-1,0,-1,-2,-1)\,,
 \end{align}
and expand the integral accordingly.
We find
\begin{align}
    I_s = \int \frac{[\D k]}{
        \big[ 2k\cdot(p_1+p_2-p_5) + (p_1+p_2-p_5)^2 \big]
        \big[ -2p_2\cdot p_5 \big]
        \big[ 2k \cdot p_4\big]
        \big[k^2\big]
        \big[ 2k \cdot p_2\big]
    }\,.
\end{align}
The second propagator now no longer depends on $k$ and can therefore be factored out.
Therefore, this integral can be mapped onto the previously calculated \ac{CT}~\eqref{eq:int:ee2uu:ex}.
This means that, apart from momentum shifts in~\eqref{eq:int:ee2uu:ex}, the \ac{CT} also remains unchanged for the pentagon topology.
A similar result can be obtained by first writing the pentagon integral in terms of boxes using Cayley reduction~\cite{Denner:2002ii,Bern:1992em,Bern:1993kr}, in which case the mapping to the box integral~\eqref{eq:int:ee2uu} becomes apparent.

The analysis can be repeated for $ee\to\pi\pi\gamma\gamma$ and finds the same result: the \ac{CT} that was constructed above is universal.
It can be used to treat threshold singularities in all processes (potentially) covered by the disperon QED framework, such as $\tau\to\pi\pi\nu_\tau$ described in FsQED~\cite{Colangelo:2025iad,Colangelo:2025ivq,Cottini:2025bjr}.

To generalise the expression for $f$ and the $\chi_j$ beyond \eepp{} we consider a generic box integral using the notation inspired by~\cite{Ellis:2007qk} but keeping our momentum convention, i.e.
\begin{align}
    I(\tilde{p}^2_1,\tilde{p}^2_2,\tilde{p}^2_3,\tilde{p}^2_4; \tilde{s}_{12},\tilde{s}_{23},m^2_1,m^2_2,m^2_3,m^2_4) = 
    \begin{gathered}
        \begin{tikzpicture}[scale=0.5]
            \draw (-1,1) -- (-2,2) node[left] {$\tilde{p}_1$};
            \draw (-1,-1) -- (-2,-2) node[left] {$\tilde{p}_2$};
            \draw (-1,1) -- (1,1) node[midway, above] {$m_3$};
            \draw (-1,1) -- (-1,-1) node[midway, left] {$m_2$};
            \draw (1,-1) -- (1,1) node[midway, right] {$m_4$};
            \draw (-1,-1) -- (1,-1) node[midway, below] {$m_1$};
            \draw (1,1) -- (2,2) node[right] {$\tilde{p}_3$};
            \draw (1,-1) -- (2,-2) node[right] {$\tilde{p}_4$};
        \end{tikzpicture}
    \end{gathered}
    \,,
\end{align}
where $\tilde{p}_1 + \tilde{p}_2 = \tilde{p}_3 + \tilde{p}_4$, $\tilde{s}_{12} = (\tilde{p}_1 + \tilde{p}_2)^2$ and $\tilde{s}_{23} = (\tilde{p}_2 - \tilde{p}_3)^2$.
In the case of $ee\to\pi\pi\gamma$ with $m_3 = \sqrt{\dpone}$ and $m_1 = 0$, the photon is emitted from or assigned to the $\tilde{p}_1$ or $\tilde{p}_3$ leg or crossed versions of it and $\thrs = \tilde{s}_{12}$.
Hence, the general integral simplifies to
\begin{align}
    &I(m^2_e,\tilde{p}^2_2,\tilde{p}^2_3,m^2_\pi; \tilde{s}_{12} = \thrs,\tilde{s}_{23},0,m^2_e,\dpone,m^2_\pi)  \\
    = &\frac1{\dpone}\Big(\frac{\thrs}{\dpone-\thrs-\io}\Big)^{1+2\epsilon}f(\tilde{p}^2_2,\tilde{p}^2_3,\thrs,\tilde{s}_{23},m_e,m_\pi) +\mathcal{O}(\dpone-\thrs)^0\,, \notag
\end{align}
where $f$ still takes the form~\eqref{eq:fexplicit}, i.e. in the case of $ee\to\pi\pi$
\begin{align}
    f(\tilde{p}^2_2 = m_e^2,\tilde{p}^2_3 = m^2_\pi,\thrs = s,\tilde{s}_{23} = t ,m_e,m_\pi) \longrightarrow f(s,t,m_e,m_\pi) \quad \text{from} \quad \eqref{eq:int:ee2uu:ex}\,,
\end{align}
but the $\chi$ have been generalised
\begin{align}
\chi_e^2 = \frac{1-\sqrt{1-\frac{4m_e^2\,\thrs}{(m_e^2-\tilde{p}_2^2+\thrs)^2}}}{1+\sqrt{1-\frac{4m_e^2\,\thrs}{(m_e^2-\tilde{p}_2^2+\thrs)^2}}}\,,\quad
\chi_\pi^2 = \frac{1-\sqrt{1-\frac{4m_\pi^2\,\thrs}{(m_\pi^2-\tilde{p}_3^2+\thrs)^2}}}{1+\sqrt{1-\frac{4m_\pi^2\,\thrs}{(m_\pi^2-\tilde{p}_3^2+\thrs)^2}}}\,,\quad
\chi_t = \frac{1-\sqrt{\frac{(m_e+m_\pi)^2-\tilde{s}_{23}}{(m_e-m_\pi)^2-\tilde{s}_{23}}}}{1+\sqrt{\frac{(m_e+m_\pi)^2-\tilde{s}_{23}}{(m_e-m_\pi)^2-\tilde{s}_{23}}}}\,.
\end{align}

\section{Phenomenological results}
\label{sec:results}
In addition to the technical results presented in the previous sections, we will now present some phenomenological results for \eepp{} (Section~\ref{sec:results-eepp}) and \eeppg{} (Section~\ref{sec:results-eeppy}) that validate our method.
All raw data and analysis pipelines can be found at~\cite{McMule:data}
\begin{quote}
    \url{https://mule-tools.gitlab.io/user-library/pion-pair/}
\end{quote}
in the corresponding folders named after the scenarios defined later.

In \mcmule{}, the following contributions are available for \eepp{}
\begin{subequations}
    \begin{align}
    \label{eq:dNLOeepp}
    \sigma^{(1)}(ee\to\pi\pi) &\supset \sigma_{\rm ISC}^{(1)} + \sigma_{\rm mixed\,FsQED}^{(1)}\,, \\
    \sigma^{(2)}(ee\to\pi\pi) &\supset \sigma_{\rm ISC}^{(2)} \supset \sigma_{\rm ISC\,VP}^{(2)}\,,
\end{align}
\end{subequations}
where the \ac{VP} contribution at \ac{NNLO}, $\sigma_{\rm ISC\,VP}^{(2)}$, contains only a single \ac{VP} insertion.
Some of these results have been presented before and most of them are not novel. 
We refer to Table~\ref{tab:eepipistatus} for an overview of calculations for $\sigma_{\rm mixed}^{(1)}$ in \ac{FsQED} or with other approximations.
We have compared our result for the virtual corrections of $\sigma_{\rm mixed\,FsQED}^{(1)}$ to \cite{Colangelo:2022lzg}.
The \ac{ISC} \ac{NNLO} corrections have mostly been presented in~\cite{Aliberti:2024fpq} using~\cite{Banerjee:2020rww}.

For \eeppg{}, \mcmule{} contains the necessary ingredients to provide (see also Chapter~\ref{sec:outlook})
\begin{subequations}
\label{eq:dalleeppg}
\begin{align}
    \label{eq:dNLOeeppg}
    \sigma^{(1)}(ee\to\pi\pi\gamma) &\supset \sigma_{\rm ISC}^{(1)} + \sigma_{\rm mixed\,FsQED}^{(1)}\big\vert_{q_e^5 \,q_\pi^3\,+\,{\rm beyond}}\,, \\
    \sigma^{(2)}(ee\to\pi\pi\gamma) &\supset \sigma_{\rm ISC}^{(2)} \supset \sigma_{\rm ISC\,VP}^{(2)}\,.
    \label{eq:dNNLOeeppg}
\end{align}
\end{subequations}
For a definition of the individual contributions we refer to Section~\ref{sec:FsQEDppg}.
By studying the impact of mixed \ac{NLO} corrections 
\begin{align}
\label{eq:defsigma1mixed}
    \sigma^{\rm mixed}_1 = \sigma^{(0)} + 
    \begin{cases}
\eqref{eq:dNLOeepp} & ee\to \pi\pi \\
\eqref{eq:dNLOeeppg} & ee\to \pi\pi\gamma
\end{cases}
\end{align}
in \ac{FsQED}, as well as the effect of resummation of the \ac{VP}, we illustrate the size of contributions that are covered by the disperon \ac{QED} method.
To that end we define
\begin{align}
    \label{eq:thedelta}
    \delta[X] = \frac{\sigma^{\rm ISC}_1 + X}{\sigma^{\rm ISC}_1} - 1\,,\quad \text{where} \quad \sigma^{\rm ISC}_1 = \sigma^{(0)}+\sigma^{(1)}_{\rm ISC}\,,
\end{align}
to show the size of different contributions w.r.t. \ac{LO} combined with \ac{NLO} \ac{ISC} effects.
For completeness, we also show the size of $\sigma^{\rm ISC}_1$ compared to \ac{LO}
\begin{align}
   \label{eq:NLOISCimpact}
    \quad \hat{\delta}[{\sigma^{(1)}_{\rm ISC}}] = \frac{\sigma^{\rm ISC}_1}{\sigma_0} - 1\,,
\end{align}
as well as, where available, the impact on the \ac{NNLO} prediction of using a resummed \ac{VP} compared to a single \ac{VP} insertion
\begin{align}
\label{eq:resumdelta}
    \tilde{\delta}[\Pires] = \frac{\sigma_{\rm ISC\,resummed\,VP}^{(2)}}{\sigma_{\rm ISC\,VP}^{(2)}}-1\,.
\end{align}

\subsection{Results for \texorpdfstring{\eepp{}}{e e -> pi pi}}
\label{sec:results-eepp}
We consider the CMD-like scenario of~\cite{Aliberti:2024fpq} that was described in Section~\ref{sec:RMCLW2}.
We use the pion \ac{VFF} from~\cite{Colangelo:2018mtw}, however we stress that \mcmule{} can deal with any \ac{VFF} that is suitable for \ac{FsQED}.

As already discussed in Section~\ref{sec:RMCLW2}, the mixed corrections only contribute to $C$-odd observables such as $\theta^{\pm}$ and functions thereof. 
As a result, we only show such observables in this work.

\begin{figure}
    \centering
    \includegraphics[width=\linewidth]{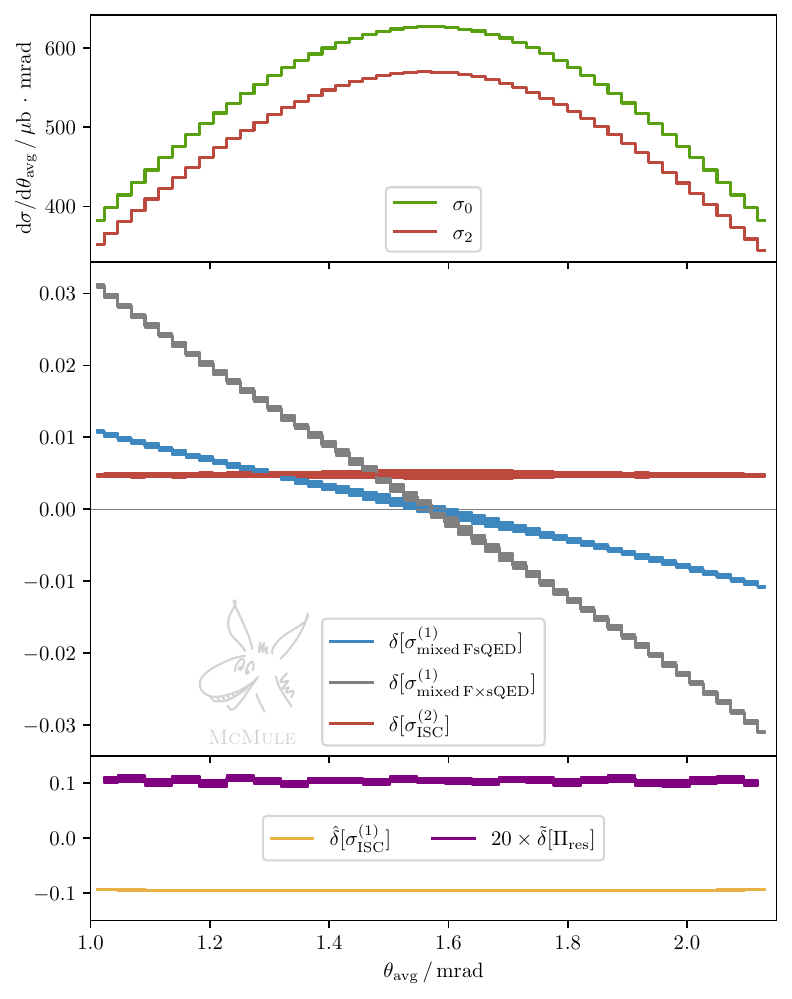}
    \caption{
    The top panel shows the distribution for $\thavg$ defined in~\eqref{eq:thav} for the CMD-like scenario at \ac{LO} and the best prediction within \mcmule{}.
    The other panels show the various $\delta$'s defined before.
    The purple line corresponds to a \ac{NNNLO} effect that results in a $10^{-6}$ effect relative to \ac{LO}.
    }
    \label{fig:thav}
\end{figure}

\begin{figure}
    \centering
    \includegraphics[width=\linewidth]{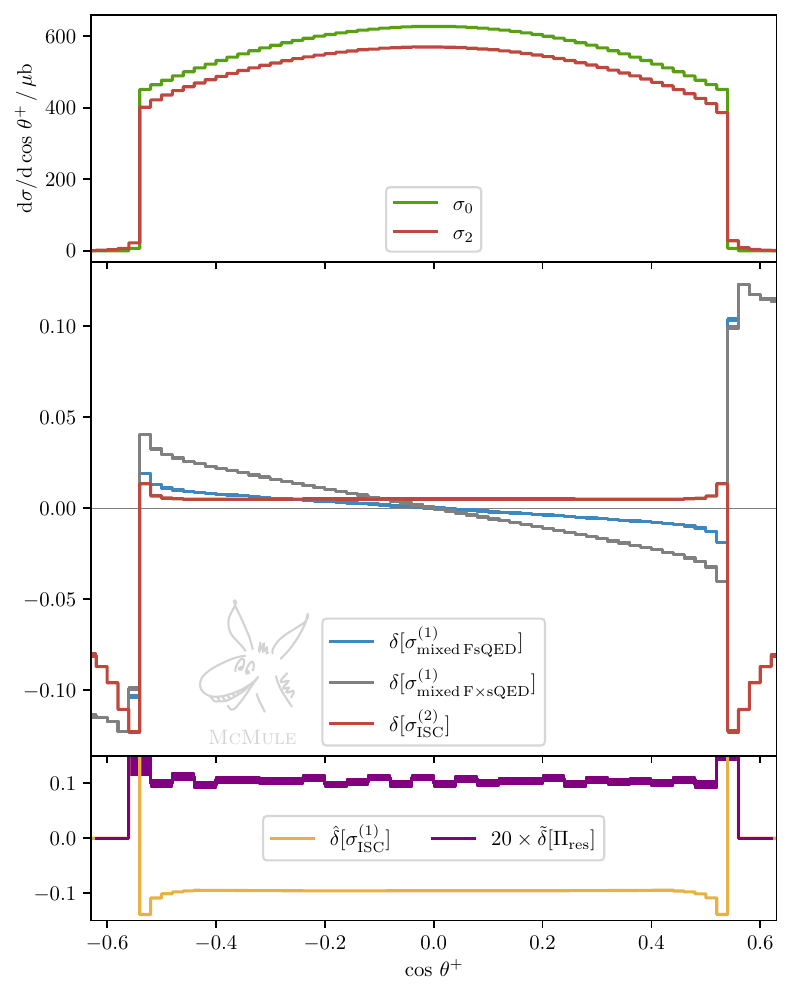}
    \caption{Same plot as in Figure~\ref{fig:thav} but for $\cos\theta^+$.}
    \label{fig:costh}
\end{figure}

Figures~\ref{fig:thav} and~\ref{fig:costh} show the size of different contributions ($\sigma^{(1)}_{\rm mixed\,FsQED},\,\sigma^{(1)}_{\rm mixed\,F{\times}sQED},\,\sigma^{(2)}_{\rm ISC}$) w.r.t.~\ac{NLO} \ac{ISC}.
We show the impact of $\sigma^{(1)}_{\rm mixed\,F{\times}sQED}$ just for illustration.
As expected for \ac{ISC}, the effect of resummation is small because there cannot be an enhancement by resonances.
Hence, these corrections are standard \ac{NNNLO} terms of the order of $10^{-6}$ relative to the \ac{LO}.
The \ac{NLO} \ac{ISC} described by~\eqref{eq:NLOISCimpact} are around~$10\%$, as already observed in~\cite{Aliberti:2024fpq}.

The $\delta$ defined in~\eqref{eq:thedelta} illustrates the importance and symmetry of \ac{NLO} mixed corrections compared to \ac{NNLO} \ac{ISC}.
The \ac{NLO} mixed corrections have a strong asymmetry that depends on the pion description used, and exceed the size of the symmetric \ac{NNLO} \ac{ISC} in the bulk of the distributions. Only at kinematic boundaries, as e.g.~illustrated  with $|\cos\theta^+|\simeq 0.55$  in Figure~\ref{fig:costh}, the \ac{NNLO} terms are of similar size. 

\begin{figure}
    \centering
    \includegraphics{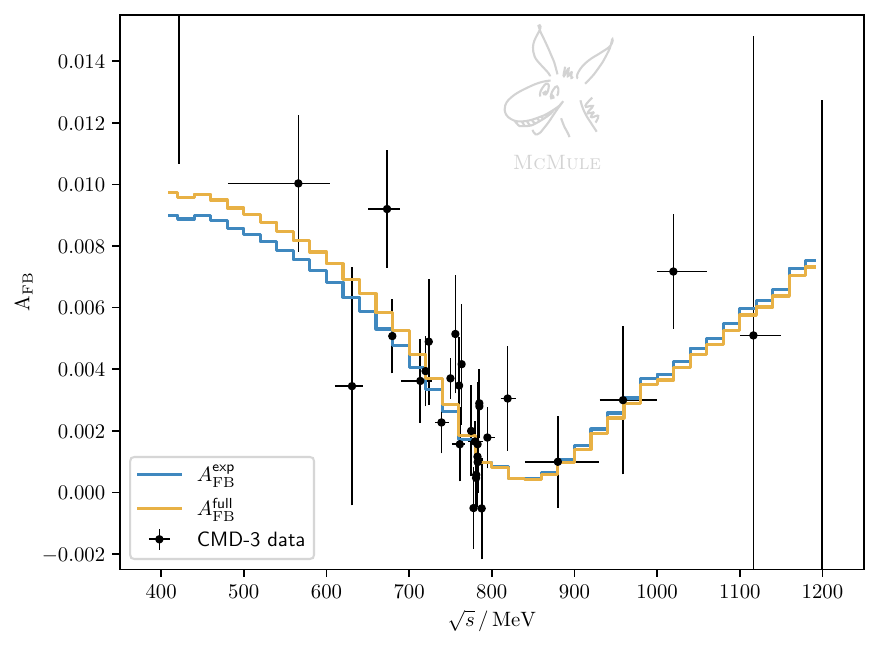}
    \caption{Different versions of the forward-backward charge asymmetry defined in~\eqref{eq:defAFBversions} together with CMD-3 data.
    }
    \label{fig:asym}
\end{figure}

Figure~\ref{fig:asym} shows the asymmetry as a function of $\sqrt{s}$ in the energy range of the CMD-3 experiment, i.e.
\begin{align}
\label{eq:CMDasym}
    A_{\rm FB}(\sqrt{s}) = \frac{\sigma(\sqrt{s})\vert_{\thavg>\frac{\pi}{2}} - \sigma(\sqrt{s})\vert_{\thavg<\frac{\pi}{2}}}{\sigma(\sqrt{s})\vert_{\thavg>\frac{\pi}{2}} + \sigma(\sqrt{s})\vert_{\thavg<\frac{\pi}{2}}}\,.
\end{align}
As an illustration, the CMD-3 measurements~\cite{CMD-3:2023alj,CMD-3:2023rfe} are also shown in Figure~\ref{fig:asym}. This quantity is completely driven by the mixed corrections and the \ac{NNLO} \ac{ISC} contribute only to the denominator.
The absence of the $\rho/\phi$ interference at $\sqrt{s}\simeq m_\phi \approx 1.02\,{\rm GeV}$ in our results is due to its absence in the \ac{VFF} that only considered CMD-2 data~\cite{Colangelo:2018mtw}, where this interference was not visible. 
When expanding~\eqref{eq:CMDasym} in terms of $\alpha$, we can define two versions
\begin{subequations}
\label{eq:defAFBversions}
    \begin{align}
    A^{\rm exp}_{\rm FB}(\sqrt{s}) &= \frac{\sigma_1(\sqrt{s})\vert_{\thavg>\frac{\pi}{2}} - \sigma_1(\sqrt{s})\vert_{\thavg<\frac{\pi}{2}}}{\sigma_0(\sqrt{s})\vert_{\thavg>\frac{\pi}{2}} + \sigma_0(\sqrt{s})\vert_{\thavg<\frac{\pi}{2}}} + \mathcal{O}(\alpha^2)\,, \\
    A^{\rm full}_{\rm FB}(\sqrt{s}) &= \frac{\sigma_1(\sqrt{s})\vert_{\thavg>\frac{\pi}{2}} - \sigma_1(\sqrt{s})\vert_{\thavg<\frac{\pi}{2}}}{\sigma_1(\sqrt{s})\vert_{\thavg>\frac{\pi}{2}} + \sigma_1(\sqrt{s})\vert_{\thavg<\frac{\pi}{2}}}\,.
\end{align}
\end{subequations}
While the first version, $A^{\rm exp}_{\rm FB}(\sqrt{s})$, is a strict expansion in $\alpha$, the second version, $ A^{\rm full}_{\rm FB}(\sqrt{s})$, uses the \ac{NLO} prediction everywhere.
The difference between these versions is the overall normalisation in the denominator. 
This is similar to what was discussed in Section~\ref{sec:perturbative} for $A_{LR}$.
As visible in Figure~\ref{fig:asym}, the different definitions have an impact, in particular for small values of $\sqrt{s}$.

Except for deviations due to different choices of the \ac{VFF}, our result for $A^{\rm full}_{\rm FB}$ agrees with~\cite{Budassi:2024whw}.

\subsection{Results for \texorpdfstring{\eeppg{}}{e e -> pi pi y}}
\label{sec:results-eeppy}
In a first step, we consider the KLOE-like large-angle scenario of~\cite{Aliberti:2024fpq} that was described in Section~\ref{sec:RMCLW2} and present results for the \ac{NLO} mixed corrections in~\eqref{eq:dNLOeeppg}.
To enable comparisons with other codes we use the RadioMonteCarLow~2 pion \ac{VFF}~\cite{Aliberti:2024fpq}.
As we explain in Chapter~\ref{sec:outlook}, the \ac{NNLO} \ac{ISC}~\eqref{eq:dNNLOeeppg} are not yet realised for the pion final state.
In a second step, we also consider the other radiative-return scenarios that were studied in~\cite{Aliberti:2024fpq}.

In general, the $\sigma_{\rm mixed\,FsQED}^{(1)}\big\vert_{q_e^5 \,q_\pi^3}$ contribution is again $C$-odd.
The contributions that go beyond that, $\sigma_{\rm mixed\,FsQED}^{(1)}\big\vert_{\rm{beyond}}$, however, contribute to all observables.

\subsubsection{KLOE-like large-angle scenario}
\begin{figure}
    \centering
    \subfloat[
        Distribution for $\thavg$ defined in~\eqref{eq:thav}.
        ]{\includegraphics[width=0.8\textwidth]{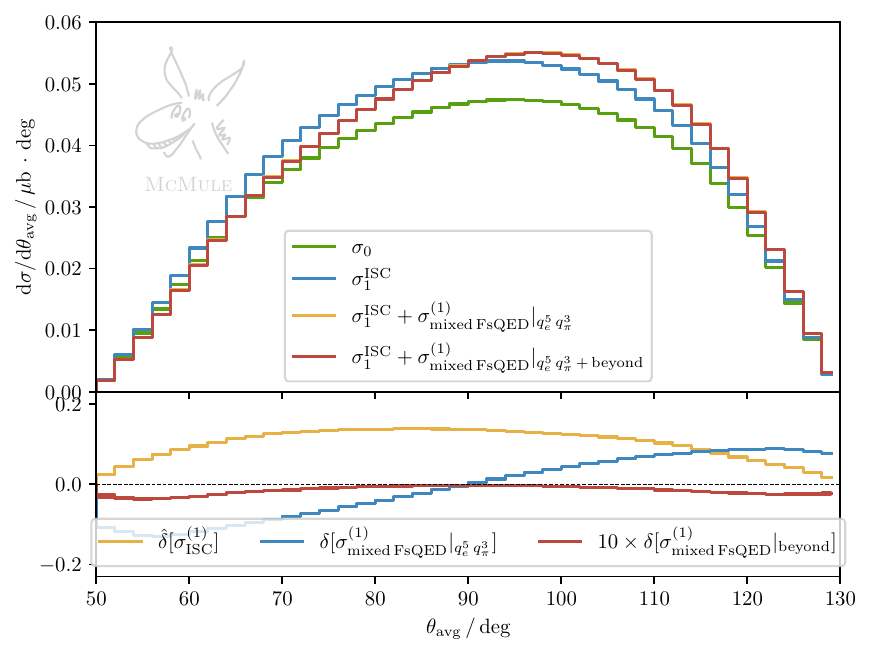}\label{fig:kloe-la-thav}}\\
    \subfloat[
    Distribution for $M_{\pi\pi}$ defined in~\eqref{cut:KLOE-LA-mass}.
    We do not show the effect of $\sigma_{\rm mixed\,FsQED}^{(1)}\big\vert_{q_e^5 \,q_\pi^3}$ in the second panel as it is zero.
    ]{\includegraphics[width=0.8\textwidth]{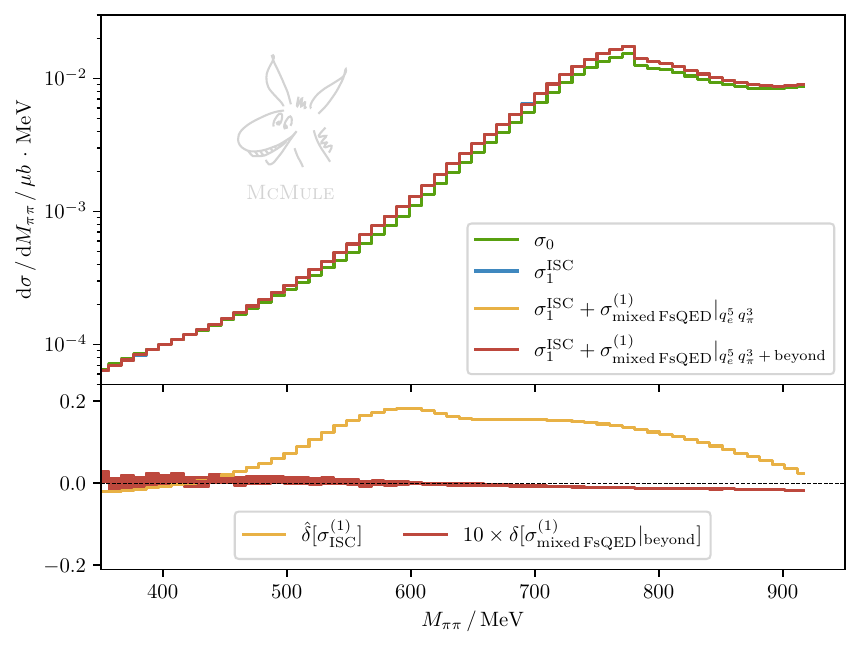}\label{fig:kloe-la-mxx}}
    \caption{
    Results for the KLOE-like large-angle scenario.
    The top panels show distributions for various contributions.
    Given the smallness of $\sigma_{\rm mixed\,FsQED}^{(1)}\big\vert_{\rm beyond}$ (see Table~\ref{tab:impactbeyond}), the red curve overlaps the blue one.
    The bottom panels show some of the $\delta$'s defined above.
    }
    \label{fig:kloe-la-ppg}
\end{figure}

In Figure~\ref{fig:kloe-la-ppg}, we show distributions for the KLOE-like large-angle scenario with cuts given in~\eqref{mcc:cutKLOE-la} for $\thavg$ (Figure~\ref{fig:kloe-la-thav}) and $M_{\pi\pi}$ (Figure~\ref{fig:kloe-la-mxx}).

A visible difference to \eepp{}'s Figure~\ref{fig:thav} is that here in Figure~\ref{fig:kloe-la-thav} the differential cross section in the upper panel is clearly not symmetric w.r.t. $\thavg = \pi/2$.
For \eepp{}, the asymmetry introduced by the mixed \ac{NLO} contributions was barely visible.
For \eeppg{} however, also the \ac{LO} has mixed and \ac{FSC} effects that are not symmetric.

The \ac{NLO} \ac{ISC} compared to the full \ac{LO} reach up to $15-20\%$.
For $\thavg$ in Figure~\ref{fig:kloe-la-thav}, the \ac{NLO} mixed contributions are up to around $15\%$ compared to the \ac{NLO} \ac{ISC} and clearly change the shape of the distribution.
We have already mentioned this before in Section~\ref{sec:RMCLW2} in the context of the RadioMonteCarLow 2 comparison plots of~\cite{Aliberti:2024fpq}.
For this KLOE scenario, mixed corrections
cannot be neglected, and hence, must be included in the best possible way.
It is reassuring to see, however, that
the huge impact stems from the comparatively better controlled contribution
$\sigma_{\rm mixed\,FsQED}^{(1)}\big\vert_{q_e^5 \,q_\pi^3}$ 
and not from $\sigma_{\rm mixed\,FsQED}^{(1)}\big\vert_{\rm{beyond}}$.
In fact, the impact of the latter, shown relative to the \ac{NLO} \ac{ISC}, has to be multiplied by a factor of $10$ in order for its shape to become visible.
We collect its impact on the total cross section for different scenarios in Table~\ref{tab:impactbeyond}.
Although
$\sigma_{\rm mixed\,FsQED}^{(1)}\big\vert_{\rm beyond}$
is only an estimate of the more complicated $q_e^4 q_\pi^4$ contributions, its smallness provides a useful indication that these contributions are unlikely to be overly large.
However, in the KLOE-like large-angle scenario, the contributions that cannot be calculated reliably ($q_e^4 q_\pi^4$ and higher powers in $q_\pi$), reach the $0.1\%$ level. 
This limits the achievable theoretical precision to the sub-percent level and therefore challenges the precision demands listed in Table~\ref{tab:experiments}.

The same observations made above are also true for $M_{\pi\pi}$ in Figure~\ref{fig:kloe-la-mxx}, except that, given the $C$ symmetry, $\sigma_{\rm mixed\,FsQED}^{(1)}\big\vert_{q_e^5 \,q_\pi^3}$ vanishes.
Hence, we do not show it in the plot.

\begin{table}[]
\centering
\begin{tabular}{p{4.5cm} p{2.8cm} p{2.5cm} p{2.2cm}p{1.9cm}}
\toprule
 & KLOE-like \newline large-angle    & KLOE-like \newline small-angle    & BESIII-like & B           \\
 \midrule
$
\delta[\sigma_{\rm mixed\,FsQED}^{(1)}\big\vert_{{\rm beyond}\,(q_e^4\,q_\pi^4)}]$  & $-1.122(3)\cdot 10^{-3}$ & $-2.66(1)\cdot 10^{-5}$ & $-1.4(3)\cdot 10^{-6}$&$-3(4)\cdot 10^{-8}$
 \\
\bottomrule
\end{tabular}
\caption{
Impact of $\sigma_{\rm mixed\,FsQED}^{(1)}\big\vert_{{\rm beyond}\,(q_e^4\,q_\pi^4)}$ for the total cross section for different scenarios.}
\label{tab:impactbeyond}
\end{table}

\subsubsection{KLOE-like small-angle scenario}
Also the KLOE-like small-angle has $\sqrt{s}=1.02\,{\rm GeV}$.
However, the photon is not directly detected. 
The angle $\theta_{\widetilde\gamma}$ associated with the `untagged' photon momentum $\vec{p}_{\widetilde\gamma}\equiv -(\vec{p}_{+}+\vec{p}_{-})$ is assumed to be small w.r.t.\ the beam.
More precisely, the cuts we apply are (see also the previously defined scenarios in Section~\ref{sec:RMCLW2})
\newcommand{\vp}{\mathsf{p}}
\begin{subequations}
\begin{align} \label{eq:kloesa-cuts}
& \theta_{\widetilde\gamma}\le 15^\circ \quad \mbox{or} \quad \theta_{\widetilde\gamma}>165^\circ \, ,\\
& 0.35\,\GeV^2 \le M_{\pi\pi}^2 \le 0.95\,\GeV^2\, , \\
& 50^\circ\le\theta^\pm\le 130^\circ\, , \\
& |\vp^z_\pm| > 90 \,{\rm MeV} \quad \mbox{or} \quad \vp^\perp_\pm > 160 \, {\rm MeV} \, .
\end{align}
\end{subequations}
In Figure~\ref{fig:kloe-sa-ppg}, we show results for  $\thavg$ (Figure~\ref{fig:kloe-sa-thav}) and  $\vp^z_+$ (Figure~\ref{fig:kloe-sa-pz}).
Given their small size (see Table~\ref{tab:impactbeyond}), we no longer show the impact of
$\sigma_{\rm mixed\,FsQED}^{(1)}\big\vert_{\rm beyond}$
explicitly.
Also the impact of \ac{NLO} \ac{ISC} and $\sigma_{\rm mixed\,FsQED}^{(1)}\big\vert_{q_e^5 \,q_\pi^3}$  is significantly larger for the KLOE-like large-angle scenario compared to the plots in Figure~\ref{fig:kloe-sa-ppg}.
In Figure~\ref{fig:kloe-sa-pz} we observe an enhancement of the \ac{NLO} \ac{ISC} effects for large $\vp^z_+$ due to large soft logarithms (see also Section~\ref{sec:perturbativeQED}).
In fact, the effect peaks at $-25\%$ w.r.t. \ac{LO}.

\begin{figure}
    \centering
    \subfloat[
        Distribution for $\thavg$ defined in~\eqref{eq:thav}.
        ]{\includegraphics[width=0.8\textwidth]{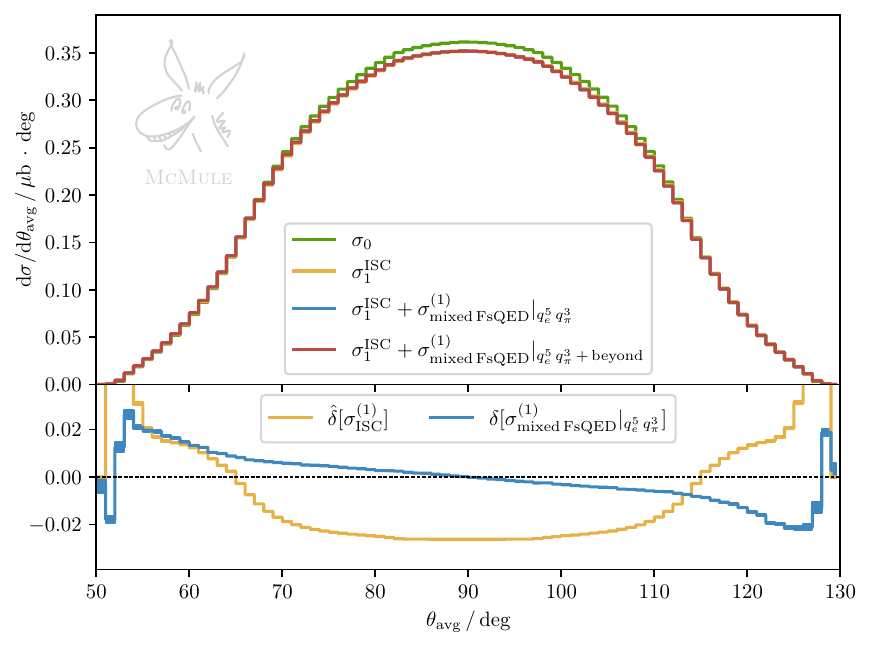}\label{fig:kloe-sa-thav}}\\
    \subfloat[
    Distribution for $\vp^z_+$ defined in Section~\ref{sec:RMCLW2}.
    We do not show the effect of $\sigma_{\rm mixed\,FsQED}^{(1)}\big\vert_{q_e^5 \,q_\pi^3}$ in the second panel as it is zero.
    ]{\includegraphics[width=0.8\textwidth]{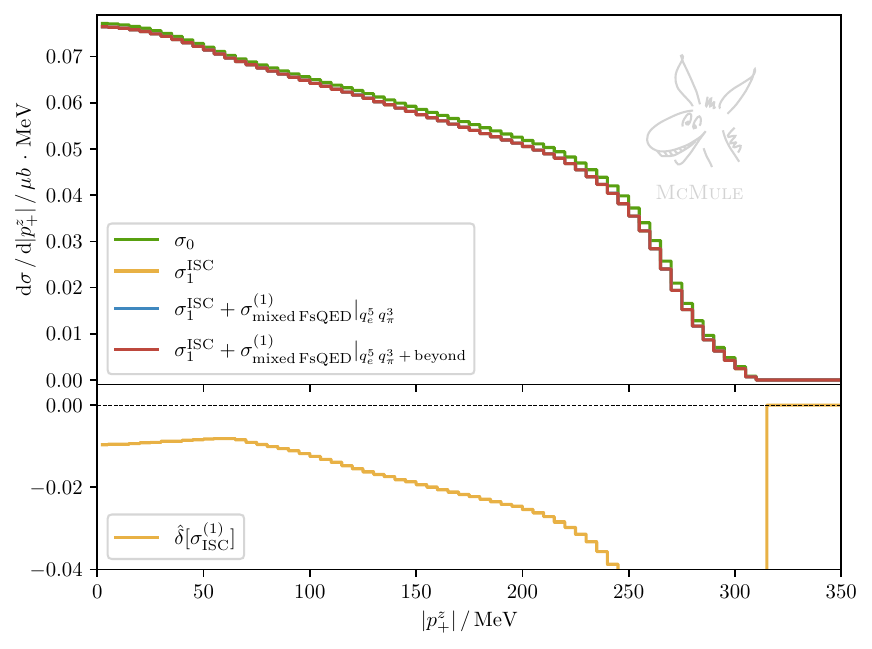}\label{fig:kloe-sa-pz}}
    \caption{
    Results for the KLOE-like small-angle scenario.
    The top panels show distributions for various contributions.
     Given the smallness of $\sigma_{\rm mixed\,FsQED}^{(1)}\big\vert_{\rm beyond}$ (see Table~\ref{tab:impactbeyond}), the red curve overlaps the blue one.
    The bottom panels show some of the $\delta$'s defined above.
    The tiny effect of $\sigma_{\rm mixed\,FsQED}^{(1)}\big\vert_{\rm beyond}$ is not shown explicitly in the lower panels.
    }
    \label{fig:kloe-sa-ppg}
\end{figure}

\subsubsection{BESIII-like scenario}
In this scenario we increase the energy to $\sqrt{s}=4\,\GeV$. 
In order to detect a charged pion or photon, they have to pass the selection cuts 
\begin{subequations}
\begin{align}\label{mcc:bescut}
&|\cos \theta^{\pm}|<0.93& &\mbox{and}&  &\vp_{\pm}^\perp >300\,{\rm MeV}\, ,& \\
& \big(|\cos\theta_\gamma| < 0.8 \ \mbox{and}\ E_\gamma > 25\,{\rm MeV}\big)&  &\mbox{or}& 
&\big(0.86 < |\cos \theta_\gamma| < 0.92\ \mbox{and} \ E_\gamma > 50\,{\rm MeV}\big)\,,
\label{eq:differentBEScut}
\end{align}
\end{subequations}
where the cuts on the photon cover regions both close to the beam axis and at larger angles.
In addition, we require that precisely one such photon has $E_\gamma \ge 400\,{\rm MeV}$.
We denote the most energetic photon passing the cut by $\gamma^{(h)}$.

\begin{figure}
    \centering
    \subfloat[
        Distribution for $\thavg$ defined in~\eqref{eq:thav}.
        ]{\includegraphics[width=0.8\textwidth]{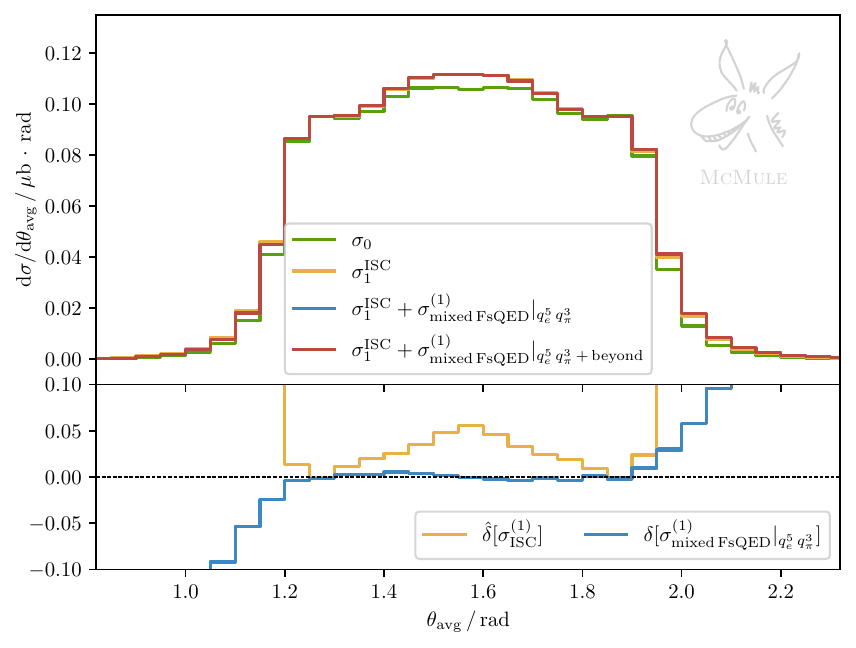}\label{fig:bes-thav}}\\
    \subfloat[
    Distribution for $\cos\theta_{\gamma^{(h)}}$.
    We do not show the effect of $\sigma_{\rm mixed\,FsQED}^{(1)}\big\vert_{q_e^5 \,q_\pi^3}$ in the second panel as it is zero.
    ]{\includegraphics[width=0.8\textwidth]{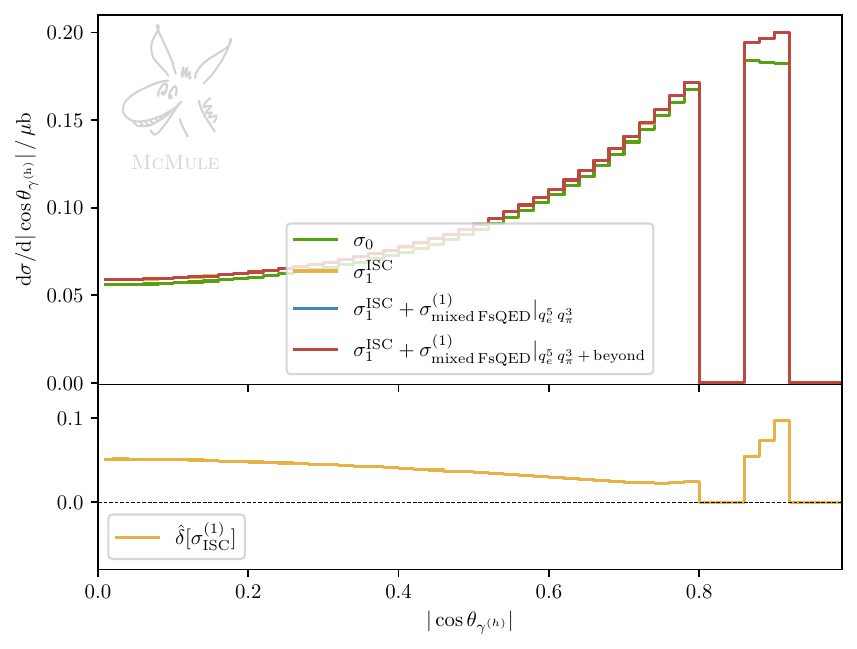}\label{fig:bes-cthg}}
    \caption{
    Results for the BESIII-like scenario.
    The top panels show distributions for various contributions.
    Given the smallness of $\sigma_{\rm mixed\,FsQED}^{(1)}\big\vert_{\rm beyond}$ (see Table~\ref{tab:impactbeyond}), the red curve overlaps the blue one.
    The bottom panels show some of the $\delta$'s defined above.
    The tiny effect of $\sigma_{\rm mixed\,FsQED}^{(1)}\big\vert_{\rm beyond}$ is not shown explicitly in the lower panels.
    }
    \label{fig:bes-ppg}
\end{figure}

In Figure~\ref{fig:bes-ppg}, we show results for  $\thavg$ (Figure~\ref{fig:bes-thav}) and  $\cos\theta_{\gamma^{(h)}}$ (Figure~\ref{fig:bes-cthg}).
For  $\thavg$ in Figure~\ref{fig:bes-thav}, both the impact of \ac{NLO} \ac{ISC} effects as well as $\sigma_{\rm mixed\,FsQED}^{(1)}\big\vert_{q_e^5 \,q_\pi^3}$ is relatively small for the bulk of the phase space, but much larger in some corners.
The effect of the two different cuts on photon detection~\eqref{eq:differentBEScut} is well visible in Figure~\ref{fig:bes-cthg}.

\subsubsection{B scenario}
This scenario is inspired by $B$ factories hosting experiments like Belle~II and BaBar with an energy of $\sqrt{s}=10\,{\rm GeV}$.
We impose the cuts
\begin{subequations}
\begin{align}\label{eq:Bcut}
&0.65\,{\rm rad}\le\theta^\pm\le 2.75\,{\rm rad}&  &\mbox{and}& &\vp_\pm > 1\,{\rm GeV}\, ,& \\
&0.6\,{\rm rad}\le\theta_\gamma\le 2.7\,{\rm rad}&  &\mbox{and}& &E_\gamma>3\,{\rm GeV}\, ,& \label{eq:Bcuty}
\end{align}
where~\eqref{eq:Bcuty} is to be understood as requiring at least one such photon.
Furthermore, introducing $M_{\pi\pi\gamma}^2\equiv(p_+ + p_- + p_{\gamma^{(h)}})^2$ we require
\begin{align}
&\theta_{\gamma^{(h)},\widetilde\gamma} = 
\sphericalangle(\vec{p}_{\gamma^{(h)}},\vec{p}_{\widetilde\gamma}) < 0.3\,{\rm rad}&  
&\mbox{and}& &M_{\pi\pi\gamma} > 8\,{\rm GeV}\, .& \label{eq:Bcuth}
\end{align}
\end{subequations}
The second cut in \eqref{eq:Bcuth} is to suppress secondary photons.

\begin{figure}
    \centering
    \subfloat[
        Distribution for $\theta_+$.
        ]{\includegraphics[width=0.8\textwidth]{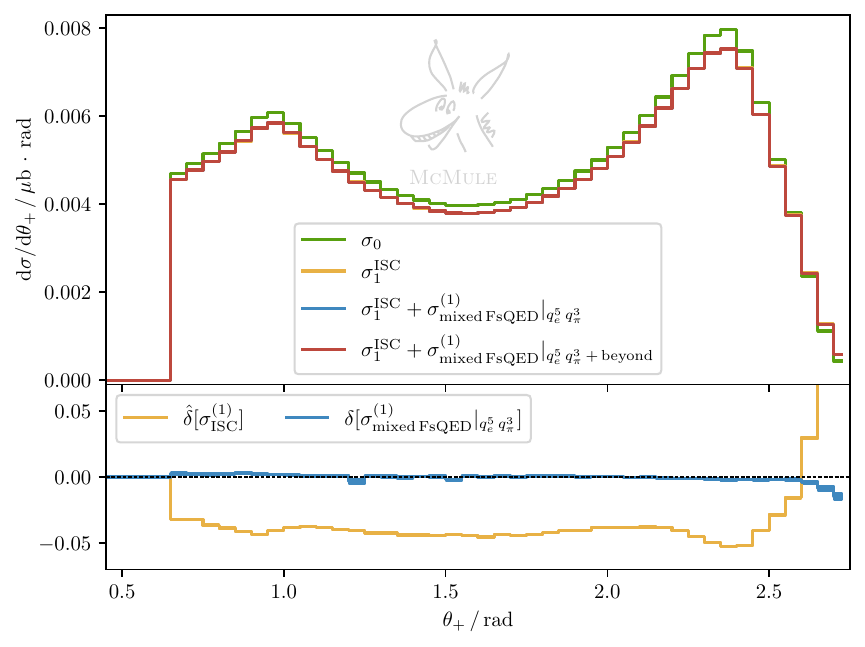}\label{fig:b-th}}\\
    \subfloat[
    Distribution for $M_{\pi\pi}$ in the region relevant for extracting $|F^V_\pi|^2$.
    We do not show the effect of $\sigma_{\rm mixed\,FsQED}^{(1)}\big\vert_{q_e^5 \,q_\pi^3}$ in the second panel as it is zero.
    ]{\includegraphics[width=0.8\textwidth]{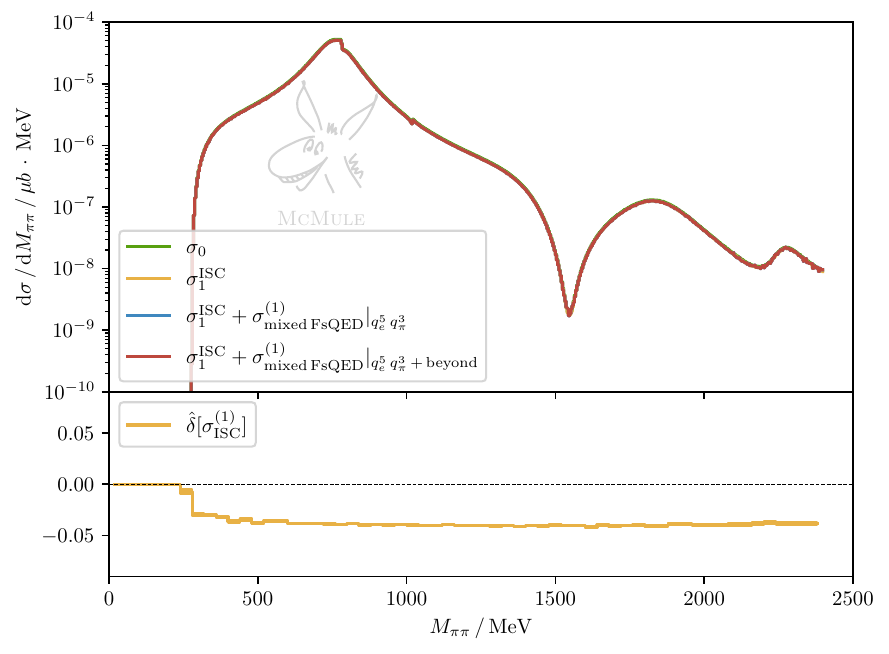}\label{fig:b-mxx}}
    \caption{
    Results for the B scenario.
    The top panels show distributions for various contributions.
    Given the smallness of $\sigma_{\rm mixed\,FsQED}^{(1)}\big\vert_{\rm beyond}$ (see Table~\ref{tab:impactbeyond}), the red curve overlaps the blue one.
    The bottom panels show some of the $\delta$'s defined above.
    The tiny effect of $\sigma_{\rm mixed\,FsQED}^{(1)}\big\vert_{\rm beyond}$ is not shown explicitly in the lower panels.
    }
    \label{fig:b-ppg}
\end{figure}

In Figure~\ref{fig:b-ppg}, we show results for  $\theta_+$ (Figure~\ref{fig:b-th}) and  $M_{\pi\pi}$ (Figure~\ref{fig:b-mxx}).

Figure~\ref{fig:b-th} illustrates an important lesson for experiments operating at higher energies: final state radiation effects (that are \ac{FSC} but also partially mixed corrections) are strongly suppressed w.r.t. radiation from the initial state.
Part of this suppression is due to the enhancement of initial-state collinear emission (see also Section~\ref{sec:perturbativeQED}). 
However, a much larger effect is the form-factor suppression. 
In the case of final-state radiation, the \ac{VFF} is evaluated at $q^2=s$, whereas in the case of initial-state radiation, the typical $q^2$ is considerably smaller.
The sharp fall of $F^V_\pi(q^2)$ with increasing $q^2$ (see also Figure~\ref{fig-fpiyears}) therefore leads to a strong dominance of initial-state radiation relative to final-state radiation.

Figure~\ref{fig:b-mxx} shows $M_{\pi\pi}$ where properties of the pion \ac{VFF} are best visible.
The bin width in the top panel is small enough to resolve the different resonances that can also be seen for $|F^V_\pi|^2$ itself in Figure~\ref{fig-fpiyears} as well as in the CMD-3 data shown in Figure~\ref{fig:asym}.

\subsubsection{Direct next steps}
\label{sec:direct-next-steps}
Triggered by the ongoing RadioMonteCarLow~2 effort, several Monte Carlo codes are actively working towards improved predictions for $ee\to\pi\pi\gamma$ (see Table~\ref{tab:eepipistatus}).
As mentioned before, comparing \mcmule{}'s physics-motivated subset of the mixed \ac{NLO} corrections in \ac{FsQED} with a calculation of the full set of mixed corrections, including effects that cannot be reliably calculated in \ac{FsQED}, will provide a lower estimate of the theory uncertainty associated to \eeppg{}.
The negligible size of $\sigma_{\rm mixed\,FsQED}^{(1)}\big\vert_{\rm beyond}$ may be taken as an indication that this difference is expected to be small.

However, at the time of writing, such a physics comparison has not yet been performed.
One challenge in this comparison is that other Monte Carlo codes~\cite{CarloniCalame:2026hhy,PetitRosas:2026iuq,BY:2026ppg} use a different classification of the contributions in \eeppg{} than the one presented in Section~\ref{sec:FsQEDppg}. 
In their approach, such a different grouping is possible because the contributions are defined w.r.t. an already \ac{IR}-finite quantity~\cite{Kollatzsch:Torino2026discussion}, namely their existing calculation in \ac{FxsQED}.

As already mentioned, potential differences for the mixed corrections at \ac{NLO} as well as between the \ac{NNLO} \ac{ISC} contributions and \textsc{BabaYaga@NLO}'s \ac{NLO}+\ac{PS}~\cite{Budassi:2026lmr}, will provide valuable insights.
They will also help define the next steps towards improving predictions for \eeppg{}, as required by the experiments (see Table~\ref{tab:experiments}).

%% file: chapter/04-outlook.tex
\label{sec:outlook}
The methods developed throughout this thesis have opened new directions for \mcmule{}.
\begin{tikzpicture}[remember picture,overlay,shift=(current page.north west)]
\begin{scope}[x={(current page.north east)},y={(current page.south west)}]
\node [overlay,remember picture] at (0.69,0.15)
{\includegraphics[width=0.5\textwidth]{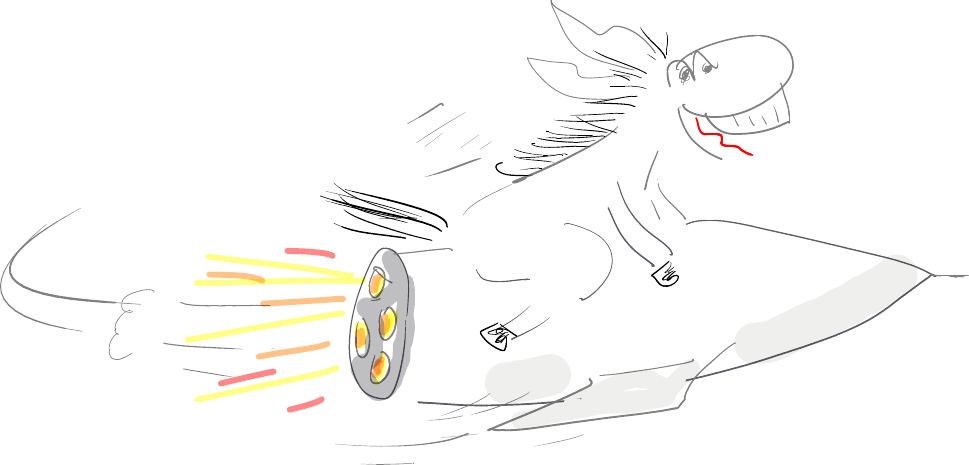}};
\end{scope}
\end{tikzpicture}

\begin{itemize}
    \item Chapter~\ref{chap:EW} took the first step towards realising \ac{EW} effects in a Monte Carlo tool capable of meeting the precision requirements of MOLLER.
    \item Chapter~\ref{chap:hadrons} developed a method to efficiently include complicated (hadronic) input in higher-order calculations in a Monte Carlo code.
\end{itemize}
At the time of writing, further refinements and applications of these methods are already underway. 
Together with the ongoing efforts of the \mcmule{} team to advance other aspects of the framework, they prepare \mcmule{} for the demands of the intensity and precision frontiers in the decades to come. 
\\

In this chapter, we comment on further applications and extensions of the methods developed.

\section*{Pushing precision QED}
As emphasised throughout this work, the next \ac{QED} precision goals for \mcmule{} are \ac{NNLO} for $2\to 3$ (based on~\cite{Badger:2023xtl,Badger:2023mgf}), which is a subset of \ac{NNNLO} for $2\to 2$ (further based on~\cite{Fael:2022rgm,Crisanti:2026luo}).
In a first step, this will be realised for \ac{ISC}, i.e. $e e \to \gamma^* \gamma$ and $e e \to \gamma^*$, where the off-shell $\gamma^*$ is attached to a muon current (and potentially crossed to $\mu e \to \mu e$ to explore the impacts for MUonE in the case of $e e \to \gamma^*$).
In a second step, the contributions are implemented into the framework described before in Section~\ref{sec:othertargets}, where they are part of the leptonic tensor and can be combined with any current.
This will provide the \ac{ISC} for $ee\to \pi\pi(\gamma)$.

For all these efforts, disperon \ac{QED} realises the (potentially resummed) (H)VP contributions, i.e.
\begin{subequations}
\begin{align}
    \begin{gathered}
    \begin{tikzpicture}[scale=0.5]
        \draw (0,0) -- (-1,1);
        \draw (0,0) -- (-1,-1);
        \draw[photon] (0,0) -- (1,0) node[right] {$*$}; 
        \draw[photon] (-0.5,-0.5) -- (0,-1) ;
        \draw[photon] (-0.8,-0.8) -- (-0.8,0.8);
        \fill[gray] (-0.8,0) circle (0.3);
    \end{tikzpicture}
    \end{gathered}
    \,&\subset\, \Amp{n}{2}(ee\to \gamma^* \gamma)\,, \\
       \begin{gathered}
    \begin{tikzpicture}[scale=0.5]
        \draw (-2,1) -- (-1,1) -- (-1,-1) -- (-2,-1);
        \draw[thick] (2,1) -- (1,1) -- (1,-1) -- (2,-1);
        \draw[photon] (-1,1) -- (1,1) ;
        \draw[photon] (-1,0) -- (-2,0) ;
        \draw[photon] (-1,-1) -- (1,-1) ;
        \fill[gray] (0,1) circle (0.3);
    \end{tikzpicture}
    \end{gathered}\,&\subset\, \Amp{n}{2}(ee\to \mu \mu \gamma)\,, \\
    \begin{gathered}
    \begin{tikzpicture}[scale=0.5]
        \draw (-2,1) -- (-1,1) -- (-1,-1) -- (-2,-1);
        \draw[thick] (2,1) -- (1,1) -- (1,-1) -- (2,-1);
        \draw[photon] (-1,1) -- (1,1) ;
        \draw[photon] (-1,-1) -- (1,-1) ;
        \fill[gray] (0,1) circle (0.3);
        \fill[gray] (0,-1) circle (0.3);
    \end{tikzpicture}
    \end{gathered}
    +
    \begin{gathered}
    \begin{tikzpicture}[scale=0.5]
        \draw (-2,1) -- (-1,1) -- (-1,-1) -- (-2,-1);
        \draw[thick] (2,1) -- (1,1) -- (1,-1) -- (2,-1);
        \draw[photon] (-1,1) -- (1,1) ;
        \draw[photon] (-1,-1) -- (1,-1) ;
        \draw[photon] (-1,0) -- (1,0) ;
        \fill[gray] (0,1) circle (0.3);
    \end{tikzpicture}
    \end{gathered} \,&\subset\, \Amp{n}{3}(ee\to \mu \mu)\,,
    \label{eq:NNNLONF}
\end{align}
\end{subequations}
where the second diagram in~\eqref{eq:NNNLONF} requires an extension of the method to two loops.
As we will comment below, disperon \ac{QED} could also help to realise \ac{HLbL} contributions.

\section*{Exploiting disperon QED further}
\label{sec:expanddisperonQED}
Disperon \ac{QED} is a method with a wide range of
applicability.
This generality is its main strength.
Instead of addressing complicated numerical input on a case-by-case basis, our approach exploits the availability of
general tools and concepts, and provides a versatile tool that renders many computations feasible.
As a result, a broad range of further applications becomes accessible.

\begin{itemize}
    \item \textbf{Kaons} The disperon \ac{QED} method has successfully been applied to \mbox{$ee\to\pi\pi(\gamma)$}~\cite{Fang:2025mhn,Fang:2026naz}, the processes that played a central role in our discussion of the muon $(g-2)$ puzzle in Section~\ref{sec:muongm2puzzle}.
However, the tensions shown in Figure~\ref{fig:summary_plot_final} also stem from $ee\to K^+ K^-(\gamma)$, e.g.~\cite{BaBar:2015lgl,Kozyrev:2017agm,Stamen:2022uqh,BESIII:2026uvs}.
A description of this process at the same level of precision as for $ee\to\pi\pi(\gamma)$ is still missing and highly demanded~\cite{BESIII:2026uvs,Wang:2026kaons}.
Since kaons should behave in a similar way as pions w.r.t. their Compton tensor decomposition, \mbox{$ee\to K^+K^-(\gamma)$} in \ac{FsQED} provides a natural next application of disperon \ac{QED}.
\item \textbf{Protons} At the beginning of Chapter~\ref{chap:hadrons}, lepton-proton scattering was highlighted as an example of a process where hadronic effects and higher-order \ac{QED} corrections must be combined.
As in \mbox{$ee\to \pi\pi(\gamma)$}, the \ac{NLO} mixed corrections (the so-called \ac{TPE} contributions) for $\ell p \to \ell p$ involve form factors (or more-complicated hadronic objects) with a dependence on the loop momentum.
In \mcmule{}~\cite{Engel:2023arz}, the form factors describing the elastic \ac{TPE} (without excitations in the intermediate state)
are currently modelled through a simple dipole ansatz, whose structure resembles that of a propagator, similar to the use of \ac{GVMD} for pions.
With disperon \ac{QED}, any form factor could be used.
Additionally, given the more complicated structure of the proton Compton tensor (for a brief overview, see~\cite{Fang:2025mhn} and references therein), there are additional dispersion relations that have to be taken into account, e.g.~\cite{Tomalak:2014sva,Blunden:2017nby}.
They can be realised within \mcmule{} through disperon \ac{QED}.
\item \textbf{Effects beyond the pion pole} As mentioned in Section~\ref{sec:ComptonTensor}, contributions in $ee\to\pi\pi$ that go beyond the pion-pole approximation are known~\cite{Hoferichter:2013ama,Colangelo:2015ama,Hoferichter:2019nlq}, but too complicated for a phenomenological application~\cite{Hoferichter:2025rescatteringpp}.
Although these effects are expected to be small for $ee\to\pi\pi$, as suggested for example by the good agreement with experimental data shown in Figure~\ref{fig:asym}, this process provides a useful test case for the more complicated $ee\to\pi\pi\gamma$.
If these contributions, or approximations of them, can be formulated in a suitable way, they can be treated directly with disperon \ac{QED}. 
\item \textbf{\ac{HLbL} effects} 
By introducing Feynman parameters~\cite{Ghinculov:1994sd,Awramik:2006uz}, even box subloops~\cite{Song:2021vru,Freitas:2022hyp} such as in
\begin{align}
    \label{eq:HLbLeegg}
    \begin{gathered}
    \begin{tikzpicture}[scale=0.5]
        \draw (-2,1) -- (-1,1) -- (-1,-1) -- (-2,-1);
        \draw[thick] (0,-1) -- (1,-1) -- (1,1) -- (0,1) -- (0,-1);
        \draw[photon] (-1,-1) -- (0,-1) ;
        \draw[photon] (-1,1) -- (0,1) ;
        \draw[photon] (1,1) -- (2,1) ;
        \draw[photon] (1,-1) -- (2,-1) ;
    \end{tikzpicture}
    \end{gathered} \,\subset\,\Amp{n}{2}(ee\to\gamma\gamma)\,,
\end{align}
can be expressed through a dispersion relation for the self-energy~\cite{Bauberger:1994by}.
As a consequence, (H)LbL diagrams as in~\eqref{eq:HLbLeegg} could be covered by a version of disperon \ac{QED}.
This is particularly relevant as it 
would enable estimation of the impacts 
of \ac{HLbL} in $ee\to\gamma\gamma$ at \ac{NNLO}, as well as in $ee\to\gamma^*$ at \ac{NNNLO} (see also challenge~\hyperlink{HAD3}{HAD3}).

\end{itemize}

\section*{A Monte Carlo for MOLLER \texorpdfstring{\&}{&} P2}
The MOLLER experiment is approaching the start of data taking, yet a suitable Monte Carlo code is still missing.
Given the ongoing effort within \mcmule{} to realise the $ss$ contributions as described in Section~\ref{sec:ssasfirststep}, the first \ac{NNLO} \ac{EW} Monte Carlo code could be available in the coming years.

Given the percent-level effect of \ac{NLL} resummation for \ac{NLO} \ac{EW} effects in $A_{LR}$~\cite{Kollatzsch:2025pnp} (compared to MOLLER's precision as stated in Table~\ref{tab:experiments}), 
the \ac{NNLO} \ac{EW} effects have to be combined with a resummation of large logarithms at \ac{NLL} accuracy.
We have already outlined the challenges and necessary ingredients towards \ac{NNLO} \ac{EW} in Section~\ref{sec:NNLOEW}.
Combining them with a resummation at \ac{NLL} also requires the anomalous dimensions to be known in the corresponding renormalisation scheme.
Hence, a fully consistent implementation of \ac{NNLO}+\ac{NLL} \ac{EW} effects requires the interplay of many areas of research such as
\begin{itemize}
    \item efforts to overcome potential limitations by the availability of (massive) loop integrals for the $ss$ part, together with efforts towards realising \ac{LEFT} in automated amplitude and matrix-element tools (challenge~\hyperlink{EFT3}{EFT3}),
    \item efforts towards the complete set of two-loop anomalous dimensions in \ac{LEFT}~\cite{Buras:2000if, Morell:2024aml, Naterop:2024cfx, Aebischer:2025hsx, Naterop:2025lzc, Naterop:2025cwg} in a suitable scheme,
    \item availability of data or descriptions for non-perturbative hadronic effects in $\gamma$-$Z$ mixing (challenge~\hyperlink{HAD1}{HAD1}, and described in Section~\ref{sec:hadronicGZeffects}), potentially provided by a tool that satisfies our flexibility requirements (challenge~\hyperlink{HAD2}{HAD2}),
    \item a way of combining non-perturbative \ac{SM} input with \ac{LEFT} and its \ac{RGE} running (see Section~\ref{sec:hadronicGZeffects}), which is related to the efforts towards realising \ac{LEFT} in the region $770\,{\rm MeV} < \mu < 2\,{\rm GeV}$ (see Section~\ref{sec:beyondperturbation}),
\end{itemize}
that all need to be combined within a Monte Carlo tool.
This endeavour will define one of \mcmule{}'s main directions in the years to come.

Furthermore, the combination of the topics addressed throughout this thesis, together with  what we discussed above, naturally leads to the P2 experiment~\cite{Becker:2018ggl} that we have briefly mentioned in Section~\ref{sec:PVES}. 
P2 imposes precision demands similar to those of MOLLER (see also Table~\ref{tab:experiments}).
However, due to its hadronic targets (protons and $\prescript{12}{}{\text{C}}$), the challenges are amplified (see the \ac{PVES} reviews~\cite{Kumar:2013yoa,Erler:2014fqa,Souder:2015mlu}).
Ultimately, the required precision for \ac{EW} effects in $\ell p \to \ell p$ needs to be combined with a procedure to resum large \ac{EW} logarithms and the best possible \ac{QED} corrections\footnote{In fact, in~\cite{Engel:2023arz,Ronchi:2026Jlab} it was shown that, for some observables, in unpolarised $\ell p \to \ell p$ scattering, the \ac{NNLO} \ac{QED} effects exceed the size of the \ac{TPE} contributions.}, all within a Monte Carlo framework.
This is precisely the type of challenge \mcmule{} is now built for.

%% file: chapter/ap-tools-used.tex
\chapter{Tools used}
In this appendix, we list the tools that have been used to carry out the calculations presented within this thesis on top of \mcmule{} and its dependencies~\cite{Buccioni:2017yxi,Buccioni:2019sur,Denner:2016kdg,McMule:manual}.
\begin{itemize}
    \item {\tt Package-X}~\cite{Patel:2015tea,Patel:2016fam} together with {\tt PVReduce} and {\tt CollierLink} has been used thoroughly.
    Its source code has been made available at
    \begin{quote}
        \url{https://gitlab.com/mule-tools/package-x}
    \end{quote}
    This allowed us to modify and add private routines to better deal with challenges related to dimensional regularisation beyond one loop.
    \item Some algebra has been performed using {\tt Tracer}~\cite{Jamin:1991dp}.
    \item {\tt FeynArts}~\cite{Hahn:2000kx} and {\tt QGraf}~\cite{Nogueira:1991ex}, in combination with a private extension, have been used to generate amplitudes.
    \item {\tt FeynHelpers}~\cite{Shtabovenko:2016whf} and {\tt Fermat}~\cite{Fermat} were employed for calculating tensor decompositions.
    \item For the reduction of two-loop integrals, we have used {\tt LiteRed}~\cite{Lee:2012cn,Lee:2013mka}, {\tt Kira}~\cite{Lange:2025fba,Klappert:2020aqs} and {\tt Reduze}~\cite{vonManteuffel:2012np}.
    \item We have checked integrals numerically against {\tt FIESTA}~\cite{Smirnov:2021rhf}. 
\end{itemize}
We have also used other tools~\cite{Fevola:2023kaw,Fevola:2023fzn,PLDwrapper,Pak:2010pt,Jantzen:2012mw,Heinrich:2021dbf,Huber:2005yg,Huber:2007dx,Fuentes-Martin:2020zaz,Celis:2017hod} for specific subtasks, that have already been mentioned throughout this thesis.

%% file: chapter/ap-renormalisation.tex
\chapter{Material for EW effects}
In this appendix, we collect supplementary material around the calculation of \ac{EW} effects described in Chapter~\ref{chap:EW}.

\section{Input parameters} \label{sec:appendixinput}
The EW scale defines our starting point for the RGE and is fixed to the on-shell $Z$ boson mass
\begin{displaymath}
    \Mew =91.1880\,\text{GeV}\,.
\end{displaymath}
The LEFT parameters at the EW scale, obtained by matching LEFT onto the SM up to one-loop accuracy, are taken from \cite{Dekens:2019ept}. All SM parameters appearing in the matching conditions are renormalised in the $\overline{\text{MS}}$ scheme. We derive their values at $\mu=\Mew$ using the input parameters defined in {\tt DsixTools} \cite{Fuentes-Martin:2020zaz,Celis:2017hod}. The couplings and heavy masses are given by
\begin{align}
\label{eq:inputval}
\begin{split}
\begin{aligned}
    \bar{\alpha}&=1/127.90\,, & \alpha_s&=0.11850\,, & \hat{s}_W^2&=0.23151\,, \\
    M_Z&=91.486\,\text{GeV}\,, & M_H&=130.60\,\text{GeV}\,, & m_t&=169.00\,\text{GeV}\,.
\end{aligned}
\end{split}
\end{align}
After diagonalising the up-quark Yukawa matrix to arrive at the up-basis used in \cite{Dekens:2019ept}, and rephasing the unitary transformations to reach the standard phase convention, we obtain the CKM matrix
\begin{displaymath}
    V_{\text{CKM}}=\begin{pmatrix}
    0.9744-0.0174\,i & 0.2243-0.0039\,i & 0.0010-0.0033\,i \\
    -0.2241+0.0040\,i & 0.9735-0.0174\,i & 0.0422 \\
    0.0084-0.0033\,i & -0.0414 & 0.9991
    \end{pmatrix}\,.
\end{displaymath}
The light scales explicitly appear only in the matching conditions and RGEs for LEFT parameters of dimension less than 6. While their running is taken into account in the solutions of the RGEs for higher-dimensional operators, we choose to employ the usual \ac{PDG} values~\cite{ParticleDataGroup:2024cfk} for the masses of the light fermions when evaluating the matrix elements in regimes where RGE-improved perturbation theory is applicable.
We use
\begin{align}
\begin{split}
\begin{aligned}
    m_e&=0.510998950\,\text{MeV}\,, & m_{\mu}&=105.658375\,\text{MeV}\,, & m_{\tau}&=1.77686\,\text{GeV}\,, \\
    m_d&=4.7\,\text{MeV}\,, & m_s&=93.5\,\text{MeV}\,, & m_b&=4.183\,\text{GeV}\,, \\
    m_u&=2.16\,\text{MeV}\,, & m_c&=1.2730\,\text{GeV}\,.
\end{aligned}
\end{split}
\end{align}
The precise value of the light quark masses has no numerical impact on the results.
The left-handed neutrinos in the SM are assumed to be massless, i.e. the PMNS matrix is set to the unit matrix.

\section{Integrals for the hard-hard part}
\label{sec:tadintegrals}
For completeness, we present the tadpole integrals that are needed in order to evaluate the $hh$ part that was briefly discussed in Section~\ref{sec:hh}.
The integrals with three general masses are taken from~\cite{Davydychev:1992mt}.
Some limits with one or two masses can be found in~\cite{Berends:1994sa}.
We provide the explicit form of the integrals in the loop convention used by {\tt Package-X}~\cite{Patel:2015tea} that differs from the \mcmule{} convention introduced in~\eqref{eq:intro-mcmule-measure} at $\mathcal{O}(\epsilon)$, see also~\cite{Ulrich:2020frs},
\begin{align}
    \left[\mathrm{d}k\right]_X = \left[\mathrm{d}k\right] \frac{e^{\epsilon \gamma_E}}{\Gamma(1-\epsilon)}\,.
\end{align}
\subsection*{One-loop tadpole}
\begin{align}
\label{eq:defTtadpole}
T(M^2) &= \int \left[\mathrm{d}k_1\right]_X \frac{1}{\left(k^2_1 - M^2\right)} \\
&= \frac{M^2}{\epsilon} + M^2 \left(1+\ln \frac{\mu^2}{M^2} \right) + \frac{M^2}{12} \left(12+ \pi^2 + 12 \ln \frac{\mu^2}{M^2} + 6 \ln^2 \frac{\mu^2}{M^2}\right)\epsilon + \cO(\epsilon^2)  \notag
\end{align}

\subsection*{Two-loop tadpole}
\begin{align}
 I(M^2_1, M^2_2,M_3^2) 
   = \int \left[\mathrm{d}k_1\right]_X  \int \left[\mathrm{d}k_2\right]_X \frac{1}{\left(k^2_1 - M^2_1\right) \left(k^2_2 - M^2_2\right) (\left(k_1+k_2\right)^2-M_3^2)}
\end{align}

\begin{subequations}
\begin{align}
    I(M^2,0,0) &= - \frac{M^2}{2 \epsilon^2} - \frac{M^2}{2 \epsilon} \left(3 + 2 \ln\frac{\mu^2}{M^2}\right) \\
    &- \frac{M^2}{4} \left(14 + \pi^2 + 12 \ln \frac{\mu^2}{M^2} + 4 \ln^2 \frac{\mu^2}{M^2}\right)+ \cO(\epsilon)  \nonumber \\
    I(M_1^2,M_2^2,0) & = -\frac{M_1^2+M_2^2}{2 \epsilon^2} - \frac{1}{2\epsilon} \left(3 \left(M_1^2+M_2^2\right) + 2 M_1^2 \ln \frac{\mu^2}{M_1^2} + 2 M_2^2 \ln  \frac{\mu^2}{M_2^2}\right) \\
    &- \frac{M_1^2+ M_2^2}{12} \left(42+\pi^2\right) - M_1^2 \left(3+ \ln\frac{\mu^2}{M_1^2}\right) \ln\frac{\mu^2}{M_1^2} - M_2^2 \left(3+ \ln \frac{\mu^2}{M_2^2}\right) \ln\frac{\mu^2}{M_2^2} \nonumber\\
    &+ \frac{M_1^2}{2} \ln^2\frac{M_1^2}{M_2^2} + (M_1^2 - M_2^2) \text{Li}_2\left(1-\frac{M_1^2}{M_2^2}\right) + \cO(\epsilon)\nonumber \\
    I(M^2,M^2,M^2) &= - \frac{3}{2}\frac{M^2}{\epsilon^2}  - \frac{M^2}{4\epsilon} \left(18+12\ln \frac{\mu^2}{M^2}\right) \\
    &- \frac{1}{4} M^2 \left( 42 + \pi^2 - 8 \sqrt{3} \text{Cl}_2\left(\frac{\pi}{3}\right) +36 \ln \frac{\mu^2}{M^2}+12 \ln^2 \frac{\mu^2}{M^2}\right) + 
    \cO(\epsilon)\nonumber \\
    I(M_1^2,M_1^2,M_2^2) &= -\frac{2 M_1^2+ M_2^2}{2 \epsilon^2} - \frac{3}{2 \epsilon} \left(2 M_1^2 + M_2^2\right) -\frac{1}{\epsilon} \left(2 M_1^2 \ln \frac{\mu^2}{M_1^2}+M_2^2 \ln \frac{\mu^2}{M_2^2} \right) \\
    &-\frac{1}{12}\left(2 M_1^2 + M_2^2\right)\left(42+\pi^2 + 36 \ln\frac{\mu^2}{M_1^2} +12 \ln^2 \frac{\mu^2}{M_1^2}\right) \nonumber \\
    &-\frac{M_2^2}{2} \ln^2 \frac{M_2^2}{M_1^2} + M_2^2 \ln \frac{M_2^2}{M_1^2} \left(3+2 \ln \frac{\mu^2}{M_1^2}\right)\nonumber \\
    &+ 2 M_2 
    \sqrt{4 M_1^2 - M_2^2} \text{Cl}_2\left(2 \arcsin{\frac{M_2}{2 M_1}}\right)+ 
    \cO(\epsilon) \quad \text{if} \quad M^2_2 < 4 M_1^2\nonumber
\end{align}
\end{subequations}
$\text{Cl}_2(x)$ is the Clausen function of order two.

%% file: chapter/ap-DET.tex
\chapter{Material for disperon QED}
In this appendix, we collect supplementary material around the disperon \ac{QED} method developed throughout Chapter~\ref{chap:hadrons}.

\section{Derivation of the dispersion relation}\label{sec:disp-proof}

\begin{figure}
    \centering
    \begin{tikzpicture}
        \def\delta{0.1}
        \def\th{0.5}
        \def\R{2}
        \def\theta{atan(\delta/\R)}
        \draw[->](-2.3,0) -- (2.3,0);
        \draw[->](0,-2.3) -- (0,2.3);
        
        \begin{scope}[decoration={markings,mark=at position 0.5 with {\arrow{>}}}]
            \draw[postaction={decorate}] (\th,\delta) -- (\R,\delta);
            \centerarc[](\th,0)(270:90:\delta);
            \centerarc[postaction={decorate}](0,0)({\theta}:{360-\theta}:\R);
            \draw[postaction={decorate}] (\R,-\delta) -- (\th,-\delta);
        \end{scope}
    \end{tikzpicture}
    \caption{The contour $\mathcal{C}$ for the dispersion relation.}
    \label{fig:contour}
\end{figure}
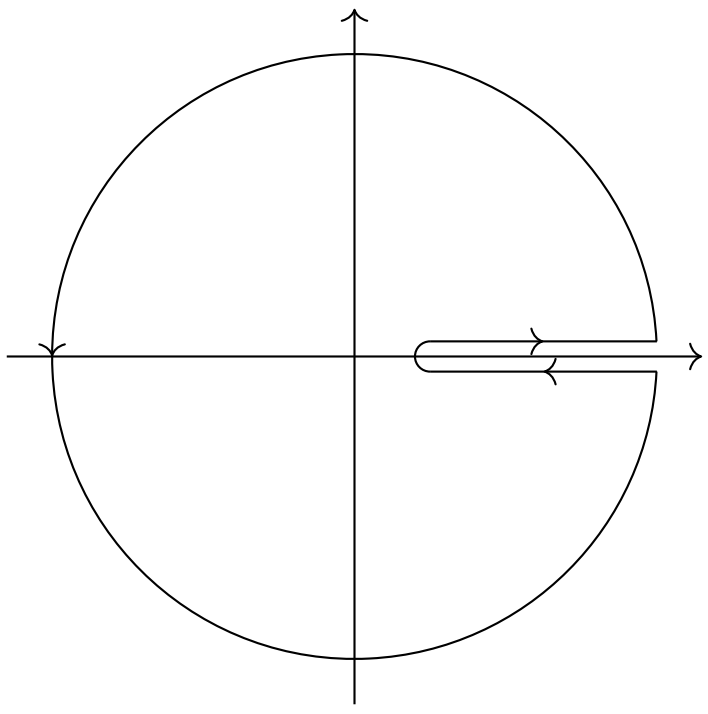

For completeness we repeat the derivation of the dispersion relation for a function $F(s)$ which will help us understand what requirements this function needs to fulfil. Our discussion follows closely~\cite{Colangelo:2025sah,Jegerlehner:2017gek,Kniehl:1996rh}. 
To start with, 
$F(s)$ shall be analytic in the $s$-plane except for a cut along the positive real axis starting at some finite $s=\sth$.
This means that Cauchy's integral formula is applicable
\begin{align}
    F(s+i\delta) 
        = \frac{1}{2\pi i} \oint_{\mathcal{C}} \frac{F(\dpone)}{\dpone-s} \D \dpone
        = \frac{1}{2\pi i} \Bigg(
            \int_{\sth+i\delta}^{R+i\delta} + \int_\text{large arc} - \int_{\sth-i\delta}^{R-i\delta} + \int_\text{small arc}
          \Bigg) \frac{F(\dpone)}{\dpone-s} \D \dpone\,,
\end{align}
where the integration contour $\mathcal{C}$ is defined as shown in Figure~\ref{fig:contour} and $s$ is inside the contour.
Assuming the function is well-behaved around threshold (for example by being linear or constant), the integral over the small arc vanishes as $\delta\to0$.
Similarly, if $F$ falls off fast enough ($\dpone^{-1-\epsilon}$ for $\epsilon > 0$) as $|\dpone|\to\infty$, the large arc vanishes as well.
Therefore,
\begin{align}
    F(s) = \lim_{\delta\to0^+} F(s+i\delta) 
        = \lim_{\delta\to0^+}\frac{1}{2\pi i} \Bigg(
            \int_{\sth+i\delta}^{\infty} - \int_{\sth-i\delta}^{\infty}
          \Bigg) \frac{F(\dpone)}{\dpone-s} \D \dpone\,.
\end{align}
We can combine the two integrals
\begin{align}
    F(s)
       = \lim_{\delta\to0^+} \frac1{2\pi i} \int_\sth^\infty \frac{F(\dpone+i\delta)-F(\dpone-i\delta)}{\dpone-s-i\delta} \D \dpone
       = \lim_{\delta\to0^+} \frac1{\pi} \int_\sth^\infty \frac{\Im \, F(\dpone)}{\dpone-s-i\delta} \D \dpone\, .
\end{align}
In the last step we have used the Schwarz reflection principle
\begin{align}
F(s^*) = F^*(s)\quad \forall\, s\, \text{except the cut}\,,
\end{align}
which requires $F(s)$ to be real for real-valued $s$ below the threshold.
Hence, $F(\dpone+i\delta)-F(\dpone-i\delta) = 2i\,\Im\,F(\dpone)$ for $\delta\to0$.
However, the functions we consider often do not fall off quickly enough, i.e.~$F(s)$ does not scale like $s^{-1-\epsilon}$.
Instead, we use a (once) subtracted dispersion relation and decompose $F(s) \to (F(s)-F(0))/s$
\begin{align}
    \frac{F(s)-F(0)}{s} = \lim_{\delta\to0^+} \frac1{\pi} \int_\sth^\infty \frac{\Im \,F(\dpone) - \Im\,F(0)}{\dpone-s-i\delta} \frac{\D \dpone}{\dpone}\,.
\end{align}
Often, we have $F(0)=0$ (e.g.~in the case of \ac{VP} corrections) or $F(0)=1$ (in the case of form factors).
Under this assumption we can further simplify
\begin{align}
    \frac{F(s) - F(0)}{s} = - \lim_{\delta\to0^+} \frac1{\pi} \int_\sth^\infty \frac{\Im \, F(\dpone)}{s-\dpone+i\delta} \frac{\D \dpone}\dpone\,.
\end{align}

In summary, the (once-subtracted) dispersion relation requires that $F(s)$ is analytic except for $s>\sth$ along the real axis, is real for real-valued $s$ below the threshold, falls off faster than $F\sim s^{-\epsilon}$ for any $\epsilon>0$, and is well-behaved around the threshold.

\section{Renormalisation constants in disperon QED}
\label{sec:renormalisation}
Including a disperon of mass $\sqrt{\dpone}$ does add additional terms to the QED renormalisation constants.
In total, the vertex and mass renormalisation read
\begin{subequations}
\label{eq:changedrenormconstants}
\begin{alignat}{2}
    \delta Z^{(1)}_2(\sqrt{\dpone}) & = \frac{\alpha}{2\pi} \left(\frac{\mu^2}{m^2}\right)^\epsilon && \left[
        - 2 - \frac{3}{2 \epsilon} \right. \nonumber\\
        & &&-\frac{3\left(4m^4 + 2m^2 \dpone - \dponesq\right)}{2 m^2 (4 m^2 - \dpone)} \, \text{DiscB}(m^2,m,\sqrt{\dpone})  \\
       & &&+  \left.\left(1-\frac{3 \dponesq}{4 m^4}\right) \ln\left(\frac{m^2}{\dpone}\right)
        - 2 - \frac{1}{2 \epsilon} - \frac{3 \dpone}{2 m^2} 
    \right]\,, \nonumber\\
    \delta Z^{(1)}_m (\sqrt{\dpone}) & = \frac{\alpha}{2\pi} \left(\frac{\mu^2}{m^2}\right)^\epsilon && \left[ - 2 - \frac{3}{2 \epsilon} \right. \nonumber\\
        & && -\frac{1}{4}\left(4+\frac{2\dpone}{m^2}\right)\text{DiscB}(m^2,m,\sqrt{\dpone})  \\
    & && -\left.\frac{\dponesq}{4 m^4} \ln\left(\frac{m^2}{\dpone}\right) - \frac{1}{4} \left(8 + \frac{6}{\epsilon}+ \frac{2 \dpone}{m^2} \right) \right]\,, \nonumber
\end{alignat}
\end{subequations}
where we have used from {\tt Package-X}
\begin{align}
\text{DiscB}(m^2,m,\sqrt{\dpone}) = \frac{\sqrt{\dpone\left(\dpone-4 m^2\right)}}{m^2} \ln\left(\frac{\dpone+\sqrt{\dpone\left(\dpone-4 m^2\right)}}{2 m \sqrt{\dpone}}\right)\,.
\end{align}
The first lines of~\eqref{eq:changedrenormconstants} contain the pure \ac{QED} contribution.
The \acp{CT} in~\eqref{eq:changedrenormconstants} are given in the \ac{HV} scheme.
As discussed in Section~\ref{sec:openloops}, they need to be combined with the rational \acp{CT} before being passed to \OpenLoops{}.

\section{Feynman rules of DET}
\label{sec:feynmanrules}
Here, we collect the Feynman rules for the operators in the DET Lagrangian~\eqref{eq:Lmatch}.
We include rules for the process $e^-(p_1)e^+(p_2)(\ell^+(p_3) \ell^-(p_4))\to\pi^-(q_1)\pi^+(q_2)(\gamma(q_3))$
\begin{alignat}{2}
     \fourpointsixd{1}\quad&=\quad -i (\gamma_\mu)(q_1-q_2)^\mu\,,
    &&\fivepointsixd{1}\quad=\quad 2ie(\gamma_\mu)\,,\\
     \fourpointeightd{1}\quad&=\quad -i (p_1+p_2)^2 \,(\gamma_\mu)(q_1-q_2)^\mu\,,  \quad 
     &&\fivepointeightd{1}\quad=\quad 2ie\,(p_1+p_2)^2\,(\gamma_\mu)\,, \\
     \sixpoint{1}\quad&=\quad i\,(\gamma_\mu)[\gamma^\mu]\,,
\end{alignat}
as well as for $e^-(p_1)e^+(p_2)\to\ell^-(q_1)\ell^+(q_2)$
\begin{align}
        \hvpsix{1}\quad&=\quad i\,(\gamma_\mu)[\gamma^\mu]\,, \\
     \hvpeight{1}\quad&=\quad -i\,(p_1+p_2)^2 (\gamma_\mu)[\gamma^\mu]\,.
\end{align}
This process specification means that the momenta $p_i$ are considered as incoming, the momenta $q_i$ as outgoing.
Additionally, the Wilson coefficients $C_i$ have to be included in the Feynman rule. 
This was done, for example, in~\eqref{eq:examplesoft}.